\documentclass[11pt,oneside]{book}

\usepackage[margin=1in]{geometry}
\usepackage{amsmath,amssymb,amsthm,mathtools,bm,mathrsfs}
\usepackage{booktabs,array,enumitem}
\usepackage{tikz}
\usetikzlibrary{arrows.meta,patterns,decorations.pathmorphing,calc,positioning}
\usepackage[hidelinks]{hyperref}
\usepackage{doi}
\usepackage{microtype}
\usepackage{graphicx}

\theoremstyle{definition}
\newtheorem*{definition}{Definition}
\theoremstyle{plain}
\newtheorem*{theorem}{Theorem}
\theoremstyle{remark}

\newcommand{\dd}{\mathrm{d}}
\newcommand{\D}{\mathrm{D}}

\title{Twenty-Three Lectures on General Relativity}
\author{
    William H. Kinney\\[6pt]
    Department of Physics\\
    University at Buffalo\\
    State University of New York
}
\date{\today}

\begin{document}
\frontmatter
\maketitle

\chapter*{Preface}
\addcontentsline{toc}{chapter}{Preface}

These lecture notes are the product of my semesters teaching PHY555: General Relativity at the University at Buffalo. Over time, I have collected hundreds of pages of handwritten notes, some dating as far back as when I was in graduate school. Since they were collected organically over many years, they were a mess of conflicting sign conventions and other notational inconsistencies, and cleaning them up was a daunting job. Enter ChatGPT and Claude. GPT-6 was able to ingest scans of the handwritten notes and convert them reliably into LaTeX, applying a consistent set of conventions as it went along. I found that Claude Opus 5.5 was markedly superior at translating the hand-drawn sketches into TikZ, and most of the figures were made with Claude, a few using GPT.

When I was a student, I had to take three runs at General Relativity before I felt like I understood the subject. The first time was as an undergrad at Princeton, taught by Ed Turner using Misner, Thorne and Wheeler~\cite{MisnerThorneWheeler1973} as a text. I struggled with the course. I took GR again in grad school from Walter Wyss, who used no textbook at all.\footnote{A story about Walter was that he was in the process of putting back cocktails at the CU Boulder Physics Department Christmas party, and some tool graduate student informed him, ``You know, alcohol kills brain cells.'' Without missing a beat, Walter growled, ``Only the \textit{weak ones}.'' He taught relativity using a similar philosophy.} Finally, I sat down and worked through Weinberg's \textit{Gravitation and Cosmology}~\cite{Weinberg1972} on my own. It finally clicked. Weinberg was famous for doing things his own way, and his book is sometimes dismissed because it eschews the more mathematically elegant coordinate-free approach, but it has the crucial advantage that it emphasizes application, and teaches you how to actually calculate physical results as a first priority. When I first taught General Relativity myself in 2007, I assigned Weinberg as the text, and my approach through much of the notes mirrors his pragmatic style. (There is, for example, no mention of differential forms or the wedge product.) In later iterations of the course I switched to the friendlier and more modern \textit{Spacetime and Geometry} by Sean Carroll~\cite{Carroll2004}. The long formal digression in Chapters 3--6 closely follows Chapter 2 of Carroll, and is worth it for no other reason than providing a definition of a tensor deeper than ``a tensor is something that transforms like a tensor.'' These chapters can be skipped by the reader in a hurry to get to concrete calculations. The more advanced material in the later notes is additionally sourced from Wald's \textit{General Relativity}~\cite{Wald1984} and the classic \textit{The Large-Scale Structure of Spacetime} by Hawking and Ellis~\cite{HawkingEllis1973}. These notes use sign conventions consistent with Carroll. 

The notes have been thoroughly tested in the field: I taught from the notes as I compiled them, and refined them as necessary based on experience in the classroom. They are aimed at graduate or advanced undergraduate students learning General Relativity for the first time. Accordingly, I begin each semester with a review of Special Relativity: those notes can be found in \textit{Special Relativity Boot Camp}~\cite{BootCamp}. (The Special Relativistic treatment of Rindler Space in \textit{Boot Camp} complements the General Relativistic treatment in Chapter 18 here.) Together, they form the basis of a one-semester introductory lecture course in  relativity. 

\tableofcontents
\mainmatter

\chapter*{Conventions and Notation}
\addcontentsline{toc}{chapter}{Conventions and Notation}

These lectures use a single set of conventions throughout.  Greek indices
\(\mu,\nu,\ldots\) run over spacetime coordinates \(0,1,2,3\), while Latin
indices \(i,j,\ldots\) run over spatial coordinates \(1,2,3\).  Repeated
upper and lower indices are summed.

The metric has signature
\begin{equation}
    g_{\mu\nu}\sim(-,+,+,+),
    \qquad
    \eta_{\mu\nu}=\operatorname{diag}(-1,1,1,1),
\end{equation}
but the proper-time line element is defined with an explicit minus sign,
\begin{equation}
    \boxed{ds^2=-g_{\mu\nu}\,dx^\mu dx^\nu}.
\end{equation}
Thus \(ds^2>0\) on timelike worldlines and a timelike four-velocity obeys
\begin{equation}
    u^\mu\equiv\frac{dx^\mu}{ds},
    \qquad
    u^\mu u_\mu=-1.
\end{equation}
Proper time is denoted by \(s\).  A general affine parameter is denoted by
\(\tau\); for null geodesics it replaces proper time.

Partial derivatives may be written with commas and covariant derivatives
with semicolons,
\begin{equation}
    A_{\mu,\nu}\equiv\partial_\nu A_\mu,
    \qquad
    A_{\mu;\nu}\equiv\nabla_\nu A_\mu.
\end{equation}
The Levi--Civita connection is
\begin{equation}
    \Gamma^\rho{}_{\mu\nu}
    =\frac12 g^{\rho\sigma}
    \left(
        \partial_\mu g_{\sigma\nu}
        +\partial_\nu g_{\sigma\mu}
        -\partial_\sigma g_{\mu\nu}
    \right).
\end{equation}

The Riemann tensor is defined by
\begin{equation}
    \boxed{
    R^\rho{}_{\sigma\mu\nu}
    =
    \partial_\nu\Gamma^\rho{}_{\sigma\mu}
    -\partial_\mu\Gamma^\rho{}_{\sigma\nu}
    +\Gamma^\rho{}_{\nu\lambda}\Gamma^\lambda{}_{\sigma\mu}
    -\Gamma^\rho{}_{\mu\lambda}\Gamma^\lambda{}_{\sigma\nu}
    }.
\end{equation}
With this definition,
\begin{equation}
    [\nabla_\mu,\nabla_\nu]A^\rho
    =-R^\rho{}_{\sigma\mu\nu}A^\sigma,
\end{equation}
and the geodesic-deviation equation is
\begin{equation}
    \frac{D^2 n^\mu}{Ds^2}
    =R^\mu{}_{\nu\lambda\rho}u^\nu n^\lambda u^\rho.
\end{equation}
The Ricci tensor and scalar curvature are
\begin{equation}
    R_{\mu\nu}\equiv R^\lambda{}_{\mu\lambda\nu},
    \qquad
    R\equiv g^{\mu\nu}R_{\mu\nu}.
\end{equation}
The Einstein tensor is
\begin{equation}
    G_{\mu\nu}\equiv R_{\mu\nu}-\frac12g_{\mu\nu}R,
\end{equation}
and the Einstein field equations are
\begin{equation}
    \boxed{G_{\mu\nu}=-8\pi G\,T_{\mu\nu}}
\end{equation}
in units with \(c=1\), or \(-8\pi G T_{\mu\nu}/c^4\) when factors of \(c\)
are restored.  Unless otherwise stated, the notes use \(c=1\) while
retaining \(G\) explicitly.

For a perfect fluid,
\begin{equation}
    T^{\mu\nu}=p\,g^{\mu\nu}+(\rho+p)u^\mu u^\nu,
\end{equation}
and the projector orthogonal to a unit timelike vector \(u^\mu\) is
\begin{equation}
    \lambda^{\mu\nu}=g^{\mu\nu}+u^\mu u^\nu.
\end{equation}
These definitions fix all sign-sensitive formulas used below.

\chapter{The Principle of Equivalence}
\label{chap:lecture06}

\section{Principle of Equivalence}

The Minkowski metric is
\begin{equation}
    \eta_{\mu\nu}
    =
    \operatorname{diag}(-1,1,1,1),
\end{equation}
with proper time defined by
\begin{equation}
    ds^2=-\eta_{\mu\nu}\,dx^\mu dx^\nu.
\end{equation}
Thus timelike intervals have \(ds^2>0\).

At every spacetime point in a gravitational field, it is possible to
construct a coordinate system in a small region around the point such
that the laws of nature are the same as those in an unaccelerated frame
with no gravitation. Such a coordinate system is called \emph{locally
inertial}.

\subsection*{Example: Uniform Gravitational Field}

The equation of motion is
\begin{equation}
    \frac{d^2\vec{x}}{dt^2}=\vec{g}.
\end{equation}

Take
\begin{equation}
    \vec{x}\,'\equiv \vec{x}-\frac{1}{2}\vec{g}\,t^2.
\end{equation}
Then
\begin{equation}
    \frac{d\vec{x}\,'}{dt}
    =
    \frac{d\vec{x}}{dt}-\vec{g}\,t,
\end{equation}
and therefore
\begin{equation}
    \frac{d^2\vec{x}\,'}{dt^2}
    =
    \frac{d^2\vec{x}}{dt^2}-\vec{g}
    =0.
\end{equation}
Thus the acceleration vanishes in the primed coordinate system.

\section{Geometric Interpretation}

General spacetime is a curved manifold. Coordinates on the curved
manifold will be denoted by \(x^\mu\). In a sufficiently small
neighborhood of any point, the manifold is approximately flat, and we
can introduce locally flat coordinates \(\xi^\mu\).

\begin{center}
\begin{tikzpicture}[>={Stealth[length=2.5mm]}, thick]
  \def\MX(#1,#2){1.15*(#1) + 0.25*(#2) + 0.25*sin(60*(#2))}
  \def\MY(#1,#2){0.9*(#2) + 0.55*sin(45*(#1)) - 0.05*(#1)}
  \foreach \t in {0,0.75,...,3.0}
    \draw plot[domain=0:6, samples=60, variable=\s] ({\MX(\s,\t)}, {\MY(\s,\t)});
  \foreach \s in {0.6,1.8,...,5.4}
    \draw plot[domain=-0.3:3.3, samples=40, variable=\t] ({\MX(\s,\t)}, {\MY(\s,\t)});

  \coordinate (P) at ({\MX(1.8,1.5)}, {\MY(1.8,1.5)});
  \draw[fill=white] (P) circle (3pt);

  \def\L{2.1}
  \coordinate (Q) at (0.2,-3.6);           
  \draw[fill=gray!8] (Q) rectangle ++(\L,\L);
  \foreach \k in {1,2}
    \draw ($(Q)+(\k*\L/3,0)$) -- ++(0,\L)
          ($(Q)+(0,\k*\L/3)$) -- ++(\L,0);
  \draw[line width=1.5pt] (Q) rectangle ++(\L,\L);
  \fill ($(Q)+(\L/2,\L/2)$) circle (1.8pt);

  \draw[->, thin] (P) -- ($(Q)+(0.05,\L-0.05)$);
  \draw[->, thin] (P) -- ($(Q)+(\L-0.05,\L-0.05)$);

  \node[anchor=west] (xl) at (7.7,2.9) {coordinates $x^\mu$};
  \draw[->, thin] (xl.west) -- ({\MX(5.4,2.6)+0.15}, {\MY(5.4,2.6)});
  \node[anchor=west] (xil) at (3.2,-3.0) {coordinates $\xi^\mu$};
  \draw[->, thin] (xil.west) -- ($(Q)+(\L+0.08,\L/2+0.1)$);
\end{tikzpicture}
\end{center}

\subsection*{Example: Sphere}

For example, a small patch on the surface of a sphere can be
approximated by a flat coordinate grid. Call the coordinate system on the curved surface \(x^\mu\).
For a sphere, one might have
\[
    x^\mu=(\theta,\phi).
\]
About any point \(P\), construct locally flat coordinates \(\xi^\mu\).

\begin{center}
\begin{tikzpicture}[thick, line join=round]
  \def\R{3}  \def\e{25}
  \def\SX(#1,#2){\R*cos(#1)*sin(#2)}
  \def\SY(#1,#2){\R*sin(#1)*cos(\e) - \R*cos(#1)*cos(#2)*sin(\e)}

  \fill[gray!8] (-\R,0) arc[start angle=180, end angle=0, radius=\R]
    arc[start angle=0, end angle=-180, x radius=\R, y radius={\R*sin(\e)}] -- cycle;

  \draw[dashed, thin] (\R,0) arc[start angle=0, end angle=180, x radius=\R, y radius={\R*sin(\e)}];
  \draw (-\R,0) arc[start angle=180, end angle=360, x radius=\R, y radius={\R*sin(\e)}];
  \draw (-\R,0) arc[start angle=180, end angle=0, radius=\R];

  \foreach \a in {30, 60} {
    \pgfmathsetmacro{\L}{acos(-tan(\a)*tan(\e))}
    \draw plot[domain=-\L:\L, samples=60, variable=\b] ({\SX(\a,\b)}, {\SY(\a,\b)});
  }
  \foreach \b in {-70, -35, 0, 35, 70}
    \draw plot[domain=0:90, samples=40, variable=\a] ({\SX(\a,\b)}, {\SY(\a,\b)});

  \def\az{40} \def\bz{52} \def\da{5} \def\db{7}
  \draw[fill=gray!35, thin]
    plot[domain=\bz-\db:\bz+\db, samples=8, variable=\b] ({\SX(\az-\da,\b)}, {\SY(\az-\da,\b)})
    -- plot[domain=\az-\da:\az+\da, samples=8, variable=\a] ({\SX(\a,\bz+\db)}, {\SY(\a,\bz+\db)})
    -- plot[domain=\bz+\db:\bz-\db, samples=8, variable=\b] ({\SX(\az+\da,\b)}, {\SY(\az+\da,\b)})
    -- plot[domain=\az+\da:\az-\da, samples=8, variable=\a] ({\SX(\a,\bz-\db)}, {\SY(\a,\bz-\db)})
    -- cycle;

  \def\L{1.5}
  \coordinate (G) at (3.4,2.4);   
  \draw[thin] ({\SX(\az+\da,\bz-\db)}, {\SY(\az+\da,\bz-\db)}) -- (G) ++(0,\L);
  \draw[thin] ({\SX(\az-\da,\bz-\db)}, {\SY(\az-\da,\bz-\db)}) -- (G);
  \draw[fill=gray!8] (G) rectangle ++(\L,\L);
  \foreach \k in {1,2} {
    \draw[thin] (G) ++(\k*\L/3,0) -- ++(0,\L);
    \draw[thin] (G) ++(0,\k*\L/3) -- ++(\L,0);
  }
  \draw[line width=1.4pt] (G) rectangle ++(\L,\L);
\end{tikzpicture}
\end{center}

\begin{definition}[Locally flat coordinates]
For an event \(P\), with global coordinates
\[
    x^\mu(P)=X^\mu,
\]
we can choose locally inertial coordinates \(\xi^\alpha\) centered at
\(P\).  In these coordinates,
\begin{equation}
    g_{\alpha\beta}(P)=\eta_{\alpha\beta},
    \qquad
    g_{\alpha\beta,\gamma}(P)=0.
\end{equation}
For an infinitesimal displacement from \(P\), the proper-time interval is
\begin{equation}
    ds^2
    =
    -\eta_{\alpha\beta}\,d\xi^\alpha d\xi^\beta
    +\mathcal{O}(d\xi^4),
\end{equation}
where
\[
    \eta_{\alpha\beta}=\operatorname{diag}(-1,1,1,1).
\]
\end{definition}

\section{Tensor Analysis}

\subsection{Coordinate Transformations}

\subsection*{Example: Rotations}

Consider a rotation in two dimensions:
\begin{equation}
    \begin{pmatrix}
        x'\\
        y'
    \end{pmatrix}
    =
    \begin{pmatrix}
        \cos\theta & -\sin\theta\\
        \sin\theta & \cos\theta
    \end{pmatrix}
    \begin{pmatrix}
        x\\
        y
    \end{pmatrix}.
\end{equation}
Thus
\begin{align}
    x' &= x\cos\theta-y\sin\theta,\\
    y' &= x\sin\theta+y\cos\theta.
\end{align}

In tensor notation, write
\begin{equation}
    (x')^i=\Lambda^i{}_j x^j.
\end{equation}
Thus
\begin{align}
    x' &= \Lambda^1{}_1 x+\Lambda^1{}_2 y,\\
    y' &= \Lambda^2{}_1 x+\Lambda^2{}_2 y.
\end{align}

\subsection{General Coordinate Systems and the Affine Connection}

Take a freely falling massive particle traveling on a world line
parameterized by its proper time \(s\). By the principle of equivalence,
at any given point \(P\) on the world line we can construct a locally
inertial coordinate system \(\{\xi^\alpha\}\) such that, at \(P\), 
\begin{equation}
    \frac{d^2\xi^\alpha}{ds^2}=0.
\end{equation}

Now transform to a general coordinate system \(\{x^\mu\}\):
\begin{equation}
    d\xi^\alpha
    =
    \frac{\partial \xi^\alpha}{\partial x^\mu}\,dx^\mu,
\end{equation}
so that
\begin{equation}
    \frac{d\xi^\alpha}{ds}
    =
    \frac{\partial \xi^\alpha}{\partial x^\mu}
    \frac{dx^\mu}{ds}.
\end{equation}
Differentiating once more,
\begin{align}
    \frac{d^2\xi^\alpha}{ds^2}
    &=
    \frac{\partial \xi^\alpha}{\partial x^\mu}
    \frac{d^2x^\mu}{ds^2}
    +
    \left[
        \frac{d}{ds}
        \left(
            \frac{\partial \xi^\alpha}{\partial x^\mu}
        \right)
    \right]
    \frac{dx^\mu}{ds}
    \\
    &=
    \frac{\partial \xi^\alpha}{\partial x^\mu}
    \frac{d^2x^\mu}{ds^2}
    +
    \frac{\partial^2\xi^\alpha}
         {\partial x^\mu\partial x^\nu}
    \frac{dx^\mu}{ds}
    \frac{dx^\nu}{ds}
    =0.
\end{align}

Multiply by \(\partial x^\lambda/\partial\xi^\alpha\), with summation
over \(\alpha\):
\begin{align}
    &\left(
        \frac{\partial x^\lambda}{\partial\xi^\alpha}
        \frac{\partial\xi^\alpha}{\partial x^\mu}
    \right)
    \frac{d^2x^\mu}{ds^2}
    \\
    &\qquad
    +
    \left[
        \frac{\partial x^\lambda}{\partial\xi^\alpha}
        \frac{\partial^2\xi^\alpha}
             {\partial x^\mu\partial x^\nu}
    \right]
    \frac{dx^\mu}{ds}
    \frac{dx^\nu}{ds}
    =0.
\end{align}
Since
\[
    \frac{\partial x^\lambda}{\partial\xi^\alpha}
    \frac{\partial\xi^\alpha}{\partial x^\mu}
    =\delta^\lambda{}_\mu,
\]
we have
\begin{equation}
    \frac{d^2x^\lambda}{ds^2}
    +
    \left[
        \frac{\partial x^\lambda}{\partial\xi^\alpha}
        \frac{\partial^2\xi^\alpha}
             {\partial x^\mu\partial x^\nu}
    \right]
    \frac{dx^\mu}{ds}
    \frac{dx^\nu}{ds}
    =0.
\end{equation}

\subsection*{Affine Connection}

At the point \(P\), where the \(\xi^\alpha\) coordinates are locally
inertial, the affine connection in the \(x^\mu\) coordinates is
\begin{equation}
    \Gamma^\lambda{}_{\mu\nu}(P)
    =
    \left.
    \frac{\partial x^\lambda}{\partial\xi^\alpha}
    \frac{\partial^2\xi^\alpha}
         {\partial x^\mu\partial x^\nu}
    \right|_{P}.
\end{equation}
We will show in Section \ref{sec:MetricCompatibility} that the affine connection can be written directly from the 
metric and its first derivatives.

\subsection*{Geodesic Equation}

Applying the same construction at every point along the world line, the
equation of motion for a freely falling massive particle in an arbitrary
coordinate system \(\{x^\mu\}\) is therefore
\begin{equation}
    \frac{d^2x^\lambda}{ds^2}
    +
    \Gamma^\lambda{}_{\mu\nu}
    \frac{dx^\mu}{ds}
    \frac{dx^\nu}{ds}
    =0.
\end{equation}

\subsection{Transformation of the Metric}

At \(P\), the metric tensor in the locally inertial coordinate system
\(\{\xi^\alpha\}\) is the Minkowski metric \(\eta_{\alpha\beta}\):
\begin{equation}
    ds^2
    =
    -\eta_{\alpha\beta}\,d\xi^\alpha d\xi^\beta.
\end{equation}
Using
\[
    d\xi^\alpha
    =
    \frac{\partial\xi^\alpha}{\partial x^\mu}\,dx^\mu,
\]
we obtain
\begin{align}
    ds^2
    &=
    -\eta_{\alpha\beta}
    \frac{\partial\xi^\alpha}{\partial x^\mu}
    \frac{\partial\xi^\beta}{\partial x^\nu}
    dx^\mu dx^\nu
    \\
    &=
    -g_{\mu\nu}\,dx^\mu dx^\nu.
\end{align}
Therefore
\begin{equation}
    \boxed{
    g_{\mu\nu}
    =
    \eta_{\alpha\beta}
    \frac{\partial\xi^\alpha}{\partial x^\mu}
    \frac{\partial\xi^\beta}{\partial x^\nu}
    }.
\end{equation}

\subsection*{Subtlety}

The above relationship holds only at the point \(P\) where we have
erected our locally flat coordinate system \(\{\xi^\alpha\}\). Calling
the coordinates of \(P\) \(X^\mu\), more properly,
\begin{equation}
    g_{\mu\nu}(X)
    =
    \left.
    \eta_{\alpha\beta}
    \frac{\partial\xi^\alpha}{\partial x^\mu}
    \frac{\partial\xi^\beta}{\partial x^\nu}
    \right|_{x=X}.
\end{equation}

\chapter{Covariant Dynamics}
\label{chap:lecture07}

\section{Locally Inertial Coordinates and Tensors}

\subsection{Locally inertial coordinates}

\begin{theorem}[Locally inertial coordinates]
Specification of the metric \(g_{\mu\nu}\) and the affine connection
\(\Gamma^\lambda{}_{\mu\nu}\) at a point \(P\) is sufficient to determine
a locally inertial coordinate system \(\{\xi^\alpha\}\) at \(P\), through
quadratic order in \(x^\mu-X^\mu\), up to a Lorentz transformation.

\end{theorem}

\begin{proof}
Taylor-expand the locally inertial coordinates about \(P\), whose
coordinates in the \(x^\mu\) system are \(X^\mu\):
\begin{align}
    \xi^\alpha(x)
    ={}&
    \xi^\alpha(X)
    +\left.
      \frac{\partial \xi^\alpha}{\partial x^\mu}
     \right|_{X}
      (x^\mu-X^\mu)
\nonumber\\
    &+
    \frac{1}{2}
    \left.
      \frac{\partial^2\xi^\alpha}
           {\partial x^\mu\partial x^\nu}
    \right|_{X}
    (x^\mu-X^\mu)(x^\nu-X^\nu)
    +\cdots .
\end{align}
At \(P\), the connection in the \(x^\mu\) coordinates is related to the
locally inertial coordinates by
\begin{equation}
    \Gamma^\lambda{}_{\mu\nu}
    =
    \frac{\partial x^\lambda}{\partial\xi^\alpha}
    \frac{\partial^2\xi^\alpha}
         {\partial x^\mu\partial x^\nu}.
\end{equation}
Therefore
\begin{equation}
    \frac{\partial\xi^\beta}{\partial x^\lambda}
    \Gamma^\lambda{}_{\mu\nu}
    =
    \frac{\partial^2\xi^\beta}
         {\partial x^\mu\partial x^\nu},
\end{equation}
and the quadratic coefficient is fixed once the linear transformation
is known.

The remaining linear coefficient is constrained by the metric:
\begin{equation}
    g_{\mu\nu}(X)
    =
    \eta_{\alpha\beta}
    \left.
    \frac{\partial\xi^\alpha}{\partial x^\mu}
    \frac{\partial\xi^\beta}{\partial x^\nu}
    \right|_{X}.
\end{equation}
This determines the linear transformation up to a Lorentz
transformation, since
\begin{equation}
    \Lambda^\alpha{}_\mu
    \Lambda^\beta{}_\nu
    \eta_{\alpha\beta}
    =
    \eta_{\mu\nu}.
\end{equation}
Thus \(g_{\mu\nu}\) and \(\Gamma^\lambda{}_{\mu\nu}\) determine the
locally inertial coordinates through quadratic order, apart from the
expected freedom to choose a local Lorentz frame.
\end{proof}

\subsection{Definition of a tensor}

A quantity
\[
    T^{\alpha_1\ldots\alpha_r}{}_{\beta_1\ldots\beta_s}
\]
is a tensor of type \((r,s)\) if, under a coordinate transformation
\(x^\mu\rightarrow x^{\mu'}\), it transforms as
\begin{align}
T^{\alpha'_1\ldots\alpha'_r}{}_{\beta'_1\ldots\beta'_s}
={}&
\left(
\frac{\partial x^{\alpha'_1}}{\partial x^{\alpha_1}}
\cdots
\frac{\partial x^{\alpha'_r}}{\partial x^{\alpha_r}}
\right)
\left(
\frac{\partial x^{\beta_1}}{\partial x^{\beta'_1}}
\cdots
\frac{\partial x^{\beta_s}}{\partial x^{\beta'_s}}
\right)
T^{\alpha_1\ldots\alpha_r}{}_{\beta_1\ldots\beta_s}.
\end{align}
Such a tensor has \(r\) contravariant indices and \(s\) covariant
indices, and rank \(r+s\).

Examples are a scalar \(S\),
\begin{equation}
    S'=S,
\end{equation}
a contravariant vector,
\begin{equation}
    V^{\mu'}
    =
    \frac{\partial x^{\mu'}}{\partial x^\alpha}V^\alpha,
\end{equation}
and a covariant vector,
\begin{equation}
    V_{\mu'}
    =
    \frac{\partial x^\alpha}{\partial x^{\mu'}}V_\alpha.
\end{equation}

\subsection{Properties of tensors}

Tensor addition is linear: if \(A^\mu{}_\nu\) and \(B^\mu{}_\nu\) are
tensors of the same type, then
\begin{equation}
    T^\mu{}_\nu=aA^\mu{}_\nu+bB^\mu{}_\nu
\end{equation}
is also a tensor.

The direct product of tensors is a tensor.  For example,
\begin{equation}
    T^{\mu\nu}{}_{\lambda\sigma}
    =
    A^\mu{}_\lambda B^\nu{}_\sigma .
\end{equation}

Contraction over one contravariant and one covariant index also
produces a tensor.  For example,
\begin{equation}
    T^\mu{}_\sigma
    =
    T^{\mu\nu}{}_{\nu\sigma}.
\end{equation}

\subsection{The inverse metric and raising and lowering indices}

\begin{theorem}[The inverse metric]
The inverse of the metric \(g_{\mu\nu}\) is the contravariant tensor
\(g^{\mu\nu}\), satisfying
\begin{equation}
    g^{\mu\lambda}g_{\lambda\nu}=\delta^\mu{}_{\nu}.
\end{equation}
\end{theorem}

\begin{proof}
The inverse metric transforms with two contravariant indices, while the
metric itself transforms with two covariant indices:
\begin{align}
 g^{\mu'\nu'}
 &=\frac{\partial x^{\mu'}}{\partial x^\alpha}
   \frac{\partial x^{\nu'}}{\partial x^\beta}
   g^{\alpha\beta},\\
 g_{\nu'\rho'}
 &=\frac{\partial x^\gamma}{\partial x^{\nu'}}
   \frac{\partial x^\delta}{\partial x^{\rho'}}
   g_{\gamma\delta}.
\end{align}
Multiplying and using the chain rule gives
\begin{align}
 g^{\mu'\nu'}g_{\nu'\rho'}
 &={\frac{\partial x^{\mu'}}{\partial x^\alpha}}
   {\frac{\partial x^{\nu'}}{\partial x^\beta}}
   {\frac{\partial x^\gamma}{\partial x^{\nu'}}}
   {\frac{\partial x^\delta}{\partial x^{\rho'}}}
   g^{\alpha\beta}g_{\gamma\delta}\\
 &={\frac{\partial x^{\mu'}}{\partial x^\alpha}}
   {\frac{\partial x^\delta}{\partial x^{\rho'}}}
   \delta^\gamma{}_{\beta}
   g^{\alpha\beta}g_{\gamma\delta}\\
 &={\frac{\partial x^{\mu'}}{\partial x^\alpha}}
   {\frac{\partial x^\delta}{\partial x^{\rho'}}}
   \delta^\alpha{}_{\delta}\\
 &=\frac{\partial x^{\mu'}}{\partial x^\delta}
   \frac{\partial x^\delta}{\partial x^{\rho'}}
  =\delta^{\mu'}{}_{\rho'}.
\end{align}
Thus the inverse relation holds in every coordinate system.
\end{proof}

Indices are raised and lowered by contraction with the metric:
\begin{equation}
    T_\mu{}^\nu
    =
    g_{\mu\lambda}T^{\lambda\nu},
    \qquad
    T^{\mu\nu}
    =
    g^{\mu\lambda}T_\lambda{}^\nu.
\end{equation}

\subsection{Transformation of the affine connection}

Transforming $\Gamma^\lambda{}_{\mu\nu}$ from $\{\xi\}\to\{x'\}$,
\begin{align}
\Gamma'^\lambda{}_{\mu\nu}
&=
\frac{\partial x'^\lambda}{\partial \xi^\alpha}
\frac{\partial^2 \xi^\alpha}
{\partial x'^\mu\,\partial x'^\nu}
\\[1ex]
&=
\left(
\frac{\partial x'^\lambda}{\partial x^\beta}
\frac{\partial x^\beta}{\partial \xi^\alpha}
\right)
\left[
\frac{\partial x^\rho}{\partial x'^\mu}
\frac{\partial}{\partial x^\rho}
\left(
\frac{\partial x^\sigma}{\partial x'^\nu}
\frac{\partial \xi^\alpha}{\partial x^\sigma}
\right)
\right]
\\[1ex]
&=
\left(
\frac{\partial x'^\lambda}{\partial x^\beta}
\frac{\partial x^\beta}{\partial \xi^\alpha}
\right)
\left[
\frac{\partial x^\rho}{\partial x'^\mu}
\frac{\partial x^\sigma}{\partial x'^\nu}
\frac{\partial^2 \xi^\alpha}
{\partial x^\rho\,\partial x^\sigma}
+
\frac{\partial x^\rho}{\partial x'^\mu}
\frac{\partial^2 x^\sigma}
{\partial x^\rho\,\partial x'^\nu}
\frac{\partial \xi^\alpha}{\partial x^\sigma}
\right]
\\[1ex]
&=
\frac{\partial x'^\lambda}{\partial x^\beta}
\frac{\partial x^\rho}{\partial x'^\mu}
\frac{\partial x^\sigma}{\partial x'^\nu}
\underbrace{
\left(
\frac{\partial x^\beta}{\partial \xi^\alpha}
\frac{\partial^2 \xi^\alpha}
{\partial x^\rho\,\partial x^\sigma}
\right)
}_{\displaystyle =\,\Gamma^\beta{}_{\rho\sigma}}
\nonumber\\
&\qquad
+
\frac{\partial x'^\lambda}{\partial x^\beta}
\frac{\partial x^\rho}{\partial x'^\mu}
\frac{\partial^2 x^\sigma}
{\partial x^\rho\,\partial x'^\nu}
\underbrace{
\left(
\frac{\partial x^\beta}{\partial \xi^\alpha}
\frac{\partial \xi^\alpha}{\partial x^\sigma}
\right)
}_{\displaystyle =\,\delta^\beta{}_\sigma}
\\[1ex]
&=
\frac{\partial x'^\lambda}{\partial x^\beta}
\frac{\partial x^\rho}{\partial x'^\mu}
\frac{\partial x^\sigma}{\partial x'^\nu}
\Gamma^\beta{}_{\rho\sigma}
+
\frac{\partial x^\rho}{\partial x'^\mu}
\frac{\partial x'^\lambda}{\partial x^\sigma}
\frac{\partial^2 x^\sigma}
{\partial x^\rho\,\partial x'^\nu}.
\end{align}

\[
\boxed{
\Gamma'^\lambda{}_{\mu\nu}
=
\underbrace{
\frac{\partial x'^\lambda}{\partial x^\beta}
\frac{\partial x^\rho}{\partial x'^\mu}
\frac{\partial x^\sigma}{\partial x'^\nu}
\Gamma^\beta{}_{\rho\sigma}
}_{\text{Tensor transformation law}}
+
\underbrace{
\frac{\partial x'^\lambda}{\partial x^\sigma}
\frac{\partial^2 x^\sigma}
{\partial x'^\mu\,\partial x'^\nu}
}_{\text{Added piece}}
}
\]

The second, inhomogeneous term is precisely what prevents
\(\Gamma^\lambda{}_{\mu\nu}\) from being a tensor.

\subsection{Covariant derivative}

We want a derivative which preserves tensor transformation laws.  To see
why an ordinary derivative does not do so, begin with a contravariant
vector \(V^\mu\), and consider its partial derivative
\begin{equation}
    V^\mu{}_{,\nu}\equiv
    \frac{\partial V^\mu}{\partial x^\nu}.
\end{equation}
Under a change of coordinates \(x^\mu\to x^{\mu'}\), the vector itself
transforms as
\begin{equation}
    V^{\mu'}=\frac{\partial x^{\mu'}}{\partial x^\sigma}V^\sigma.
\end{equation}
Differentiating this expression with respect to \(x^{\nu'}\), and using
the chain rule and the product rule, we find
\begin{align}
 V^{\mu'}{}_{,\nu'}
 &=\frac{\partial}{\partial x^{\nu'}}
   \left(\frac{\partial x^{\mu'}}{\partial x^\sigma}V^\sigma\right)
   \nonumber\\[2pt]
 &=\frac{\partial x^\lambda}{\partial x^{\nu'}}
   \frac{\partial}{\partial x^\lambda}
   \left(\frac{\partial x^{\mu'}}{\partial x^\sigma}V^\sigma\right)
   \nonumber\\[2pt]
 &=\frac{\partial x^\lambda}{\partial x^{\nu'}}
   \left[
     \frac{\partial x^{\mu'}}{\partial x^\sigma}V^\sigma{}_{,\lambda}
     +\frac{\partial^2x^{\mu'}}{\partial x^\lambda\partial x^\sigma}
      V^\sigma
   \right]
   \nonumber\\[2pt]
 &=\underbrace{
    \frac{\partial x^{\mu'}}{\partial x^\sigma}
    \frac{\partial x^\lambda}{\partial x^{\nu'}}
    V^\sigma{}_{,\lambda}
   }_{\text{tensor transformation law}}
 +\underbrace{
    \frac{\partial x^\lambda}{\partial x^{\nu'}}
    \frac{\partial^2x^{\mu'}}{\partial x^\lambda\partial x^\sigma}
    V^\sigma
   }_{\text{additional term}}.
 \label{eq:ch2-partial-transform}
\end{align}
The first term has the transformation law of a type \((1,1)\) tensor;
the second does not.  Consequently \(V^\mu{}_{,\nu}\) is not, in
general, a tensor.  Notice that the second term has the same structure
as the inhomogeneous term in the connection transformation, with the
roles of \(x\) and \(x'\) interchanged.  This suggests adding a
connection term to the ordinary derivative.

\begin{definition}[Covariant derivative of a contravariant vector]
For a vector field \(V^\mu\), define
\begin{equation}
 \boxed{
 V^\mu{}_{;\nu}
 \equiv V^\mu{}_{,\nu}+\Gamma^\mu{}_{\nu\lambda}V^\lambda.
 }
 \label{eq:ch2-covector-def-up}
\end{equation}
\end{definition}

\begin{theorem}
The covariant derivative \(V^\mu{}_{;\nu}\) transforms as a tensor
of type \((1,1)\):
\begin{equation}
 \boxed{
 V^{\mu'}{}_{;\nu'}
 =\frac{\partial x^{\mu'}}{\partial x^\sigma}
  \frac{\partial x^\lambda}{\partial x^{\nu'}}
  V^\sigma{}_{;\lambda}.
 }
 \label{eq:ch2-covector-transform}
\end{equation}
\end{theorem}

\begin{proof}
Start with the definition in the primed coordinate system:
\begin{equation}
 V^{\mu'}{}_{;\nu'}
 =V^{\mu'}{}_{,\nu'}
 +\Gamma^{\mu'}{}_{\nu'\lambda'}V^{\lambda'}.
 \label{eq:ch2-cov-proof-start}
\end{equation}
We already found the transformation of the first term in
Eq.~\eqref{eq:ch2-partial-transform}.  For the second term, use the
connection transformation derived in the preceding subsection,
\begin{equation}
\begin{aligned}
 \Gamma^{\mu'}{}_{\nu'\lambda'}
 ={}&
 \frac{\partial x^{\mu'}}{\partial x^\rho}
 \frac{\partial x^\alpha}{\partial x^{\nu'}}
 \frac{\partial x^\beta}{\partial x^{\lambda'}}
 \Gamma^\rho{}_{\alpha\beta}\\
 &+\frac{\partial x^{\mu'}}{\partial x^\rho}
 \frac{\partial^2x^\rho}{\partial x^{\nu'}\partial x^{\lambda'}},
\end{aligned}
\end{equation}
and the vector transformation law
\begin{equation}
 V^{\lambda'}=\frac{\partial x^{\lambda'}}{\partial x^\sigma}V^\sigma.
\end{equation}
Multiplying these two expressions, without omitting either term, gives
\begin{align}
 \Gamma^{\mu'}{}_{\nu'\lambda'}V^{\lambda'}
 ={}&
 \frac{\partial x^{\mu'}}{\partial x^\rho}
 \frac{\partial x^\alpha}{\partial x^{\nu'}}
 \frac{\partial x^\beta}{\partial x^{\lambda'}}
 \Gamma^\rho{}_{\alpha\beta}
 \frac{\partial x^{\lambda'}}{\partial x^\sigma}V^\sigma
 \nonumber\\[2pt]
 &+\frac{\partial x^{\mu'}}{\partial x^\rho}
 \frac{\partial^2x^\rho}{\partial x^{\nu'}\partial x^{\lambda'}}
 \frac{\partial x^{\lambda'}}{\partial x^\sigma}V^\sigma.
\end{align}
In the first term, the chain rule yields
\begin{equation}
 \frac{\partial x^\beta}{\partial x^{\lambda'}}
 \frac{\partial x^{\lambda'}}{\partial x^\sigma}
 =\delta^\beta{}_{\sigma}.
\end{equation}
Therefore
\begin{align}
 \Gamma^{\mu'}{}_{\nu'\lambda'}V^{\lambda'}
 ={}&\frac{\partial x^{\mu'}}{\partial x^\sigma}
 \frac{\partial x^\alpha}{\partial x^{\nu'}}
 \Gamma^\sigma{}_{\alpha\beta}V^\beta
 \nonumber\\
 &+\frac{\partial x^{\mu'}}{\partial x^\rho}
 \frac{\partial^2x^\rho}{\partial x^{\nu'}\partial x^{\lambda'}}
 \frac{\partial x^{\lambda'}}{\partial x^\sigma}V^\sigma.
 \label{eq:ch2-gammaV-transform}
\end{align}
Substitute Eqs.~\eqref{eq:ch2-partial-transform} and
\eqref{eq:ch2-gammaV-transform} into
Eq.~\eqref{eq:ch2-cov-proof-start}.  Collecting terms gives
\begin{align}
 V^{\mu'}{}_{;\nu'}
 ={}&\frac{\partial x^{\mu'}}{\partial x^\sigma}
     \frac{\partial x^\alpha}{\partial x^{\nu'}}
     \left(V^\sigma{}_{,\alpha}
             +\Gamma^\sigma{}_{\alpha\beta}V^\beta\right)
             \nonumber\\[3pt]
  &+\Biggl[
      \frac{\partial x^\alpha}{\partial x^{\nu'}}
      \frac{\partial^2x^{\mu'}}{\partial x^\alpha\partial x^\sigma}
      +\frac{\partial x^{\mu'}}{\partial x^\rho}
       \frac{\partial^2x^\rho}{\partial x^{\nu'}\partial x^{\lambda'}}
       \frac{\partial x^{\lambda'}}{\partial x^\sigma}
   \Biggr]V^\sigma.
 \label{eq:ch2-proof-two-extra}
\end{align}
The bracketed expression is the sum of the two additional terms.  We
must show explicitly that it vanishes.  The Jacobian matrices are
inverses, so
\begin{equation}
 \frac{\partial x^{\mu'}}{\partial x^\rho}
 \frac{\partial x^\rho}{\partial x^{\lambda'}}
 =\delta^{\mu'}{}_{\lambda'}.
\end{equation}
Differentiate this identity with respect to \(x^{\nu'}\):
\begin{equation}
\begin{aligned}
 0={}&
 \frac{\partial x^\alpha}{\partial x^{\nu'}}
 \frac{\partial^2x^{\mu'}}{\partial x^\alpha\partial x^\rho}
 \frac{\partial x^\rho}{\partial x^{\lambda'}}\\
 &+\frac{\partial x^{\mu'}}{\partial x^\rho}
  \frac{\partial^2x^\rho}{\partial x^{\nu'}\partial x^{\lambda'}}.
\end{aligned}
 \label{eq:ch2-jacobian-identity}
\end{equation}
Now multiply by \(\partial x^{\lambda'}/\partial x^\sigma\)
and sum over \(\lambda'\).  Using
\(
 (\partial x^\rho/\partial x^{\lambda'})
 (\partial x^{\lambda'}/\partial x^\sigma)
 =\delta^\rho{}_{\sigma}
\), we obtain
\begin{equation}
\boxed{
 \frac{\partial x^\alpha}{\partial x^{\nu'}}
 \frac{\partial^2x^{\mu'}}{\partial x^\alpha\partial x^\sigma}
 +\frac{\partial x^{\mu'}}{\partial x^\rho}
  \frac{\partial^2x^\rho}{\partial x^{\nu'}\partial x^{\lambda'}}
  \frac{\partial x^{\lambda'}}{\partial x^\sigma}
 =0.
}
\end{equation}
Thus the two additional terms in Eq.~\eqref{eq:ch2-proof-two-extra}
exactly cancel, leaving
\begin{align}
 V^{\mu'}{}_{;\nu'}
 &=\frac{\partial x^{\mu'}}{\partial x^\sigma}
   \frac{\partial x^\alpha}{\partial x^{\nu'}}
   \left(V^\sigma{}_{,\alpha}
      +\Gamma^\sigma{}_{\alpha\beta}V^\beta\right)
      \nonumber\\
 &=\frac{\partial x^{\mu'}}{\partial x^\sigma}
   \frac{\partial x^\alpha}{\partial x^{\nu'}}
   V^\sigma{}_{;\alpha},
\end{align}
which is the transformation law of a type \((1,1)\) tensor.
\end{proof}

\subsection{Covariant derivatives of covectors and general tensors}

For a covariant vector \(V_\mu\), the connection term has the opposite
sign.  The sign can be derived by requiring that the derivative obey
the product rule and reduce to an ordinary derivative on scalars.
Consider the scalar \(S=V_\mu W^\mu\).  Since \(S\) is a scalar,
\begin{equation}
 S_{;\nu}=S_{,\nu}
 =V_{\mu,\nu}W^\mu+V_\mu W^\mu{}_{,\nu}.
\end{equation}
On the other hand, by the product rule,
\begin{align}
 S_{;\nu}
 &=V_{\mu;\nu}W^\mu+V_\mu W^\mu{}_{;\nu}
 \nonumber\\
 &=V_{\mu;\nu}W^\mu
   +V_\mu\left(W^\mu{}_{,\nu}
   +\Gamma^\mu{}_{\nu\lambda}W^\lambda\right).
\end{align}
Comparing the two expressions and canceling the ordinary derivatives
of \(W^\mu\), we have
\begin{equation}
 V_{\mu;\nu}W^\mu
 =\left(V_{\mu,\nu}-\Gamma^\lambda{}_{\mu\nu}V_\lambda\right)W^\mu.
\end{equation}
Since this must hold for every vector \(W^\mu\), we obtain
\begin{equation}
 \boxed{V_{\mu;\nu}
   \equiv V_{\mu,\nu}-\Gamma^\lambda{}_{\mu\nu}V_\lambda.}
\end{equation}

For an arbitrary tensor, there is one connection term for each index:
add a term of \(+\Gamma\) for every contravariant index and a term
of \(-\Gamma\) for every covariant index.  For example, a tensor of
type \((2,1)\) has
\begin{align}
 T^{\mu\sigma}{}_{\lambda;\rho}
 ={}& T^{\mu\sigma}{}_{\lambda,\rho}
 +\Gamma^\mu{}_{\rho\nu}T^{\nu\sigma}{}_{\lambda}
 +\Gamma^\sigma{}_{\rho\nu}T^{\mu\nu}{}_{\lambda}
 \nonumber\\
 &-\Gamma^\nu{}_{\lambda\rho}T^{\mu\sigma}{}_{\nu}.
\end{align}
The free indices remain \(\mu,\sigma,\lambda,\rho\) in every term;
the repeated indices are summed.  This rule follows from applying the
product rule to tensor products and contractions.

\subsection{Metric compatibility and the affine connection} \label{sec:MetricCompatibility}

We have defined the covariant derivative of a tensor, but so far have
expressed the affine connection in terms of the coordinate
transformation to a locally inertial frame.  We now show that the
connection can be calculated directly from the metric.  The key
observation is that the covariant derivative of the metric vanishes.

\begin{theorem}[Metric compatibility]
For the connection defined by locally inertial coordinates,
\begin{equation}
    \boxed{g_{\mu\nu;\lambda}=\nabla_\lambda g_{\mu\nu}=0.}
    \label{eq:ch2-metric-compatibility}
\end{equation}
\end{theorem}

\begin{proof}
The metric is a rank-\((0,2)\) tensor.  Using the rule for the
covariant derivative of a tensor with two covariant indices, we have
\begin{equation}
\begin{aligned}
    g_{\mu\nu;\lambda}
    & =g_{\mu\nu,\lambda}
       -\Gamma^\rho{}_{\mu\lambda}g_{\rho\nu}
       -\Gamma^\rho{}_{\nu\lambda}g_{\mu\rho}.
\end{aligned}
\label{eq:ch2-metric-derivative-expanded}
\end{equation}

Choose an arbitrary spacetime point \(P\), and introduce locally
inertial coordinates \(\xi^\alpha\) centered at that point.  In these
coordinates,
\begin{equation}
    g_{\alpha\beta}(P)=\eta_{\alpha\beta},\qquad
    g_{\alpha\beta,\gamma}(P)=0,\qquad
    \Gamma^\rho{}_{\alpha\gamma}(P)=0.
\end{equation}
The first equality states that the metric is Minkowskian at \(P\);
the second and third express the defining local-inertial properties
of the coordinates.  Substituting into the covariant derivative gives
\begin{align}
    g_{\alpha\beta;\gamma}(P)
    &=g_{\alpha\beta,\gamma}(P)
      -\Gamma^\rho{}_{\alpha\gamma}(P)g_{\rho\beta}(P)
      -\Gamma^\rho{}_{\beta\gamma}(P)g_{\alpha\rho}(P)
      \nonumber\\
    &=0-0-0=0.
\end{align}
We have already established that the covariant derivative of a tensor
is itself a tensor.  Therefore, if \(g_{\alpha\beta;\gamma}=0\) in one
coordinate system at \(P\), its components vanish in every coordinate
system at \(P\).  Since \(P\) was arbitrary, the result holds
everywhere:
\begin{equation}
    g_{\mu\nu;\lambda}=0.
\end{equation}
\end{proof}

The condition \(\nabla_\lambda g_{\mu\nu}=0\) is called
\emph{metric compatibility}.  It says that the metric is preserved by
parallel transport; in particular, parallel transport preserves the
inner product of two vectors.

To solve for the connection, we need one additional property.  Recall
that the affine connection introduced in Chapter~1 was obtained from a
locally inertial coordinate system:
\begin{equation}
    \Gamma^\rho{}_{\mu\nu}(P)
    =\left.
       \frac{\partial x^\rho}{\partial\xi^\alpha}
       \frac{\partial^2\xi^\alpha}
            {\partial x^\mu\,\partial x^\nu}
      \right|_P.
\end{equation}
Since ordinary mixed partial derivatives commute, the connection is
symmetric in its lower indices:
\begin{equation}
    \boxed{\Gamma^\rho{}_{\mu\nu}=\Gamma^\rho{}_{\nu\mu}.}
    \label{eq:ch2-torsion-free}
\end{equation}
This property is also called \emph{vanishing torsion}.

\begin{theorem}[Connection in terms of the metric]
Metric compatibility together with
\(\Gamma^\rho{}_{\mu\nu}=\Gamma^\rho{}_{\nu\mu}\)
determines the affine connection uniquely:
\begin{equation}
    \boxed{
    \Gamma^\sigma{}_{\mu\nu}
    =\frac12 g^{\sigma\lambda}
     \left(g_{\lambda\nu,\mu}
          +g_{\mu\lambda,\nu}
          -g_{\mu\nu,\lambda}\right).}
    \label{eq:ch2-metric-connection}
\end{equation}
\end{theorem}

\begin{proof}
Begin by setting the covariant derivative of the metric to zero in
Eq.~\eqref{eq:ch2-metric-derivative-expanded}:
\begin{equation}
    g_{\mu\nu,\lambda}
    =\Gamma^\alpha{}_{\mu\lambda}g_{\alpha\nu}
     +\Gamma^\alpha{}_{\nu\lambda}g_{\mu\alpha}.
    \label{eq:ch2-metric-permutation-a}
\end{equation}
Permute the three indices \(\mu,\nu,\lambda\) to obtain two more
equations:
\begin{align}
    g_{\lambda\nu,\mu}
    &=\Gamma^\alpha{}_{\lambda\mu}g_{\alpha\nu}
      +\Gamma^\alpha{}_{\nu\mu}g_{\lambda\alpha},
      \label{eq:ch2-metric-permutation-b}\\
    g_{\mu\lambda,\nu}
    &=\Gamma^\alpha{}_{\mu\nu}g_{\alpha\lambda}
      +\Gamma^\alpha{}_{\lambda\nu}g_{\mu\alpha}.
      \label{eq:ch2-metric-permutation-c}
\end{align}
Add Eqs.~\eqref{eq:ch2-metric-permutation-a} and
\eqref{eq:ch2-metric-permutation-b}, and subtract
Eq.~\eqref{eq:ch2-metric-permutation-c}.  Keeping all of the
connection terms visible gives
\begin{align}
 &g_{\mu\nu,\lambda}+g_{\lambda\nu,\mu}
       -g_{\mu\lambda,\nu}
       \nonumber\\[3pt]
 &\quad=\bigl(\Gamma^\alpha{}_{\mu\lambda}
             +\Gamma^\alpha{}_{\lambda\mu}\bigr)g_{\alpha\nu}
       \nonumber\\
 &\qquad\quad
       +\bigl(\Gamma^\alpha{}_{\nu\lambda}
             -\Gamma^\alpha{}_{\lambda\nu}\bigr)g_{\mu\alpha}
       \nonumber\\
 &\qquad\quad
       +\bigl(\Gamma^\alpha{}_{\nu\mu}
             -\Gamma^\alpha{}_{\mu\nu}\bigr)g_{\lambda\alpha}.
       \label{eq:ch2-three-metric-terms}
\end{align}
By the symmetry of the connection, the last two parentheses vanish,
while the first becomes \(2\Gamma^\alpha{}_{\mu\lambda}\).
Consequently,
\begin{equation}
    g_{\mu\nu,\lambda}+g_{\lambda\nu,\mu}
       -g_{\mu\lambda,\nu}
    =2g_{\alpha\nu}\Gamma^\alpha{}_{\mu\lambda}.
\end{equation}
Now multiply both sides by \(\tfrac12 g^{\sigma\nu}\).  On the
right-hand side, the metric and its inverse contract to a Kronecker
delta:
\begin{align}
 \frac12 g^{\sigma\nu}
    \bigl(g_{\mu\nu,\lambda}+g_{\lambda\nu,\mu}
       -g_{\mu\lambda,\nu}\bigr)
  &=g^{\sigma\nu}g_{\alpha\nu}
        \Gamma^\alpha{}_{\mu\lambda}
        \nonumber\\
  &=\delta^\sigma{}_\alpha\Gamma^\alpha{}_{\mu\lambda}
        \nonumber\\
  &=\Gamma^\sigma{}_{\mu\lambda}.
\end{align}
Finally, relabel the dummy index \(\nu\) and the free index
\(\lambda\) to write the result in its usual form,
\begin{equation}
    \Gamma^\sigma{}_{\mu\nu}
    =\frac12g^{\sigma\lambda}
      \left(g_{\lambda\nu,\mu}
            +g_{\mu\lambda,\nu}
            -g_{\mu\nu,\lambda}\right).
\end{equation}
\end{proof}

It is worth checking that this formula really satisfies the
conditions used to derive it.  It is symmetric in \(\mu\) and \(\nu\).
For metric compatibility, lower its first index:
\begin{equation}
\begin{aligned}
 \Gamma_{\nu\mu\lambda}
 &\equiv g_{\nu\sigma}\Gamma^\sigma{}_{\mu\lambda}\\
 &=\frac12\left(g_{\mu\nu,\lambda}
                 +g_{\lambda\nu,\mu}
                 -g_{\mu\lambda,\nu}\right).
\end{aligned}
\end{equation}
Interchanging \(\mu\) and \(\nu\) and adding the two expressions,
\begin{align}
 \Gamma_{\nu\mu\lambda}+\Gamma_{\mu\nu\lambda}
 &=\frac12\left(g_{\mu\nu,\lambda}
                  +g_{\lambda\nu,\mu}
                  -g_{\mu\lambda,\nu}\right)
   \nonumber\\
 &\quad+\frac12\left(g_{\mu\nu,\lambda}
                   +g_{\lambda\mu,\nu}
                   -g_{\nu\lambda,\mu}\right)
   \nonumber\\
 &=g_{\mu\nu,\lambda}.
\end{align}
Therefore
\begin{equation}
 g_{\mu\nu;\lambda}
 =g_{\mu\nu,\lambda}
  -\Gamma_{\nu\mu\lambda}
  -\Gamma_{\mu\nu\lambda}=0,
\end{equation}
as required.  Thus symmetry and metric compatibility give a unique
connection for a specified metric.  This is the
\emph{Levi--Civita connection}.

\subsection{Covariant differentiation along a world line}

Take a vector \(A^\mu(\tau)\), such as a momentum vector, defined along
a world line \(x^\mu(\tau)\) parameterized by an invariant parameter
\(\tau\).  The vector obeys its usual transformation law at each point
of the curve,
\begin{equation}
 A^{\mu'}(\tau)
 =\frac{\partial x^{\mu'}}{\partial x^\nu}
 A^\nu(\tau).
\end{equation}
If we differentiate this expression with respect to \(\tau\), then
\begin{align}
 \frac{dA^{\mu'}}{d\tau}
 & =\frac{d}{d\tau}
    \left(\frac{\partial x^{\mu'}}{\partial x^\nu}A^\nu\right)
    \nonumber\\
 & =\frac{\partial x^{\mu'}}{\partial x^\nu}
    \frac{dA^\nu}{d\tau}
   +\frac{\partial^2x^{\mu'}}{\partial x^\lambda\partial x^\nu}
    \frac{dx^\lambda}{d\tau}A^\nu.
\end{align}
Again the second term prevents the ordinary derivative along the
curve from transforming as a vector.  As in the field case above, the
connection term removes the additional piece.

\begin{definition}[Covariant derivative along a world line]
For a contravariant vector defined along \(x^\mu(\tau)\), define
\begin{equation}
 \boxed{
 \frac{DA^\mu}{D\tau}
 \equiv\frac{dA^\mu}{d\tau}
 +\Gamma^\mu{}_{\nu\lambda}
  \frac{dx^\nu}{d\tau}A^\lambda.
 }
 \label{eq:ch2-deriv-worldline}
\end{equation}
\end{definition}
To see why this is covariant, write the definition as a contraction of
two tensors:
\begin{align}
 \frac{DA^\mu}{D\tau}
 &=A^\mu{}_{;\nu}\frac{dx^\nu}{d\tau}
 \nonumber\\
 &=\left(A^\mu{}_{,\nu}
       +\Gamma^\mu{}_{\nu\lambda}A^\lambda\right)
    \frac{dx^\nu}{d\tau}
 \nonumber\\
 &=\frac{dA^\mu}{d\tau}
    +\Gamma^\mu{}_{\nu\lambda}
     \frac{dx^\nu}{d\tau}A^\lambda.
\end{align}
The vector \(dx^\nu/d\tau\) transforms contravariantly because
\(\tau\) is invariant, and we have just proved that
\(A^\mu{}_{;\nu}\) is a tensor.  Consequently
\begin{equation}
 \frac{DA^{\mu'}}{D\tau}
 =\frac{\partial x^{\mu'}}{\partial x^\sigma}
  \frac{DA^\sigma}{D\tau}.
\end{equation}
For a covariant vector the corresponding formula is
\begin{equation}
 \boxed{
 \frac{DA_\mu}{D\tau}
 =\frac{dA_\mu}{d\tau}
 -\Gamma^\lambda{}_{\mu\nu}
  \frac{dx^\nu}{d\tau}A_\lambda.
 }
\end{equation}

\section{Dynamics in a Static Gravitational Field}

\subsection{Equation of motion for a particle}

Take a massive particle with four-velocity
\begin{equation}
    u^\mu=\frac{dx^\mu}{ds},
\end{equation}
where \(s\) is proper time.

In the particle's local inertial frame, force-free motion is
\begin{equation}
    \frac{du^\alpha}{ds}=0.
\end{equation}
Since the tangent to the world line is the vector
\(u^\mu=dx^\mu/ds\), its covariant derivative along the curve is
\begin{align}
 \frac{Du^\mu}{Ds}
 &=\frac{D}{Ds}\left(\frac{dx^\mu}{ds}\right)
 \nonumber\\
 &=\frac{du^\mu}{ds}
  +\Gamma^\mu{}_{\nu\lambda}u^\nu u^\lambda.
\end{align}
Thus in general coordinates, force-free motion takes the form
\begin{equation}
    \frac{Du^\mu}{Ds}=0,
\end{equation}
or, equivalently,
\begin{equation}
    \frac{d^2x^\mu}{ds^2}
    +
    \Gamma^\mu{}_{\nu\lambda}
    \frac{dx^\nu}{ds}
    \frac{dx^\lambda}{ds}
    =
    0.
\end{equation}
This is the geodesic equation.

If an external four-force \(f^\mu\) acts on a particle of mass \(m\),
the equation of motion generalizes to
\begin{equation}
    m\frac{Du^\mu}{Ds}=f^\mu,
\end{equation}
or
\begin{equation}
    m\frac{d^2x^\mu}{ds^2}
    =
    f^\mu
    -
    m\Gamma^\mu{}_{\nu\lambda}
    \frac{dx^\nu}{ds}
    \frac{dx^\lambda}{ds}.
\end{equation}
The connection term is the coordinate expression of gravitational
free fall; it is not itself a four-force.

\subsection{Spin and four-velocity}

In the particle's rest frame, define the spin four-vector by
\begin{equation}
    S^\mu=(0,\vec S).
\end{equation}
Then
\begin{equation}
    S_\mu u^\mu=0
\end{equation}
in the rest frame.  Since this is a scalar, the orthogonality relation
holds in every coordinate system.

For a freely falling particle without torque, spin is parallel
transported along the world line,
\begin{equation}
    \frac{DS^\mu}{Ds}
    =
    \frac{dS^\mu}{ds}
    +
    \Gamma^\mu{}_{\nu\lambda}u^\nu S^\lambda
    =
    0.
\end{equation}

\subsection{Analogy with inertial forces}

The connection term in the geodesic equation is analogous to the
inertial-force terms that appear when Newtonian mechanics is written in
non-inertial coordinates.

For example, in a frame rotating with constant angular velocity
\(\vec\omega\),
\begin{equation}
    \left(\frac{D\vec A}{Dt}\right)_{\rm inertial}
    =
    \left(\frac{d\vec A}{dt}\right)_{\rm rotating}
    +
    \vec\omega\times\vec A .
\end{equation}
Applying this to the position and velocity gives
\begin{equation}
    \vec a_{\rm inertial}
    =
    \vec a_{\rm rotating}
    +
    2\vec\omega\times\vec v_{\rm rotating}
    +
    \vec\omega\times(\vec\omega\times\vec x),
\end{equation}
for constant \(\vec\omega\).  Thus a free particle,
\(\vec a_{\rm inertial}=0\), obeys
\begin{equation}
    \vec a_{\rm rotating}
    =
    -2\vec\omega\times\vec v_{\rm rotating}
    -
    \vec\omega\times(\vec\omega\times\vec x),
\end{equation}
with the Coriolis and centrifugal terms arising from the choice of
coordinates.

General relativity makes the analogous statement geometrically:
the tangent to a freely falling world line is parallel transported,
\begin{equation}
    u^\mu=\frac{dx^\mu}{ds},
    \qquad
    \frac{Du^\mu}{Ds}=0,
\end{equation}
which is exactly the geodesic equation
\begin{equation}
    \frac{du^\mu}{ds}
    +
    \Gamma^\mu{}_{\nu\lambda}u^\nu u^\lambda
    =
    0.
\end{equation}
The connection coefficients can be made to vanish at a point by a
choice of locally inertial coordinates, although tidal effects cannot
in general be transformed away.

\chapter{Manifolds and Tangent Vectors}
\label{chap:lecture08}

\section{Maps}

\begin{definition}[Map]
A map \(\phi\) from a set \(M\) to a set \(N\) is a rule
\begin{equation}
    \phi:M\to N
\end{equation}
such that for every \(m\in M\), there exists a unique
\(\phi(m)\in N\).
\end{definition}

A map \(\phi:M\to N\) is \emph{one-to-one} (injective) if
\begin{equation}
    \phi(m_1)=\phi(m_2)
    \quad\Longrightarrow\quad
    m_1=m_2.
\end{equation}
Equivalently, for every \(n\in N\), there is at most one \(m\in M\)
such that \(\phi(m)=n\).

A map is \emph{onto} (surjective) if
\begin{equation}
    \forall n\in N,\qquad
    \exists m\in M
    \quad\text{such that}\quad
    \phi(m)=n.
\end{equation}

A map is \emph{invertible} if it is both one-to-one and onto.  Then
there exists an inverse map
\begin{equation}
    \phi^{-1}:N\to M,
    \qquad
    \phi^{-1}(\phi(m))=m.
\end{equation}

\section{Smooth Maps and Diffeomorphisms}

\begin{definition}[\(C^p\) map]
A map
\begin{equation}
    \phi:\mathbb{R}^m\to\mathbb{R}^n
\end{equation}
is \(C^p\) if all partial derivatives of \(\phi\) through order \(p\)
exist and are continuous.
\end{definition}

\begin{definition}[Diffeomorphism]
A diffeomorphism is an invertible \(C^\infty\) map
\begin{equation}
    \phi:M\to N
\end{equation}
whose inverse
\begin{equation}
    \phi^{-1}:N\to M
\end{equation}
is also \(C^\infty\).  The spaces \(M\) and \(N\) are then said to be
\emph{diffeomorphic}.
\end{definition}

\subsection{Composition}

For two maps
\begin{equation}
    \phi:A\to B,
    \qquad
    \psi:B\to C,
\end{equation}
their composition is
\begin{equation}
    (\psi\circ\phi)(a)
    \equiv
    \psi(\phi(a)),
    \qquad
    a\in A.
\end{equation}

\subsection{Chain rule}

Let
\begin{equation}
    f:\mathbb{R}^m\to\mathbb{R}^n,
    \qquad
    g:\mathbb{R}^n\to\mathbb{R}^{\ell},
\end{equation}
with coordinates \(x^a\) on \(\mathbb{R}^m\), \(y^b\) on
\(\mathbb{R}^n\), and \(z^c\) on \(\mathbb{R}^{\ell}\).  Then
\begin{equation}
    \frac{\partial (g\circ f)^c}{\partial x^a}
    =
    \sum_{b=1}^{n}
    \frac{\partial g^c}{\partial y^b}
    \frac{\partial f^b}{\partial x^a}.
\end{equation}
Equivalently,
\begin{equation}
    \frac{\partial}{\partial x^a}
    =
    \sum_{b=1}^{n}
    \frac{\partial y^b}{\partial x^a}
    \frac{\partial}{\partial y^b}.
\end{equation}
The matrix
\begin{equation}
    \left[
        \frac{\partial y^b}{\partial x^a}
    \right]
\end{equation}
is the Jacobian matrix of \(f\).

\section{Open Sets}

\begin{definition}[Open ball]
An open ball in \(\mathbb{R}^n\) centered at \(y\in\mathbb{R}^n\)
with radius \(r>0\) is
\begin{equation}
    B_r(y)
    =
    \left\{
        x\in\mathbb{R}^n:
        \lVert x-y\rVert<r
    \right\},
\end{equation}
where
\begin{equation}
    \lVert x-y\rVert
    \equiv
    \sqrt{\sum_{i=1}^{n}(x^i-y^i)^2}.
\end{equation}
\end{definition}

Thus an open ball is the interior of an \(n\)-sphere, excluding its
boundary.

\begin{center}
\begin{minipage}{0.95\textwidth}\centering
\begin{tikzpicture}[scale=1.0,>=Latex]
    \fill[pattern=north east lines,pattern color=black!35] (0,0) circle (1.12);
    \draw[thick,dashed] (0,0) circle (1.12);
    \fill (0,0) circle (1.5pt) node[below left] {$y$};
    \draw[->,thick] (0,0)--(0.97,0.56) node[midway,above left,fill=white,inner sep=1pt] {$r$};
    \node[anchor=west] at (1.35,0.55) {$B_r(y)$};
    \draw[->,thin] (1.35,0.35)--(0.72,0.23);
\end{tikzpicture}
\par\smallskip
\emph{An open ball: the dashed boundary is not part of the set.}\par
\end{minipage}
\end{center}

\begin{definition}[Open set]
A set \(V\subset\mathbb{R}^n\) is open if, for every \(x\in V\), there
exists an open ball \(B_r(x)\) such that
\begin{equation}
    B_r(x)\subset V.
\end{equation}
\end{definition}

Thus every point of an open set has a sufficiently small neighborhood
lying entirely within the set; boundary points are excluded.

\begin{center}
\begin{minipage}{0.95\textwidth}\centering
\begin{tikzpicture}[>=Latex]
    \path[pattern=north east lines,pattern color=black!25]
        (-3.1,-0.2) .. controls (-3.7,0.5) and (-2.9,1.25) .. (-1.8,1.03)
        .. controls (-0.65,1.48) and (0.3,0.62) .. (-0.08,-0.03)
        .. controls (-0.35,-0.65) and (-0.95,-0.2) .. (-1.52,-0.85)
        .. controls (-2.29,-1.35) and (-3.45,-0.98) .. (-3.1,-0.2) -- cycle;
    \draw[thick,dashed]
        (-3.1,-0.2) .. controls (-3.7,0.5) and (-2.9,1.25) .. (-1.8,1.03)
        .. controls (-0.65,1.48) and (0.3,0.62) .. (-0.08,-0.03)
        .. controls (-0.35,-0.65) and (-0.95,-0.2) .. (-1.52,-0.85)
        .. controls (-2.29,-1.35) and (-3.45,-0.98) .. (-3.1,-0.2) -- cycle;
    \path[pattern=north east lines,pattern color=black!25]
        (0.7,-0.55) .. controls (0.35,0.1) and (0.85,0.95) .. (1.7,0.8)
        .. controls (2.55,1.2) and (3.1,0.38) .. (2.65,-0.22)
        .. controls (2.27,-1.0) and (1.1,-1.15) .. (0.7,-0.55) -- cycle;
    \draw[thick,dashed]
        (0.7,-0.55) .. controls (0.35,0.1) and (0.85,0.95) .. (1.7,0.8)
        .. controls (2.55,1.2) and (3.1,0.38) .. (2.65,-0.22)
        .. controls (2.27,-1.0) and (1.1,-1.15) .. (0.7,-0.55) -- cycle;
    \fill[white] (-1.95,0.06) circle (0.37);
    \draw[dashed,thick] (-1.95,0.06) circle (0.37);
    \fill (-1.95,0.06) circle (1.5pt) node[below right,inner sep=1pt] {$x$};
    \node[above] at (-1.95,1.39) {$B_r(x)\subset V$};
    \draw[->] (-1.95,1.35)--(-1.95,0.46);
    \node at (0,-1.15) {$V$};
\end{tikzpicture}
\par\smallskip
\emph{An open set may have an irregular boundary or several components. Every point has an open ball contained in the set.}\par
\end{minipage}
\end{center}

\section{Charts and Manifolds}

\begin{definition}[Chart]
Let \(M\) be a set and \(U\subset M\).  A chart, or coordinate system,
on \(U\) is a one-to-one map
\begin{equation}
    \phi:U\to\mathbb{R}^n
\end{equation}
such that \(\phi(U)\) is open in \(\mathbb{R}^n\).
Equivalently, \(\phi\) is a bijection from \(U\) onto the open set
\(\phi(U)\).
\end{definition}

\begin{definition}[Cover]
A collection of subsets \(\{U_\alpha\}\) of a set \(M\) \emph{covers}
\(M\) if
\begin{equation}
    M=\bigcup_\alpha U_\alpha.
\end{equation}
Equivalently, every point \(p\in M\) lies in at least one \(U_\alpha\).

\begin{center}
\begin{minipage}{0.95\textwidth}\centering
\begin{tikzpicture}[thick, >={Stealth[length=2.5mm]}]
  \def\Mshape{plot[smooth cycle, tension=0.8] coordinates
    {(0,1.3) (1.5,2.15) (3.5,2.25) (5.8,1.95) (7.2,1.05) (7.0,-0.25)
     (5.5,-0.6) (3.6,-0.55) (2.0,-1.35) (0.3,-1.05) (-0.6,0.1)}}
  \fill[gray!6] \Mshape;

  \begin{scope}
    \clip \Mshape;
    \foreach \x/\y/\a/\b/\r in {0.5/0.4/1.3/1.0/20, 1.9/1.5/1.25/0.9/-10,
        1.5/-0.6/1.2/0.85/10, 5.6/0.2/1.3/0.95/15, 6.6/1.0/0.95/0.85/0,
        3.4/1.7/1.0/0.7/0}
      \draw[gray!70, dashed, fill=gray!25, fill opacity=0.35]
        (\x,\y) ellipse[x radius=\a, y radius=\b, rotate=\r];
    \draw[blue!60!black, dashed, fill=blue!25, fill opacity=0.45]
      (3.1,0.4) ellipse[x radius=1.45, y radius=1.0, rotate=10];
    \draw[orange!80!black, dashed, fill=orange!30, fill opacity=0.45]
      (4.6,1.25) ellipse[x radius=1.3, y radius=0.95, rotate=-15];
  \end{scope}

  \draw[line width=1.4pt] \Mshape;

  \node[blue!50!black] at (2.6,0.2) {$U_\alpha$};
  \node[orange!60!black] at (5.0,1.55) {$U_\beta$};
  \node[font=\small] (ov) at (4.3,-1.35) {$U_\alpha \cap U_\beta$};
  \draw[->, thin] (ov.north) -- (3.85,0.95);
  \node (M) at (8.1,1.9) {$M$};
  \draw[->, thin] (M.south west) -- (7.15,1.2);
\end{tikzpicture}
\par\smallskip
\emph{A cover of $M$ by overlapping neighborhoods $U_\alpha$.}\par
\end{minipage}
\end{center}

\end{definition}

\begin{definition}[Smooth manifold]
An \(n\)-dimensional smooth manifold is a set \(M\) equipped with a
collection of charts
\begin{equation}
    \phi_\alpha:U_\alpha\to\mathbb{R}^n
\end{equation}
such that:
\begin{enumerate}
    \item The sets \(\{U_\alpha\}\) cover \(M\).
    \item Each \(\phi_\alpha(U_\alpha)\) is open in \(\mathbb{R}^n\).
    \item Whenever \(U_\alpha\cap U_\beta\neq\varnothing\), the
    transition maps
    \begin{equation}
        \phi_\beta\circ\phi_\alpha^{-1}
    \end{equation}
    are \(C^\infty\) on their domains.
\end{enumerate}
\end{definition}

\begin{center}
\begin{minipage}{0.95\textwidth}\centering
\begin{tikzpicture}[x=1cm,y=1cm,>=Latex]
    \draw[very thick] (0.05,4.04) .. controls (-0.25,4.70) and (0.55,4.91) .. (0.55,5.70)
        .. controls (0.55,6.42) and (1.70,6.80) .. (2.88,6.70)
        .. controls (4.12,6.72) and (4.25,5.72) .. (3.70,5.22)
        .. controls (3.28,4.77) and (2.51,4.62) .. (1.83,4.19)
        .. controls (1.05,3.68) and (0.24,3.55) .. (0.05,4.04) -- cycle;
    \node[left] at (0.53,6.25) {$M$};
    \begin{scope}
        \clip (2.66,5.66) ellipse (1.05 and 0.70);
        \path[pattern=north east lines,pattern color=black!65] (1.73,5.08) ellipse (1.05 and 0.70);
    \end{scope}
    \draw[thick] (2.66,5.66) ellipse (1.05 and 0.70);
    \draw[thick] (1.73,5.08) ellipse (1.05 and 0.70);
    \node at (2.94,5.84) {$U_\alpha$};
    \node at (1.36,4.99) {$U_\beta$};
    \draw[thick] (6.85,4.13) rectangle (10.55,6.90);
    \node[above right,inner sep=1pt] at (10.55,6.90) {$\mathbb R^n$};
    \begin{scope}
        \clip (8.70,5.61) ellipse (1.24 and 0.81);
        \path[pattern=north east lines,pattern color=black!65] (7.77,5.00) ellipse (1.05 and 0.70);
        \draw[thick,dashed] (7.77,5.00) ellipse (1.05 and 0.70);
    \end{scope}
    \draw[thick,dashed] (8.70,5.61) ellipse (1.24 and 0.81);
    \node at (9.12,5.82) {$\phi_\alpha(U_\alpha)$};
    \draw[thick] (1.05,0.02) rectangle (4.85,2.78);
    \node[below right,inner sep=1pt] at (4.85,0.02) {$\mathbb R^n$};
    \begin{scope}
        \clip (2.80,1.40) ellipse (1.24 and 0.81);
        \path[pattern=north east lines,pattern color=black!65] (3.73,2.01) ellipse (1.05 and 0.70);
        \draw[thick,dashed] (3.73,2.01) ellipse (1.05 and 0.70);
    \end{scope}
    \draw[thick,dashed] (2.80,1.40) ellipse (1.24 and 0.81);
    \node at (2.30,1.18) {$\phi_\beta(U_\beta)$};
    \draw[->,thick] (3.40,5.72) .. controls (4.70,5.76) and (6.33,6.05) .. (8.12,5.99)
        node[pos=0.42,above] {$\phi_\alpha$};
    \draw[->,thick] (1.32,4.67) .. controls (1.33,3.54) and (1.83,2.55) .. (2.30,1.87)
        node[pos=0.49,left=3pt] {$\phi_\beta$};
    \draw[->,thick] (7.95,5.11) .. controls (6.55,4.57) and (4.37,3.44) .. (3.63,1.96)
        node[pos=0.51,sloped,above=3pt] {$\phi_\beta\circ\phi_\alpha^{-1}$};
    \draw[->,thick] (3.63,1.61) .. controls (5.76,1.90) and (7.31,3.33) .. (8.36,4.99)
        node[pos=0.53,sloped,below=3pt] {$\phi_\alpha\circ\phi_\beta^{-1}$};
\end{tikzpicture}
\par\smallskip
\emph{Two overlapping charts on $M$. The hatched regions represent $U_\alpha\cap U_\beta$ and its images in the two coordinate spaces. The transition maps relate only these overlap regions.}\par
\end{minipage}
\end{center}

On an overlap \(U_\alpha\cap U_\beta\), the transition map takes the
coordinate representation in one chart into the coordinate
representation in the other:
\begin{equation}
    \phi_\beta\circ\phi_\alpha^{-1}:
    \phi_\alpha(U_\alpha\cap U_\beta)
    \longrightarrow
    \phi_\beta(U_\alpha\cap U_\beta).
\end{equation}

\section{Tangent Vectors}

\begin{definition}[Tangent vector]
Let \(P\in M\), and let \(\mathcal{F}\) denote the set of smooth
real-valued functions on \(M\),
\begin{equation}
    \mathcal{F}=C^\infty(M).
\end{equation}
A tangent vector at \(P\) is a map
\begin{equation}
    V:\mathcal{F}\to\mathbb{R}
\end{equation}
satisfying
\begin{align}
    V(af+bg)
    &=aV(f)+bV(g),
    \qquad a,b\in\mathbb{R},\\
    V(fg)
    &=f(P)V(g)+g(P)V(f),
\end{align}
for all \(f,g\in\mathcal{F}\).
\end{definition}

The set of tangent vectors at \(P\) forms a vector space, the
\emph{tangent space} \(T_PM\), with
\begin{align}
    (V_1+V_2)(f)&=V_1(f)+V_2(f),\\
    (aV)(f)&=aV(f).
\end{align}

\section{Geometric Interpretation of Tangent Vectors}

Consider a point \(P\in M\) and a smooth real-valued function
\begin{equation}
    f:M\to\mathbb{R}.
\end{equation}

\begin{center}
\begin{minipage}{0.95\textwidth}\centering
\begin{tikzpicture}[>=Latex]
    \draw[thick] (-2.63,-0.68) .. controls (-3.63,-0.4) and (-2.96,0.78) .. (-1.65,1.15)
      .. controls (-0.78,1.48) and (0.05,0.8) .. (-0.55,0.16)
      .. controls (-1.10,-0.22) and (-1.67,-1.0) .. (-2.63,-0.68) -- cycle;
    \node[above] at (-1.00,1.34) {$M$};
    \fill (-1.83,0.40) circle (1.7pt) node[above left] {$P$};
    \draw[thick,<->] (1.28,-0.90)--(3.50,1.32) node[above] {$\mathbb R$};
    \fill (2.29,0.11) circle (1.7pt) node[below right] {$f(P)$};
    \draw[->,thick] (-1.83,0.40) .. controls (-0.80,-0.46) and (0.96,-0.43) .. (2.25,0.10)
      node[pos=0.50,above] {$f$};
\end{tikzpicture}
\par\smallskip
\emph{A real-valued function maps the point $P\in M$ to the number $f(P)$.}\par
\end{minipage}
\end{center}

Choose a chart
\begin{equation}
    \phi:U\to\mathbb{R}^n,
    \qquad P\in U.
\end{equation}
The function \(f\) is represented in coordinates by
\begin{equation}
    F
    \equiv
    f\circ\phi^{-1}:
    \phi(U)\to\mathbb{R}.
\end{equation}

\begin{center}
\begin{minipage}{0.95\textwidth}\centering
\begin{tikzpicture}[>=Latex]
    \draw[thick] (-3.90,1.42) .. controls (-4.44,2.08) and (-3.48,2.58) .. (-3.10,3.44)
      .. controls (-2.68,4.05) and (-0.95,4.08) .. (-0.67,3.39)
      .. controls (-0.45,2.60) and (-1.53,2.40) .. (-2.27,1.62)
      .. controls (-2.90,0.99) and (-3.66,1.03) .. (-3.90,1.42) -- cycle;
    \node[above left] at (-3.54,3.38) {$M$};
    \draw[thick,dashed] (-2.18,2.95) ellipse (0.89 and 0.66);
    \node at (-2.18,3.20) {$U$};
    \fill (-2.18,2.78) circle (1.7pt) node[left=2pt] {$P$};
    \draw[thick] (1.0,2.03) rectangle (4.35,3.98);
    \node[above right] at (4.35,3.98) {$\mathbb R^n$};
    \draw[thick,dashed] (2.70,3.0) ellipse (1.0 and 0.65);
    \node at (2.70,3.32) {$\phi(U)$};
    \fill (2.7,2.81) circle (1.7pt) node[right=2pt] {$\phi(P)$};
    \draw[thick,<->] (-4.0,-0.10)--(3.9,-0.10) node[right] {$\mathbb R$};
    \fill (-1.45,-0.10) circle (1.7pt) node[below] {$f(P)$};
    \draw[->,thick] (-2.17,2.80) .. controls (-0.65,3.06) and (1.05,3.06) .. (2.66,2.82)
        node[pos=0.50,above] {$\phi$};
    \draw[->,thick] (-2.15,2.74) .. controls (-2.1,1.75) and (-1.65,0.38) .. (-1.47,-0.06)
        node[pos=0.5,left] {$f$};
    \draw[->,thick] (2.67,2.77) .. controls (1.94,1.31) and (0.04,0.20) .. (-1.40,-0.08)
        node[pos=0.44,sloped,above=3pt] {$F=f\circ\phi^{-1}$};
\end{tikzpicture}
\par\smallskip
\emph{In a chart, the function $f$ is represented by $F=f\circ\phi^{-1}$, with $F(\phi(P))=f(P)$.}\par
\end{minipage}
\end{center}

Let
\begin{equation}
    a^\mu=x^\mu(P)
\end{equation}
denote the coordinates of \(P\), and consider a smooth curve through
\(P\),
\begin{equation}
    x^\mu=x^\mu(\lambda),
    \qquad
    x^\mu(0)=a^\mu.
\end{equation}

\begin{center}
\begin{minipage}{0.95\textwidth}\centering
\begin{tikzpicture}[>=Latex,scale=1.05]
    \draw[thick] (-3.0,-1.10) .. controls (-1.4,-0.69) and (-0.1,-1.02) .. (1.52,-1.35)
      .. controls (1.68,-0.10) and (2.35,1.03) .. (3.38,1.49)
      .. controls (1.98,1.74) and (0.15,1.83) .. (-1.43,1.64)
      .. controls (-1.65,0.54) and (-2.13,-0.47) .. (-3.0,-1.10) -- cycle;
    \begin{scope}
    \clip (-3.0,-1.10) .. controls (-1.4,-0.69) and (-0.1,-1.02) .. (1.52,-1.35)
      .. controls (1.68,-0.10) and (2.35,1.03) .. (3.38,1.49)
      .. controls (1.98,1.74) and (0.15,1.83) .. (-1.43,1.64)
      .. controls (-1.65,0.54) and (-2.13,-0.47) .. (-3.0,-1.10) -- cycle;
    \foreach \k in {-2.2,-1.05,0.10,1.25} {
        \draw[thin,black!50] (\k,-1.45) .. controls ({\k+0.35},-0.36) and ({\k+0.76},0.62) .. ({\k+1.67},1.90);
    }
    \foreach \y in {-0.43,0.43,1.20} {
        \draw[thin,black!50] (-3.4,\y) .. controls (-1.0,{\y+0.28}) and (1.1,{\y-0.24}) .. (3.6,{\y+0.04});
    }
    \end{scope}
    \node[right] at (3.42,1.42) {$\mathbb R^n$};
    \draw[very thick] (-1.96,-0.42) .. controls (-1.06,-0.07) and (-0.72,0.36) .. (0,0.40)
        .. controls (0.75,0.44) and (1.35,0.79) .. (2.28,1.13);
    \fill (0,0.40) circle (1.7pt) node[below=2pt,fill=white,inner sep=1pt] {$a=\phi(P)$};
    \draw[->,very thick] (0,0.40)--(1.27,0.46) node[below right=1pt,fill=white,inner sep=1pt] {$V^\mu$};
    \node[above,fill=white,inner sep=1pt] at (-1.05,0.46) {$x^\mu(\lambda)$};
    \draw[->] (2.92,-0.95)--(3.75,-1.17) node[right] {$x^j$};
    \draw[->] (2.92,-0.95)--(3.32,-0.13) node[above] {$x^i$};
\end{tikzpicture}
\par\smallskip
\emph{A coordinate curve through $a=\phi(P)$. Its tangent components at $a$ are $V^\mu=dx^\mu/d\lambda\vert_{\lambda=0}$.}\par
\end{minipage}
\end{center}

Then
\begin{align}
    \left.\frac{dF}{d\lambda}\right|_{\lambda=0}
    &=
    \left.
    \sum_{\mu=1}^{n}
    \frac{\partial F}{\partial x^\mu}
    \frac{dx^\mu}{d\lambda}
    \right|_{\lambda=0}.
\end{align}

Define
\begin{equation}
    V^\mu
    \equiv
    \left.
    \frac{dx^\mu}{d\lambda}
    \right|_{\lambda=0}.
\end{equation}
The corresponding directional-derivative operator is
\begin{equation}
    V
    =
    \sum_{\mu=1}^{n}
    V^\mu
    \left.\frac{\partial}{\partial x^\mu}\right|_P.
\end{equation}
The coordinate basis vectors
\begin{equation}
    \mathbf{e}_\mu
    \equiv
    \left.\frac{\partial}{\partial x^\mu}\right|_P
\end{equation}
form a basis of \(T_PM\).  Thus
\begin{equation}
    V
    =
    V^\mu\mathbf{e}_\mu.
\end{equation}

Acting on \(f\),
\begin{align}
    V(f)
    &=
    V^\mu
    \left.
    \frac{\partial}{\partial x^\mu}
    (f\circ\phi^{-1})
    \right|_{\phi(P)}.
\end{align}

\section{Change of Coordinates}

Let \(x^\mu\) and \(x^{\mu'}\) be two coordinate systems on an
overlapping neighborhood of \(P\).  Since the geometric tangent vector
\(V\) is independent of coordinates,
\begin{equation}
    V
    =
    V^\mu\mathbf{e}_\mu
    =
    V^{\mu'}\mathbf{e}_{\mu'}.
\end{equation}
The components transform as
\begin{equation}
    V^{\mu'}
    =
    \frac{\partial x^{\mu'}}{\partial x^\nu}
    V^\nu,
\end{equation}
while the coordinate basis transforms with the inverse Jacobian,
\begin{equation}
    \mathbf{e}_{\mu'}
    =
    \frac{\partial x^\nu}{\partial x^{\mu'}}
    \mathbf{e}_\nu.
\end{equation}
Thus the components transform contravariantly, while the basis vectors
transform covariantly, leaving \(V\) unchanged.

\chapter{Tangent Spaces}
\label{chap:lecture09}

\section{Tangent Space}

Since a manifold is locally diffeomorphic to an open subset of
\(\mathbb{R}^n\), we are free to work in local coordinates.

\begin{definition}[Tangent space]
At a point \(P\) of an \(n\)-dimensional manifold \(M\), the tangent
space \(T_PM\) is the vector space of tangent vectors at \(P\).  A
tangent vector may be represented by the directional derivative along
a smooth curve through \(P\):
\begin{equation}
    \frac{d}{d\lambda}
    =
    \left.
    \frac{dx^\mu}{d\lambda}
    \right|_P
    \left.
    \frac{\partial}{\partial x^\mu}
    \right|_P
    \equiv
    V^\mu \partial_\mu .
\end{equation}
\end{definition}

The real numbers
\begin{equation}
    V^\mu
    =
    \left.
    \frac{dx^\mu}{d\lambda}
    \right|_P
\end{equation}
are the components of the tangent vector in the coordinate basis
\begin{equation}
    \partial_\mu
    \equiv
    \left.
    \frac{\partial}{\partial x^\mu}
    \right|_P.
\end{equation}
The set
\begin{equation}
    \{\partial_\mu\},
    \qquad
    \mu=1,\ldots,n,
\end{equation}
is a basis for \(T_PM\).

This construction gives an embedding-free definition of tangent
vectors.  For example, on a two-dimensional surface such as a sphere,
the tangent vectors are defined intrinsically by derivatives along
curves on the surface; no embedding in a higher-dimensional Euclidean
space is required.

\begin{center}
\begin{minipage}{0.95\textwidth}\centering
\begin{minipage}[b]{0.48\linewidth}\centering
\begin{tikzpicture}[scale=0.94,>=Latex]
    \draw[thin,black!55] plot[smooth] coordinates {(-0.5275,2.4437) (-0.6053,2.4252) (-0.6785,2.4042) (-0.7465,2.3809) (-0.8089,2.3554) (-0.8651,2.3280) (-0.9146,2.2989) (-0.9573,2.2683) (-0.9926,2.2364) (-1.0204,2.2034) (-1.0404,2.1697) (-1.0525,2.1355) (-1.0565,2.1010) (-1.0526,2.0665) (-1.0406,2.0322) (-1.0207,1.9985) (-0.9930,1.9656) (-0.9577,1.9336) (-0.9152,1.9030) (-0.8657,1.8739) (-0.8095,1.8465) (-0.7473,1.8210) (-0.6793,1.7976) (-0.6062,1.7766) (-0.5284,1.7581) (-0.4466,1.7421) (-0.3615,1.7289) (-0.2735,1.7185) (-0.1835,1.7110) (-0.0921,1.7065) (0.0000,1.7050) (0.0921,1.7065) (0.1835,1.7110) (0.2735,1.7185) (0.3615,1.7289) (0.4466,1.7421) (0.5284,1.7581) (0.6062,1.7766) (0.6793,1.7976) (0.7473,1.8210) (0.8095,1.8465) (0.8657,1.8739) (0.9152,1.9030) (0.9577,1.9336) (0.9930,1.9656) (1.0207,1.9985) (1.0406,2.0322) (1.0526,2.0665) (1.0565,2.1010) (1.0525,2.1355) (1.0404,2.1697) (1.0204,2.2034) (0.9926,2.2364) (0.9573,2.2683) (0.9146,2.2989) (0.8651,2.3280) (0.8089,2.3554) (0.7465,2.3809) (0.6785,2.4042) (0.6053,2.4252) (0.5275,2.4437)};
    \draw[thin,black!55] plot[smooth] coordinates {(-1.7306,1.8042) (-1.7707,1.7617) (-1.8034,1.7183) (-1.8285,1.6743) (-1.8460,1.6297) (-1.8557,1.5847) (-1.8576,1.5397) (-1.8518,1.4947) (-1.8381,1.4499) (-1.8168,1.4055) (-1.7879,1.3618) (-1.7514,1.3188) (-1.7076,1.2768) (-1.6567,1.2360) (-1.5988,1.1965) (-1.5342,1.1585) (-1.4631,1.1221) (-1.3859,1.0875) (-1.3030,1.0549) (-1.2145,1.0243) (-1.1210,0.9960) (-1.0227,0.9700) (-0.9202,0.9464) (-0.8138,0.9254) (-0.7040,0.9069) (-0.5912,0.8912) (-0.4760,0.8783) (-0.3587,0.8681) (-0.2400,0.8609) (-0.1203,0.8565) (0.0000,0.8551) (0.1203,0.8565) (0.2400,0.8609) (0.3587,0.8681) (0.4760,0.8783) (0.5912,0.8912) (0.7040,0.9069) (0.8138,0.9254) (0.9202,0.9464) (1.0227,0.9700) (1.1210,0.9960) (1.2145,1.0243) (1.3030,1.0549) (1.3859,1.0875) (1.4631,1.1221) (1.5342,1.1585) (1.5988,1.1965) (1.6567,1.2360) (1.7076,1.2768) (1.7514,1.3188) (1.7879,1.3618) (1.8168,1.4055) (1.8381,1.4499) (1.8518,1.4947) (1.8576,1.5397) (1.8557,1.5847) (1.8460,1.6297) (1.8285,1.6743) (1.8034,1.7183) (1.7707,1.7617) (1.7306,1.8042)};
    \draw[thin,black!55] plot[smooth] coordinates {(-2.3237,0.9222) (-2.3397,0.8722) (-2.3480,0.8219) (-2.3485,0.7715) (-2.3414,0.7211) (-2.3266,0.6710) (-2.3042,0.6213) (-2.2742,0.5722) (-2.2368,0.5238) (-2.1920,0.4763) (-2.1400,0.4298) (-2.0811,0.3845) (-2.0152,0.3405) (-1.9428,0.2980) (-1.8640,0.2572) (-1.7791,0.2181) (-1.6884,0.1809) (-1.5921,0.1457) (-1.4906,0.1126) (-1.3842,0.0817) (-1.2732,0.0532) (-1.1581,0.0271) (-1.0392,0.0035) (-0.9169,-0.0175) (-0.7916,-0.0358) (-0.6637,-0.0514) (-0.5336,-0.0643) (-0.4017,-0.0743) (-0.2685,-0.0815) (-0.1345,-0.0858) (0.0000,-0.0872) (0.1345,-0.0858) (0.2685,-0.0815) (0.4017,-0.0743) (0.5336,-0.0643) (0.6637,-0.0514) (0.7916,-0.0358) (0.9169,-0.0175) (1.0392,0.0035) (1.1581,0.0271) (1.2732,0.0532) (1.3842,0.0817) (1.4906,0.1126) (1.5921,0.1457) (1.6884,0.1809) (1.7791,0.2181) (1.8640,0.2572) (1.9428,0.2980) (2.0152,0.3405) (2.0811,0.3845) (2.1400,0.4298) (2.1920,0.4763) (2.2368,0.5238) (2.2742,0.5722) (2.3042,0.6213) (2.3266,0.6710) (2.3414,0.7211) (2.3485,0.7715) (2.3480,0.8219) (2.3397,0.8722) (2.3237,0.9222)};
    \draw[thin,black!55] plot[smooth] coordinates {(0.0000,2.3180) (-0.0912,2.3001) (-0.1823,2.2786) (-0.2731,2.2534) (-0.3635,2.2245) (-0.4532,2.1919) (-0.5422,2.1559) (-0.6304,2.1163) (-0.7175,2.0733) (-0.8035,2.0270) (-0.8881,1.9773) (-0.9713,1.9245) (-1.0530,1.8685) (-1.1329,1.8095) (-1.2110,1.7476) (-1.2871,1.6828) (-1.3611,1.6153) (-1.4330,1.5452) (-1.5025,1.4726) (-1.5696,1.3975) (-1.6341,1.3203) (-1.6960,1.2408) (-1.7551,1.1594) (-1.8114,1.0761) (-1.8647,0.9910) (-1.9150,0.9044) (-1.9622,0.8162) (-2.0062,0.7268) (-2.0470,0.6361) (-2.0845,0.5444) (-2.1185,0.4519) (-2.1492,0.3586) (-2.1763,0.2647) (-2.1999,0.1704) (-2.2200,0.0759) (-2.2364,-0.0188) (-2.2492,-0.1135) (-2.2584,-0.2080) (-2.2639,-0.3021) (-2.2658,-0.3958)};
    \draw[thin,black!55] plot[smooth] coordinates {(0.0000,2.3180) (-0.0425,2.2819) (-0.0850,2.2421) (-0.1274,2.1988) (-0.1695,2.1518) (-0.2113,2.1013) (-0.2528,2.0475) (-0.2939,1.9903) (-0.3346,1.9299) (-0.3747,1.8664) (-0.4141,1.7998) (-0.4529,1.7303) (-0.4910,1.6580) (-0.5283,1.5830) (-0.5647,1.5055) (-0.6002,1.4255) (-0.6347,1.3432) (-0.6682,1.2587) (-0.7006,1.1722) (-0.7319,1.0838) (-0.7620,0.9936) (-0.7908,0.9018) (-0.8184,0.8085) (-0.8446,0.7140) (-0.8695,0.6182) (-0.8930,0.5215) (-0.9150,0.4239) (-0.9355,0.3257) (-0.9545,0.2269) (-0.9720,0.1277) (-0.9879,0.0283) (-1.0022,-0.0711) (-1.0148,-0.1704) (-1.0258,-0.2694) (-1.0352,-0.3680) (-1.0429,-0.4660) (-1.0488,-0.5632) (-1.0531,-0.6595) (-1.0557,-0.7547) (-1.0565,-0.8488)};
    \draw[thin,black!55] plot[smooth] coordinates {(0.0000,2.3180) (0.0425,2.2819) (0.0850,2.2421) (0.1274,2.1988) (0.1695,2.1518) (0.2113,2.1013) (0.2528,2.0475) (0.2939,1.9903) (0.3346,1.9299) (0.3747,1.8664) (0.4141,1.7998) (0.4529,1.7303) (0.4910,1.6580) (0.5283,1.5830) (0.5647,1.5055) (0.6002,1.4255) (0.6347,1.3432) (0.6682,1.2587) (0.7006,1.1722) (0.7319,1.0838) (0.7620,0.9936) (0.7908,0.9018) (0.8184,0.8085) (0.8446,0.7140) (0.8695,0.6182) (0.8930,0.5215) (0.9150,0.4239) (0.9355,0.3257) (0.9545,0.2269) (0.9720,0.1277) (0.9879,0.0283) (1.0022,-0.0711) (1.0148,-0.1704) (1.0258,-0.2694) (1.0352,-0.3680) (1.0429,-0.4660) (1.0488,-0.5632) (1.0531,-0.6595) (1.0557,-0.7547) (1.0565,-0.8488)};
    \draw[thin,black!55] plot[smooth] coordinates {(0.0000,2.3180) (0.0912,2.3001) (0.1823,2.2786) (0.2731,2.2534) (0.3635,2.2245) (0.4532,2.1919) (0.5422,2.1559) (0.6304,2.1163) (0.7175,2.0733) (0.8035,2.0270) (0.8881,1.9773) (0.9713,1.9245) (1.0530,1.8685) (1.1329,1.8095) (1.2110,1.7476) (1.2871,1.6828) (1.3611,1.6153) (1.4330,1.5452) (1.5025,1.4726) (1.5696,1.3975) (1.6341,1.3203) (1.6960,1.2408) (1.7551,1.1594) (1.8114,1.0761) (1.8647,0.9910) (1.9150,0.9044) (1.9622,0.8162) (2.0062,0.7268) (2.0470,0.6361) (2.0845,0.5444) (2.1185,0.4519) (2.1492,0.3586) (2.1763,0.2647) (2.1999,0.1704) (2.2200,0.0759) (2.2364,-0.0188) (2.2492,-0.1135) (2.2584,-0.2080) (2.2639,-0.3021) (2.2658,-0.3958)};
    \draw[thick] (2.5,0) arc[start angle=0,end angle=180,radius=2.5];
    \draw[thick] plot[smooth] coordinates {(-2.5000,0.0000) (-2.4966,-0.0490) (-2.4863,-0.0979) (-2.4692,-0.1465) (-2.4454,-0.1947) (-2.4148,-0.2424) (-2.3776,-0.2894) (-2.3340,-0.3356) (-2.2839,-0.3809) (-2.2275,-0.4252) (-2.1651,-0.4683) (-2.0967,-0.5101) (-2.0225,-0.5505) (-1.9429,-0.5894) (-1.8579,-0.6267) (-1.7678,-0.6622) (-1.6728,-0.6960) (-1.5733,-0.7278) (-1.4695,-0.7577) (-1.3616,-0.7854) (-1.2500,-0.8110) (-1.1350,-0.8344) (-1.0168,-0.8556) (-0.8959,-0.8743) (-0.7725,-0.8907) (-0.6470,-0.9046) (-0.5198,-0.9161) (-0.3911,-0.9250) (-0.2613,-0.9314) (-0.1308,-0.9352) (0.0000,-0.9365) (0.1308,-0.9352) (0.2613,-0.9314) (0.3911,-0.9250) (0.5198,-0.9161) (0.6470,-0.9046) (0.7725,-0.8907) (0.8959,-0.8743) (1.0168,-0.8556) (1.1350,-0.8344) (1.2500,-0.8110) (1.3616,-0.7854) (1.4695,-0.7577) (1.5733,-0.7278) (1.6728,-0.6960) (1.7678,-0.6622) (1.8579,-0.6267) (1.9429,-0.5894) (2.0225,-0.5505) (2.0967,-0.5101) (2.1651,-0.4683) (2.2275,-0.4252) (2.2839,-0.3809) (2.3340,-0.3356) (2.3776,-0.2894) (2.4148,-0.2424) (2.4454,-0.1947) (2.4692,-0.1465) (2.4863,-0.0979) (2.4966,-0.0490) (2.5000,0.0000)};
    \filldraw[fill=white,draw=black,thick] (-1.5890,1.8046)--(-0.5000,1.3967)--(-1.1586,0.0836)--(-2.2476,0.4915)--cycle;
    \draw[thin,black!55] (-1.3168,1.7027)--(-1.9753,0.3895);
    \draw[thin,black!55] (-1.7536,1.4763)--(-0.6647,1.0684);
    \draw[thin,black!55] (-1.0445,1.6007)--(-1.7031,0.2875);
    \draw[thin,black!55] (-1.9183,1.1481)--(-0.8293,0.7401);
    \draw[thin,black!55] (-0.7723,1.4987)--(-1.4309,0.1855);
    \draw[thin,black!55] (-2.0829,0.8198)--(-0.9940,0.4119);
    \fill (-1.3738,0.9441) circle (1.6pt) node[above left,inner sep=2pt] {$P$};
    \node[font=\small,anchor=south] at (-1.55,2.99) {tangent plane};
    \draw[->,thin] (-1.55,2.96)--(-1.2854,1.6363);
\end{tikzpicture}
\par\smallskip
{\small (a) Embedded tangent plane}\par
\end{minipage}\hfill
\begin{minipage}[b]{0.48\linewidth}\centering
\begin{tikzpicture}[scale=0.94,>=Latex]
    \draw[thin,black!55] plot[smooth] coordinates {(-0.5275,2.4437) (-0.6053,2.4252) (-0.6785,2.4042) (-0.7465,2.3809) (-0.8089,2.3554) (-0.8651,2.3280) (-0.9146,2.2989) (-0.9573,2.2683) (-0.9926,2.2364) (-1.0204,2.2034) (-1.0404,2.1697) (-1.0525,2.1355) (-1.0565,2.1010) (-1.0526,2.0665) (-1.0406,2.0322) (-1.0207,1.9985) (-0.9930,1.9656) (-0.9577,1.9336) (-0.9152,1.9030) (-0.8657,1.8739) (-0.8095,1.8465) (-0.7473,1.8210) (-0.6793,1.7976) (-0.6062,1.7766) (-0.5284,1.7581) (-0.4466,1.7421) (-0.3615,1.7289) (-0.2735,1.7185) (-0.1835,1.7110) (-0.0921,1.7065) (0.0000,1.7050) (0.0921,1.7065) (0.1835,1.7110) (0.2735,1.7185) (0.3615,1.7289) (0.4466,1.7421) (0.5284,1.7581) (0.6062,1.7766) (0.6793,1.7976) (0.7473,1.8210) (0.8095,1.8465) (0.8657,1.8739) (0.9152,1.9030) (0.9577,1.9336) (0.9930,1.9656) (1.0207,1.9985) (1.0406,2.0322) (1.0526,2.0665) (1.0565,2.1010) (1.0525,2.1355) (1.0404,2.1697) (1.0204,2.2034) (0.9926,2.2364) (0.9573,2.2683) (0.9146,2.2989) (0.8651,2.3280) (0.8089,2.3554) (0.7465,2.3809) (0.6785,2.4042) (0.6053,2.4252) (0.5275,2.4437)};
    \draw[thin,black!55] plot[smooth] coordinates {(-1.7306,1.8042) (-1.7707,1.7617) (-1.8034,1.7183) (-1.8285,1.6743) (-1.8460,1.6297) (-1.8557,1.5847) (-1.8576,1.5397) (-1.8518,1.4947) (-1.8381,1.4499) (-1.8168,1.4055) (-1.7879,1.3618) (-1.7514,1.3188) (-1.7076,1.2768) (-1.6567,1.2360) (-1.5988,1.1965) (-1.5342,1.1585) (-1.4631,1.1221) (-1.3859,1.0875) (-1.3030,1.0549) (-1.2145,1.0243) (-1.1210,0.9960) (-1.0227,0.9700) (-0.9202,0.9464) (-0.8138,0.9254) (-0.7040,0.9069) (-0.5912,0.8912) (-0.4760,0.8783) (-0.3587,0.8681) (-0.2400,0.8609) (-0.1203,0.8565) (0.0000,0.8551) (0.1203,0.8565) (0.2400,0.8609) (0.3587,0.8681) (0.4760,0.8783) (0.5912,0.8912) (0.7040,0.9069) (0.8138,0.9254) (0.9202,0.9464) (1.0227,0.9700) (1.1210,0.9960) (1.2145,1.0243) (1.3030,1.0549) (1.3859,1.0875) (1.4631,1.1221) (1.5342,1.1585) (1.5988,1.1965) (1.6567,1.2360) (1.7076,1.2768) (1.7514,1.3188) (1.7879,1.3618) (1.8168,1.4055) (1.8381,1.4499) (1.8518,1.4947) (1.8576,1.5397) (1.8557,1.5847) (1.8460,1.6297) (1.8285,1.6743) (1.8034,1.7183) (1.7707,1.7617) (1.7306,1.8042)};
    \draw[thin,black!55] plot[smooth] coordinates {(-2.3237,0.9222) (-2.3397,0.8722) (-2.3480,0.8219) (-2.3485,0.7715) (-2.3414,0.7211) (-2.3266,0.6710) (-2.3042,0.6213) (-2.2742,0.5722) (-2.2368,0.5238) (-2.1920,0.4763) (-2.1400,0.4298) (-2.0811,0.3845) (-2.0152,0.3405) (-1.9428,0.2980) (-1.8640,0.2572) (-1.7791,0.2181) (-1.6884,0.1809) (-1.5921,0.1457) (-1.4906,0.1126) (-1.3842,0.0817) (-1.2732,0.0532) (-1.1581,0.0271) (-1.0392,0.0035) (-0.9169,-0.0175) (-0.7916,-0.0358) (-0.6637,-0.0514) (-0.5336,-0.0643) (-0.4017,-0.0743) (-0.2685,-0.0815) (-0.1345,-0.0858) (0.0000,-0.0872) (0.1345,-0.0858) (0.2685,-0.0815) (0.4017,-0.0743) (0.5336,-0.0643) (0.6637,-0.0514) (0.7916,-0.0358) (0.9169,-0.0175) (1.0392,0.0035) (1.1581,0.0271) (1.2732,0.0532) (1.3842,0.0817) (1.4906,0.1126) (1.5921,0.1457) (1.6884,0.1809) (1.7791,0.2181) (1.8640,0.2572) (1.9428,0.2980) (2.0152,0.3405) (2.0811,0.3845) (2.1400,0.4298) (2.1920,0.4763) (2.2368,0.5238) (2.2742,0.5722) (2.3042,0.6213) (2.3266,0.6710) (2.3414,0.7211) (2.3485,0.7715) (2.3480,0.8219) (2.3397,0.8722) (2.3237,0.9222)};
    \draw[thin,black!55] plot[smooth] coordinates {(0.0000,2.3180) (-0.0912,2.3001) (-0.1823,2.2786) (-0.2731,2.2534) (-0.3635,2.2245) (-0.4532,2.1919) (-0.5422,2.1559) (-0.6304,2.1163) (-0.7175,2.0733) (-0.8035,2.0270) (-0.8881,1.9773) (-0.9713,1.9245) (-1.0530,1.8685) (-1.1329,1.8095) (-1.2110,1.7476) (-1.2871,1.6828) (-1.3611,1.6153) (-1.4330,1.5452) (-1.5025,1.4726) (-1.5696,1.3975) (-1.6341,1.3203) (-1.6960,1.2408) (-1.7551,1.1594) (-1.8114,1.0761) (-1.8647,0.9910) (-1.9150,0.9044) (-1.9622,0.8162) (-2.0062,0.7268) (-2.0470,0.6361) (-2.0845,0.5444) (-2.1185,0.4519) (-2.1492,0.3586) (-2.1763,0.2647) (-2.1999,0.1704) (-2.2200,0.0759) (-2.2364,-0.0188) (-2.2492,-0.1135) (-2.2584,-0.2080) (-2.2639,-0.3021) (-2.2658,-0.3958)};
    \draw[thin,black!55] plot[smooth] coordinates {(0.0000,2.3180) (-0.0425,2.2819) (-0.0850,2.2421) (-0.1274,2.1988) (-0.1695,2.1518) (-0.2113,2.1013) (-0.2528,2.0475) (-0.2939,1.9903) (-0.3346,1.9299) (-0.3747,1.8664) (-0.4141,1.7998) (-0.4529,1.7303) (-0.4910,1.6580) (-0.5283,1.5830) (-0.5647,1.5055) (-0.6002,1.4255) (-0.6347,1.3432) (-0.6682,1.2587) (-0.7006,1.1722) (-0.7319,1.0838) (-0.7620,0.9936) (-0.7908,0.9018) (-0.8184,0.8085) (-0.8446,0.7140) (-0.8695,0.6182) (-0.8930,0.5215) (-0.9150,0.4239) (-0.9355,0.3257) (-0.9545,0.2269) (-0.9720,0.1277) (-0.9879,0.0283) (-1.0022,-0.0711) (-1.0148,-0.1704) (-1.0258,-0.2694) (-1.0352,-0.3680) (-1.0429,-0.4660) (-1.0488,-0.5632) (-1.0531,-0.6595) (-1.0557,-0.7547) (-1.0565,-0.8488)};
    \draw[thin,black!55] plot[smooth] coordinates {(0.0000,2.3180) (0.0425,2.2819) (0.0850,2.2421) (0.1274,2.1988) (0.1695,2.1518) (0.2113,2.1013) (0.2528,2.0475) (0.2939,1.9903) (0.3346,1.9299) (0.3747,1.8664) (0.4141,1.7998) (0.4529,1.7303) (0.4910,1.6580) (0.5283,1.5830) (0.5647,1.5055) (0.6002,1.4255) (0.6347,1.3432) (0.6682,1.2587) (0.7006,1.1722) (0.7319,1.0838) (0.7620,0.9936) (0.7908,0.9018) (0.8184,0.8085) (0.8446,0.7140) (0.8695,0.6182) (0.8930,0.5215) (0.9150,0.4239) (0.9355,0.3257) (0.9545,0.2269) (0.9720,0.1277) (0.9879,0.0283) (1.0022,-0.0711) (1.0148,-0.1704) (1.0258,-0.2694) (1.0352,-0.3680) (1.0429,-0.4660) (1.0488,-0.5632) (1.0531,-0.6595) (1.0557,-0.7547) (1.0565,-0.8488)};
    \draw[thin,black!55] plot[smooth] coordinates {(0.0000,2.3180) (0.0912,2.3001) (0.1823,2.2786) (0.2731,2.2534) (0.3635,2.2245) (0.4532,2.1919) (0.5422,2.1559) (0.6304,2.1163) (0.7175,2.0733) (0.8035,2.0270) (0.8881,1.9773) (0.9713,1.9245) (1.0530,1.8685) (1.1329,1.8095) (1.2110,1.7476) (1.2871,1.6828) (1.3611,1.6153) (1.4330,1.5452) (1.5025,1.4726) (1.5696,1.3975) (1.6341,1.3203) (1.6960,1.2408) (1.7551,1.1594) (1.8114,1.0761) (1.8647,0.9910) (1.9150,0.9044) (1.9622,0.8162) (2.0062,0.7268) (2.0470,0.6361) (2.0845,0.5444) (2.1185,0.4519) (2.1492,0.3586) (2.1763,0.2647) (2.1999,0.1704) (2.2200,0.0759) (2.2364,-0.0188) (2.2492,-0.1135) (2.2584,-0.2080) (2.2639,-0.3021) (2.2658,-0.3958)};
    \draw[thick] (2.5,0) arc[start angle=0,end angle=180,radius=2.5];
    \draw[thick] plot[smooth] coordinates {(-2.5000,0.0000) (-2.4966,-0.0490) (-2.4863,-0.0979) (-2.4692,-0.1465) (-2.4454,-0.1947) (-2.4148,-0.2424) (-2.3776,-0.2894) (-2.3340,-0.3356) (-2.2839,-0.3809) (-2.2275,-0.4252) (-2.1651,-0.4683) (-2.0967,-0.5101) (-2.0225,-0.5505) (-1.9429,-0.5894) (-1.8579,-0.6267) (-1.7678,-0.6622) (-1.6728,-0.6960) (-1.5733,-0.7278) (-1.4695,-0.7577) (-1.3616,-0.7854) (-1.2500,-0.8110) (-1.1350,-0.8344) (-1.0168,-0.8556) (-0.8959,-0.8743) (-0.7725,-0.8907) (-0.6470,-0.9046) (-0.5198,-0.9161) (-0.3911,-0.9250) (-0.2613,-0.9314) (-0.1308,-0.9352) (0.0000,-0.9365) (0.1308,-0.9352) (0.2613,-0.9314) (0.3911,-0.9250) (0.5198,-0.9161) (0.6470,-0.9046) (0.7725,-0.8907) (0.8959,-0.8743) (1.0168,-0.8556) (1.1350,-0.8344) (1.2500,-0.8110) (1.3616,-0.7854) (1.4695,-0.7577) (1.5733,-0.7278) (1.6728,-0.6960) (1.7678,-0.6622) (1.8579,-0.6267) (1.9429,-0.5894) (2.0225,-0.5505) (2.0967,-0.5101) (2.1651,-0.4683) (2.2275,-0.4252) (2.2839,-0.3809) (2.3340,-0.3356) (2.3776,-0.2894) (2.4148,-0.2424) (2.4454,-0.1947) (2.4692,-0.1465) (2.4863,-0.0979) (2.4966,-0.0490) (2.5000,0.0000)};
    \fill (-1.3738,0.9441) circle (1.6pt) node[above left,inner sep=2pt] {$P$};
    \draw[->,very thick] (-1.3738,0.9441)--(-0.7374,0.7057) node[above right,inner sep=1pt] {$\partial_1$};
    \draw[->,very thick] (-1.3738,0.9441)--(-1.7610,0.1722) node[below left,inner sep=1pt] {$\partial_2$};
    \path (-2.55,3.35);
\end{tikzpicture}
\par\smallskip
{\small (b) Intrinsic coordinate basis}\par
\end{minipage}
\par\smallskip
\emph{On a sphere, the tangent plane can be visualized in an embedding space (a), but the coordinate derivatives $\partial_1$ and $\partial_2$ define tangent vectors intrinsically on the surface (b).}\par
\end{minipage}
\end{center}

\section{Coordinate Transformations}

Let
\begin{equation}
    x^\mu\longrightarrow x^{\mu'}
\end{equation}
be a smooth change of coordinates.  The tangent vector itself is
coordinate independent, although its components and coordinate basis
are not.

\begin{center}
\begin{minipage}{0.95\textwidth}\centering
\begin{tikzpicture}[>=Latex,scale=1.0]
    \draw[thick] plot[smooth] coordinates {(-1.9200,-0.6200) (-1.7720,-0.6594) (-1.6240,-0.6956) (-1.4760,-0.7286) (-1.3280,-0.7584) (-1.1800,-0.7850) (-1.0320,-0.8084) (-0.8840,-0.8286) (-0.7360,-0.8456) (-0.5880,-0.8594) (-0.4400,-0.8700) (-0.2920,-0.8774) (-0.1440,-0.8816) (0.0040,-0.8826) (0.1520,-0.8804) (0.3000,-0.8750) (0.4480,-0.8664) (0.5960,-0.8546) (0.7440,-0.8396) (0.8920,-0.8214) (1.0400,-0.8000)};
    \draw[thick] plot[smooth] coordinates {(1.0400,-0.8000) (1.0866,-0.7260) (1.1364,-0.6520) (1.1894,-0.5780) (1.2456,-0.5040) (1.3050,-0.4300) (1.3676,-0.3560) (1.4334,-0.2820) (1.5024,-0.2080) (1.5746,-0.1340) (1.6500,-0.0600) (1.7286,0.0140) (1.8104,0.0880) (1.8954,0.1620) (1.9836,0.2360) (2.0750,0.3100) (2.1696,0.3840) (2.2674,0.4580) (2.3684,0.5320) (2.4726,0.6060) (2.5800,0.6800)};
    \draw[thick] plot[smooth] coordinates {(-1.0600,1.3800) (-0.8780,1.3146) (-0.6960,1.2524) (-0.5140,1.1934) (-0.3320,1.1376) (-0.1500,1.0850) (0.0320,1.0356) (0.2140,0.9894) (0.3960,0.9464) (0.5780,0.9066) (0.7600,0.8700) (0.9420,0.8366) (1.1240,0.8064) (1.3060,0.7794) (1.4880,0.7556) (1.6700,0.7350) (1.8520,0.7176) (2.0340,0.7034) (2.2160,0.6924) (2.3980,0.6846) (2.5800,0.6800)};
    \draw[thick] plot[smooth] coordinates {(-1.9200,-0.6200) (-1.9074,-0.5200) (-1.8916,-0.4200) (-1.8726,-0.3200) (-1.8504,-0.2200) (-1.8250,-0.1200) (-1.7964,-0.0200) (-1.7646,0.0800) (-1.7296,0.1800) (-1.6914,0.2800) (-1.6500,0.3800) (-1.6054,0.4800) (-1.5576,0.5800) (-1.5066,0.6800) (-1.4524,0.7800) (-1.3950,0.8800) (-1.3344,0.9800) (-1.2706,1.0800) (-1.2036,1.1800) (-1.1334,1.2800) (-1.0600,1.3800)};
    \draw[thin,black!55] plot[smooth] coordinates {(-1.2096,-0.7799) (-1.1888,-0.6862) (-1.1649,-0.5924) (-1.1377,-0.4987) (-1.1074,-0.4049) (-1.0738,-0.3111) (-1.0370,-0.2174) (-0.9971,-0.1236) (-0.9539,-0.0299) (-0.9076,0.0639) (-0.8580,0.1577) (-0.8052,0.2514) (-0.7493,0.3452) (-0.6901,0.4389) (-0.6278,0.5327) (-0.5622,0.6265) (-0.4934,0.7202) (-0.4215,0.8140) (-0.3463,0.9077) (-0.2680,1.0015) (-0.1864,1.0953)};
    \draw[thin,black!55] plot[smooth] coordinates {(-1.8303,-0.1400) (-1.6742,-0.1856) (-1.5180,-0.2281) (-1.3619,-0.2673) (-1.2057,-0.3034) (-1.0495,-0.3362) (-0.8934,-0.3658) (-0.7372,-0.3923) (-0.5811,-0.4155) (-0.4249,-0.4356) (-0.2687,-0.4524) (-0.1126,-0.4660) (0.0436,-0.4765) (0.1997,-0.4837) (0.3559,-0.4878) (0.5121,-0.4886) (0.6682,-0.4862) (0.8244,-0.4807) (0.9805,-0.4719) (1.1367,-0.4600) (1.2929,-0.4448)};
    \draw[thin,black!55] plot[smooth] coordinates {(-0.4400,-0.8700) (-0.4104,-0.7830) (-0.3776,-0.6960) (-0.3416,-0.6090) (-0.3024,-0.5220) (-0.2600,-0.4350) (-0.2144,-0.3480) (-0.1656,-0.2610) (-0.1136,-0.1740) (-0.0584,-0.0870) (0.0000,0.0000) (0.0616,0.0870) (0.1264,0.1740) (0.1944,0.2610) (0.2656,0.3480) (0.3400,0.4350) (0.4176,0.5220) (0.4984,0.6090) (0.5824,0.6960) (0.6696,0.7830) (0.7600,0.8700)};
    \draw[thin,black!55] plot[smooth] coordinates {(-1.6500,0.3800) (-1.4850,0.3276) (-1.3200,0.2784) (-1.1550,0.2324) (-0.9900,0.1896) (-0.8250,0.1500) (-0.6600,0.1136) (-0.4950,0.0804) (-0.3300,0.0504) (-0.1650,0.0236) (0.0000,0.0000) (0.1650,-0.0204) (0.3300,-0.0376) (0.4950,-0.0516) (0.6600,-0.0624) (0.8250,-0.0700) (0.9900,-0.0744) (1.1550,-0.0756) (1.3200,-0.0736) (1.4850,-0.0684) (1.6500,-0.0600)};
    \draw[thin,black!55] plot[smooth] coordinates {(0.3296,-0.8735) (0.3680,-0.7933) (0.4097,-0.7131) (0.4545,-0.6328) (0.5026,-0.5526) (0.5538,-0.4723) (0.6082,-0.3921) (0.6659,-0.3119) (0.7267,-0.2316) (0.7908,-0.1514) (0.8580,-0.0711) (0.9284,0.0091) (1.0021,0.0893) (1.0789,0.1696) (1.1590,0.2498) (1.2422,0.3301) (1.3286,0.4103) (1.4183,0.4905) (1.5111,0.5708) (1.6072,0.6510) (1.7064,0.7313)};
    \draw[thin,black!55] plot[smooth] coordinates {(-1.3831,0.9000) (-1.2093,0.8408) (-1.0355,0.7849) (-0.8616,0.7321) (-0.6878,0.6826) (-0.5139,0.6362) (-0.3401,0.5930) (-0.1663,0.5531) (0.0076,0.5163) (0.1814,0.4828) (0.3553,0.4524) (0.5291,0.4252) (0.7029,0.4013) (0.8768,0.3805) (1.0506,0.3630) (1.2245,0.3486) (1.3983,0.3374) (1.5721,0.3295) (1.7460,0.3247) (1.9198,0.3232) (2.0937,0.3248)};
    \draw[very thick] plot[smooth] coordinates {(-1.4652,-0.0691) (-1.3941,-0.0727) (-1.3225,-0.0755) (-1.2505,-0.0774) (-1.1780,-0.0785) (-1.1050,-0.0789) (-1.0315,-0.0784) (-0.9575,-0.0771) (-0.8830,-0.0751) (-0.8079,-0.0723) (-0.7322,-0.0687) (-0.6560,-0.0643) (-0.5791,-0.0592) (-0.5017,-0.0534) (-0.4235,-0.0468) (-0.3448,-0.0394) (-0.2653,-0.0314) (-0.1852,-0.0226) (-0.1043,-0.0131) (-0.0227,-0.0029) (0.0596,0.0079) (0.1427,0.0195) (0.2266,0.0318) (0.3113,0.0447) (0.3969,0.0583) (0.4833,0.0725) (0.5705,0.0874) (0.6587,0.1030) (0.7478,0.1192) (0.8378,0.1360) (0.9287,0.1535) (1.0206,0.1715) (1.1136,0.1902) (1.2075,0.2095) (1.3025,0.2294) (1.3986,0.2498) (1.4957,0.2708) (1.5939,0.2925) (1.6933,0.3146) (1.7938,0.3374) (1.8955,0.3607)};
    \fill (0,0) circle (1.8pt) node[below right,inner sep=2pt] {$P$};
    \draw[->,very thick] (0,0)--(0.8924,0.1165) node[above=3pt,inner sep=1pt,fill=white] {$d/d\lambda$};
\end{tikzpicture}
\par\smallskip
\emph{A tangent vector at $P$ is defined by the directional derivative along a curve through $P$, independently of the coordinate grid used to describe it.}\par
\end{minipage}
\end{center}

Writing
\begin{equation}
    \frac{d}{d\lambda}
    =
    V^\mu\partial_\mu,
\end{equation}
the transformed components are
\begin{align}
    V^{\mu'}
    &=
    \left.
    \frac{dx^{\mu'}}{d\lambda}
    \right|_P \\
    &=
    \frac{\partial x^{\mu'}}{\partial x^\nu}
    \left.
    \frac{dx^\nu}{d\lambda}
    \right|_P \\
    &=
    \frac{\partial x^{\mu'}}{\partial x^\nu}
    V^\nu.
\end{align}
Thus vector components transform \emph{contravariantly}.

The coordinate basis transforms with the inverse Jacobian:
\begin{align}
    \partial_{\mu'}
    &\equiv
    \frac{\partial}{\partial x^{\mu'}} \\
    &=
    \frac{\partial x^\nu}{\partial x^{\mu'}}
    \frac{\partial}{\partial x^\nu} \\
    &=
    \frac{\partial x^\nu}{\partial x^{\mu'}}
    \partial_\nu.
\end{align}
Consequently,
\begin{align}
    V^{\mu'}\partial_{\mu'}
    &=
    \left(
        \frac{\partial x^{\mu'}}{\partial x^\nu}V^\nu
    \right)
    \left(
        \frac{\partial x^\sigma}{\partial x^{\mu'}}
        \partial_\sigma
    \right) \\
    &=
    \frac{\partial x^{\mu'}}{\partial x^\nu}
    \frac{\partial x^\sigma}{\partial x^{\mu'}}
    V^\nu\partial_\sigma \\
    &=
    \delta^\sigma{}_\nu V^\nu\partial_\sigma \\
    &=
    V^\nu\partial_\nu.
\end{align}
Thus the geometric tangent vector is unchanged by a coordinate
transformation.

\section{Functions and Tangent Vectors}

Let
\begin{equation}
    F:M\to\mathbb{R}
\end{equation}
be a smooth scalar function.  A tangent vector at \(P\) acts on \(F\)
as a directional derivative,
\begin{equation}
    V(F)
    =
    V^\mu
    \left.
    \frac{\partial F}{\partial x^\mu}
    \right|_P.
\end{equation}
This result is independent of the coordinate system.

Equivalently, if the tangent vector is represented by a curve
\(x^\mu(\lambda)\) through \(P\), then
\begin{equation}
    V(F)
    =
    \left.
    \frac{dF}{d\lambda}
    \right|_P.
\end{equation}

\section{Cotangent Space}

The differential of a smooth function \(F\) at \(P\) is the map
\begin{equation}
    dF:T_PM\to\mathbb{R}
\end{equation}
defined by
\begin{equation}
    dF(V)
    \equiv
    V(F).
\end{equation}
For the tangent vector represented by \(d/d\lambda\),
\begin{equation}
    dF\left(\frac{d}{d\lambda}\right)
    =
    \left.
    \frac{dF}{d\lambda}
    \right|_P.
\end{equation}

\begin{definition}[Cotangent space]
The cotangent space \(T_P^*M\) at \(P\) is the dual vector space to
\(T_PM\):
\begin{equation}
    T_P^*M
    =
    \operatorname{Hom}(T_PM,\mathbb{R}).
\end{equation}
Its elements are linear maps
\begin{equation}
    \omega:T_PM\to\mathbb{R},
\end{equation}
called \emph{covectors} or \emph{one-forms}.
\end{definition}

In particular,
\begin{equation}
    dF\in T_P^*M.
\end{equation}
Since \(T_PM\) is \(n\)-dimensional, its dual \(T_P^*M\) is also
\(n\)-dimensional.

\section{Coordinate Basis for the Cotangent Space}

In coordinates \(x^\mu\), the differential of \(F\) is
\begin{equation}
    dF
    =
    \left.
    \frac{\partial F}{\partial x^\mu}
    \right|_P
    dx^\mu.
\end{equation}
Writing
\begin{equation}
    dF=V_\mu dx^\mu,
\end{equation}
the components are
\begin{equation}
    V_\mu
    =
    \left.
    \frac{\partial F}{\partial x^\mu}
    \right|_P.
\end{equation}

The one-forms
\begin{equation}
    \{dx^\mu\},
    \qquad
    \mu=1,\ldots,n,
\end{equation}
form the coordinate basis for \(T_P^*M\).  They are dual to the
coordinate basis \(\{\partial_\mu\}\) of \(T_PM\):
\begin{equation}
    dx^\mu(\partial_\nu)
    =
    \delta^\mu{}_\nu.
\end{equation}

Under a coordinate transformation,
\begin{equation}
    dx^{\mu'}
    =
    \frac{\partial x^{\mu'}}{\partial x^\nu}
    dx^\nu.
\end{equation}
The components of a covector transform with the inverse Jacobian:
\begin{equation}
    V_{\mu'}
    =
    \frac{\partial x^\nu}{\partial x^{\mu'}}
    V_\nu.
\end{equation}
Thus covector components transform covariantly.

\section{Summary}

At any point \(P\) of an \(n\)-dimensional manifold:

\begin{itemize}
    \item A tangent vector can be represented by a curve through \(P\):

\begin{center}
\begin{minipage}{0.88\linewidth}\centering
\begin{tikzpicture}[>=Latex,scale=0.76]
    \draw[thick] plot[smooth] coordinates {(-1.9200,-0.6200) (-1.7720,-0.6594) (-1.6240,-0.6956) (-1.4760,-0.7286) (-1.3280,-0.7584) (-1.1800,-0.7850) (-1.0320,-0.8084) (-0.8840,-0.8286) (-0.7360,-0.8456) (-0.5880,-0.8594) (-0.4400,-0.8700) (-0.2920,-0.8774) (-0.1440,-0.8816) (0.0040,-0.8826) (0.1520,-0.8804) (0.3000,-0.8750) (0.4480,-0.8664) (0.5960,-0.8546) (0.7440,-0.8396) (0.8920,-0.8214) (1.0400,-0.8000)};
    \draw[thick] plot[smooth] coordinates {(1.0400,-0.8000) (1.0866,-0.7260) (1.1364,-0.6520) (1.1894,-0.5780) (1.2456,-0.5040) (1.3050,-0.4300) (1.3676,-0.3560) (1.4334,-0.2820) (1.5024,-0.2080) (1.5746,-0.1340) (1.6500,-0.0600) (1.7286,0.0140) (1.8104,0.0880) (1.8954,0.1620) (1.9836,0.2360) (2.0750,0.3100) (2.1696,0.3840) (2.2674,0.4580) (2.3684,0.5320) (2.4726,0.6060) (2.5800,0.6800)};
    \draw[thick] plot[smooth] coordinates {(-1.0600,1.3800) (-0.8780,1.3146) (-0.6960,1.2524) (-0.5140,1.1934) (-0.3320,1.1376) (-0.1500,1.0850) (0.0320,1.0356) (0.2140,0.9894) (0.3960,0.9464) (0.5780,0.9066) (0.7600,0.8700) (0.9420,0.8366) (1.1240,0.8064) (1.3060,0.7794) (1.4880,0.7556) (1.6700,0.7350) (1.8520,0.7176) (2.0340,0.7034) (2.2160,0.6924) (2.3980,0.6846) (2.5800,0.6800)};
    \draw[thick] plot[smooth] coordinates {(-1.9200,-0.6200) (-1.9074,-0.5200) (-1.8916,-0.4200) (-1.8726,-0.3200) (-1.8504,-0.2200) (-1.8250,-0.1200) (-1.7964,-0.0200) (-1.7646,0.0800) (-1.7296,0.1800) (-1.6914,0.2800) (-1.6500,0.3800) (-1.6054,0.4800) (-1.5576,0.5800) (-1.5066,0.6800) (-1.4524,0.7800) (-1.3950,0.8800) (-1.3344,0.9800) (-1.2706,1.0800) (-1.2036,1.1800) (-1.1334,1.2800) (-1.0600,1.3800)};
    \draw[very thick] plot[smooth] coordinates {(-1.4652,-0.0691) (-1.3941,-0.0727) (-1.3225,-0.0755) (-1.2505,-0.0774) (-1.1780,-0.0785) (-1.1050,-0.0789) (-1.0315,-0.0784) (-0.9575,-0.0771) (-0.8830,-0.0751) (-0.8079,-0.0723) (-0.7322,-0.0687) (-0.6560,-0.0643) (-0.5791,-0.0592) (-0.5017,-0.0534) (-0.4235,-0.0468) (-0.3448,-0.0394) (-0.2653,-0.0314) (-0.1852,-0.0226) (-0.1043,-0.0131) (-0.0227,-0.0029) (0.0596,0.0079) (0.1427,0.0195) (0.2266,0.0318) (0.3113,0.0447) (0.3969,0.0583) (0.4833,0.0725) (0.5705,0.0874) (0.6587,0.1030) (0.7478,0.1192) (0.8378,0.1360) (0.9287,0.1535) (1.0206,0.1715) (1.1136,0.1902) (1.2075,0.2095) (1.3025,0.2294) (1.3986,0.2498) (1.4957,0.2708) (1.5939,0.2925) (1.6933,0.3146) (1.7938,0.3374) (1.8955,0.3607)};
    \fill (0,0) circle (1.8pt) node[below right,inner sep=2pt] {$P$};
\end{tikzpicture}
\par\smallskip
\emph{Choose a curve through $P$. The tangent vector acts on any smooth function by differentiation along the curve.}\par
\end{minipage}
\end{center}

    \begin{equation}
        V
        =
        \frac{d}{d\lambda}
        =
        V^\mu\partial_\mu,
        \qquad
        V^\mu
        =
        \left.
        \frac{dx^\mu}{d\lambda}
        \right|_P.
    \end{equation}
    The coordinate basis of \(T_PM\) is
    \begin{equation}
        \partial_\mu
        =
        \frac{\partial}{\partial x^\mu}.
    \end{equation}

    \item A covector is a linear map from \(T_PM\) to
    \(\mathbb{R}\).  The differential of a scalar function is the
    canonical example:

\begin{center}
\begin{minipage}{0.88\linewidth}\centering
\begin{tikzpicture}[>=Latex,scale=0.76]
    \draw[thick] plot[smooth] coordinates {(-1.9200,-0.6200) (-1.7720,-0.6594) (-1.6240,-0.6956) (-1.4760,-0.7286) (-1.3280,-0.7584) (-1.1800,-0.7850) (-1.0320,-0.8084) (-0.8840,-0.8286) (-0.7360,-0.8456) (-0.5880,-0.8594) (-0.4400,-0.8700) (-0.2920,-0.8774) (-0.1440,-0.8816) (0.0040,-0.8826) (0.1520,-0.8804) (0.3000,-0.8750) (0.4480,-0.8664) (0.5960,-0.8546) (0.7440,-0.8396) (0.8920,-0.8214) (1.0400,-0.8000)};
    \draw[thick] plot[smooth] coordinates {(1.0400,-0.8000) (1.0866,-0.7260) (1.1364,-0.6520) (1.1894,-0.5780) (1.2456,-0.5040) (1.3050,-0.4300) (1.3676,-0.3560) (1.4334,-0.2820) (1.5024,-0.2080) (1.5746,-0.1340) (1.6500,-0.0600) (1.7286,0.0140) (1.8104,0.0880) (1.8954,0.1620) (1.9836,0.2360) (2.0750,0.3100) (2.1696,0.3840) (2.2674,0.4580) (2.3684,0.5320) (2.4726,0.6060) (2.5800,0.6800)};
    \draw[thick] plot[smooth] coordinates {(-1.0600,1.3800) (-0.8780,1.3146) (-0.6960,1.2524) (-0.5140,1.1934) (-0.3320,1.1376) (-0.1500,1.0850) (0.0320,1.0356) (0.2140,0.9894) (0.3960,0.9464) (0.5780,0.9066) (0.7600,0.8700) (0.9420,0.8366) (1.1240,0.8064) (1.3060,0.7794) (1.4880,0.7556) (1.6700,0.7350) (1.8520,0.7176) (2.0340,0.7034) (2.2160,0.6924) (2.3980,0.6846) (2.5800,0.6800)};
    \draw[thick] plot[smooth] coordinates {(-1.9200,-0.6200) (-1.9074,-0.5200) (-1.8916,-0.4200) (-1.8726,-0.3200) (-1.8504,-0.2200) (-1.8250,-0.1200) (-1.7964,-0.0200) (-1.7646,0.0800) (-1.7296,0.1800) (-1.6914,0.2800) (-1.6500,0.3800) (-1.6054,0.4800) (-1.5576,0.5800) (-1.5066,0.6800) (-1.4524,0.7800) (-1.3950,0.8800) (-1.3344,0.9800) (-1.2706,1.0800) (-1.2036,1.1800) (-1.1334,1.2800) (-1.0600,1.3800)};
    \fill (0,0) circle (1.8pt) node[below right,inner sep=2pt] {$P$};
    \draw[thick] (4.65,-1.04)--(4.65,1.19) node[above] {$\mathbb R$};
    \draw[->,thick] (0.09,0.02) .. controls (1.28,0.30) and (3.18,0.49) ..
        (4.61,0.43) node[pos=0.80,above] {$F$};
    \fill (4.65,0.43) circle (1.8pt) node[right=3pt] {$F(P)$};
\end{tikzpicture}
\par\smallskip
\emph{Choose a smooth real-valued function $F$. Its differential $dF$ acts on any tangent vector at $P$.}\par
\end{minipage}
\end{center}

    \begin{equation}
        dF
        =
        V_\mu dx^\mu,
        \qquad
        V_\mu
        =
        \left.
        \frac{\partial F}{\partial x^\mu}
        \right|_P.
    \end{equation}
    The coordinate basis of \(T_P^*M\) is \(\{dx^\mu\}\).
\end{itemize}

The dual bases satisfy
\begin{equation}
    dx^\mu(\partial_\nu)
    =
    \delta^\mu{}_\nu.
\end{equation}

\chapter{Tensors and the Covariant Derivative}
\label{chap:lecture10}

\section{Tensors}

Let \(M\) be an \(n\)-dimensional manifold, and let \(T_PM\) and
\(T_P^*M\) denote the tangent and cotangent spaces at \(P\in M\).

\begin{definition}[\((k,\ell)\) tensor]
A tensor of type \((k,\ell)\) at \(P\) is a multilinear map
\begin{equation}
    T:
    \underbrace{T_P^*M\times\cdots\times T_P^*M}_{k}
    \times
    \underbrace{T_PM\times\cdots\times T_PM}_{\ell}
    \longrightarrow \mathbb{R}.
\end{equation}
Equivalently,
\begin{equation}
    T\in
    \underbrace{T_PM\otimes\cdots\otimes T_PM}_{k}
    \otimes
    \underbrace{T_P^*M\otimes\cdots\otimes T_P^*M}_{\ell}.
\end{equation}
\end{definition}

In a coordinate basis,
\begin{equation}
    T
    =
    T^{\mu_1\cdots\mu_k}{}_{\nu_1\cdots\nu_\ell}
    \,
    \partial_{\mu_1}\otimes\cdots\otimes\partial_{\mu_k}
    \otimes
    dx^{\nu_1}\otimes\cdots\otimes dx^{\nu_\ell}.
\end{equation}

A scalar is a \((0,0)\) tensor.  A vector
\begin{equation}
    V=V^\mu\partial_\mu
\end{equation}
is a \((1,0)\) tensor, while a one-form
\begin{equation}
    \omega=\omega_\mu dx^\mu
\end{equation}
is a \((0,1)\) tensor.  In particular, for a scalar function \(F\),
\begin{equation}
    dF
    =
    \partial_\mu F\,dx^\mu
\end{equation}
is a one-form.

\section{Tensor Fields}

\begin{definition}[Tensor field]
A tensor field of rank \((k,\ell)\) assigns a \((k,\ell)\) tensor to
each point \(P\in M\).
\end{definition}

Examples include scalar fields,
\begin{equation}
    \phi:M\to\mathbb{R},
\end{equation}
and vector fields, which assign a tangent vector
\begin{equation}
    V(P)\in T_PM
\end{equation}
to every point \(P\in M\).

\section{Vectors, Covectors, and the Need for a Metric}

For a scalar function \(F\), its derivative along a curve
\(x^\mu(\lambda)\) through \(P\) may be written as
\begin{equation}
    \frac{dF}{d\lambda}
    =
    V^\mu\partial_\mu F,
    \qquad
    V^\mu
    =
    \left.
    \frac{dx^\mu}{d\lambda}
    \right|_P.
\end{equation}
Alternatively,
\begin{equation}
    \frac{dF}{d\lambda}
    =
    (\partial_\mu F)V^\mu
    =
    V_\mu V^\mu,
\end{equation}
where, in this particular example,
\begin{equation}
    V_\mu\equiv\partial_\mu F.
\end{equation}

The coordinate bases \(\{\partial_\mu\}\) and \(\{dx^\mu\}\) are dual:
\begin{equation}
    dx^\mu(\partial_\nu)=\delta^\mu{}_\nu.
\end{equation}
Therefore
\begin{equation}
    \dim T_PM=\dim T_P^*M=n.
\end{equation}
The two vector spaces are isomorphic, but there is no canonical
isomorphism between them.  A metric supplies such an isomorphism.

\section{The Metric}

\begin{definition}[Metric]
A metric \(g\) is a smooth \((0,2)\) tensor field,
\begin{equation}
    g_P:T_PM\times T_PM\to\mathbb{R},
\end{equation}
such that, at every point \(P\in M\),

\begin{enumerate}
    \item \(g\) is symmetric:
    \begin{equation}
        g(V,W)=g(W,V);
    \end{equation}

    \item \(g\) is nondegenerate:
    \begin{equation}
        g(V,W)=0\quad\text{for all }W\in T_PM
        \quad\Longrightarrow\quad
        V=0.
    \end{equation}
\end{enumerate}
\end{definition}

Thus the metric maps a pair of tangent vectors at \(P\) to a real
number.

In coordinates,
\begin{equation}
    g
    =
    g_{\mu\nu}\,dx^\mu\otimes dx^\nu.
\end{equation}
For vectors \(V,W\in T_PM\),
\begin{equation}
    g(V,W)
    =
    g_{\mu\nu}V^\mu W^\nu.
\end{equation}
Symmetry implies
\begin{equation}
    g_{\mu\nu}=g_{\nu\mu},
\end{equation}
and nondegeneracy implies
\begin{equation}
    \det(g_{\mu\nu})\neq 0.
\end{equation}

\subsection{The Metric as an Isomorphism}

Fixing one argument of the metric defines a covector:
\begin{equation}
    g(\,\cdot\,,V)
    =
    V_\mu dx^\mu,
\end{equation}
where
\begin{align}
    V_\mu
    &=
    g_{\mu\nu}\,dx^\nu(V) \\
    &=
    g_{\mu\nu}V^\nu.
\end{align}
Thus the metric gives the isomorphism
\begin{equation}
    T_PM\longrightarrow T_P^*M,
    \qquad
    V^\mu\longmapsto V_\mu=g_{\mu\nu}V^\nu.
\end{equation}

Because \(g_{\mu\nu}\) is nonsingular, an inverse metric exists.

\begin{definition}[Inverse metric]
The inverse metric is the \((2,0)\) tensor
\begin{equation}
    g^{-1}
    =
    g^{\mu\nu}\partial_\mu\otimes\partial_\nu,
\end{equation}
whose components satisfy
\begin{equation}
    g^{\mu\lambda}g_{\lambda\nu}
    =
    \delta^\mu{}_\nu.
\end{equation}
\end{definition}

The inverse metric provides the inverse isomorphism
\begin{equation}
    T_P^*M\longrightarrow T_PM,
    \qquad
    V_\mu\longmapsto V^\mu=g^{\mu\nu}V_\nu.
\end{equation}

\section{Covariant Derivatives}

Let \(\mathcal{T}^{(k,\ell)}(M)\) denote the space of smooth
\((k,\ell)\) tensor fields on \(M\).

\begin{definition}[Covariant derivative]
A covariant derivative is an operator
\begin{equation}
    \nabla:
    \mathcal{T}^{(k,\ell)}(M)
    \longrightarrow
    \mathcal{T}^{(k,\ell+1)}(M)
\end{equation}
satisfying the following properties.

\begin{enumerate}
    \item \textbf{Linearity.} For tensor fields \(A,B\) of the same
    type and constants \(a,b\in\mathbb{R}\),
    \begin{equation}
        \nabla(aA+bB)
        =
        a\nabla A+b\nabla B.
    \end{equation}

    \item \textbf{Leibniz rule.}
    \begin{equation}
        \nabla(A\otimes B)
        =
        (\nabla A)\otimes B
        +
        A\otimes(\nabla B).
    \end{equation}

    \item \textbf{Action on scalars.} For a scalar field \(f\),
    \begin{equation}
        \nabla_\mu f=\partial_\mu f.
    \end{equation}

    \item \textbf{Vanishing torsion.} For a scalar field \(f\),
    \begin{equation}
        \nabla_\mu\nabla_\nu f
        =
        \nabla_\nu\nabla_\mu f.
    \end{equation}

    \item \textbf{Compatibility with contraction.} Covariant
    differentiation commutes with tensor contraction.
\end{enumerate}
\end{definition}

The fourth condition restricts attention here to torsion-free
covariant derivatives.

\section{Difference of Two Covariant Derivatives}

Let \(\nabla\) and \(\widetilde{\nabla}\) be two torsion-free covariant
derivatives on \(M\).

\begin{theorem}
For a covector field \(V_\nu\), the difference between the two
covariant derivatives is tensorial and can be written
\begin{equation}
    (\widetilde{\nabla}_\mu-\nabla_\mu)V_\nu
    =
    C^\lambda{}_{\mu\nu}V_\lambda,
\end{equation}
where
\begin{equation}
    C^\lambda{}_{\mu\nu}
    =
    C^\lambda{}_{\nu\mu}.
\end{equation}
\end{theorem}

\begin{proof}
By linearity, the difference
\(\widetilde{\nabla}-\nabla\) is itself linear.  Therefore its action
on a covector may be written locally as
\begin{equation}
    (\widetilde{\nabla}_\mu-\nabla_\mu)V_\nu
    =
    C^\lambda{}_{\mu\nu}V_\lambda.
\end{equation}
To determine the symmetry of \(C^\lambda{}_{\mu\nu}\), choose
\begin{equation}
    V_\nu=\nabla_\nu f=\partial_\nu f
\end{equation}
for an arbitrary scalar \(f\).  Since both derivatives are
torsion-free,
\begin{align}
    \nabla_\mu\nabla_\nu f
    &=
    \nabla_\nu\nabla_\mu f,\\
    \widetilde{\nabla}_\mu\widetilde{\nabla}_\nu f
    &=
    \widetilde{\nabla}_\nu\widetilde{\nabla}_\mu f.
\end{align}
Hence
\begin{equation}
    C^\lambda{}_{\mu\nu}\nabla_\lambda f
    =
    C^\lambda{}_{\nu\mu}\nabla_\lambda f.
\end{equation}
Since \(f\) is arbitrary,
\begin{equation}
    C^\lambda{}_{\mu\nu}
    =
    C^\lambda{}_{\nu\mu}.
\end{equation}
\end{proof}

\begin{theorem}
For a vector field \(t^\nu\),
\begin{equation}
    (\widetilde{\nabla}_\mu-\nabla_\mu)t^\nu
    =
    -C^\nu{}_{\mu\lambda}t^\lambda.
\end{equation}
\end{theorem}

\begin{proof}
For an arbitrary covector \(V_\lambda\), the contraction
\(V_\lambda t^\lambda\) is a scalar, so
\begin{equation}
    (\widetilde{\nabla}_\mu-\nabla_\mu)
    (V_\lambda t^\lambda)
    =
    0.
\end{equation}
Using the Leibniz rule,
\begin{equation}
    C^\sigma{}_{\mu\lambda}V_\sigma t^\lambda
    +
    V_\lambda
    (\widetilde{\nabla}_\mu-\nabla_\mu)t^\lambda
    =
    0.
\end{equation}
Since \(V_\lambda\) is arbitrary,
\begin{equation}
    (\widetilde{\nabla}_\mu-\nabla_\mu)t^\lambda
    =
    -C^\lambda{}_{\mu\sigma}t^\sigma.
\end{equation}
\end{proof}

The action on an arbitrary tensor follows directly.  For
\begin{equation}
    T^{\alpha_1\cdots\alpha_k}{}_{\beta_1\cdots\beta_\ell},
\end{equation}
one has
\begin{align}
    (\widetilde{\nabla}_\mu-\nabla_\mu)
    T^{\alpha_1\cdots\alpha_k}{}_{\beta_1\cdots\beta_\ell}
    ={}&
    -\sum_{i=1}^{k}
    C^{\alpha_i}{}_{\mu\lambda}
    T^{\alpha_1\cdots\lambda\cdots\alpha_k}
      {}_{\beta_1\cdots\beta_\ell}
    \nonumber\\
    &+
    \sum_{j=1}^{\ell}
    C^\lambda{}_{\mu\beta_j}
    T^{\alpha_1\cdots\alpha_k}
      {}_{\beta_1\cdots\lambda\cdots\beta_\ell}.
\end{align}

\chapter{Levi-Civita Connection and Flat FRW Spacetime}
\label{chap:lecture11}

In Chapter \ref{chap:lecture07} we obtained the connection coefficients directly from metric compatibility. We now establish the more general theorem that a metric determines a unique torsion-free covariant derivative.

\section{The Levi-Civita Connection}

\begin{theorem}
For a metric \(g_{\mu\nu}\) on a manifold \(M\), there is a unique
torsion-free covariant derivative satisfying
\begin{equation}
    \nabla_\mu g_{\lambda\sigma}=0.
\end{equation}
This is the Levi-Civita connection associated with \(g_{\mu\nu}\).
\end{theorem}

\begin{proof}
Let \(\widetilde{\nabla}\) be any torsion-free covariant derivative.
Then
\begin{equation}
    (\widetilde{\nabla}_\mu-\nabla_\mu)V_\nu
    =
    C^\alpha{}_{\mu\nu}V_\alpha,
\end{equation}
with
\begin{equation}
    C^\alpha{}_{\mu\nu}=C^\alpha{}_{\nu\mu}.
\end{equation}
Metric compatibility of \(\nabla\) gives
\begin{align}
    0
    =
    \nabla_\mu g_{\lambda\sigma}
    &=
    \widetilde{\nabla}_\mu g_{\lambda\sigma}
    -
    C^\alpha{}_{\mu\lambda}g_{\alpha\sigma}
    -
    C^\alpha{}_{\mu\sigma}g_{\lambda\alpha},
\end{align}
and hence
\begin{equation}
    \widetilde{\nabla}_\mu g_{\lambda\sigma}
    =
    C^\alpha{}_{\mu\lambda}g_{\alpha\sigma}
    +
    C^\alpha{}_{\mu\sigma}g_{\lambda\alpha}.
\end{equation}
Permuting the indices,
\begin{align}
    \widetilde{\nabla}_\lambda g_{\mu\sigma}
    &=
    C^\alpha{}_{\lambda\mu}g_{\alpha\sigma}
    +
    C^\alpha{}_{\lambda\sigma}g_{\mu\alpha},\\
    \widetilde{\nabla}_\sigma g_{\lambda\mu}
    &=
    C^\alpha{}_{\sigma\lambda}g_{\alpha\mu}
    +
    C^\alpha{}_{\sigma\mu}g_{\lambda\alpha}.
\end{align}
Using the symmetry of \(C^\alpha{}_{\mu\nu}\),
\begin{equation}
    \widetilde{\nabla}_\mu g_{\lambda\sigma}
    +
    \widetilde{\nabla}_\lambda g_{\mu\sigma}
    -
    \widetilde{\nabla}_\sigma g_{\lambda\mu}
    =
    2C^\alpha{}_{\mu\lambda}g_{\alpha\sigma}.
\end{equation}
Therefore
\begin{equation}
    C^\nu{}_{\mu\lambda}
    =
    \frac{1}{2}g^{\nu\sigma}
    \left(
        \widetilde{\nabla}_\mu g_{\lambda\sigma}
        +
        \widetilde{\nabla}_\lambda g_{\mu\sigma}
        -
        \widetilde{\nabla}_\sigma g_{\lambda\mu}
    \right).
\end{equation}
Thus, for any chosen torsion-free \(\widetilde{\nabla}\), there is
exactly one \(C^\nu{}_{\mu\lambda}\), and hence exactly one
metric-compatible torsion-free connection \(\nabla\).
\end{proof}

In a coordinate basis we may choose the reference derivative
\(\widetilde{\nabla}\) to be ordinary partial differentiation. Then the corresponding \(C^\sigma{}_{\mu\nu}\)
is the usual Christoffel symbol.  Thus
\begin{equation}
    \Gamma^\sigma{}_{\mu\nu}
    =
    C^\sigma{}_{\mu\nu}
    =
    \frac{1}{2}g^{\sigma\lambda}
    \left(
        \partial_\mu g_{\lambda\nu}
        +
        \partial_\nu g_{\lambda\mu}
        -
        \partial_\lambda g_{\mu\nu}
    \right).
\end{equation}

Equivalently, the Levi-Civita derivative acts on vectors and covectors
as
\begin{align}
    \nabla_\mu V^\nu
    &=
    \partial_\mu V^\nu
    +
    \Gamma^\nu{}_{\mu\lambda}V^\lambda,\\
    \nabla_\mu \omega_\nu
    &=
    \partial_\mu \omega_\nu
    -
    \Gamma^\lambda{}_{\mu\nu}\omega_\lambda.
\end{align}

\section{Example: Spatially Flat FRW Spacetime}

We now return to an applied example.  Adopt the \((-+++)\) signature
and the spatially flat FRW metric
\begin{equation}
    ds^2
    =
    dt^2-a^2(t)\,\delta_{ij}\,dx^i dx^j.
\end{equation}
Thus
\begin{equation}
    g_{\mu\nu}
    =
    \operatorname{diag}
    \left(-1,a^2,a^2,a^2\right),
\end{equation}
and
\begin{equation}
    g^{\mu\nu}
    =
    \operatorname{diag}
    \left(-1,a^{-2},a^{-2},a^{-2}\right).
\end{equation}

The spatial coordinates
\begin{equation}
    \mathbf{x}=(x^1,x^2,x^3)
\end{equation}
are comoving coordinates.  For two comoving observers at fixed
coordinate separation \(d\mathbf{x}\), the physical spatial
separation at fixed \(t\) is
\begin{equation}
    d\ell_{\rm phys}
    =
    a(t)\,|d\mathbf{x}|.
\end{equation}

\subsection{Christoffel Symbols}

The Christoffel symbols are
\begin{equation}
    \Gamma^\sigma{}_{\lambda\mu}
    =
    \frac{1}{2}g^{\sigma\nu}
    \left(
        \partial_\lambda g_{\mu\nu}
        +
        \partial_\mu g_{\lambda\nu}
        -
        \partial_\nu g_{\lambda\mu}
    \right).
\end{equation}
Since the metric depends only on \(t=x^0\),
\begin{equation}
    \partial_i g_{\mu\nu}=0,
\end{equation}
and the only nonzero derivatives are
\begin{equation}
    \partial_0 g_{ij}
    =
    2a\dot a\,\delta_{ij}.
\end{equation}

For an upper time index,
\begin{align}
    \Gamma^0{}_{ij}
    &=
    \frac{1}{2}g^{00}
    \left(
        -\partial_0 g_{ij}
    \right)\\
    &=
    a\dot a\,\delta_{ij}\\
    &=
    H g_{ij},
\end{align}
where
\begin{equation}
    H\equiv\frac{\dot a}{a}.
\end{equation}
All other \(\Gamma^0{}_{\mu\nu}\) vanish.

For an upper spatial index,
\begin{align}
    \Gamma^i{}_{0j}
    =
    \Gamma^i{}_{j0}
    &=
    \frac{1}{2}g^{ik}\partial_0 g_{jk}\\
    &=
    \frac{\dot a}{a}\delta^i{}_j\\
    &=
    H\delta^i{}_j.
\end{align}
All other \(\Gamma^i{}_{\mu\nu}\) vanish.

Thus the nonzero Christoffel symbols may be summarized as
\begin{equation}
    \boxed{
    \Gamma^0{}_{ij}=H g_{ij},
    \qquad
    \Gamma^i{}_{0j}
    =
    \Gamma^i{}_{j0}
    =
    H\delta^i{}_j
    }.
\end{equation}

\section{Timelike Geodesics and Cosmological Redshift}

Consider a freely falling massive particle with four-velocity
\begin{equation}
    u^\mu=\frac{dx^\mu}{ds},
\end{equation}
where \(s\) is proper time along the timelike worldline.  The geodesic
equation is
\begin{equation}
    \frac{du^\mu}{ds}
    +
    \Gamma^\mu{}_{\lambda\nu}u^\lambda u^\nu
    =
    0.
\end{equation}

The time component is
\begin{equation}
    \frac{du^0}{ds}
    +
    H g_{ij}u^i u^j
    =
    0.
\end{equation}
Define the squared physical spatial momentum per unit mass,
\begin{equation}
    |\mathbf{u}|^2
    \equiv
    g_{ij}u^i u^j
    =
    a^2\delta_{ij}u^i u^j.
\end{equation}
Then
\begin{equation}
    \frac{du^0}{ds}
    +
    H|\mathbf{u}|^2
    =
    0.
\end{equation}

The normalization of the four-velocity is
\begin{equation}
    u_\mu u^\mu=-1,
\end{equation}
so
\begin{equation}
    -(u^0)^2+|\mathbf{u}|^2=-1,
\end{equation}
or
\begin{equation}
    (u^0)^2-|\mathbf{u}|^2=1.
\end{equation}
Differentiating with respect to \(s\),
\begin{equation}
    2u^0\frac{du^0}{ds}
    -
    \frac{d|\mathbf{u}|^2}{ds}
    =
    0,
\end{equation}
and therefore
\begin{equation}
    \frac{du^0}{ds}
    =
    \frac{1}{2u^0}
    \frac{d|\mathbf{u}|^2}{ds}.
\end{equation}
Combining this with the time-component geodesic equation gives
\begin{equation}
    \frac{1}{2u^0}
    \frac{d|\mathbf{u}|^2}{ds}
    +
    H|\mathbf{u}|^2
    =
    0.
\end{equation}
Since
\begin{equation}
    u^0=\frac{dt}{ds},
\end{equation}
we have
\begin{equation}
    \frac{1}{u^0}\frac{d}{ds}
    =
    \frac{d}{dt}.
\end{equation}
Hence
\begin{equation}
    \frac{1}{2}
    \frac{d|\mathbf{u}|^2}{dt}
    +
    H|\mathbf{u}|^2
    =
    0,
\end{equation}
or, equivalently,
\begin{equation}
    \boxed{
    \frac{1}{|\mathbf{u}|}
    \frac{d|\mathbf{u}|}{dt}
    =
    -H
    }.
\end{equation}
Thus
\begin{equation}
    |\mathbf{u}|\propto a^{-1}.
\end{equation}

For a massive particle,
\begin{equation}
    p^\mu=mu^\mu,
\end{equation}
so its physical spatial momentum obeys
\begin{equation}
    \boxed{
    |\mathbf{p}|\propto a^{-1}
    }.
\end{equation}
This is the cosmological redshifting of freely propagating momentum.

\section{Photons}

The same scaling applies to photons.  For a photon,
\begin{equation}
    E=|\mathbf{p}|=\hbar\omega=\frac{2\pi\hbar}{\lambda},
\end{equation}
so
\begin{equation}
    |\mathbf{p}|\propto a^{-1}
\end{equation}
implies
\begin{equation}
    \boxed{
    \lambda\propto a
    }.
\end{equation}
Equivalently,
\begin{equation}
    \frac{\dot\lambda}{\lambda}
    =
    \frac{\dot a}{a}
    =
    H.
\end{equation}

The wavelength of freely propagating radiation scales in proportion to the scale factor, $\lambda \propto a$. 
Note that this is \textit{not} a Doppler shift! It is a General Relativistic effect due to expansion. 

\chapter{Geodesic Deviation}
\label{chap:lecture12}

\section{Geometric Motivation}

Consider two ants walking on a flat surface.  Suppose they begin a small
separation $\Delta\vec x$ apart and walk along parallel straight lines.
The separation remains constant:
\begin{equation}
    \frac{\dd}{\dd s}\Delta\vec x=0.
\end{equation}
A schematic picture is
\begin{center}
\begin{tikzpicture}[>=Latex,scale=1.0]
    \draw[->,thick] (0,1.15) -- (6.0,1.15);
    \draw[->,thick] (0,0) -- (6.0,0);
    \fill (0.35,1.15) circle (1.5pt);
    \fill (0.35,0) circle (1.5pt);
    \draw[->,thick] (2.0,0.08) -- (2.0,1.07)
        node[midway,right] {$\Delta\vec x$};
\end{tikzpicture}
\end{center}

Now place the ants on the surface of a sphere.  They may start out moving
in locally parallel directions, but if they both follow geodesics---great
circles---their paths can eventually converge.  For example, two meridians
that point north at the equator meet at the north pole.  Thus relative
acceleration of neighboring geodesics provides a natural local measure of
curvature.

\begin{center}
\begin{tikzpicture}[>=Latex,scale=1.0]
    \draw[thick] (-2.4,0) arc[start angle=180,end angle=0,x radius=2.4,y radius=2.4];
    \draw[thick] (-2.4,0) arc[start angle=180,end angle=360,x radius=2.4,y radius=0.52];
    \draw[dashed] (-2.4,0) arc[start angle=180,end angle=0,x radius=2.4,y radius=0.52];

    \draw[->,thick] (-0.82,-0.04) .. controls (-0.72,0.95) and (-0.42,1.75) .. (0,2.4);
    \draw[->,thick] (0.82,-0.04) .. controls (0.72,0.95) and (0.42,1.75) .. (0,2.4);
    \fill (0,2.4) circle (1.5pt);
    \node[above right] at (0.05,2.35) {north pole};
    \node[right,align=left] at (2.65,1.45)
      {shortest paths are\\great circles};
    \draw[->] (2.55,1.4) -- (0.85,1.55);
\end{tikzpicture}
\end{center}

The same idea will be used in spacetime: curvature is revealed by the
relative acceleration of neighboring freely falling observers.

\section{Neighboring Worldlines in Minkowski Spacetime}

First consider two parallel inertial worldlines in flat spacetime.  By a
Lorentz transformation, we may always view the pair in a frame in which
both observers are at rest.  Let $n^\mu$ be the infinitesimal separation
vector joining corresponding events on the two worldlines.

\begin{center}
\begin{tikzpicture}[>=Latex,scale=0.95]
    \draw[->] (-2.8,0) -- (3.0,0) node[right] {$x$};
    \draw[->] (0,-2.0) -- (0,3.6) node[above] {$t$};
    \draw[->,thick] (-0.85,-1.6) -- (-0.85,3.15);
    \draw[->,thick] (0.7,-1.6) -- (0.7,3.15);
    \draw[->,thick] (2.15,-1.6) -- (2.15,3.15);
    \fill (0.7,1.45) circle (1.5pt);
    \draw[->,thick] (0.78,1.45) -- (2.05,1.45)
        node[midway,above] {$n^\mu$};
\end{tikzpicture}
\end{center}

For parallel worldlines the separation is independent of proper time,
\begin{equation}
    \frac{\dd n^\mu}{\dd s}=0.
\end{equation}

For two inertial worldlines that are not parallel, $n^\mu$ generally does
change with $s$:
\begin{equation}
    \frac{\dd n^\mu}{\dd s}\neq 0.
\end{equation}
For example,
\begin{center}
\begin{tikzpicture}[>=Latex,scale=0.95]
    \draw[->] (-2.8,0) -- (3.0,0) node[right] {$x$};
    \draw[->] (0,-2.0) -- (0,3.6) node[above] {$t$};
    \draw[->,thick] (-0.65,-1.65) -- (-0.65,3.15) node[above] {$A$};
    \draw[->,thick] (0.15,-1.65) -- (1.75,3.15) node[above] {$B$};
    \fill (-0.65,1.25) circle (1.5pt);
    \draw[->,thick] (-0.58,1.25) -- (1.05,1.72)
        node[midway,above] {$n^\mu$};
\end{tikzpicture}
\end{center}
Yet both observers are inertial, so their relative velocity is constant
and their relative acceleration vanishes:
\begin{equation}
    \frac{\dd^2 n^\mu}{\dd s^2}=0.
\end{equation}
We detect the effect of gravity by the relative acceleration between two nearby inertial world lines. 

\section{A One-Parameter Family of Nearby Geodesics}

To make the construction precise, consider a one-parameter family of
geodesics
\begin{equation}
    x^\mu=x^\mu(s,\epsilon),
\end{equation}
where $s$ is an affine parameter along each geodesic.  For timelike
geodesics we choose $s$ to be proper time.  The reference geodesic is
$x^\mu(s,0)$, and the infinitesimal separation vector is
\begin{equation}
    n^\mu(s)
    \equiv
    \left.\frac{\partial x^\mu(s,\epsilon)}{\partial\epsilon}\right|_{\epsilon=0}.
\end{equation}
Thus, to first order in the separation parameter,
\begin{equation}
    x^\mu(s,\epsilon)
    =x^\mu(s,0)+\epsilon n^\mu(s)+O(\epsilon^2).
\end{equation}
Absorbing the small parameter $\epsilon$ into $n^\mu$, we write the nearby
worldline schematically as $x^\mu+n^\mu$.

\begin{center}
\begin{tikzpicture}[>=Latex,scale=1.0]
    \draw[->,thick] (-2.2,-1.55) .. controls (-1.25,-0.4) and (-0.8,1.25) .. (-0.15,3.0);
    \draw[->,thick] (0.2,-1.6) .. controls (1.15,-0.5) and (1.3,1.2) .. (2.05,3.0);
    \fill (-0.7,0.95) circle (1.5pt);
    \fill (1.05,1.05) circle (1.5pt);
    \draw[->,thick] (-0.62,0.98) -- (0.96,1.05)
      node[midway,above] {$n^\mu$};
    \node[left] at (-1.75,-1.05) {$x^\mu$};
    \node[right] at (1.5,-1.0) {$x^\mu+n^\mu$};
\end{tikzpicture}
\end{center}

The tangent vector to the reference geodesic is
\begin{equation}
    u^\mu\equiv\frac{\dd x^\mu}{\dd s}.
\end{equation}
The reference geodesic satisfies
\begin{equation}
    \frac{\D^2x^\mu}{\D s^2}
    =
    \frac{\dd^2x^\mu}{\dd s^2}
    +\Gamma^\mu{}_{\nu\lambda}(x)
    \frac{\dd x^\nu}{\dd s}
    \frac{\dd x^\lambda}{\dd s}
    =0,
\end{equation}
or equivalently
\begin{equation}
    \frac{\dd u^\mu}{\dd s}
    =-\Gamma^\mu{}_{\nu\lambda}u^\nu u^\lambda.
    \label{eq:geodesic-u}
\end{equation}

The neighboring geodesic obeys
\begin{equation}
    0=
    \frac{\dd^2(x^\mu+n^\mu)}{\dd s^2}
    +\Gamma^\mu{}_{\nu\lambda}(x+n)
    \frac{\dd(x^\nu+n^\nu)}{\dd s}
    \frac{\dd(x^\lambda+n^\lambda)}{\dd s}.
    \label{eq:nearby-geodesic}
\end{equation}
We now expand this equation to first order in $n^\mu$.

\section{Linearizing the Neighboring Geodesic Equation}

There are three pieces to expand.

First,
\begin{equation}
    \frac{\dd^2(x^\mu+n^\mu)}{\dd s^2}
    =
    \frac{\dd^2x^\mu}{\dd s^2}
    +\frac{\dd^2n^\mu}{\dd s^2}.
\end{equation}
Second, Taylor-expand the connection about the reference worldline:
\begin{equation}
    \Gamma^\mu{}_{\nu\lambda}(x+n)
    =
    \Gamma^\mu{}_{\nu\lambda}(x)
    +\Gamma^\mu{}_{\nu\lambda,\rho}(x)n^\rho
    +O(n^2),
    \label{eq:GammaTaylor}
\end{equation}
where a comma denotes an ordinary partial derivative,
$\Gamma^\mu{}_{\nu\lambda,\rho}\equiv
\partial_\rho\Gamma^\mu{}_{\nu\lambda}$.

Third,
\begin{align}
    \frac{\dd(x^\nu+n^\nu)}{\dd s}
    \frac{\dd(x^\lambda+n^\lambda)}{\dd s}
    &=(u^\nu+\dot n^\nu)(u^\lambda+\dot n^\lambda)\\
    &=u^\nu u^\lambda
      +u^\nu\dot n^\lambda
      +\dot n^\nu u^\lambda
      +O(n^2),
\end{align}
where $\dot n^\mu\equiv\dd n^\mu/\dd s$.  The product
$\dot n^\nu\dot n^\lambda$ is second order in the separation and is therefore
dropped.

Substituting these expansions into Eq.~\eqref{eq:nearby-geodesic} gives
\begin{align}
0={}&
\frac{\dd^2x^\mu}{\dd s^2}
+\frac{\dd^2n^\mu}{\dd s^2}
+\Gamma^\mu{}_{\nu\lambda}u^\nu u^\lambda
\nonumber\\
&
+\Gamma^\mu{}_{\nu\lambda}
\left(u^\nu\dot n^\lambda+\dot n^\nu u^\lambda\right)
+\Gamma^\mu{}_{\nu\lambda,\rho}
 n^\rho u^\nu u^\lambda
+O(n^2).
\end{align}
Because the Levi--Civita connection is symmetric in its lower indices,
\begin{equation}
    \Gamma^\mu{}_{\nu\lambda}
    \left(u^\nu\dot n^\lambda+\dot n^\nu u^\lambda\right)
    =2\Gamma^\mu{}_{\nu\lambda}u^\nu\dot n^\lambda.
\end{equation}
The zeroth-order terms vanish by the reference geodesic equation.  The
first-order equation for the separation vector is therefore
\begin{equation}
    \boxed{
    \frac{\dd^2n^\mu}{\dd s^2}
    +2\Gamma^\mu{}_{\nu\lambda}u^\nu\frac{\dd n^\lambda}{\dd s}
    +\Gamma^\mu{}_{\nu\lambda,\rho}
      u^\nu u^\lambda n^\rho
    =0
    }.
    \label{eq:linearized-geodesic}
\end{equation}
All connection coefficients in this equation are evaluated along the
unperturbed geodesic $x^\mu(s)$.

Equation~\eqref{eq:linearized-geodesic} is correct, but it is not manifestly
covariant: ordinary derivatives of $n^\mu$ are not tensors.  We therefore
rewrite it in terms of covariant derivatives along the worldline.

\section{Covariant Relative Acceleration}

The covariant derivative of the separation vector along the reference
geodesic is
\begin{equation}
    \frac{\D n^\mu}{\D s}
    \equiv
    u^\rho\nabla_\rho n^\mu
    =
    \frac{\dd n^\mu}{\dd s}
    +\Gamma^\mu{}_{\nu\lambda}u^\nu n^\lambda.
    \label{eq:first-cov-derivative}
\end{equation}
The second covariant derivative is
\begin{equation}
    \frac{\D^2n^\mu}{\D s^2}
    \equiv
    u^\rho\nabla_\rho
    \left(\frac{\D n^\mu}{\D s}\right).
\end{equation}
Because $\D n^\mu/\D s$ is itself a vector,
\begin{equation}
    \frac{\D^2n^\mu}{\D s^2}
    =
    \frac{\dd}{\dd s}\left(\frac{\D n^\mu}{\D s}\right)
    +\Gamma^\mu{}_{\rho\sigma}u^\rho
    \frac{\D n^\sigma}{\D s}.
    \label{eq:D2-start}
\end{equation}
Now expand the first term using Eq.~\eqref{eq:first-cov-derivative}:
\begin{align}
\frac{\dd}{\dd s}\left(\frac{\D n^\mu}{\D s}\right)
={}&
\frac{\dd^2n^\mu}{\dd s^2}
+\frac{\dd}{\dd s}
  \left(\Gamma^\mu{}_{\nu\lambda}u^\nu n^\lambda\right)
\\
={}&
\frac{\dd^2n^\mu}{\dd s^2}
+\Gamma^\mu{}_{\nu\lambda,\rho}
 u^\rho u^\nu n^\lambda
+\Gamma^\mu{}_{\nu\lambda}
 \frac{\dd u^\nu}{\dd s}n^\lambda
+\Gamma^\mu{}_{\nu\lambda}
 u^\nu\frac{\dd n^\lambda}{\dd s}.
\end{align}
The second term in Eq.~\eqref{eq:D2-start} is
\begin{align}
\Gamma^\mu{}_{\rho\sigma}u^\rho
\frac{\D n^\sigma}{\D s}
={}&
\Gamma^\mu{}_{\rho\sigma}u^\rho
\frac{\dd n^\sigma}{\dd s}
+\Gamma^\mu{}_{\rho\sigma}\Gamma^\sigma{}_{\alpha\beta}
 u^\rho u^\alpha n^\beta.
\end{align}
Combining the two pieces, and relabeling dummy indices in the terms linear
in $\dd n/\dd s$, gives
\begin{align}
\frac{\D^2n^\mu}{\D s^2}
={}&
\frac{\dd^2n^\mu}{\dd s^2}
+2\Gamma^\mu{}_{\nu\lambda}u^\nu
  \frac{\dd n^\lambda}{\dd s}
+\Gamma^\mu{}_{\nu\lambda,\rho}
  u^\rho u^\nu n^\lambda
\nonumber\\
&
+\Gamma^\mu{}_{\nu\lambda}
  \frac{\dd u^\nu}{\dd s}n^\lambda
+\Gamma^\mu{}_{\rho\sigma}\Gamma^\sigma{}_{\alpha\beta}
  u^\rho u^\alpha n^\beta.
    \label{eq:D2-expanded-before-geodesic}
\end{align}
Using the geodesic equation \eqref{eq:geodesic-u},
\begin{equation}
    \Gamma^\mu{}_{\nu\lambda}
    \frac{\dd u^\nu}{\dd s}n^\lambda
    =
    -\Gamma^\mu{}_{\nu\lambda}\Gamma^\nu{}_{\alpha\beta}
    u^\alpha u^\beta n^\lambda,
\end{equation}
so
\begin{align}
\frac{\D^2n^\mu}{\D s^2}
={}&
\frac{\dd^2n^\mu}{\dd s^2}
+2\Gamma^\mu{}_{\nu\lambda}u^\nu
  \frac{\dd n^\lambda}{\dd s}
+\Gamma^\mu{}_{\nu\lambda,\rho}
  u^\rho u^\nu n^\lambda
\nonumber\\
&
-\Gamma^\mu{}_{\nu\lambda}\Gamma^\nu{}_{\alpha\beta}
 u^\alpha u^\beta n^\lambda
+\Gamma^\mu{}_{\rho\sigma}\Gamma^\sigma{}_{\alpha\beta}
 u^\rho u^\alpha n^\beta.
    \label{eq:D2-expanded}
\end{align}

We now use Eq.~\eqref{eq:linearized-geodesic} to eliminate the first two
terms on the right-hand side:
\begin{equation}
    \frac{\dd^2n^\mu}{\dd s^2}
    +2\Gamma^\mu{}_{\nu\lambda}u^\nu
      \frac{\dd n^\lambda}{\dd s}
    =
    -\Gamma^\mu{}_{\nu\lambda,\rho}
      u^\nu u^\lambda n^\rho.
\end{equation}
Therefore
\begin{align}
\frac{\D^2n^\mu}{\D s^2}
={}&
-\Gamma^\mu{}_{\nu\lambda,\rho}
  u^\nu u^\lambda n^\rho
+\Gamma^\mu{}_{\nu\lambda,\rho}
  u^\rho u^\nu n^\lambda
\nonumber\\
&
-\Gamma^\mu{}_{\nu\lambda}\Gamma^\nu{}_{\alpha\beta}
  u^\alpha u^\beta n^\lambda
+\Gamma^\mu{}_{\rho\sigma}\Gamma^\sigma{}_{\alpha\beta}
  u^\rho u^\alpha n^\beta.
\end{align}
At this point all that remains is to relabel dummy indices so that every
term carries the common factor $u^\nu n^\lambda u^\rho$.

For the first term,
\begin{equation}
-\Gamma^\mu{}_{\nu\lambda,\rho}
 u^\nu u^\lambda n^\rho
= -\Gamma^\mu{}_{\nu\rho,\lambda}
  u^\nu n^\lambda u^\rho.
\end{equation}
The second term is already
\begin{equation}
\Gamma^\mu{}_{\nu\lambda,\rho}
  u^\nu n^\lambda u^\rho.
\end{equation}
For the third term, use the symmetry
$\Gamma^\mu{}_{\nu\lambda}=\Gamma^\mu{}_{\lambda\nu}$ and rename dummy
indices:
\begin{equation}
-\Gamma^\mu{}_{\nu\lambda}\Gamma^\nu{}_{\alpha\beta}
 u^\alpha u^\beta n^\lambda
=
-\Gamma^\mu{}_{\lambda\sigma}\Gamma^\sigma{}_{\nu\rho}
 u^\nu n^\lambda u^\rho.
\end{equation}
Finally,
\begin{equation}
\Gamma^\mu{}_{\rho\sigma}\Gamma^\sigma{}_{\alpha\beta}
 u^\rho u^\alpha n^\beta
=
\Gamma^\mu{}_{\rho\sigma}\Gamma^\sigma{}_{\nu\lambda}
 u^\nu n^\lambda u^\rho.
\end{equation}
Hence
\begin{equation}
\boxed{
\frac{\D^2n^\mu}{\D s^2}
=
\Bigl[
\Gamma^\mu{}_{\nu\lambda,\rho}
-\Gamma^\mu{}_{\nu\rho,\lambda}
+\Gamma^\mu{}_{\rho\sigma}\Gamma^\sigma{}_{\nu\lambda}
-\Gamma^\mu{}_{\lambda\sigma}\Gamma^\sigma{}_{\nu\rho}
\Bigr]
 u^\nu n^\lambda u^\rho
}
\label{eq:D2-curvature-bracket}
\end{equation}
The bracket is tensorial even though its individual connection terms are
not.

\section{The Riemann Curvature Tensor}

We can then express Eq.~\eqref{eq:D2-curvature-bracket} as a tensor, the \textit{Riemann curvature tensor}:
\begin{definition}[Riemann curvature tensor]
\begin{equation}
    \boxed{
    R^\mu{}_{\nu\lambda\rho}
    =
    \Gamma^\mu{}_{\nu\lambda,\rho}
    -\Gamma^\mu{}_{\nu\rho,\lambda}
    +\Gamma^\mu{}_{\rho\sigma}\Gamma^\sigma{}_{\nu\lambda}
    -\Gamma^\mu{}_{\lambda\sigma}\Gamma^\sigma{}_{\nu\rho}
    }.
\end{equation}
\end{definition}
Thus the geodesic-deviation equation is
\begin{equation}
    \boxed{
    \frac{\D^2n^\mu}{\D s^2}
    =R^\mu{}_{\nu\lambda\rho}
      u^\nu n^\lambda u^\rho
    }.
    \label{eq:geodesic-deviation}
\end{equation}
This is the covariant relative acceleration of neighboring freely falling
worldlines.  In Newtonian language it is a tidal acceleration; in general
relativity that tidal field is precisely the spacetime curvature encoded in
$R^\mu{}_{\nu\lambda\rho}$.

\section{A More Geometric Derivation}

The same result can be obtained more compactly from a two-parameter family
$x^\mu(s,\epsilon)$.  Define
\begin{equation}
    u^\mu=\left(\frac{\partial x^\mu}{\partial s}\right)_\epsilon,
    \qquad
    n^\mu=\left(\frac{\partial x^\mu}{\partial\epsilon}\right)_s.
\end{equation}
Because $s$ and $\epsilon$ are coordinates on the two-dimensional surface
swept out by the geodesics, the corresponding vector fields commute,
\begin{equation}
    [u,n]^\mu=0.
\end{equation}
For a torsion-free connection this implies
\begin{equation}
    \nabla_u n=\nabla_n u.
\end{equation}
Since each curve of constant $\epsilon$ is a geodesic,
\begin{equation}
    \nabla_u u=0.
\end{equation}
Therefore
\begin{align}
    \frac{\D^2 n}{\D s^2}
    &=\nabla_u\nabla_u n
      =\nabla_u\nabla_n u\\
    &=\left(\nabla_u\nabla_n-\nabla_n\nabla_u\right)u.
\end{align}
Using
\begin{equation}
    [\nabla_\mu,\nabla_\nu]A^\rho
    =-R^\rho{}_{\sigma\mu\nu}A^\sigma,
\end{equation}
we obtain
\begin{align}
    \left(\frac{\D^2 n}{\D s^2}\right)^\mu
    &=-u^\rho n^\lambda
      R^\mu{}_{\nu\rho\lambda}u^\nu\\
    &=R^\mu{}_{\nu\lambda\rho}
      u^\nu n^\lambda u^\rho,
\end{align}
where in the last step we used antisymmetry of the Riemann tensor in its
last two indices.  This reproduces Eq.~\eqref{eq:geodesic-deviation}.

\chapter{Parallel Transport and Curvature}
\label{chap:lecture13}

\section{Parallel Transport}

Suppose a covector $S_\mu$ is carried along a curve $x^\mu(\tau)$.
At any point on the curve we may introduce a local inertial frame.  At that
point the affine connection vanishes, so ``keeping the vector fixed'' means
that its components do not change:
\begin{equation}
    \Gamma^\lambda{}_{\mu\nu}=0,
    \qquad
    \frac{\dd S_\mu}{\dd\tau}=0.
\end{equation}
The corresponding covariant statement is
\begin{equation}
    \boxed{
    \frac{\D S_\mu}{\D\tau}
    \equiv
    \frac{\dd S_\mu}{\dd\tau}
    -\Gamma^\lambda{}_{\mu\nu}
    \frac{\dd x^\nu}{\dd\tau}S_\lambda
    =0
    }.
    \label{eq:parallel-covector}
\end{equation}
Equation~\eqref{eq:parallel-covector} is the equation of parallel transport
for a covector.

For a contravariant vector $S^\mu$ the corresponding equation is
\begin{equation}
    \boxed{
    \frac{\D S^\mu}{\D\tau}
    \equiv
    \frac{\dd S^\mu}{\dd\tau}
    +\Gamma^\mu{}_{\lambda\nu}
    \frac{\dd x^\nu}{\dd\tau}S^\lambda
    =0
    }.
    \label{eq:parallel-vector}
\end{equation}
More generally, every upper index contributes a $+\Gamma$ term and every
lower index contributes a $-\Gamma$ term.

It is useful to visualize parallel transport as carrying a vector along a
curve while keeping it as ``unchanged'' as the geometry permits:
\begin{center}
\begin{tikzpicture}[>=Latex,scale=1.0]
    \draw[thick,->] (-3.1,-0.9)
        .. controls (-2.0,0.6) and (-0.8,0.9) .. (0.2,0.2)
        .. controls (1.1,-0.5) and (2.0,-0.2) .. (3.0,1.0);
    \coordinate (p1) at (-2.35,0.05);
    \coordinate (p2) at (-0.85,0.63);
    \coordinate (p3) at (0.75,-0.10);
    \coordinate (p4) at (2.25,0.30);
    \foreach \p/\ang in {p1/65,p2/20,p3/45,p4/68}{
        \fill (\p) circle (1.35pt);
        \draw[->,thick] (\p) -- ++(\ang:1.0);
    }
    \node[below left] at (-2.9,-0.65) {$x^\mu(\tau)$};
    \node[above] at (-0.05,1.15) {parallel-transported $S^\mu$};
\end{tikzpicture}
\end{center}

Parallel transport preserves inner products.  If $A^\mu$ and $B^\mu$ are
both parallel transported along the same curve, then metric compatibility
implies
\begin{align}
    \frac{\D}{\D\tau}(A^\mu B_\mu)
    &=
    \frac{\D A^\mu}{\D\tau}B_\mu
    +A^\mu\frac{\D B_\mu}{\D\tau}
    =0.
\end{align}
Thus lengths and angles measured with the metric are unchanged by parallel
transport along a given path.

\section{Curvature from Parallel Transport Around a Small Loop}

The distinction between flat and curved geometry becomes apparent when a
vector is transported around a closed curve.  In flat space, transporting a
vector around an infinitesimal closed loop returns it to its original value.
In curved space the final vector generally differs from the initial one.
The difference is an infinitesimal holonomy, and its leading term is
controlled by the Riemann tensor.

Consider a covector $S_\mu$ parallel transported around a small closed curve
$C$.  Equation~\eqref{eq:parallel-covector} may be written as
\begin{equation}
    \frac{\dd S_\mu}{\dd\tau}
    =
    \Gamma^\lambda{}_{\mu\nu}(x)
    \frac{\dd x^\nu}{\dd\tau}S_\lambda,
\end{equation}
or, equivalently,
\begin{equation}
    \dd S_\mu
    =
    \Gamma^\lambda{}_{\mu\nu}(x)S_\lambda\,\dd x^\nu.
    \label{eq:dS-parallel}
\end{equation}
Choose a reference point $x_0^\mu$ inside the loop and define
\begin{equation}
    X^\mu\equiv x^\mu-x_0^\mu.
\end{equation}
For an infinitesimal loop, $X^\mu$ is first order in the size of the loop.
Taylor-expand the connection about $x_0$:
\begin{equation}
    \Gamma^\lambda{}_{\mu\nu}(x)
    =
    \Gamma^\lambda{}_{\mu\nu}(x_0)
    +\Gamma^\lambda{}_{\mu\nu,\sigma}(x_0)X^\sigma
    +O(X^2).
    \label{eq:Gamma-expand-loop}
\end{equation}

To obtain the change in $S_\mu$ through second order in the size of the
loop, we must also keep the first-order change of $S_\lambda$ itself.
Integrating Eq.~\eqref{eq:dS-parallel} once gives
\begin{equation}
    S_\lambda(x)
    =
    S_\lambda(x_0)
    +\Gamma^\rho{}_{\lambda\kappa}(x_0)
      S_\rho(x_0)X^\kappa
    +O(X^2).
    \label{eq:S-expand-loop}
\end{equation}
Substituting Eqs.~\eqref{eq:Gamma-expand-loop} and
\eqref{eq:S-expand-loop} into Eq.~\eqref{eq:dS-parallel}, and keeping terms
through second order, gives
\begin{align}
    \dd S_\mu
    ={}&
    \Gamma^\lambda{}_{\mu\nu}S_\lambda\,\dd x^\nu
    \nonumber\\
    &+
    \left(
        \Gamma^\lambda{}_{\mu\nu,\sigma}
        +\Gamma^\rho{}_{\mu\nu}
         \Gamma^\lambda{}_{\rho\sigma}
    \right)
    S_\lambda X^\sigma\,\dd x^\nu
    +O(X^3),
    \label{eq:dS-expanded}
\end{align}
where all quantities multiplying $X^\sigma$ are evaluated at $x_0$.

Now integrate around the closed curve.  It is useful to write the line
integrals explicitly in terms of the parameter $\tau$.  Since
\begin{equation}
    \dd x^\nu
    =
    \frac{\dd x^\nu}{\dd\tau}\,\dd\tau,
\end{equation}
the change in $S_\mu$ after one circuit is
\begin{align}
    \Delta S_\mu
    &\equiv
    S_\mu(\tau_f)-S_\mu(\tau_i)
    =\oint_C \dd S_\mu
    \nonumber\\
    &=
    \Gamma^\lambda{}_{\mu\nu}S_\lambda
    \int_{\tau_i}^{\tau_f}
    \frac{\dd x^\nu}{\dd\tau}\,\dd\tau
    \nonumber\\
    &\quad+
    C^\lambda{}_{\mu\sigma\nu}S_\lambda
    \int_{\tau_i}^{\tau_f}
    X^\sigma
    \frac{\dd x^\nu}{\dd\tau}\,\dd\tau,
\end{align}
where
\begin{equation}
    C^\lambda{}_{\mu\sigma\nu}
    \equiv
    \Gamma^\lambda{}_{\mu\nu,\sigma}
    +\Gamma^\rho{}_{\mu\nu}
     \Gamma^\lambda{}_{\rho\sigma}.
\end{equation}
The first integral vanishes because the path is closed:
\begin{align}
    \oint_C \dd x^\nu
    &=
    \int_{\tau_i}^{\tau_f}
    \frac{\dd x^\nu}{\dd\tau}\,\dd\tau
    \nonumber\\
    &=
    x^\nu(\tau_f)-x^\nu(\tau_i)
    =0.
\end{align}
Thus
\begin{equation}
    \Delta S_\mu
    =
    C^\lambda{}_{\mu\sigma\nu}S_\lambda
    \oint_C X^\sigma\,\dd x^\nu,
    \label{eq:DeltaS-C}
\end{equation}
where the remaining line integral may likewise be written as
\begin{equation}
    \oint_C X^\sigma\,\dd x^\nu
    =
    \int_{\tau_i}^{\tau_f}
    X^\sigma
    \frac{\dd x^\nu}{\dd\tau}\,\dd\tau.
    \label{eq:loop-parametrized}
\end{equation}

We now show explicitly that this integral is antisymmetric under interchange
of $\sigma$ and $\nu$.  Recall that
\begin{equation}
    X^\mu(\tau)\equiv x^\mu(\tau)-x_0^\mu,
\end{equation}
where $x_0^\mu$ is fixed.  Therefore
\begin{equation}
    \frac{\dd X^\mu}{\dd\tau}
    =
    \frac{\dd x^\mu}{\dd\tau}.
\end{equation}
Using this in Eq.~\eqref{eq:loop-parametrized},
\begin{align}
    \oint_C X^\sigma\,\dd x^\nu
    &=
    \int_{\tau_i}^{\tau_f}
    X^\sigma
    \frac{\dd X^\nu}{\dd\tau}\,\dd\tau.
\end{align}
Integrating by parts gives
\begin{align}
    \int_{\tau_i}^{\tau_f}
    X^\sigma
    \frac{\dd X^\nu}{\dd\tau}\,\dd\tau
    &=
    \left[X^\sigma X^\nu\right]_{\tau_i}^{\tau_f}
    -
    \int_{\tau_i}^{\tau_f}
    X^\nu
    \frac{\dd X^\sigma}{\dd\tau}\,\dd\tau.
    \label{eq:loop-integration-by-parts}
\end{align}
Because the curve is closed,
\begin{equation}
    x^\mu(\tau_f)=x^\mu(\tau_i),
    \qquad
    X^\mu(\tau_f)=X^\mu(\tau_i),
\end{equation}
so the boundary term in Eq.~\eqref{eq:loop-integration-by-parts} vanishes.
Consequently,
\begin{align}
    \oint_C X^\sigma\,\dd x^\nu
    &=
    -\int_{\tau_i}^{\tau_f}
    X^\nu
    \frac{\dd X^\sigma}{\dd\tau}\,\dd\tau
    \nonumber\\
    &=
    -\int_{\tau_i}^{\tau_f}
    X^\nu
    \frac{\dd x^\sigma}{\dd\tau}\,\dd\tau
    \nonumber\\
    &=
    -\oint_C X^\nu\,\dd x^\sigma.
    \label{eq:loop-antisym}
\end{align}
Thus the loop integral itself is an antisymmetric rank-two object in the
indices $\sigma$ and $\nu$.  It is therefore natural to define the oriented
area bivector
\begin{align}
    \Sigma^{\sigma\nu}
    &\equiv
    \frac12\oint_C
    \left(
        X^\sigma\,\dd x^\nu
        -X^\nu\,\dd x^\sigma
    \right)
    \nonumber\\
    &=
    \frac12\left(
        \oint_C X^\sigma\,\dd x^\nu
        -\oint_C X^\nu\,\dd x^\sigma
    \right)
    \nonumber\\
    &=
    \frac12\left(
        \oint_C X^\sigma\,\dd x^\nu
        +\oint_C X^\sigma\,\dd x^\nu
    \right)
    \nonumber\\
    &=
    \oint_C X^\sigma\,\dd x^\nu,
    \label{eq:area-bivector}
\end{align}
where Eq.~\eqref{eq:loop-antisym} was used in the third line.
Only the antisymmetric part of $C^\lambda{}_{\mu\sigma\nu}$ contributes to
Eq.~\eqref{eq:DeltaS-C}:
\begin{align}
    C^\lambda{}_{\mu\sigma\nu}
    -C^\lambda{}_{\mu\nu\sigma}
    ={}&
    \Gamma^\lambda{}_{\mu\nu,\sigma}
    -\Gamma^\lambda{}_{\mu\sigma,\nu}
    \nonumber\\
    &+
    \Gamma^\rho{}_{\mu\nu}
    \Gamma^\lambda{}_{\rho\sigma}
    -
    \Gamma^\rho{}_{\mu\sigma}
    \Gamma^\lambda{}_{\rho\nu}
    \nonumber\\
    ={}&
    -R^\lambda{}_{\mu\sigma\nu}.
    \label{eq:CminusC}
\end{align}
Hence the change in the covector after one circuit of the infinitesimal loop
is
\begin{equation}
    \boxed{
    \Delta S_\mu
    =
    -\frac12
    R^\lambda{}_{\mu\sigma\nu}
    S_\lambda\,
    \Sigma^{\sigma\nu}
    }.
    \label{eq:holonomy-covector}
\end{equation}
Reversing the orientation of the loop reverses the sign of
$\Sigma^{\sigma\nu}$ and therefore reverses the change in $S_\mu$.

A schematic infinitesimal loop is shown below.  The initial and final
covectors are drawn at the same base point; their small difference is the
holonomy.
\begin{center}
\begin{tikzpicture}[>=Latex,scale=1.0]
    \coordinate (O) at (0,0);
    \coordinate (A) at (3.4,0.35);
    \coordinate (B) at (4.4,2.45);
    \coordinate (C) at (1.0,2.10);
    \draw[->,thick] (O) -- (A);
    \draw[->,thick] (A) -- (B);
    \draw[->,thick] (B) -- (C);
    \draw[->,thick] (C) -- (O);
    \fill (O) circle (1.5pt);
    \draw[->,very thick] (O) -- ++(72:1.55)
        node[above] {$S_\mu$};
    \draw[->,very thick,dashed] (O) -- ++(82:1.62)
        node[above left] {$S_\mu+\Delta S_\mu$};
    \node at (2.20,1.18) {$\Sigma^{\sigma\nu}$};
    \node[below] at (1.65,-0.05) {$C$};
\end{tikzpicture}
\end{center}

Equation~\eqref{eq:holonomy-covector} gives a direct geometric meaning to
curvature: the Riemann tensor measures the failure of parallel transport to
be path independent.

\begin{definition}
The Riemann curvature tensor is
\begin{equation}
    \boxed{
    R^\rho{}_{\sigma\mu\nu}
    =
    \partial_\nu\Gamma^\rho{}_{\sigma\mu}
    -\partial_\mu\Gamma^\rho{}_{\sigma\nu}
    +\Gamma^\rho{}_{\nu\lambda}\Gamma^\lambda{}_{\sigma\mu}
    -\Gamma^\rho{}_{\mu\lambda}\Gamma^\lambda{}_{\sigma\nu}
    }.
    \label{eq:Riemann}
\end{equation}
\end{definition}

If $R^\rho{}_{\sigma\mu\nu}=0$ throughout a simply connected region, then
parallel transport is locally path independent there.  Conversely, a
nonzero Riemann tensor produces a nontrivial infinitesimal holonomy.

\section{Parallel Transport Around General Closed Curves}

The infinitesimal result can be used to understand a finite closed curve.
Divide a surface bounded by the curve into many small cells.  Parallel
transport around each cell produces an infinitesimal change determined by
the local curvature.  When the cell boundaries are combined, the
contributions from shared interior edges cancel, leaving only the outer
boundary.

\begin{center}
\begin{tikzpicture}[>=Latex,scale=0.9]
    \begin{scope}
      \clip
        plot[smooth cycle,tension=0.75] coordinates
        {(-2.6,-1.0) (-2.1,1.7) (-0.4,2.45) (1.6,2.05)
         (2.7,0.6) (2.2,-1.45) (0.4,-2.15) (-1.5,-1.85)};
      \foreach \x in {-2.5,-1.8,-1.1,-0.4,0.3,1.0,1.7,2.4}{
        \draw[thin] (\x,-2.4) -- (\x,2.7);
      }
      \foreach \y in {-1.9,-1.2,-0.5,0.2,0.9,1.6,2.3}{
        \draw[thin] (-2.9,\y) -- (3.0,\y);
      }
    \end{scope}
    \draw[thick]
      plot[smooth cycle,tension=0.75] coordinates
      {(-2.6,-1.0) (-2.1,1.7) (-0.4,2.45) (1.6,2.05)
       (2.7,0.6) (2.2,-1.45) (0.4,-2.15) (-1.5,-1.85)};
    \draw[->,very thick] (2.45,-0.45)
      .. controls (2.78,0.05) and (2.70,0.45) .. (2.48,0.82);
    \node[right] at (2.55,0.25) {$C$};
    \node[fill=white,inner sep=1.5pt] at (0.15,0.25) {small loops};
\end{tikzpicture}
\end{center}

This construction is analogous to Stokes' theorem, but for finite loops the
curvature acts as a matrix on tensor components and transports at different
points do not generally commute.  Thus one cannot in general replace the
finite holonomy by an ordinary scalar surface integral of the Riemann
tensor.  The infinitesimal-loop result is the local statement we will use.

\section{Algebraic Properties of the Riemann Tensor}

Lower the first index with the metric,
\begin{equation}
    R_{\lambda\mu\nu\kappa}
    \equiv
    g_{\lambda\rho}R^\rho{}_{\mu\nu\kappa}.
\end{equation}
For the Levi--Civita connection, the Riemann tensor obeys several important
algebraic identities.

\subsection*{Antisymmetry}
It is antisymmetric in the first pair and in the second pair:
\begin{equation}
    \boxed{
    R_{\lambda\mu\nu\kappa}
    =-R_{\mu\lambda\nu\kappa}
    =-R_{\lambda\mu\kappa\nu}
    }.
    \label{eq:Riemann-antisym}
\end{equation}
The antisymmetry in the last pair follows directly from the definition of
$R^\rho{}_{\sigma\mu\nu}$.  The antisymmetry in the first pair follows from
metric compatibility.

\subsection*{Pair symmetry}
Interchanging the two antisymmetric index pairs leaves the tensor unchanged:
\begin{equation}
    \boxed{
    R_{\lambda\mu\nu\kappa}
    =R_{\nu\kappa\lambda\mu}
    }.
    \label{eq:Riemann-pair-symmetry}
\end{equation}

\subsection*{First Bianchi identity}
For a torsion-free connection,
\begin{equation}
    \boxed{
    R_{\lambda\mu\nu\kappa}
    +R_{\lambda\nu\kappa\mu}
    +R_{\lambda\kappa\mu\nu}
    =0
    }.
    \label{eq:first-bianchi}
\end{equation}
This is sometimes called the cyclic identity because the last three indices
are cycled while the first is held fixed.

The identities above reduce the number of independent components of the
Riemann tensor.  In $n$ dimensions,
\begin{equation}
    N_R=\frac{n^2(n^2-1)}{12}.
\end{equation}
Thus in four-dimensional spacetime the Riemann tensor has $20$ independent
components.

\subsection*{Differential Bianchi identity}
The Riemann tensor also obeys the differential identity
\begin{equation}
    \boxed{
    R_{\lambda\mu\nu\kappa;\eta}
    +R_{\lambda\mu\kappa\eta;\nu}
    +R_{\lambda\mu\eta\nu;\kappa}
    =0
    }.
    \label{eq:differential-bianchi}
\end{equation}
Equivalently,
\begin{equation}
    \nabla_\eta R_{\lambda\mu\nu\kappa}
    +\nabla_\nu R_{\lambda\mu\kappa\eta}
    +\nabla_\kappa R_{\lambda\mu\eta\nu}
    =0.
\end{equation}

\section{Contractions of the Curvature Tensor}

\subsection{Ricci Tensor}

The rank-$(0,2)$ Ricci tensor is obtained by contracting the first and third
indices of the Riemann tensor:
\begin{equation}
    \boxed{
    R_{\mu\nu}
    \equiv
    R^\lambda{}_{\mu\lambda\nu}
    }.
    \label{eq:Ricci-def}
\end{equation}
Using the algebraic symmetries of the Riemann tensor, one finds
\begin{equation}
    \boxed{R_{\mu\nu}=R_{\nu\mu}}.
\end{equation}

Substituting Eq.~\eqref{eq:Riemann} into Eq.~\eqref{eq:Ricci-def} gives the
Ricci tensor explicitly in terms of the affine connection:
\begin{align}
    R_{\mu\nu}
    ={}&
    \partial_\nu\Gamma^\lambda{}_{\mu\lambda}
    -\partial_\lambda\Gamma^\lambda{}_{\mu\nu}
    \nonumber\\
    &+
    \Gamma^\lambda{}_{\nu\rho}
    \Gamma^\rho{}_{\mu\lambda}
    -
    \Gamma^\lambda{}_{\lambda\rho}
    \Gamma^\rho{}_{\mu\nu}.
    \label{eq:Ricci-Gamma}
\end{align}
In comma notation,
\begin{equation}
    R_{\mu\nu}
    =
    \Gamma^\lambda{}_{\mu\lambda,\nu}
    -\Gamma^\lambda{}_{\mu\nu,\lambda}
    +\Gamma^\lambda{}_{\nu\rho}\Gamma^\rho{}_{\mu\lambda}
    -\Gamma^\lambda{}_{\lambda\rho}\Gamma^\rho{}_{\mu\nu}.
\end{equation}

\subsection{Ricci Scalar}

A further contraction gives the scalar curvature,
\begin{equation}
    \boxed{
    R
    \equiv
    g^{\mu\nu}R_{\mu\nu}
    }.
    \label{eq:Ricci-scalar}
\end{equation}
The Ricci scalar is a true scalar under coordinate transformations and gives
one scalar measure of the local curvature.

\section{The Contracted Bianchi Identity}

The differential Bianchi identity contains an important contracted form.
Starting from Eq.~\eqref{eq:differential-bianchi} and contracting one index
from the first antisymmetric pair with one index from the cyclic set gives
an identity relating the divergence of the Ricci tensor to the gradient of
the Ricci scalar.  A second contraction yields
\begin{equation}
    \boxed{
    \nabla_\mu R^\mu{}_{\nu}
    -\frac12\nabla_\nu R
    =0
    }.
\end{equation}
Because the metric is covariantly constant,
$\nabla_\lambda g_{\mu\nu}=0$, this may be written as
\begin{equation}
    \boxed{
    \nabla_\mu
    \left(
        R^{\mu\nu}-\frac12 g^{\mu\nu}R
    \right)
    =0
    }.
\end{equation}
This motivates defining the Einstein tensor
\begin{equation}
    \boxed{
    G_{\mu\nu}
    \equiv
    R_{\mu\nu}-\frac12 g_{\mu\nu}R
    }.
\end{equation}
It obeys the geometric identity
\begin{equation}
    \boxed{\nabla_\mu G^{\mu\nu}=0}.
\end{equation}

\section{Curvature as a Commutator of Covariant Derivatives}

The Riemann tensor can also be characterized by the failure of covariant
derivatives to commute.  This gives a local algebraic version of the same
path dependence seen in parallel transport around a loop.

For a vector $A^\lambda$,
\begin{equation}
    A^\lambda{}_{;\nu}
    =
    \partial_\nu A^\lambda
    +\Gamma^\lambda{}_{\alpha\nu}A^\alpha.
    \label{eq:first-covder}
\end{equation}
The object $A^\lambda{}_{;\nu}$ is a $(1,1)$ tensor, so taking a second
covariant derivative gives
\begin{align}
    A^\lambda{}_{;\nu;\sigma}
    ={}&
    \partial_\sigma\left(A^\lambda{}_{;\nu}\right)
    +\Gamma^\lambda{}_{\alpha\sigma}A^\alpha{}_{;\nu}
    -\Gamma^\alpha{}_{\nu\sigma}A^\lambda{}_{;\alpha}.
    \label{eq:second-covder}
\end{align}
Interchanging $\nu$ and $\sigma$ and subtracting, the terms containing
second partial derivatives cancel.  The terms proportional to first
derivatives of $A^\mu$ also cancel, leaving
\begin{align}
    A^\lambda{}_{;\nu;\sigma}
    -A^\lambda{}_{;\sigma;\nu}
    ={}&
    \Big(
        \partial_\sigma\Gamma^\lambda{}_{\mu\nu}
        -\partial_\nu\Gamma^\lambda{}_{\mu\sigma}
        \nonumber\\
        &\qquad
        +\Gamma^\lambda{}_{\alpha\sigma}
         \Gamma^\alpha{}_{\mu\nu}
        -\Gamma^\lambda{}_{\alpha\nu}
         \Gamma^\alpha{}_{\mu\sigma}
    \Big)A^\mu.
\end{align}
The quantity in parentheses is precisely
$R^\lambda{}_{\mu\nu\sigma}$.  Therefore
\begin{theorem}
For any vector $A^\mu$,
\begin{equation}
    \boxed{
    A^\lambda{}_{;\nu;\sigma}
    -A^\lambda{}_{;\sigma;\nu}
    =
    R^\lambda{}_{\mu\nu\sigma}A^\mu
    }.
    \label{eq:Ricci-identity-semicolon}
\end{equation}
Equivalently,
\begin{equation}
    \boxed{
    [\nabla_\nu,\nabla_\sigma]A^\lambda
    =
    -R^\lambda{}_{\mu\nu\sigma}A^\mu
    }.
    \label{eq:commutator-vector}
\end{equation}
\end{theorem}

For a covector $\omega_\lambda$, the corresponding relation is
\begin{equation}
    \boxed{
    [\nabla_\mu,\nabla_\nu]\omega_\lambda
    =
    R^\rho{}_{\lambda\mu\nu}\omega_\rho
    }.
    \label{eq:commutator-covector}
\end{equation}
For a general tensor, the commutator contributes one curvature term for each
index, with the appropriate sign for upper or lower indices.

\section{Bianchi Identity as a Jacobi Identity}

The differential Bianchi identity can be understood as the Jacobi identity
for covariant derivative operators.  Any three operators satisfy
\begin{equation}
    [X,[Y,Z]]+[Y,[Z,X]]+[Z,[X,Y]]=0.
\end{equation}
Choosing
\begin{equation}
    X=\nabla_\eta,
    \qquad
    Y=\nabla_\nu,
    \qquad
    Z=\nabla_\kappa,
\end{equation}
and acting on a vector $A^\lambda$ gives
\begin{equation}
    \left(
        [\nabla_\eta,[\nabla_\nu,\nabla_\kappa]]
        +[\nabla_\nu,[\nabla_\kappa,\nabla_\eta]]
        +[\nabla_\kappa,[\nabla_\eta,\nabla_\nu]]
    \right)A^\lambda
    =0.
    \label{eq:Jacobi}
\end{equation}
Using Eq.~\eqref{eq:commutator-vector}, the terms in which a curvature
tensor multiplies a derivative of $A^\lambda$ cancel among the three cyclic
terms.  The remaining terms are
\begin{equation}
    \left(
        \nabla_\eta R^\lambda{}_{\rho\nu\kappa}
        +\nabla_\nu R^\lambda{}_{\rho\kappa\eta}
        +\nabla_\kappa R^\lambda{}_{\rho\eta\nu}
    \right)A^\rho
    =0.
\end{equation}
Since this holds for an arbitrary vector $A^\rho$,
\begin{equation}
    \boxed{
    \nabla_\eta R^\lambda{}_{\rho\nu\kappa}
    +\nabla_\nu R^\lambda{}_{\rho\kappa\eta}
    +\nabla_\kappa R^\lambda{}_{\rho\eta\nu}
    =0
    },
\end{equation}
which is the differential Bianchi identity.

These three viewpoints are the same local
geometric content expressed in different forms:
\begin{itemize}
    \item geodesic deviation measures curvature through relative
    acceleration of neighboring freely falling worldlines;
    \item parallel transport measures curvature through infinitesimal
    holonomy around a closed loop;
    \item the commutator of covariant derivatives measures curvature through
    the failure of successive covariant differentiations to commute.
\end{itemize}

\chapter{Energy--Momentum, Congruences, and Hypersurfaces}
\label{chap:lecture14}

\section{Energy--Momentum}

\subsection*{Four-Momentum}

Consider a particle of mass $m$ moving on a timelike geodesic.  Its
four-velocity satisfies
\begin{equation}
    u^\mu u_\mu=-1.
\end{equation}

We define the four-momentum $p^\mu$ by
\begin{equation}
    p^\mu\equiv mu^\mu.
\end{equation}
Therefore
\begin{equation}
    p^\mu p_\mu=m^2u^\mu u_\mu=-m^2.
\end{equation}

In a local inertial frame we may write
\begin{equation}
    p^\mu=(p^0,\vec p)=(E,\vec p),
\end{equation}
so that
\begin{equation}
    m^2=-p^\mu p_\mu=(p^0)^2-|\vec p|^2.
\end{equation}
Hence
\begin{equation}
    (p^0)^2=E^2=|\vec p|^2+m^2.
\end{equation}

The invariant hyperbola
\begin{equation}
    (p^0)^2-|\vec p|^2=m^2
\end{equation}
is called the \emph{mass shell} for a particle of mass $m$.

\begin{center}
\begin{tikzpicture}[scale=1.5, >={Stealth[length=2.5mm]}, thick]
  \def\m{1}

  \draw[->, thin] (-2.8,0) -- (3.0,0) node[right] {$p^i$};
  \draw[->, thin] (0,-0.5) -- (0,3.2) node[above] {$p^0$};

  \draw[dashed, thin, gray] (0,0) -- (2.8,2.8);
  \draw[dashed, thin, gray] (0,0) -- (-2.8,2.8);

  \draw[line width=1.3pt] plot[domain=-2.6:2.6, samples=100, variable=\p]
    ({\p}, {sqrt(\m*\m + \p*\p)});
  \draw[thin] (-0.06,\m) -- (0.06,\m);
  \node[left] at (0,\m-0.12) {$m$};

  \draw[->, line width=1.2pt] (0,0) -- (0.9,{sqrt(\m*\m + 0.81)})
    node[pos=0.6, left=1pt] {$p^\mu$};

  \node[anchor=west, align=left] (ms) at (2.15,1.1)
    {Mass shell\\ $(p^0)^2 - |\vec{p}|^2 = m^2$};
  \draw[->, thin] (ms.north west) -- (1.75,{sqrt(\m*\m + 1.75*1.75)-0.06});
\end{tikzpicture}
\end{center}

In the nonrelativistic limit, $|\vec p|\ll m$, we expand
\begin{align}
    E
    &=\sqrt{|\vec p|^2+m^2}
    =m\sqrt{1+\frac{|\vec p|^2}{m^2}} \\
    &=m\left(1+\frac12\frac{|\vec p|^2}{m^2}+\cdots\right)
    =m+\frac{|\vec p|^2}{2m}+\cdots.
\end{align}
Restoring factors of $c$, this becomes
\begin{equation}
    E=E_0+\frac{|\vec p|^2}{2m}+\cdots=mc^2+\frac12mv^2+\cdots,
\end{equation}
to lowest order in $v^2$.

For a massless particle we have
\begin{equation}
    p^\mu p_\mu=0,
\end{equation}
and it is convenient to define the energy and three-momentum by
\begin{equation}
    E=\hbar\omega,
    \qquad
    \vec p=\hbar\vec k,
\end{equation}
where $\vec k$ is the wave vector.  The dispersion relation is
\begin{equation}
    \omega^2-|\vec k|^2=0.
\end{equation}
Therefore we define
\begin{equation}
    p^\mu=\hbar(\omega,\vec k),
\end{equation}
so that
\begin{equation}
    p^\mu p_\mu=-\hbar^2(\omega^2-|\vec k|^2)=0.
\end{equation}
Thus the mass shell for a photon is just the light cone.

\section{Congruences and Hypersurfaces}

\begin{definition}[Congruence]
A congruence is a collection of worldlines such that any event $P$ has
exactly one worldline passing through it.
\end{definition}

The tangents to a congruence form a vector field $u^\mu$.

\begin{center}
\begin{tikzpicture}[scale=1.2, >={Stealth[length=2.5mm]}, thick]
  \draw[->] (0,0) -- (0,4.3) node[right=2pt] {$t$};
  \draw[->] (0,0) -- (3.9,0) node[right=2pt] {$y$};
  \draw[->] (0,0) -- (-2.64,-1.3) node[below left=1pt] {$x$};

  \draw[->] plot[smooth] coordinates {(-1.14,-1.7) (-1.54,-0.5) (-1.84,1.5) (-2.08,3.0)};
  \draw[->] plot[smooth] coordinates {(-0.54,-1.5) (-0.74,-0.3) (-0.8,1.9) (-0.94,3.7)};
  \draw[->] plot[smooth] coordinates {(-0.25,-0.85) (-0.15,0.3) (0.15,1.2) (0.45,2.04) (0.68,3.0) (0.8,3.95)};
  \draw[->] plot[smooth] coordinates {(0.72,-0.34) (0.86,1.3) (1.56,2.7) (1.92,4.06)};
  \draw[->] plot[smooth] coordinates {(1.86,-0.4) (1.76,1.3) (2.26,2.7) (2.46,3.94)};

  \fill (0.45,2.04) circle (2pt) node[right=3pt] {$P$};
\end{tikzpicture}
\end{center}

\begin{definition}[Timelike congruence]
A timelike congruence is one whose tangent vectors may be normalized
everywhere as
\begin{equation}
    u^\mu u_\mu=-1.
\end{equation}
\end{definition}

It is also useful to introduce the orthogonal projection tensor
\begin{equation}
    \lambda^{\mu\nu}\equiv g^{\mu\nu}+u^\mu u^\nu.
\end{equation}
This projects onto the three-dimensional subspace orthogonal to the timelike
congruence.  We will use it below when discussing the stress-energy tensor of
a fluid.

\begin{definition}[Null congruence]
A null congruence is one whose tangent vectors $\xi^\mu$ are everywhere
null,
\begin{equation}
    \xi^\mu\xi_\mu=0.
\end{equation}
\end{definition}

In the case of a timelike congruence, we were able to normalize the
tangent vectors by imposing $u^\mu u_\mu=-1$.  But we cannot do this
for a null congruence, since if $\tilde\xi^\mu=C\xi^\mu$, then
\begin{equation}
    \tilde\xi^\mu\tilde\xi_\mu=C^2\xi^\mu\xi_\mu=0,
\end{equation}
so there is no intrinsic normalization.

\begin{definition}[Hypersurface]
A hypersurface of a manifold of dimension $N$ is an embedded
submanifold of dimension $N-1$.
\end{definition}

\begin{definition}[Foliation]
A foliation is a set of nonintersecting hypersurfaces which cover a
manifold.
\end{definition}

\begin{center}
\begin{tikzpicture}[scale=0.75, >={Stealth[length=3mm]},
    axis/.style={line width=1.4pt, ->},
    world/.style={gray!70, line width=0.9pt},
    sheet/.style={fill=white, line width=1.8pt, line join=round}]

  \newcommand{\sheet}[1]{
    \draw[sheet, yshift=#1 cm]
      plot[smooth] coordinates {(-8.75,3.75) (-7.2,3.25) (-5.7,2.3) (-3.8,1.0) (-2.0,0.45)}
      -- plot[smooth] coordinates {(-2.0,0.45) (0.0,1.45) (2.5,2.1) (4.8,2.6) (6.5,3.3) (7.6,4.1)}
      -- plot[smooth] coordinates {(7.6,4.1) (5.0,4.85) (2.5,5.15) (0.3,5.3)}
      -- plot[smooth] coordinates {(0.3,5.3) (-4.0,4.6) (-8.75,3.75)}
      -- cycle;
  }

  \newcommand{\shadow}[1]{
    \foreach \d/\c in {0.24/6, 0.17/10, 0.10/16} {
      \draw[gray!\c, line width=5pt, line cap=round, yshift={#1 cm - \d cm}]
        plot[smooth] coordinates {(-8.75,3.75) (-7.2,3.25) (-5.7,2.3) (-3.8,1.0) (-2.0,0.45)}
        -- plot[smooth] coordinates {(-2.0,0.45) (0.0,1.45) (2.5,2.1) (4.8,2.6) (6.5,3.3) (7.6,4.1)};
    }
  }

  \draw[axis] (0,0) -- (-5.9,-2.15) node[left] {\Large $x$};
  \draw[axis] (0,0) -- (6.0,-2.2) node[right] {\Large $y$};
  \draw[line width=1.4pt] (0,0) -- (0,1.0);

  \draw[world] plot[smooth] coordinates {(-3.55,-2.3) (-3.7,-0.8) (-3.75,0.4)};
  \draw[world] plot[smooth] coordinates {(-0.05,-2.1) (-0.45,-0.6) (-0.65,0.6)};
  \draw[world] plot[smooth] coordinates {(1.2,-2.0) (1.55,-0.6) (1.75,1.0)};
  \draw[world] plot[smooth] coordinates {(3.3,-2.4) (3.9,-0.5) (4.2,1.8)};

  \sheet{-1.25}
  \shadow{-0.6}
  \sheet{-0.6}
  \shadow{0}
  \sheet{0}

  \draw[axis] (0,3.45) -- (0,6.8) node[above] {\Large $t$};

  \draw[world, ->] plot[smooth] coordinates {(-3.7,2.5) (-3.45,4.4) (-2.9,5.9)};
  \draw[world, ->] plot[smooth] coordinates {(-1.0,1.85) (-0.98,4.0) (-0.9,5.85)};
  \draw[world, ->] plot[smooth] coordinates {(1.75,2.35) (1.65,3.4) (1.5,4.25)};
  \draw[world, ->] plot[smooth] coordinates {(4.2,3.25) (4.0,5.4) (3.55,7.45)};

  \node[anchor=west] at (4.0,7.0) {\Large $\dfrac{d}{ds} = u^\mu D_\mu$};
  \draw[line width=1.4pt, ->] (4.1,5.8) -- (4.05,6.5);
  \draw[line width=1.4pt, ->] (4.1,5.8) -- (4.8,5.9);
  \node[anchor=west] at (4.8,5.85) {\Large $\nabla_{\perp}^\mu = \lambda^{\mu\nu} D_\nu$};
\end{tikzpicture}

\textit{A foliation of spacetime into spacelike hypersurfaces.}
\end{center}

\begin{definition}[Geodesic congruence]
A geodesic congruence is one whose tangent vectors $u^\mu$ have zero
covariant derivative along themselves:
\begin{equation}
    \frac{\D u^\mu}{\D s}=u^\mu{}_{;\nu}u^\nu=\dot u^\mu=0.
\end{equation}
\end{definition}

A geodesic congruence may be either timelike or null.

\begin{definition}[Orthogonal projection]
We define an orthogonal projection tensor by
\begin{equation}
    \lambda^{\mu\nu}\equiv g^{\mu\nu}+u^\mu u^\nu,
\end{equation}
which is everywhere orthogonal to the tangent space $u^\mu$.
\end{definition}
Indeed,
\begin{equation}
    \lambda^{\mu\nu}u_\nu=g^{\mu\nu}u_\nu+u^\mu u^\nu u_\nu=u^\mu-u^\mu=0.
\end{equation}

\begin{definition}[Gradient]
The gradient operation is defined by
\begin{equation}
    (\nabla_{\perp} T)^\mu\equiv \lambda^{\mu\nu}T_{;\nu}
\end{equation}
for any scalar $T$.
\end{definition}

\section{Energy--Momentum Tensor}

Now consider a collection of particles with four-velocities $u^\mu$.
Draw a three-dimensional subspace with three-volume $\dd V$ and normal
$n^\mu$, with
\begin{equation}
    n^\mu n_\mu=-1.
\end{equation}
Note that $n^\mu$ is not the four-velocity of the particles, but is
arbitrary.

\begin{center}
\begin{tikzpicture}[scale=1.2, >={Stealth[length=2.5mm]}, thick]
  \draw[->] (0,0) -- (0,3.6) node[right=2pt] {$t$};
  \draw[->] (0,0) -- (4.7,0) node[right=2pt] {$y$};
  \draw[->] (0,0) -- (-2.5,-1.46) node[below left=1pt] {$x$};

  \draw[->] plot[smooth] coordinates {(0.9,-0.66) (0.95,0.6) (1.15,1.9) (1.6,3.14)};
  \draw[->] plot[smooth] coordinates {(1.66,-0.66) (1.72,0.6) (1.95,2.0) (2.4,3.44)}
    node[above right=-1pt] {$u^\mu$};
  \draw[->] plot[smooth] coordinates {(2.4,-0.26) (2.45,0.9) (2.85,2.1) (3.4,3.14)};

  \draw[fill=gray!20, fill opacity=0.75, line join=round]
    (1.6,2.3) -- (2.6,2.62) -- (3.5,2.2) -- (2.5,1.88) -- cycle;
  \draw[->] (2.55,2.25) -- (2.72,3.05) node[right] {$n^\mu$};
  \draw[->] (3.25,1.2) -- (3.05,1.95);
  \node[below] at (3.25,1.2) {$dV$};
\end{tikzpicture}
\end{center}

Define the momentum density as
\begin{equation}
    \frac{\dd p^\mu}{\dd V}\equiv \text{flux of four-momentum through a three-volume }\dd V.
\end{equation}

\begin{definition}[Energy--momentum tensor]
The energy--momentum tensor $T^{\mu\nu}$ (also called the stress--energy
tensor) is defined so that the momentum density through a three-surface
with unit normal $n^\mu$ is given by
\begin{equation}
    \frac{\dd p^\mu}{\dd V}=-T^{\mu\nu}n_\nu,
    \qquad n^\mu n_\mu=-1.
\end{equation}
\end{definition}

\subsection*{Example: Hypersurfaces Orthogonal to the Flow}

A particularly simple choice is to foliate spacetime by spatial
hypersurfaces orthogonal to the four-velocity $u^\mu$ of the matter.
The unit normal to each hypersurface is then
\begin{equation}
    n^\mu=u^\mu,
    \qquad
    n_\mu=u_\mu.
\end{equation}
The four-momentum density crossing such a hypersurface is therefore
\begin{equation}
    \frac{\dd p^\mu}{\dd V}
    =-T^{\mu\nu}u_\nu.
    \label{eq:comoving-momentum-flux}
\end{equation}

Now evaluate this expression in the local rest frame of the matter.  In
that frame,
\begin{equation}
    u^\mu=(1,0,0,0),
    \qquad
    u_\mu=(-1,0,0,0).
\end{equation}
Since the matter is at rest in this frame, there is no spatial momentum
density, and the only nonzero component of the four-momentum density is
the energy density $\rho$.  Thus
\begin{equation}
    \frac{\dd p^\mu}{\dd V}
    =\left(\rho,0,0,0\right)
    =\rho u^\mu.
\end{equation}
Equivalently,
\begin{equation}
    -T^{\mu\nu}u_\nu=\rho u^\mu.
    \label{eq:comoving-flux-rho}
\end{equation}
Contracting once more with $u_\mu$ gives the scalar energy density,
\begin{equation}
    \boxed{
    \rho=T^{\mu\nu}u_\mu u_\nu
    =T_{\mu\nu}u^\mu u^\nu.
    }
\end{equation}
So when the spatial hypersurfaces are chosen to be orthogonal to the
matter four-velocity, the four-momentum flux through them is purely in
the timelike direction: in the comoving frame it is simply the energy
density $\rho$.

\subsection*{Perfect Fluid}

\begin{definition}[Perfect fluid]
A perfect fluid is a continuous medium for which, in the local rest frame of
the fluid, there is an energy density $\rho$ and an isotropic pressure $p$,
but no preferred spatial direction.  Equivalently, the fluid has no shear
stress or viscosity and no heat flux in its local rest frame.  The fluid
four-velocity $u^\mu$ is the unit timelike tangent to the worldlines of the
fluid elements,
\begin{equation}
    u^\mu u_\mu=-1.
\end{equation}
\end{definition}

The worldlines of the fluid elements form a timelike congruence.  At each
point, the tensor
\begin{equation}
    \lambda^{\mu\nu}\equiv g^{\mu\nu}+u^\mu u^\nu
\end{equation}
projects into the three-dimensional rest space orthogonal to $u^\mu$.

\subsubsection*{Pressure as a spatial stress}

Pressure is the normal force
per unit area transmitted across a surface inside the fluid.  Consider a
small surface element of area $\dd A$ with outward unit spatial normal
$\hat n$. The normal force on the surface element satisfies
\begin{equation}
    \dd {\vec F} \cdot {\hat n} = p\,\dd A,
\end{equation}
where $p$ is the pressure. The force transmitted across the surface is the rate of momentum transfer,
\begin{equation}
    \dd\vec F = \frac{\dd\vec p}{dt},
\end{equation}
where $\dd\vec p$ is the momentum transferred through the surface during the interval $dt$.
\begin{center}
\begin{tikzpicture}[scale=1.2, >={Stealth[length=2.5mm]}, thick]
  \coordinate (O) at (0.60,0.80);

  \draw[->] (O) -- (2.03,1.20) node[right] {\large $\hat{n}$};

  \shade[left color=gray!55, right color=gray!10, fill opacity=0.8]
    (0.24,0.12) -- (1.14,-0.48) -- (0.96,1.48) -- (0.06,2.08) -- cycle;
  \draw[line join=round] (0.24,0.12) -- (1.14,-0.48) -- (0.96,1.48) -- (0.06,2.08) -- cycle;
  \node at (0.55,1.39) {\large $dA$};

  \draw[->] (-1.22,-0.09) -- (O);
  \node[above left] at (-0.86,0.08) {\large $\dd \vec{F}$};
  \fill (O) circle (1.5pt);

  \begin{scope}[every node/.style={inner sep=1pt, anchor=base west, font=\Large}]
    \node (dP) at (2.8,0.75) {$\dd {\vec F} \cdot {\hat n}$};
    \node (mid) [right=4pt of dP.base east, anchor=base west] {$=\ p$};
    \node (dA) [right=2pt of mid.base east, anchor=base west] {$dA$};
  \end{scope}

  \node[anchor=north] (plab) at ([yshift=-1.0cm]dP.south) {pressure};
  \draw[->] (plab.north) -- ([yshift=-2pt]mid.south);
  \node[anchor=north, align=center] (alab) at ([yshift=-1.0cm]dA.south)
    {differential\\ area};
  \draw[->] (alab.north) -- ([yshift=-2pt]dA.south);
\end{tikzpicture}
\end{center}

In the local rest frame of the fluid, isotropy implies that there is no
momentum density or energy flux,
\begin{equation}
    T^{0i}=T^{i0}=0,
\end{equation}
that there are no off-diagonal spatial stresses,
\begin{equation}
    T^{ij}=0 \qquad (i\neq j),
\end{equation}
and that the three diagonal spatial stresses are equal,
\begin{equation}
    T^{11}=T^{22}=T^{33}=p.
\end{equation}
In general, the force transmitted across a surface element
is given by the flux of momentum,
\begin{equation}
    \dd F^i = T^{ij}n_j\,\dd A.
\end{equation}
For an isotropic fluid in its local rest frame,
$T^{ij}=p\delta^{ij}$, so
\begin{equation}
    \dd F^i = p\,n^i\,\dd A.
\end{equation}
Thus the diagonal spatial components of the stress-energy
tensor are identified with the pressure. The rest-frame energy density is $T^{00}=\rho$.  Therefore
\begin{equation}
    T^{\mu\nu}_{\rm rest}
    =
    \begin{pmatrix}
        \rho & 0 & 0 & 0\\
        0 & p & 0 & 0\\
        0 & 0 & p & 0\\
        0 & 0 & 0 & p
    \end{pmatrix}.
    \label{eq:perfect-fluid-rest-L14}
\end{equation}
This is what it means, in tensor language, for the pressure to be isotropic.

The energy density measured by an observer comoving with the fluid is
\begin{equation}
    \rho\equiv T_{\mu\nu}u^\mu u^\nu,
\end{equation}
while isotropy implies that the pressure is one third of the spatial trace,
\begin{equation}
    p\equiv \frac13\lambda^{\mu\nu}T_{\mu\nu}.
\end{equation}

We now derive the covariant form of $T^{\mu\nu}$.  Because there is no
preferred spatial direction in the local rest frame, the only symmetric
rank-two tensors available are $g^{\mu\nu}$ and $u^\mu u^\nu$.  We therefore
write
\begin{equation}
    T^{\mu\nu}=A\,g^{\mu\nu}+B\,u^\mu u^\nu,
\end{equation}
where $A$ and $B$ are scalars to be determined from $\rho$ and $p$.

First contract with $u_\mu u_\nu$:
\begin{align}
    \rho
    &=T_{\mu\nu}u^\mu u^\nu \\
    &=A\,g_{\mu\nu}u^\mu u^\nu
      +B\,(u_\mu u^\mu)(u_\nu u^\nu) \\
    &=-A+B.
\end{align}
Thus
\begin{equation}
    B=\rho+A.
\end{equation}

Next take the spatial trace using $\lambda^{\mu\nu}$.  Since
$\lambda^{\mu\nu}u_\nu=0$ and, in four spacetime dimensions,
$\lambda^{\mu\nu}g_{\mu\nu}=3$,
\begin{align}
    3p
    &=\lambda^{\mu\nu}T_{\mu\nu} \\
    &=A\,\lambda^{\mu\nu}g_{\mu\nu}
      +B\,\lambda^{\mu\nu}u_\mu u_\nu \\
    &=3A.
\end{align}
Therefore
\begin{equation}
    A=p,
\end{equation}
and hence
\begin{equation}
    B=\rho+p.
\end{equation}
The stress-energy tensor of a perfect fluid is therefore
\begin{equation}
    \boxed{T^{\mu\nu}=p\,g^{\mu\nu}+(\rho+p)u^\mu u^\nu.}
    \label{eq:perfect-fluid-standard-L14}
\end{equation}

Using $\lambda^{\mu\nu}=g^{\mu\nu}+u^\mu u^\nu$, the same result can be
written in the especially transparent form
\begin{equation}
    \boxed{T^{\mu\nu}=\rho u^\mu u^\nu+p\lambda^{\mu\nu}.}
    \label{eq:perfect-fluid-projector-L14}
\end{equation}
The first term is the energy density carried along the fluid worldlines; the
second is the isotropic spatial stress in the three-space orthogonal to
$u^\mu$.

As a special case, pressureless dust has $p=0$, so
\begin{equation}
    T^{\mu\nu}=\rho\,u^\mu u^\nu.
\end{equation}

\chapter{Energy--Momentum Conservation and the Einstein Field Equations}
\label{chap:lecture15}

\section{Energy--Momentum Conservation}

Now consider the four-momentum flowing through the boundary of a closed
four-dimensional spacetime region $\mathcal{V}$, which we take to be differentially small. 
The boundary itself is a collection of
three-dimensional hypersurface elements.  If no four-momentum is created or
destroyed inside the region, then the net four-momentum flux through the
boundary must vanish.

\begin{center}
\begin{tikzpicture}[scale=1.2, >={Stealth[length=2.5mm]}, thick]
  \coordinate (A) at (0,0);   \coordinate (B) at (3,0);
  \coordinate (C) at (3,2.5); \coordinate (D) at (0,2.5);
  \coordinate (A') at (1,0.6);   \coordinate (B') at (4,0.6);
  \coordinate (C') at (4,3.1);   \coordinate (D') at (1,3.1);

  \draw[dashed, thin] (A) -- (A') -- (B');
  \draw[dashed, thin] (A') -- (D');

  \foreach \x/\d/\o/\i in {0.1/0.2/58/-68, 1.25/0.2/58/-68, 2.2/0.2/58/-68, 3.1/0.2/58/-68}
    \draw[->] (\x,-0.9) to[out=\o, in=\i] (\x+\d,4.1);

  \fill[gray!25, fill opacity=0.55] (A) -- (B) -- (C) -- (D) -- cycle;
  \fill[gray!40, fill opacity=0.55] (B) -- (B') -- (C') -- (C) -- cycle;
  \fill[gray!12, fill opacity=0.55] (D) -- (C) -- (C') -- (D') -- cycle;
  \draw[line join=round] (A) -- (B) -- (B') -- (C') -- (D') -- (D) -- cycle;
  \draw[line join=round] (D) -- (C) -- (C') (C) -- (B);

  \fill (3.5,1.55) circle (1.5pt);
  \draw[->] (3.5,1.55) -- (4.8,1.55) node[right] {\large $n^\nu$};

  \node at (2.3,1.15) {\Large $\mathcal{V}$};
  \node (dV) at (-1.1,3.3) {\Large $\partial \mathcal{V}$};
  \draw[->, thin] (dV.east) to[bend left=15] (0.35,2.75);
\end{tikzpicture}
\end{center}

If $n_\nu$ is the outward-pointing unit normal to a boundary element
and $\dd\Sigma$ is its induced three-volume element, the integral
statement of conservation, to leading order in the volume, is
\begin{equation}
    \boxed{
    \oint_{\partial\mathcal V} T^{\mu\nu}n_\nu\,\dd\Sigma=0.
    }
    \label{eq:integral-conservation}
\end{equation}
For each fixed value of $\mu$, this says that the total flux of the
$\mu$ component of four-momentum out of the region vanishes.
For a differential four-volume $\mathcal V$, choose a
locally inertial coordinate system centered at $P$.
In the infinitesimal-volume limit, we can apply
the divergence theorem to obtain
\begin{equation}
    \oint_{\partial\mathcal V}
    T^{\mu\nu}n_\nu\,\dd\Sigma
    \simeq
    \int_{\mathcal V}
    \nabla_\nu T^{\mu\nu}\sqrt{-g}\,\dd^4x.
\end{equation}
Since Eq.~\eqref{eq:integral-conservation} must hold
for an arbitrary differential four-volume
$\mathcal V$, the integrand must vanish pointwise:
\begin{theorem}[Local conservation of energy and momentum]
\begin{equation}
    \boxed{T^{\mu\nu}{}_{;\nu}=\nabla_\nu T^{\mu\nu}=0.}
    \label{eq:Tconservation}
\end{equation}
\end{theorem}

\subsection*{Example: Pressureless Dust}

For pressureless dust,
\begin{equation}
    T^{\mu\nu}=\rho u^\mu u^\nu.
\end{equation}
Applying the conservation equation gives
\begin{align}
    0
    &=T^{\mu\nu}{}_{;\nu}
      =\left(\rho u^\mu u^\nu\right)_{;\nu} \\
    &=\rho_{;\nu}u^\mu u^\nu
      +\rho\,u^\mu{}_{;\nu}u^\nu
      +\rho\,u^\mu u^\nu{}_{;\nu} \\
    &=u^\mu\left(u^\nu\rho_{;\nu}+\rho u^\nu{}_{;\nu}\right)
      +\rho u^\nu u^\mu{}_{;\nu}.
    \label{eq:dust-expanded}
\end{align}
The expression in parentheses is just the divergence of the mass-energy
current:
\begin{equation}
    u^\nu\rho_{;\nu}+\rho u^\nu{}_{;\nu}
    =\left(\rho u^\nu\right)_{;\nu}.
\end{equation}
Thus
\begin{equation}
    u^\mu\left(\rho u^\nu\right)_{;\nu}
    +\rho u^\nu u^\mu{}_{;\nu}=0.
    \label{eq:dust-split}
\end{equation}

To separate the component parallel to the flow from the component
orthogonal to it, contract with $u_\mu$.  Using $u_\mu u^\mu=-1$,
\begin{align}
    0
    &=u_\mu u^\mu\left(\rho u^\nu\right)_{;\nu}
      +\rho u_\mu u^\nu u^\mu{}_{;\nu} \\
    &=-\left(\rho u^\nu\right)_{;\nu}
      +\rho u^\nu u_\mu u^\mu{}_{;\nu}.
\end{align}
But
\begin{equation}
    u_\mu u^\mu{}_{;\nu}
    =\frac12\left(u_\mu u^\mu\right)_{;\nu}
    =\frac12(-1)_{;\nu}=0,
\end{equation}
so we obtain the continuity equation
\begin{equation}
    \boxed{\left(\rho u^\nu\right)_{;\nu}=0.}
    \label{eq:dust-continuity}
\end{equation}
Equivalently,
\begin{equation}
    \dot\rho+\rho\,u^\nu{}_{;\nu}=0,
    \qquad
    \dot\rho\equiv u^\nu\rho_{;\nu}.
\end{equation}

Substituting Eq.~\eqref{eq:dust-continuity} back into
Eq.~\eqref{eq:dust-split} gives
\begin{equation}
    \rho u^\nu u^\mu{}_{;\nu}=0.
\end{equation}
For nonzero $\rho$,
\begin{equation}
    \boxed{
    u^\nu u^\mu{}_{;\nu}
    =\frac{\D u^\mu}{\D s}=0.
    }
\end{equation}
Thus a pressureless fluid follows a congruence of timelike geodesics.
The two pieces of $T^{\mu\nu}{}_{;\nu}=0$ are therefore conservation
of mass-energy along the flow and the equation of motion of the flow.

\section{Einstein Field Equations}

The perfect-fluid stress-energy tensor and the interpretation of pressure as
spatial stress were developed in Chapter~\ref{chap:lecture14}.  Here we turn to the relation
between the stress-energy tensor and spacetime curvature.

We now have two sets of machinery.  On the geometric side, the metric
determines the connection and curvature:
\begin{equation}
    g_{\mu\nu}(x)
    \longrightarrow
    \Gamma^\lambda{}_{\mu\nu}(x)
    \longrightarrow
    R^\lambda{}_{\mu\nu\rho}(x),
\end{equation}
while the distribution and flux of energy and momentum are encoded in
$T_{\mu\nu}(x)$. 

\paragraph{Key Question.}
Given a matter distribution $T_{\mu\nu}$, how do we determine the
spacetime metric $g_{\mu\nu}$?

We look for a tensor equation of the form
\begin{equation}
    G_{\mu\nu}=\kappa T_{\mu\nu},
    \label{eq:general-field-eq}
\end{equation}
where $G_{\mu\nu}$ is a rank-$(0,2)$ tensor constructed from the metric
and its derivatives, and $\kappa$ is a universal constant.

This is analogous in spirit to Maxwell's equations: a field is sourced
by a current.  In gravity the source is the stress-energy tensor, and
the field is the spacetime geometry itself.

The left-hand side of Eq.~\eqref{eq:general-field-eq} must satisfy three
important requirements.
\begin{enumerate}
    \item \textbf{Symmetry:}
    \begin{equation}
        G_{\mu\nu}=G_{\nu\mu},
    \end{equation}
    since $T_{\mu\nu}=T_{\nu\mu}$.

    \item \textbf{Zero covariant divergence:}
    \begin{equation}
        \nabla_\mu G^{\mu\nu}=0,
    \end{equation}
    so that the field equation is compatible with
    $\nabla_\mu T^{\mu\nu}=0$.

    \item \textbf{Newtonian limit:} in the weak-field,
    nonrelativistic limit it must reduce to
    \begin{equation}
        \nabla^2\Phi=4\pi G\rho.
    \end{equation}
\end{enumerate}

The Ricci tensor $R_{\mu\nu}$ is symmetric, but in general it does not
have zero covariant divergence.  To see what combination does, start
from the differential Bianchi identity and contract it.  The result is
\begin{equation}
    2\nabla_\mu R^{\mu}{}_{\nu}-\nabla_\nu R=0,
\end{equation}
or equivalently
\begin{equation}
    \boxed{
    \nabla_\mu R^{\mu}{}_{\nu}
    =\frac12\nabla_\nu R.
    }
\end{equation}
Therefore
\begin{align}
    \nabla_\mu
    \left(
        R^{\mu}{}_{\nu}-\frac12\delta^{\mu}{}_{\nu}R
    \right)
    &=
    \nabla_\mu R^{\mu}{}_{\nu}
    -\frac12\nabla_\nu R \\
    &=0.
\end{align}
This motivates the definition
\begin{definition}[Einstein Tensor]
\begin{equation}
    \boxed{
    G_{\mu\nu}\equiv
    R_{\mu\nu}-\frac12g_{\mu\nu}R.
    }
\end{equation}
It is symmetric and identically divergence-free:
\begin{equation}
    \nabla_\mu G^{\mu\nu}=0.
\end{equation}
\end{definition}

The remaining task is to determine the constant $\kappa$.  In the
Newtonian limit, with
\begin{equation}
    g_{00}\simeq -(1+2\Phi),
    \qquad
    |\Phi|\ll1,
\end{equation}
one finds
\begin{equation}
    G_{00}\simeq -2\nabla^2\Phi,
    \qquad
    T_{00}\simeq\rho.
\end{equation}
Then Eq.~\eqref{eq:general-field-eq} becomes
\begin{equation}
    -2\nabla^2\Phi\simeq\kappa\rho.
\end{equation}
Matching to the Poisson equation $\nabla^2\Phi=4\pi G\rho$ fixes
\begin{equation}
    \kappa=-8\pi G.
\end{equation}
Thus the Einstein field equations are
\begin{theorem}[Einstein field equations]
\begin{equation}
    \boxed{
    G_{\mu\nu}
    =R_{\mu\nu}-\frac12g_{\mu\nu}R
    =-8\pi G\,T_{\mu\nu}.
    }
    \label{eq:EFE}
\end{equation}
\end{theorem}

\subsection*{Trace-Reversed Form}

It is often useful to solve Eq.~\eqref{eq:EFE} for $R_{\mu\nu}$.  First
contract with $g^{\mu\nu}$:
\begin{align}
    g^{\mu\nu}R_{\mu\nu}
    -\frac12 g^{\mu\nu}g_{\mu\nu}R
    &=-8\pi G\,g^{\mu\nu}T_{\mu\nu}.
\end{align}
In four spacetime dimensions,
\begin{equation}
    g^{\mu\nu}R_{\mu\nu}=R,
    \qquad
    g^{\mu\nu}g_{\mu\nu}=4,
    \qquad
    T\equiv T^\mu{}_{\mu},
\end{equation}
so
\begin{align}
    R-2R&=-8\pi G\,T,\\
    -R&=-8\pi G\,T,
\end{align}
and therefore
\begin{equation}
    R=8\pi G\,T.
\end{equation}
Substituting back into Eq.~\eqref{eq:EFE},
\begin{align}
    R_{\mu\nu}-4\pi G\,g_{\mu\nu}T
    &=-8\pi G\,T_{\mu\nu},
\end{align}
so
\begin{equation}
    \boxed{
    R_{\mu\nu}
    =-8\pi G
    \left(
        T_{\mu\nu}-\frac12g_{\mu\nu}T
    \right).
    }
    \label{eq:trace-reversed}
\end{equation}

\section{How to Solve the Einstein Field Equations}

The Einstein equations are a coupled system of nonlinear partial
differential equations for the metric.  Symmetry is therefore crucial.
Several important simplifying cases are worth keeping in mind.

\subsection*{Vacuum}

In vacuum,
\begin{equation}
    T_{\mu\nu}=0.
\end{equation}
Equation~\eqref{eq:trace-reversed} becomes
\begin{equation}
    \boxed{R_{\mu\nu}=0.}
\end{equation}
This is the vacuum field equation.  It does \emph{not} imply that the
full Riemann tensor vanishes.  A spacetime can therefore be curved even
in a region containing no matter.

\subsection*{Linearized Theory and Gravitational Waves}

If the metric is only weakly perturbed away from flat spacetime, we may write
\begin{equation}
    g_{\mu\nu}=\eta_{\mu\nu}+h_{\mu\nu},
    \qquad
    |h_{\mu\nu}|\ll 1.
\end{equation}
Keeping only terms linear in $h_{\mu\nu}$ converts the Einstein equations
into a much simpler system.  After an appropriate gauge choice, the vacuum
field equations reduce to wave equations for the metric perturbation.  These
solutions describe \emph{gravitational waves}: propagating disturbances of the
spacetime geometry.

\subsection*{Spherical Symmetry}

Under spherical symmetry, the vacuum equations lead to the Schwarzschild
solution, which describes the exterior spacetime of a spherically symmetric
gravitating body and, in particular, a nonrotating black hole.

\subsection*{Coordinate Form and Gauge Freedom}

Because the metric is symmetric,
\begin{equation}
    g_{\mu\nu}=g_{\nu\mu},
\end{equation}
it has
\begin{equation}
    \frac{4(4+1)}{2}=10
\end{equation}
independent components.  The Einstein equations therefore appear to be
ten nonlinear, second-order differential equations for ten unknown
functions.

To see the differential order explicitly, recall
\begin{equation}
    \Gamma^\rho{}_{\mu\nu}
    =\frac12g^{\rho\sigma}
    \left(
        g_{\sigma\mu,\nu}
        +g_{\sigma\nu,\mu}
        -g_{\mu\nu,\sigma}
    \right),
\end{equation}
so the connection contains first derivatives of the metric. The Riemann tensor is
\begin{equation}
    R^\rho{}_{\sigma\mu\nu}
    =
    \Gamma^\rho{}_{\sigma\mu,\nu}
    -\Gamma^\rho{}_{\sigma\nu,\mu}
    +\Gamma^\rho{}_{\nu\lambda}\Gamma^\lambda{}_{\sigma\mu}
    -\Gamma^\rho{}_{\mu\lambda}\Gamma^\lambda{}_{\sigma\nu},
\end{equation}
and hence
\begin{align}
    R_{\mu\nu}
    &=R^\lambda{}_{\mu\lambda\nu} \\
    &=\Gamma^\lambda{}_{\mu\lambda,\nu}
      -\Gamma^\lambda{}_{\mu\nu,\lambda}
      +\Gamma^\lambda{}_{\nu\rho}\Gamma^\rho{}_{\mu\lambda}
      -\Gamma^\lambda{}_{\lambda\rho}\Gamma^\rho{}_{\mu\nu}.
\end{align}
Thus the Einstein tensor contains second derivatives of the metric as
well as terms quadratic in first derivatives.

However, the ten equations are not all independent.  The contracted
Bianchi identity gives four differential identities,
\begin{equation}
    \nabla_\mu G^{\mu\nu}=0,
\end{equation}
and the matter equations satisfy the corresponding conservation laws
\begin{equation}
    \nabla_\mu T^{\mu\nu}=0.
\end{equation}
In addition, a general coordinate transformation
\begin{equation}
    x^\mu\longrightarrow x'^\mu(x)
\end{equation}
contains four freely specifiable functions.  Choosing four coordinate
conditions is therefore analogous to choosing a gauge in
Electromagnetism.

The practical lesson is that one should exploit symmetry and choose
coordinates adapted to the problem before attempting to solve the
field equations.  Coordinate freedom changes the component form of the
metric, but not the underlying spacetime geometry.

\chapter{The Weak-Field and Newtonian Limits of General Relativity}
\label{chap:lecture16}

In this lecture we take the weak-field limit of general relativity, first recovering Newtonian gravity and then deriving the linearized vacuum wave equation describing gravitational waves.

\section{Weak-Field Expansion}

Write the metric as a small perturbation about Minkowski spacetime:
\begin{equation}
    \boxed{
    g_{\mu\nu}
    =
    \eta_{\mu\nu}+h_{\mu\nu},
    \qquad
    |h_{\mu\nu}|\ll1
    }.
\end{equation}
Indices on \(h_{\mu\nu}\) are raised and lowered with the Minkowski
metric to linear order.

\subsection{Inverse Metric}

Let
\begin{equation}
    g^{\mu\nu}
    =
    \eta^{\mu\nu}-h^{\mu\nu}+O(h^2).
\end{equation}
We then have to linear order,
\begin{align}
    g^{\mu\lambda}g_{\lambda\nu}
    &=
    \left(\eta^{\mu\lambda}-h^{\mu\lambda}\right)
    \left(\eta_{\lambda\nu}+h_{\lambda\nu}\right)
    +O(h^2)
    \nonumber\\
    &=
    \delta^\mu{}_\nu
    +
    \eta^{\mu\lambda}h_{\lambda\nu}
    -
    h^{\mu\lambda}\eta_{\lambda\nu}
    +O(h^2)
    \nonumber\\
    &=
    \delta^\mu{}_\nu+O(h^2).
\end{align}
Thus
\begin{equation}
    \boxed{
    h^{\mu\nu}
    =
    \eta^{\mu\lambda}\eta^{\nu\sigma}h_{\lambda\sigma}
    }.
\end{equation}

\subsection{Linearized Connection}

The exact Christoffel symbols are
\begin{equation}
    \Gamma^\alpha{}_{\beta\gamma}
    =
    \frac12g^{\alpha\delta}
    \left(
        g_{\delta\gamma,\beta}
        +
        g_{\delta\beta,\gamma}
        -
        g_{\beta\gamma,\delta}
    \right).
\end{equation}
Since \(\eta_{\mu\nu}\) is constant, retaining only terms linear in
\(h_{\mu\nu}\) gives
\begin{equation}
    \boxed{
    \Gamma^\alpha{}_{\beta\gamma}
    =
    \frac12\eta^{\alpha\delta}
    \left(
        h_{\delta\gamma,\beta}
        +
        h_{\delta\beta,\gamma}
        -
        h_{\beta\gamma,\delta}
    \right)
    +O(h^2)
    }.
\end{equation}

\section{Newtonian Limit}

To compare with Newtonian gravity, consider a weak, static
gravitational field generated by nonrelativistic matter.  Introduce
the Newtonian potential \(\Phi\) through
\begin{equation}
    ds^2
    =
    (1+2\Phi)\,dt^2
    -
    (1-2\Phi)\,\delta_{ij}dx^i dx^j,
\end{equation}
where \(c=1\) and \(|\Phi|\ll1\).  Equivalently,
\begin{equation}
    h_{\mu\nu}
    =
    -2\Phi\,
    \mathrm{diag}(1,1,1,1)
\end{equation}
since $\eta_{\mu\nu}=\operatorname{diag}(-1,1,1,1)$.  To first order,
\begin{equation}
    h^{\mu\nu}
    =
    -2\Phi\,
    \mathrm{diag}(1,1,1,1).
\end{equation}

For a nonrelativistic source,
\begin{equation}
    v\ll1,
    \qquad
    p\ll\rho,
\end{equation}
so the stress-energy tensor is dominated by
\begin{equation}
    T_{00}\simeq\rho,
\end{equation}
with spatial stresses negligible at leading order.  Its trace is
therefore
\begin{equation}
    T
    =
    T^\lambda{}_\lambda
    \simeq -\rho.
\end{equation}

Using the trace-reversed Einstein equation,
\begin{equation}
    R_{\mu\nu}
    =
    -8\pi G
    \left(
        T_{\mu\nu}
        -
        \frac12g_{\mu\nu}T
    \right),
\end{equation}
the \(00\) component becomes, to lowest order,
\begin{align}
    R_{00}
    &\simeq
    -8\pi G
    \left[
        \rho
        -
        \frac12(-1)(-\rho)
    \right]
    \nonumber\\
    &=
    -4\pi G\rho.
\end{align}
Thus
\begin{equation}
    \boxed{R_{00}=-4\pi G\rho}
\end{equation}
at Newtonian order.

\subsection{Computing \texorpdfstring{\(R_{00}\)}{R00}}

With the Riemann tensor defined above,
\begin{equation}
    R_{\mu\nu}
    =
    \Gamma^\lambda{}_{\mu\lambda,\nu}
    -
    \Gamma^\lambda{}_{\mu\nu,\lambda}
    -
    \Gamma^\lambda{}_{\lambda\sigma}
        \Gamma^\sigma{}_{\mu\nu}
    +
    \Gamma^\lambda{}_{\nu\sigma}
        \Gamma^\sigma{}_{\mu\lambda}.
\end{equation}
In the weak-field expansion,
\begin{equation}
    \Gamma=O(\partial h),
\end{equation}
so the quadratic terms are \(O[(\partial h)^2]\) and may be dropped.
For a static field, time derivatives may also be neglected.  Hence
\begin{equation}
    R_{00}
    \simeq
    -\partial_i\Gamma^i{}_{00}.
\end{equation}

The required connection coefficient is
\begin{align}
    \Gamma^i{}_{00}
    &=
    \frac12\eta^{i\nu}
    \left(
        h_{\nu0,0}
        +
        h_{0\nu,0}
        -
        h_{00,\nu}
    \right)
    \nonumber\\
    &\simeq
    -\frac12\delta^{ij}h_{00,j}
    \nonumber\\
    &=
    \delta^{ij}\Phi_{,j}.
\end{align}
Therefore
\begin{equation}
    \boxed{
    R_{00}
    =
    -\delta^{ij}\Phi_{,ij}
    =
    -\nabla^2\Phi
    }.
\end{equation}
Combining this with the \(00\) Einstein equation gives
\begin{equation}
    \boxed{
    \nabla^2\Phi
    =
    4\pi G\rho
    },
\end{equation}
which is precisely Poisson's equation for Newtonian gravity.

\section{Newtonian Limit of the Geodesic Equation}

The same weak-field metric reproduces the Newtonian equation of
motion.  The spatial components of the geodesic equation are
\begin{equation}
    \frac{d^2x^i}{ds^2}
    +
    \Gamma^i{}_{\mu\nu}
    \frac{dx^\mu}{ds}
    \frac{dx^\nu}{ds}
    =
    0.
\end{equation}
For a slowly moving particle,
\begin{equation}
    \left|\frac{dx^i}{dt}\right|\ll1,
\end{equation}
and in the weak-field limit \(dt/ds\simeq1\).  The dominant connection
term is therefore \(\Gamma^i{}_{00}\), giving
\begin{equation}
    \frac{d^2x^i}{dt^2}
    +
    \Gamma^i{}_{00}
    =
    0.
\end{equation}
Using
\begin{equation}
    \Gamma^i{}_{00}
    =
    \delta^{ij}\Phi_{,j},
\end{equation}
we obtain
\begin{equation}
    \boxed{
    \frac{d^2\mathbf{x}}{dt^2}
    =
    -\boldsymbol{\nabla}\Phi
    }.
\end{equation}
Thus both the Einstein field equations and the geodesic equation
reduce to their Newtonian counterparts in the weak-field,
slow-motion limit.

\section{Gravitational Waves}
\label{sec:weakfield-gravitational-waves}

The Newtonian limit describes the nearly static gravitational field of
slow-moving matter.  We now consider the complementary situation: a weak,
time-dependent gravitational field that propagates through otherwise empty
spacetime.  We will find that the linearized Einstein equations support
waves traveling at the speed of light, that only two independent
polarizations are physical, and that these waves transport energy and
momentum.

As in the preceding sections, we write
\begin{equation}
    g_{\mu\nu}=\eta_{\mu\nu}+h_{\mu\nu},
    \qquad |h_{\mu\nu}|\ll1,
    \qquad \eta_{\mu\nu}=\operatorname{diag}(-1,1,1,1).
\end{equation}
We raise and lower indices on perturbations with $\eta_{\mu\nu}$,
neglecting corrections of order $h^2$ when working at linear order.  It
will be useful to introduce the trace and the flat-spacetime wave
operator,
\begin{equation}
    h\equiv\eta^{\mu\nu}h_{\mu\nu},
    \qquad
    \Box\equiv\eta^{\alpha\beta}\partial_\alpha\partial_\beta
    =-\frac{\partial^2}{\partial t^2}
      +\delta^{ij}\partial_i\partial_j.
\end{equation}

\subsection{The linearized Ricci tensor}
\label{subsec:gw-linearized-ricci}

We derived the first-order affine connection above:
\begin{equation}
    \Gamma^{(1)\lambda}{}_{\mu\nu}
    =\frac12\eta^{\lambda\sigma}
      \left(h_{\sigma\mu,\nu}+h_{\sigma\nu,\mu}
                        -h_{\mu\nu,\sigma}\right).
\end{equation}
The exact Ricci tensor is
\begin{align}
    R_{\mu\nu}
    ={}&\partial_\nu\Gamma^\lambda{}_{\mu\lambda}
       -\partial_\lambda\Gamma^\lambda{}_{\mu\nu}
       +\Gamma^\lambda{}_{\nu\sigma}
                         \Gamma^\sigma{}_{\mu\lambda}
       -\Gamma^\lambda{}_{\lambda\sigma}
                         \Gamma^\sigma{}_{\mu\nu}.
\end{align}
Since $\Gamma^{(1)}=O(h)$, the products of two connection coefficients
are $O(h^2)$ and do not contribute at linear order.  First compute the
trace of the connection:
\begin{align}
    \Gamma^{(1)\lambda}{}_{\mu\lambda}
    &=\frac12\eta^{\lambda\sigma}
      \left(h_{\sigma\mu,\lambda}
            +h_{\sigma\lambda,\mu}
            -h_{\mu\lambda,\sigma}\right)\\
    &=\frac12\left(\partial^\lambda h_{\lambda\mu}
                  +\partial_\mu h
                  -\partial^\sigma h_{\mu\sigma}\right)\\
    &=\frac12\partial_\mu h.
\end{align}
The other derivative is
\begin{align}
    \partial_\lambda\Gamma^{(1)\lambda}{}_{\mu\nu}
    &=\frac12\eta^{\lambda\sigma}
      \left(h_{\sigma\mu,\nu\lambda}
           +h_{\sigma\nu,\mu\lambda}
           -h_{\mu\nu,\sigma\lambda}\right)\\
    &=\frac12\left(
        \partial_\nu\partial^\lambda h_{\lambda\mu}
       +\partial_\mu\partial^\lambda h_{\lambda\nu}
       -\Box h_{\mu\nu}\right).
\end{align}
Consequently,
\begin{equation}
    \boxed{
    R^{(1)}_{\mu\nu}
       =\frac12\left(
          \Box h_{\mu\nu}
          +\partial_\mu\partial_\nu h
          -\partial_\mu\partial^\lambda h_{\lambda\nu}
          -\partial_\nu\partial^\lambda h_{\lambda\mu}
       \right).}
    \label{eq:gw-linear-ricci}
\end{equation}
Notice the overall sign: with our definition of the Riemann tensor, the
coefficient of $\Box h_{\mu\nu}$ is \emph{positive}.  This sign must be
used consistently with the Einstein equation
$G_{\mu\nu}=-8\pi G T_{\mu\nu}$.

The Ricci scalar to first order follows by contraction:
\begin{align}
    R^{(1)}
    &=\eta^{\mu\nu}R^{(1)}_{\mu\nu}\\
    &=\frac12\left(
         \Box h+\Box h
         -2\partial_\mu\partial_\nu h^{\mu\nu}\right)\\
    &=\Box h-\partial_\mu\partial_\nu h^{\mu\nu}.
\end{align}

\subsection{Infinitesimal coordinate transformations and gauge freedom}
\label{subsec:gw-coordinate-gauge}

Consider an infinitesimal change of coordinates,
\begin{equation}
    x'^\mu=x^\mu+\xi^\mu(x),
    \qquad \xi^\mu=O(h).
\end{equation}
The metric is a tensor, so
\begin{equation}
    g'_{\mu\nu}(x')
    =\frac{\partial x^\alpha}{\partial x'^\mu}
     \frac{\partial x^\beta}{\partial x'^\nu}
     g_{\alpha\beta}(x).
\end{equation}
To first order in $\xi^\mu$,
\begin{equation}
    \frac{\partial x^\alpha}{\partial x'^\mu}
       =\delta^\alpha{}_\mu-\partial_\mu\xi^\alpha
          +O(\xi^2).
\end{equation}
Inserting $g_{\alpha\beta}=\eta_{\alpha\beta}+h_{\alpha\beta}$
and dropping products of first-order quantities gives
\begin{align}
    g'_{\mu\nu}(x')
    &=\left(\delta^\alpha{}_\mu-\partial_\mu\xi^\alpha\right)
      \left(\delta^\beta{}_\nu-\partial_\nu\xi^\beta\right)
      \left(\eta_{\alpha\beta}+h_{\alpha\beta}\right)+O(h^2)\\
    &=\eta_{\mu\nu}+h_{\mu\nu}
       -\eta_{\alpha\nu}\partial_\mu\xi^\alpha
       -\eta_{\mu\beta}\partial_\nu\xi^\beta+O(h^2).
\end{align}
Thus the metric perturbation transforms as
\begin{equation}
    \boxed{
    h'_{\mu\nu}
      =h_{\mu\nu}-\partial_\mu\xi_\nu
                    -\partial_\nu\xi_\mu+O(h^2).}
    \label{eq:gw-gauge-transformation}
\end{equation}
Here we have suppressed the distinction between the arguments $x$ and
$x'$ in expressions already accurate only to first order.  The
corresponding transformation written as $x'^\mu=x^\mu-\xi^\mu$ has the
opposite sign.  This is the coordinate freedom of the weak-field
theory, not an additional physical gravitational disturbance.

Define the trace-reversed perturbation
\begin{equation}
    \bar h_{\mu\nu}
        \equiv h_{\mu\nu}-\frac12\eta_{\mu\nu}h.
\end{equation}
Since $\eta^{\mu\nu}\eta_{\mu\nu}=4$,
\begin{equation}
    \bar h\equiv\eta^{\mu\nu}\bar h_{\mu\nu}
        =h-\frac12(4)h=-h,
    \qquad
    h_{\mu\nu}=\bar h_{\mu\nu}-\frac12\eta_{\mu\nu}\bar h.
\end{equation}
Taking the trace of Eq.~\eqref{eq:gw-gauge-transformation} gives
\begin{equation}
    h'=h-2\partial_\alpha\xi^\alpha,
\end{equation}
so that
\begin{equation}
    \bar h'_{\mu\nu}
      =\bar h_{\mu\nu}-\partial_\mu\xi_\nu
         -\partial_\nu\xi_\mu
         +\eta_{\mu\nu}\partial_\alpha\xi^\alpha.
\end{equation}

Introduce the combination
\begin{equation}
    C_\nu\equiv\partial^\mu\bar h_{\mu\nu}
        =\partial^\mu h_{\mu\nu}-\frac12\partial_\nu h.
\end{equation}
Using the preceding transformation law,
\begin{align}
    C'_\nu
    &=C_\nu-\Box\xi_\nu
      -\partial_\nu(\partial_\mu\xi^\mu)
      +\partial_\nu(\partial_\alpha\xi^\alpha)\\
    &=C_\nu-\Box\xi_\nu.
\end{align}
We may therefore choose the four functions $\xi_\nu$ to satisfy
\begin{equation}
    \Box\xi_\nu=C_\nu,
\end{equation}
which imposes the \emph{harmonic} (or Lorenz) gauge condition
\begin{equation}
    \boxed{\partial^\mu\bar h_{\mu\nu}=0,}
    \qquad\text{equivalently}\qquad
    \partial^\mu h_{\mu\nu}=\frac12\partial_\nu h.
    \label{eq:gw-harmonic-gauge}
\end{equation}
There remains a residual coordinate freedom: a further transformation
preserves this condition whenever
\begin{equation}
    \boxed{\Box\xi_\mu=0.}
    \label{eq:gw-residual-gauge}
\end{equation}

In terms of $C_\mu$, Eq.~\eqref{eq:gw-linear-ricci} can be rewritten
as
\begin{equation}
    R^{(1)}_{\mu\nu}
      =\frac12\Box h_{\mu\nu}
       -\frac12\left(\partial_\mu C_\nu+\partial_\nu C_\mu\right).
\end{equation}
Thus in harmonic gauge,
\begin{equation}
    \boxed{R^{(1)}_{\mu\nu}=\frac12\Box h_{\mu\nu}.}
\end{equation}
Similarly, using
$R^{(1)}=\frac12\Box h$ in this gauge, the linearized Einstein tensor
is
\begin{align}
    G^{(1)}_{\mu\nu}
    &=R^{(1)}_{\mu\nu}-\frac12\eta_{\mu\nu}R^{(1)}\\
    &=\frac12\Box h_{\mu\nu}-\frac14\eta_{\mu\nu}\Box h\\
    &=\frac12\Box\bar h_{\mu\nu}.
\end{align}
Inserting this into the Einstein equations gives
\begin{equation}
    \boxed{\Box\bar h_{\mu\nu}=-16\pi G\,T_{\mu\nu}}
    \qquad\text{(linear order, harmonic gauge).}
    \label{eq:gw-linear-field-equation}
\end{equation}
In vacuum $T_{\mu\nu}=0$, and hence
\begin{equation}
    \boxed{\Box\bar h_{\mu\nu}=0.}
    \label{eq:gw-vacuum-wave-equation}
\end{equation}
This is the flat-spacetime wave equation.

\subsection{Plane waves and their degrees of freedom}
\label{subsec:gw-polarization-count}

Consider a real plane-wave solution, expressed using a complex
polarization tensor $e_{\mu\nu}$:
\begin{equation}
    h_{\mu\nu}(x)
      =e_{\mu\nu}e^{ik_\alpha x^\alpha}
       +e_{\mu\nu}^{*}e^{-ik_\alpha x^\alpha},
    \qquad e_{\mu\nu}=e_{\nu\mu}.
    \label{eq:gw-plane-wave}
\end{equation}
Substitution into the vacuum equation gives
\begin{align}
    0=\Box\bar h_{\mu\nu}
      &=\eta^{\alpha\beta}\partial_\alpha\partial_\beta
          \bar h_{\mu\nu}\\
      &=-k_\alpha k^\alpha\bar h_{\mu\nu},
\end{align}
so for a nonzero wave amplitude,
\begin{equation}
    \boxed{k_\alpha k^\alpha=0.}
\end{equation}
The wave four-vector is therefore null.  With signature $(-,+,+,+)$,
\begin{equation}
    -\omega^2+\delta^{ij}k_i k_j=0,
    \qquad \omega=|\mathbf{k}|,
\end{equation}
so gravitational waves propagate at the speed of light.

The harmonic gauge condition also restricts the polarization:
\begin{align}
    0=\partial^\mu\bar h_{\mu\nu}
      &\ \Longrightarrow\ k^\mu\bar e_{\mu\nu}=0\\
      &\ \Longrightarrow\
      \boxed{k^\mu e_{\mu\nu}=\frac12 k_\nu e},
      \qquad e\equiv\eta^{\mu\nu}e_{\mu\nu}.
\end{align}
A symmetric rank-two tensor has ten independent components.  The four
harmonic-gauge conditions reduce these to six.  The residual solutions
of Eq.~\eqref{eq:gw-residual-gauge} provide four further independent
gauge choices, leaving
\begin{equation}
    \boxed{10-4-4=2\ \text{physical polarizations}.}
\end{equation}
We now exhibit these two degrees of freedom explicitly.

\subsection{Transverse--traceless (TT) gauge}
\label{subsec:gw-tt-gauge}

Choose a wave traveling in the positive $z$ direction.  Its null wave
vector and covector are
\begin{equation}
    k^\mu=(\omega,0,0,\omega),
    \qquad k_\mu=(-\omega,0,0,\omega).
\end{equation}
The four harmonic-gauge relations become
\begin{align}
    e_{00}+e_{03}&=-\frac12 e,\\
    e_{01}+e_{31}&=0,\\
    e_{02}+e_{32}&=0,\\
    e_{03}+e_{33}&=\frac12 e.
\end{align}

The residual coordinate transformation can be chosen as another plane
wave,
\begin{equation}
    \xi_\mu(x)
       =a_\mu e^{ik_\alpha x^\alpha}
        +a_\mu^{*}e^{-ik_\alpha x^\alpha}.
\end{equation}
Because $k_\mu k^\mu=0$, it obeys $\Box\xi_\mu=0$ automatically.
Equation~\eqref{eq:gw-gauge-transformation} gives
\begin{equation}
    e'_{\mu\nu}
      =e_{\mu\nu}-i(k_\mu a_\nu+k_\nu a_\mu).
\end{equation}
In particular,
\begin{align}
    e'_{00}&=e_{00}+2i\omega a_0,\\
    e'_{01}&=e_{01}+i\omega a_1,\\
    e'_{02}&=e_{02}+i\omega a_2,\\
    e'_{03}&=e_{03}+i\omega a_3-i\omega a_0.
\end{align}
The specific choice
\begin{equation}
    a_0=\frac{i e_{00}}{2\omega},
    \qquad a_1=\frac{i e_{01}}{\omega},
    \qquad a_2=\frac{i e_{02}}{\omega},
    \qquad a_3=a_0+\frac{i e_{03}}{\omega}
\end{equation}
sets all four components $e'_{0\mu}$ to zero.  We drop primes from
now on.  The harmonic conditions, still valid after this residual
gauge transformation, then imply the remaining restrictions:
\begin{itemize}
    \item With $\nu=0$, the condition $k^\mu\bar e_{\mu0}=0$ and
          $e_{0\mu}=0$ give $e=0$.
    \item With $\nu=1,2$, the conditions $k^\mu e_{\mu i}=0$ give
          $e_{31}=e_{32}=0$.
    \item With $\nu=3$, the condition $k^\mu e_{\mu3}=0$ gives
          $e_{33}=0$.
    \item Finally, $e=0$ together with $e_{00}=e_{33}=0$ gives
          $e_{11}+e_{22}=0$.
\end{itemize}
Thus the only nonvanishing independent components are
$e_{11}=-e_{22}$ and $e_{12}=e_{21}$.  The polarization tensor takes
the form
\begin{equation}
    \boxed{
    e_{\mu\nu}^{\mathrm{TT}}
      =\begin{pmatrix}
           0&0&0&0\\
           0&e_+&e_\times&0\\
           0&e_\times&-e_+&0\\
           0&0&0&0
        \end{pmatrix}.}
    \label{eq:gw-tt-matrix}
\end{equation}
The TT conditions may be summarized as
\begin{equation}
    h_{0\mu}^{\mathrm{TT}}=0,
    \qquad \partial^i h_{ij}^{\mathrm{TT}}=0,
    \qquad \delta^{ij}h_{ij}^{\mathrm{TT}}=0.
\end{equation}
The name \emph{transverse--traceless} refers to the last two
conditions.  For a general propagation direction, the spatial
tensor is transverse to that direction rather than necessarily to the
$z$ axis.

Defining the two real waveforms as
\begin{equation}
    h_+(x)=e_+e^{ik_\alpha x^\alpha}
             +e_+^*e^{-ik_\alpha x^\alpha},
    \qquad
    h_\times(x)=e_\times e^{ik_\alpha x^\alpha}
             +e_\times^*e^{-ik_\alpha x^\alpha},
\end{equation}
the spatial perturbation can be written
\begin{equation}
    h_{ij}^{\mathrm{TT}}
      =\begin{pmatrix}
          h_+ & h_\times & 0\\
          h_\times & -h_+ & 0\\
          0&0&0
        \end{pmatrix}.
\end{equation}
The $+$ and $\times$ patterns describe the two independent ways a
wave can stretch and compress distances perpendicular to its direction
of travel.  A rotation by $45^\circ$ about the direction of propagation
interchanges these patterns up to signs.

\subsection{Stress--energy carried by gravitational waves}
\label{subsec:gw-stress-energy}

At first order, a gravitational wave in vacuum obeys
$G^{(1)}_{\mu\nu}=0$ and does not appear as an ordinary matter source.
Nevertheless, waves transport energy and momentum, which first enter
the gravitational field equations at \emph{quadratic} order in the
perturbation. 

To keep track of orders, write the metric schematically as
\begin{equation}
    g_{\mu\nu}
      =\eta_{\mu\nu}+h_{\mu\nu}+H_{\mu\nu}+\cdots,
    \qquad h_{\mu\nu}=O(\epsilon),\quad
           H_{\mu\nu}=O(\epsilon^2).
\end{equation}
The first-order wave $h_{\mu\nu}$ solves the vacuum equation; the
slowly varying $H_{\mu\nu}$ describes the response to the wave's
averaged quadratic stress--energy.  Expanding the Einstein tensor,
\begin{equation}
    G_{\mu\nu}
      =G^{(1)}_{\mu\nu}[h]
       +G^{(1)}_{\mu\nu}[H]
       +G^{(2)}_{\mu\nu}[h,h]+O(\epsilon^3),
\end{equation}
and using $G^{(1)}_{\mu\nu}[h]=0$, the vacuum equation at quadratic order
becomes
\begin{equation}
    G^{(1)}_{\mu\nu}[H]
      =-G^{(2)}_{\mu\nu}[h,h].
\end{equation}
Average over many wavelengths, but over scales small compared with any
background curvature scale or variation scale of the wave envelope.
The right-hand side then acts as an effective source.  Since our
Einstein equation has the sign
$G_{\mu\nu}=-8\pi G T_{\mu\nu}$, we define
\begin{equation}
    \boxed{
    t_{\mu\nu}^{\mathrm{GW}}
      \equiv\frac{1}{8\pi G}
        \left\langle G^{(2)}_{\mu\nu}[h,h]\right\rangle.}
    \label{eq:gw-effective-stress-definition}
\end{equation}
The averaged effective source is independent of residual short-wave
gauge changes under the usual short-wavelength averaging assumptions;
unlike a matter stress tensor, a gravitational-wave energy density is
not uniquely localizable before averaging.

We can compute $t_{\mu\nu}^{\mathrm{GW}}$ explicitly.  First expand
the inverse metric and connection:
\begin{align}
    g^{\mu\nu}
       &=\eta^{\mu\nu}-h^{\mu\nu}+O(h^2),\\
    \Gamma^\lambda{}_{\mu\nu}
       &=\Gamma^{(1)\lambda}{}_{\mu\nu}
         +\Gamma^{(2)\lambda}{}_{\mu\nu}+O(h^3),\\
    \Gamma^{(2)\lambda}{}_{\mu\nu}
       &=-\frac12h^{\lambda\sigma}
          \left(h_{\sigma\mu,\nu}
                +h_{\sigma\nu,\mu}
                -h_{\mu\nu,\sigma}\right).
\end{align}
The Ricci tensor through quadratic order is
\begin{align}
    R^{(2)}_{\mu\nu}
       ={}&\partial_\nu\Gamma^{(2)\lambda}{}_{\mu\lambda}
          -\partial_\lambda\Gamma^{(2)\lambda}{}_{\mu\nu}
          +\Gamma^{(1)\lambda}{}_{\nu\sigma}
                            \Gamma^{(1)\sigma}{}_{\mu\lambda}
          -\Gamma^{(1)\lambda}{}_{\lambda\sigma}
                            \Gamma^{(1)\sigma}{}_{\mu\nu}.
    \label{eq:gw-quadratic-ricci}
\end{align}
The first two terms are total derivatives.  Their wavelength averages
vanish for a periodic wave, or are negligible for a slowly varying
wave packet.  In TT gauge, the contracted first-order connection is
\begin{equation}
    \Gamma^{(1)\lambda}{}_{\lambda\sigma}
       =\frac12\partial_\sigma h=0.
\end{equation}
It follows that
\begin{equation}
    \left\langle R^{(2)}_{\mu\nu}\right\rangle
       =\left\langle
          \Gamma^{(1)\lambda}{}_{\nu\sigma}
          \Gamma^{(1)\sigma}{}_{\mu\lambda}
         \right\rangle.
\end{equation}

For the plane wave of Eq.~\eqref{eq:gw-plane-wave}, the connection is
\begin{align}
    \Gamma^{(1)\lambda}{}_{\nu\sigma}
    ={}&\frac{i}{2}
       \left(k_\nu e^\lambda{}_{\sigma}
             +k_\sigma e^\lambda{}_{\nu}
             -k^\lambda e_{\nu\sigma}\right)e^{ik_\alpha x^\alpha}
       +\text{complex conjugate},
\end{align}
where the phrase ``complex conjugate'' includes the complex conjugate
of the factor $i$, so that the full connection is real.  When two such
connections are multiplied, averaging removes terms proportional to
$e^{2ik_\alpha x^\alpha}$ and $e^{-2ik_\alpha x^\alpha}$.
The remaining products simplify using
\begin{equation}
    k^\mu e_{\mu\nu}=0,\qquad e=0,\qquad k^\mu k_\mu=0
    \qquad\text{(TT gauge)},
\end{equation}
which eliminate all contractions containing
$k^\alpha e_{\alpha\beta}$ or $k^\alpha k_\alpha$.  The surviving
term is
\begin{equation}
    \left\langle R^{(2)}_{\mu\nu}\right\rangle
      =\frac12 k_\mu k_\nu
         e_{\alpha\beta}e^{*\alpha\beta}
      =\frac14\left\langle
          \partial_\mu h_{\alpha\beta}^{\mathrm{TT}}
          \partial_\nu h_{\mathrm{TT}}^{\alpha\beta}
        \right\rangle.
    \label{eq:gw-ricci-averaged}
\end{equation}
The second equality follows by differentiating the two terms in
Eq.~\eqref{eq:gw-plane-wave} and averaging their product:
\begin{equation}
    \left\langle
       \partial_\mu h_{\alpha\beta}^{\mathrm{TT}}
       \partial_\nu h_{\mathrm{TT}}^{\alpha\beta}
     \right\rangle
       =2k_\mu k_\nu
          e_{\alpha\beta}e^{*\alpha\beta}.
\end{equation}
Because $k^\mu k_\mu=0$, the averaged Ricci tensor has zero trace.
Also $R^{(1)}_{\mu\nu}=0$ for the first-order vacuum wave, so the
quadratic Einstein tensor reduces, after averaging, to the quadratic
Ricci tensor.  Substituting into
Eq.~\eqref{eq:gw-effective-stress-definition} yields
\begin{equation}
    \boxed{
    t_{\mu\nu}^{\mathrm{GW}}
      =\frac{1}{32\pi G}\left\langle
          \partial_\mu h_{ij}^{\mathrm{TT}}
          \partial_\nu h_{ij}^{\mathrm{TT}}
        \right\rangle.}
    \label{eq:gw-isaacson-stress}
\end{equation}
This is the gravitational-wave stress--energy tensor in the
short-wavelength, weak-field approximation.  Spatial indices are
contracted with $\delta_{ij}$.

For the complex plane wave, Eq.~\eqref{eq:gw-isaacson-stress} is
\begin{equation}
    t_{\mu\nu}^{\mathrm{GW}}
      =\frac{k_\mu k_\nu}{16\pi G}
         e_{ij}e_{ij}^*.
\end{equation}
The TT polarization matrix in Eq.~\eqref{eq:gw-tt-matrix} has
\begin{align}
    e_{ij}e_{ij}^*
       &=|e_{11}|^2+|e_{22}|^2
         +|e_{12}|^2+|e_{21}|^2\\
       &=2\left(|e_+|^2+|e_\times|^2\right),
\end{align}
where $e_{11}=-e_{22}=e_+$ and $e_{12}=e_{21}=e_\times$.
Therefore
\begin{equation}
    \boxed{
    t_{\mu\nu}^{\mathrm{GW}}
      =\frac{k_\mu k_\nu}{8\pi G}
         \left(|e_+|^2+|e_\times|^2\right).}
    \label{eq:gw-energy-plus-cross}
\end{equation}
The energy density $t_{00}^{\mathrm{GW}}$ is positive, as it must be.
For propagation in the positive $z$ direction, the energy flux is
$t^{03}_{\mathrm{GW}}=t^{00}_{\mathrm{GW}}>0$.

It is sometimes convenient to work instead with the two circular
(helicity) amplitudes,
\begin{equation}
    e_{\mathrm R}\equiv e_++i e_\times,
    \qquad
    e_{\mathrm L}\equiv e_+-i e_\times.
\end{equation}
Expanding their magnitudes shows explicitly that
\begin{align}
    |e_{\mathrm R}|^2+|e_{\mathrm L}|^2
    &=|e_++i e_\times|^2+|e_+-i e_\times|^2\\
    &=2\left(|e_+|^2+|e_\times|^2\right).
\end{align}
Consequently,
\begin{equation}
    \boxed{
    t_{\mu\nu}^{\mathrm{GW}}
      =\frac{k_\mu k_\nu}{16\pi G}
         \left(|e_{\mathrm R}|^2+|e_{\mathrm L}|^2\right).}
\end{equation}

\chapter{Spherical Symmetry and the Schwarzschild Solution}
\label{chap:lecture17}

\section{Spherical Symmetry}

Suppose we want to determine the metric for the spacetime surrounding a
star, planet, or other spherically symmetric body.  The matter occupies a
finite region, while the spacetime outside the body is vacuum.

\begin{center}
\begin{tikzpicture}[scale=1.0,>=Latex]
    \fill[pattern=north east lines] (0,0) circle (1.05);
    \draw[thick] (0,0) circle (1.05);
    \node at (0,-1.42) {matter};

    \draw[->,thick] (1.6,0.8) -- (3.3,1.55);
    \node[right] at (3.3,1.55) {vacuum: $T_{\mu\nu}=0$};

    \draw[->,thick] (-0.1,0.1) -- (0.72,0.72);
    \node[above left] at (0.25,0.45) {$r$};
\end{tikzpicture}
\end{center}

Outside the body the Einstein field equations reduce to the vacuum equations,
\begin{equation}
    T_{\mu\nu}=0
    \qquad\Longrightarrow\qquad
    R_{\mu\nu}=0.
\end{equation}

The problem is therefore different from the weak-field gravitational-wave
problem.  We will not assume that the metric differs only slightly from the
Minkowski metric.  Instead, we impose spherical symmetry and solve the vacuum
field equations exactly.

We take a static, spherically symmetric metric of the form
\begin{equation}
    \boxed{
    g_{\mu\nu}\,\dd x^\mu\dd x^\nu
    =-\dd s^2
    =
    -B(r)\,\dd t^2
    +A(r)\,\dd r^2
    +r^2\dd\Omega^2
    },
    \label{eq:ss-ansatz}
\end{equation}
where
\begin{equation}
    \dd\Omega^2
    \equiv
    \dd\theta^2+\sin^2\theta\,\dd\phi^2.
\end{equation}
Thus, in coordinates $(t,r,\theta,\phi)$,
\begin{equation}
    g_{\mu\nu}
    =
    \begin{pmatrix}
        -B(r) & 0 & 0 & 0\\
        0 & A(r) & 0 & 0\\
        0 & 0 & r^2 & 0\\
        0 & 0 & 0 & r^2\sin^2\theta
    \end{pmatrix}.
\end{equation}
The inverse metric is
\begin{equation}
    g^{\mu\nu}
    =
    \begin{pmatrix}
        -B^{-1}(r) & 0 & 0 & 0\\
        0 & A^{-1}(r) & 0 & 0\\
        0 & 0 & r^{-2} & 0\\
        0 & 0 & 0 & (r^2\sin^2\theta)^{-1}
    \end{pmatrix}.
\end{equation}

The coordinate $r$ has already been chosen in a particular way: the area of a
two-sphere at fixed $t$ and $r$ is
\begin{equation}
    \mathcal A=4\pi r^2.
    \label{eq:areal-area}
\end{equation}
We will return to the geometrical meaning of this choice below.

\section{Curvature of the Spherically Symmetric Metric}

For reference, some of the nonzero connection coefficients are
\begin{align}
    \Gamma^t{}_{tr}
    &=\Gamma^t{}_{rt}=\frac{B'}{2B},
    &
    \Gamma^r{}_{tt}
    &=\frac{B'}{2A},
    &
    \Gamma^r{}_{rr}
    &=\frac{A'}{2A},
    \\
    \Gamma^r{}_{\theta\theta}
    &=-\frac{r}{A},
    &
    \Gamma^r{}_{\phi\phi}
    &=-\frac{r\sin^2\theta}{A},
    &
    \Gamma^\theta{}_{r\theta}
    &=\Gamma^\phi{}_{r\phi}=\frac1r,
    \\
    \Gamma^\theta{}_{\phi\phi}
    &=-\sin\theta\cos\theta,
    &
    \Gamma^\phi{}_{\theta\phi}
    &=\cot\theta.
\end{align}
Here and below a prime denotes differentiation with respect to $r$.

Using these in the definition of the curvature tensor, the nonzero diagonal
components of the Ricci tensor are
\begin{align}
    R_{rr}
    &=
    \frac{B''}{2B}
    -\frac14\frac{B'}{B}
    \left(
        \frac{A'}{A}+\frac{B'}{B}
    \right)
    -\frac1r\frac{A'}{A},
    \label{eq:Rrr}
    \\
    R_{tt}
    &=
    -\frac{B''}{2A}
    +\frac14\frac{B'}{A}
    \left(
        \frac{A'}{A}+\frac{B'}{B}
    \right)
    -\frac1r\frac{B'}{A},
    \label{eq:Rtt}
    \\
    R_{\theta\theta}
    &=
    -1
    +\frac{r}{2A}
    \left(
        \frac{B'}{B}-\frac{A'}{A}
    \right)
    +\frac1A,
    \label{eq:Rthetatheta}
    \\
    R_{\phi\phi}
    &=\sin^2\theta\,R_{\theta\theta}.
    \label{eq:Rphiphi}
\end{align}
All off-diagonal components vanish.

Outside the spherical body the field equations are simply
\begin{equation}
    R_{rr}=R_{tt}=R_{\theta\theta}=R_{\phi\phi}=0.
\end{equation}

\section{Solving the Vacuum Equations}

We first combine the $rr$ and $tt$ equations in a way that eliminates the
second derivative $B''$.  Divide Eq.~\eqref{eq:Rrr} by $A$ and
Eq.~\eqref{eq:Rtt} by $B$ and add.  The $B''$ terms cancel:
\begin{align}
    \frac{R_{rr}}{A}+\frac{R_{tt}}{B}
    &=
    \frac1A\left[
        \frac{B''}{2B}
        -\frac14\frac{B'}{B}
        \left(\frac{A'}A+\frac{B'}B\right)
        -\frac1r\frac{A'}A
    \right]
    \nonumber\\
    &\quad
    +\frac1B\left[
        -\frac{B''}{2A}
        +\frac14\frac{B'}A
        \left(\frac{A'}A+\frac{B'}B\right)
        -\frac1r\frac{B'}A
    \right]
    \\
    &=-\frac{1}{rA}
    \left(
        \frac{A'}A+\frac{B'}B
    \right).
    \label{eq:Rsum}
\end{align}
In vacuum the left-hand side vanishes, so
\begin{equation}
    \frac{A'}A+\frac{B'}B=0.
\end{equation}
But
\begin{equation}
    \frac{A'}A+\frac{B'}B
    =\frac{\dd}{\dd r}\ln A+\frac{\dd}{\dd r}\ln B
    =\frac{\dd}{\dd r}\ln(AB),
\end{equation}
therefore
\begin{equation}
    \frac{\dd}{\dd r}\ln(AB)=0
    \qquad\Longrightarrow\qquad
    AB=C_0,
    \label{eq:ABconst}
\end{equation}
where $C_0$ is a constant.

For a localized spherical body, the spacetime must approach Minkowski spacetime far
from the source.  Thus
\begin{equation}
    \lim_{r\to\infty}A(r)=1,
    \qquad
    \lim_{r\to\infty}B(r)=1.
\end{equation}
Applying these limits to Eq.~\eqref{eq:ABconst} gives
\begin{equation}
    C_0=1,
\end{equation}
and hence
\begin{equation}
    \boxed{A(r)B(r)=1},
    \qquad
    A(r)=\frac1{B(r)}.
    \label{eq:Aequals1overB}
\end{equation}

The metric now takes the simpler form
\begin{equation}
    g_{\mu\nu}\,\dd x^\mu\dd x^\nu
    =-\dd s^2
    =-B(r)\,\dd t^2
    +\frac{\dd r^2}{B(r)}
    +r^2\dd\Omega^2.
    \label{eq:metric-B}
\end{equation}

It is useful to substitute $A=1/B$ back into all three independent Ricci
components.  Since
\begin{equation}
    \frac{A'}A=-\frac{B'}B,
\end{equation}
the combination in parentheses in Eqs.~\eqref{eq:Rrr} and
\eqref{eq:Rtt} vanishes.  We obtain
\begin{align}
    R_{rr}
    &=\frac{B''}{2B}+\frac{B'}{rB},
    \label{eq:Rrr-B}
    \\
    R_{tt}
    &=-B\left(\frac12B''+\frac{B'}r\right),
    \label{eq:Rtt-B}
    \\
    R_{\theta\theta}
    &=rB'(r)+B(r)-1
    =\frac{\dd}{\dd r}[rB(r)]-1.
    \label{eq:Rtheta-B}
\end{align}

The angular equation is now immediately integrable.  Setting
$R_{\theta\theta}=0$ gives
\begin{equation}
    \frac{\dd}{\dd r}[rB(r)]-1=0,
\end{equation}
or
\begin{equation}
    \frac{\dd}{\dd r}[rB(r)]=1.
\end{equation}
Integrating once,
\begin{equation}
    rB(r)=r+C,
\end{equation}
where $C$ is an integration constant.  Therefore
\begin{equation}
    \boxed{B(r)=1+\frac{C}{r}.}
    \label{eq:B-C}
\end{equation}

This solution also satisfies the remaining vacuum equations.  Indeed,
\begin{equation}
    B'=-\frac{C}{r^2},
    \qquad
    B''=\frac{2C}{r^3},
\end{equation}
so that
\begin{equation}
    \frac12B''+\frac{B'}r
    =\frac{C}{r^3}-\frac{C}{r^3}=0.
\end{equation}
Equations~\eqref{eq:Rrr-B} and \eqref{eq:Rtt-B} therefore vanish as well.

At this stage the vacuum equations have determined the metric up to the
single constant $C$:
\begin{equation}
    g_{\mu\nu}\,\dd x^\mu\dd x^\nu
    =-\dd s^2
    =-
    \left(1+\frac{C}{r}\right)\dd t^2
    +\frac{\dd r^2}{1+C/r}
    +r^2\dd\Omega^2.
    \label{eq:metric-C}
\end{equation}

\section{Fixing the Integration Constant: The Weak-Field Limit}

To determine the physical meaning of $C$, go very far from the gravitating
body, where
\begin{equation}
    \left|\frac{C}{r}\right|\ll1.
\end{equation}
Then
\begin{equation}
    B(r)=1+\frac{C}{r},
\end{equation}
and, to first order in $C/r$,
\begin{equation}
    \frac1{B(r)}
    =\left(1+\frac{C}{r}\right)^{-1}
    \simeq1-\frac{C}{r}.
\end{equation}
Thus Eq.~\eqref{eq:metric-C} becomes
\begin{equation}
    g_{\mu\nu}\,\dd x^\mu\dd x^\nu
    =-\dd s^2
    \simeq
    -\left(1+\frac{C}{r}\right)\dd t^2
    +\left(1-\frac{C}{r}\right)\dd r^2
    +r^2\dd\Omega^2.
    \label{eq:weak-C}
\end{equation}

The general weak-field metric may be written
\begin{equation}
    g_{\mu\nu}\,\dd x^\mu\dd x^\nu
    =-\dd s^2
    \simeq
    -(1+2\Phi)\,\dd t^2
    +(1-2\Phi)\,\delta_{ij}\dd x^i\dd x^j,
\end{equation}
where the Newtonian potential of a point mass $M$ is
\begin{equation}
    \Phi(r)=-\frac{GM}{r}.
\end{equation}
Comparing the time-time terms gives
\begin{equation}
    \frac{C}{r}=2\Phi=-\frac{2GM}{r},
\end{equation}
so
\begin{equation}
    \boxed{C=-2GM.}
    \label{eq:Cmass}
\end{equation}

Therefore
\begin{equation}
    B(r)=1-\frac{2GM}{r},
    \qquad
    A(r)=\left(1-\frac{2GM}{r}\right)^{-1}.
    \label{eq:AB-final}
\end{equation}
The weak-field approximation was used only to identify the integration
constant $C$ with the mass $M$.  Once $C$ is fixed, the resulting metric is
an exact vacuum solution, not a weak-field approximation.

\section{The Meaning of the Radial Coordinate}

There is an apparent puzzle if we compare Eq.~\eqref{eq:weak-C}, with
$C=-2GM$, to the weak-field metric written in Cartesian coordinates.  We find
\begin{equation}
    g_{\mu\nu}\,\dd x^\mu\dd x^\nu
    =-\dd s^2
    \simeq
    -\left(1-\frac{2GM}{r}\right)\dd t^2
    +\left(1+\frac{2GM}{r}\right)\dd r^2
    +r^2\dd\Omega^2.
    \label{eq:weak-schwarzschild}
\end{equation}
Why does the factor $(1+2GM/r)$ multiply only the radial term, rather than the
entire spatial line element?

The answer is that this is a matter of coordinate definition.  In
Eq.~\eqref{eq:ss-ansatz}, the coordinate $r$ was chosen so that a sphere of
constant $r$ has area exactly $4\pi r^2$.

\begin{center}
\begin{tikzpicture}[scale=1.05,>=Latex]
    \draw[thick] (0,0) circle (1.65);
    \draw[dashed] (-1.65,0) arc[start angle=180,end angle=360,x radius=1.65,y radius=0.48];
    \draw[thick] (1.65,0) arc[start angle=0,end angle=180,x radius=1.65,y radius=0.48];
    \fill (0,0) circle (1.5pt);
    \draw[->,thick] (0,0) -- (1.05,1.05) node[midway,above left] {$r$};
    \node[right] at (2.05,0.55) {$\mathcal A=4\pi r^2$};
\end{tikzpicture}
\end{center}

Thus $r$ is defined invariantly by
\begin{equation}
    \boxed{
    r\equiv\sqrt{\frac{\mathcal A}{4\pi}}
    }.
    \label{eq:areal-radius}
\end{equation}
It is therefore called the \emph{areal radius}.  It is not, in general, the
proper radial distance.  At fixed $t,\theta,\phi$, the proper radial distance
satisfies
\begin{equation}
    \dd\ell
    =\sqrt{A(r)}\,\dd r
    =\frac{\dd r}{\sqrt{1-2GM/r}},
\end{equation}
which is different from $\dd r$ except asymptotically.

This also explains the apparent mismatch with the weak-field Cartesian form:
the radial coordinate used in Schwarzschild coordinates is fixed by the area
of the symmetry two-spheres.  As $r\to\infty$,
\begin{equation}
    \frac{2GM}{r}\to0,
\end{equation}
so $r$ approaches the usual flat-space radial coordinate.

\section{The Schwarzschild Metric}

Substituting Eq.~\eqref{eq:Cmass} into Eq.~\eqref{eq:metric-C} gives
\begin{theorem}[Schwarzschild metric]
\begin{equation}
    \boxed{
    g_{\mu\nu}\,\dd x^\mu\dd x^\nu
    =-\dd s^2
    =
    -\left(1-\frac{2GM}{r}\right)\dd t^2
    +\frac{\dd r^2}{1-2GM/r}
    +r^2\dd\Omega^2
    }.
    \label{eq:schwarzschild}
\end{equation}
\end{theorem}

This is the exact spherically symmetric vacuum metric exterior to a body of
mass $M$.

The Schwarzschild coordinates become ill-behaved at
\begin{equation}
    r=2GM,
\end{equation}
but the behavior of individual metric components is not by itself enough to
determine whether the spacetime has a physical singularity there.  That
question requires a coordinate-independent analysis.

\section{Birkhoff's Theorem}

The derivation above began with a static spherically symmetric ansatz.  The
result is actually stronger than this assumption suggests.

\begin{theorem}[Birkhoff]
Every spherically symmetric vacuum solution of the Einstein field equations is
locally isometric to a region of the Schwarzschild solution.  In particular,
a spherically symmetric vacuum spacetime is static wherever the Schwarzschild
time coordinate is timelike.
\end{theorem}

Thus staticity need not be imposed as an additional physical assumption on a
spherically symmetric vacuum exterior: it follows from spherical symmetry and
the vacuum Einstein equations.

\chapter{Geodesic Motion in Schwarzschild Spacetime}
\label{chap:lecture18}

\section{The Schwarzschild Metric}

From the spherically symmetric vacuum solution obtained previously,
\begin{equation}
    \boxed{
    g_{\mu\nu}\,\dd x^\mu\dd x^\nu
    =-\dd s^2
    =-
    \left(1-\frac{2GM}{r}\right)\dd t^2
    +\frac{\dd r^2}{1-2GM/r}
    +r^2\dd\Omega^2
    },
\end{equation}
where
\begin{equation}
    \dd\Omega^2
    =\dd\theta^2+\sin^2\theta\,\dd\phi^2.
\end{equation}
It is convenient to define
\begin{equation}
    f(r)\equiv1-\frac{2GM}{r}.
\end{equation}
Then
\begin{equation}
    g_{\mu\nu}\,\dd x^\mu\dd x^\nu
    =-\dd s^2
    =-f(r)\,\dd t^2+f^{-1}(r)\,\dd r^2
    +r^2\dd\theta^2+r^2\sin^2\theta\,\dd\phi^2.
\end{equation}

Birkhoff's theorem tells us that this is the most general spherically symmetric
vacuum spacetime, locally, outside the matter distribution.

\section{Inverse Metric and Connection Coefficients}

In coordinates $(t,r,\theta,\phi)$ the nonzero components of the metric are
\begin{equation}
    g_{tt}=-f,
    \qquad
    g_{rr}=f^{-1},
    \qquad
    g_{\theta\theta}=r^2,
    \qquad
    g_{\phi\phi}=r^2\sin^2\theta.
\end{equation}
Since the metric is diagonal, its inverse is obtained simply by taking the
reciprocal of each diagonal entry:
\begin{equation}
    g^{tt}=-f^{-1},
    \qquad
    g^{rr}=f,
    \qquad
    g^{\theta\theta}=\frac{1}{r^2},
    \qquad
    g^{\phi\phi}=\frac{1}{r^2\sin^2\theta}.
\end{equation}

The Levi--Civita connection is
\begin{equation}
    \Gamma^\rho{}_{\mu\nu}
    =\frac12g^{\rho\sigma}
    \left(
        g_{\sigma\mu,\nu}
        +g_{\sigma\nu,\mu}
        -g_{\mu\nu,\sigma}
    \right).
\end{equation}
Only $r$-derivatives of $g_{tt}$ and $g_{rr}$ are nonzero, while the angular
part also carries the usual $\theta$-dependence of spherical coordinates.
For example,
\begin{align}
    \Gamma^t{}_{tr}
    &=\frac12g^{tt}g_{tt,r}
      =\frac12(-f^{-1})(-f')
      =\frac{f'}{2f}
      =\frac{GM}{r^2}f^{-1},
    \\
    \Gamma^r{}_{tt}
    &=-\frac12g^{rr}g_{tt,r}
      =\frac12 f f'
      =\frac{GM}{r^2}f,
    \\
    \Gamma^r{}_{rr}
    &=\frac12g^{rr}g_{rr,r}
      =\frac12 f\frac{\dd}{\dd r}(f^{-1})
      =-\frac{f'}{2f}
      =-\frac{GM}{r^2}f^{-1},
\end{align}
where
\begin{equation}
    f'(r)=\frac{2GM}{r^2}.
\end{equation}
Similarly,
\begin{align}
    \Gamma^r{}_{\theta\theta}
    &=-\frac12g^{rr}g_{\theta\theta,r}
      =-\frac12f(2r)
      =-rf,
    \\
    \Gamma^r{}_{\phi\phi}
    &=-\frac12g^{rr}g_{\phi\phi,r}
      =-rf\sin^2\theta.
\end{align}

Collecting the nonvanishing independent connection coefficients,
\begin{align}
    \Gamma^t{}_{tr}
    =\Gamma^t{}_{rt}
    &=\frac{GM}{r^2}f^{-1},
    \\
    \Gamma^r{}_{tt}
    &=\frac{GM}{r^2}f,
    \\
    \Gamma^r{}_{rr}
    &=-\frac{GM}{r^2}f^{-1},
    \\
    \Gamma^r{}_{\theta\theta}
    &=-rf,
    \\
    \Gamma^r{}_{\phi\phi}
    &=-rf\sin^2\theta,
    \\
    \Gamma^\theta{}_{r\theta}
    =\Gamma^\theta{}_{\theta r}
    &=\frac1r,
    \\
    \Gamma^\phi{}_{r\phi}
    =\Gamma^\phi{}_{\phi r}
    &=\frac1r,
    \\
    \Gamma^\theta{}_{\phi\phi}
    &=-\sin\theta\cos\theta,
    \\
    \Gamma^\phi{}_{\theta\phi}
    =\Gamma^\phi{}_{\phi\theta}
    &=\frac{\cos\theta}{\sin\theta}=\cot\theta.
\end{align}
The last few angular components are exactly the familiar connection
coefficients of a two-sphere of radius $r$.  Substitution into the curvature
tensor gives
\begin{equation}
    R_{\mu\nu}=0,
\end{equation}
as required for the Schwarzschild vacuum solution.

\section{Radial Equation in Effective-Potential Form}

The radial first integral may be written
\begin{equation}
    \left(\frac{\dd r}{\dd s}\right)^2
    +
    \left(1-\frac{2GM}{r}\right)
    \left(\frac{J^2}{r^2}+m^2\right)
    =E^2.
\end{equation}
For a massive particle we may introduce proper time $s$ through
\begin{equation}
    \dd s=m\,\dd\tau,
\end{equation}
and define energy and angular momentum per unit mass,
\begin{equation}
    \widetilde E\equiv\frac{E}{m},
    \qquad
    \widetilde J\equiv\frac{J}{m}.
\end{equation}
Then
\begin{equation}
    \left(\frac{\dd r}{\dd s}\right)^2
    +
    \left(1-\frac{2GM}{r}\right)
    \left(1+\frac{\widetilde J^2}{r^2}\right)
    =\widetilde E^2.
\end{equation}
This is the starting point for the effective-potential treatment of orbits.
Here, however, we want to see how the conserved quantities arise directly
from the geodesic equations.

\section{Equations of Motion}

For any affine parameter $\tau$, the geodesic equation is
\begin{equation}
    \frac{\dd^2x^\mu}{\dd\tau^2}
    +\Gamma^\mu{}_{\nu\lambda}
    \frac{\dd x^\nu}{\dd\tau}
    \frac{\dd x^\lambda}{\dd\tau}
    =0.
\end{equation}
The affine parameter need not be proper time.  For timelike motion it can be
chosen proportional to $s$; for null geodesics proper time vanishes and one
must use an affine parameter instead.

We now write the equation explicitly for each coordinate.

\subsection*{Time coordinate}

For $\mu=t$, only $\Gamma^t{}_{tr}=\Gamma^t{}_{rt}$ contributes:
\begin{align}
    0
    &=\frac{\dd^2t}{\dd\tau^2}
      +\Gamma^t{}_{tr}\frac{\dd t}{\dd\tau}\frac{\dd r}{\dd\tau}
      +\Gamma^t{}_{rt}\frac{\dd r}{\dd\tau}\frac{\dd t}{\dd\tau}
    \\
    &=\frac{\dd^2t}{\dd\tau^2}
      +2\Gamma^t{}_{tr}\frac{\dd r}{\dd\tau}\frac{\dd t}{\dd\tau}.
\end{align}
Hence
\begin{equation}
    \boxed{
    \frac{\dd^2t}{\dd\tau^2}
    +\frac{2GM}{r^2}f^{-1}
    \frac{\dd r}{\dd\tau}\frac{\dd t}{\dd\tau}=0
    }.
\end{equation}

\subsection*{Radial coordinate}

For $\mu=r$, the contributing terms are $tt$, $rr$, $\theta\theta$, and
$\phi\phi$:
\begin{align}
    0={}&\frac{\dd^2r}{\dd\tau^2}
    +\Gamma^r{}_{tt}\left(\frac{\dd t}{\dd\tau}\right)^2
    +\Gamma^r{}_{rr}\left(\frac{\dd r}{\dd\tau}\right)^2
    \nonumber\\
    &\quad
    +\Gamma^r{}_{\theta\theta}\left(\frac{\dd\theta}{\dd\tau}\right)^2
    +\Gamma^r{}_{\phi\phi}\left(\frac{\dd\phi}{\dd\tau}\right)^2.
\end{align}
Substitution gives
\begin{equation}
    \boxed{
    \begin{aligned}
    0={}&\frac{\dd^2r}{\dd\tau^2}
    +\frac{GM}{r^2}f
    \left(\frac{\dd t}{\dd\tau}\right)^2
    -\frac{GM}{r^2}f^{-1}
    \left(\frac{\dd r}{\dd\tau}\right)^2
    \\
    &\quad
    -rf\left[
        \left(\frac{\dd\theta}{\dd\tau}\right)^2
        +\sin^2\theta
        \left(\frac{\dd\phi}{\dd\tau}\right)^2
    \right].
    \end{aligned}
    }
\end{equation}

\subsection*{Polar angle}

For $\mu=\theta$, the nonzero terms are
$\Gamma^\theta{}_{r\theta}$, $\Gamma^\theta{}_{\theta r}$, and
$\Gamma^\theta{}_{\phi\phi}$:
\begin{align}
    0
    &=\frac{\dd^2\theta}{\dd\tau^2}
      +\Gamma^\theta{}_{r\theta}
       \frac{\dd r}{\dd\tau}\frac{\dd\theta}{\dd\tau}
      +\Gamma^\theta{}_{\theta r}
       \frac{\dd\theta}{\dd\tau}\frac{\dd r}{\dd\tau}
      +\Gamma^\theta{}_{\phi\phi}
       \left(\frac{\dd\phi}{\dd\tau}\right)^2
    \\
    &=\frac{\dd^2\theta}{\dd\tau^2}
      +\frac{2}{r}\frac{\dd r}{\dd\tau}\frac{\dd\theta}{\dd\tau}
      -\sin\theta\cos\theta
       \left(\frac{\dd\phi}{\dd\tau}\right)^2.
\end{align}
Thus
\begin{equation}
    \boxed{
    \frac{\dd^2\theta}{\dd\tau^2}
    +\frac{2}{r}\frac{\dd r}{\dd\tau}\frac{\dd\theta}{\dd\tau}
    -\sin\theta\cos\theta
    \left(\frac{\dd\phi}{\dd\tau}\right)^2=0
    }.
\end{equation}

\subsection*{Azimuthal angle}

Similarly,
\begin{align}
    0
    &=\frac{\dd^2\phi}{\dd\tau^2}
      +\Gamma^\phi{}_{r\phi}
       \frac{\dd r}{\dd\tau}\frac{\dd\phi}{\dd\tau}
      +\Gamma^\phi{}_{\phi r}
       \frac{\dd\phi}{\dd\tau}\frac{\dd r}{\dd\tau}
    \nonumber\\
    &\quad
      +\Gamma^\phi{}_{\theta\phi}
       \frac{\dd\theta}{\dd\tau}\frac{\dd\phi}{\dd\tau}
      +\Gamma^\phi{}_{\phi\theta}
       \frac{\dd\phi}{\dd\tau}\frac{\dd\theta}{\dd\tau},
\end{align}
so
\begin{equation}
    \boxed{
    \frac{\dd^2\phi}{\dd\tau^2}
    +\frac{2}{r}\frac{\dd r}{\dd\tau}\frac{\dd\phi}{\dd\tau}
    +2\cot\theta\frac{\dd\theta}{\dd\tau}\frac{\dd\phi}{\dd\tau}=0
    }.
\end{equation}

These four equations are the relativistic analogue of the equations of motion
for a particle moving in a central force field.

\section{Planar Motion}

The $\theta$ equation is solved by
\begin{equation}
    \theta=\text{constant}=\frac{\pi}{2},
    \qquad
    \frac{\dd\theta}{\dd\tau}=0.
\end{equation}
Indeed, when $\theta=\pi/2$ we have $\cos\theta=0$, so every term in the
$\theta$ equation vanishes.  Thus if the orbit begins in the equatorial
plane with no velocity out of that plane, it remains there.

This is the same geometrical statement familiar from Newtonian central-force
motion: the orbit lies in a plane.  By spherical symmetry we may always rotate
our coordinates so that this orbital plane is the equatorial plane.

Henceforth we set
\begin{equation}
    \theta=\frac{\pi}{2},
    \qquad
    \sin\theta=1,
    \qquad
    \frac{\dd\theta}{\dd\tau}=0.
\end{equation}
The equations reduce to
\begin{align}
    \frac{\dd^2t}{\dd\tau^2}
    +\frac{2GM}{r^2}f^{-1}
    \frac{\dd r}{\dd\tau}\frac{\dd t}{\dd\tau}
    &=0,
    \\
    \frac{\dd^2r}{\dd\tau^2}
    +\frac{GM}{r^2}f
    \left(\frac{\dd t}{\dd\tau}\right)^2
    -\frac{GM}{r^2}f^{-1}
    \left(\frac{\dd r}{\dd\tau}\right)^2
    -rf\left(\frac{\dd\phi}{\dd\tau}\right)^2
    &=0,
    \\
    \frac{\dd^2\phi}{\dd\tau^2}
    +\frac{2}{r}\frac{\dd r}{\dd\tau}\frac{\dd\phi}{\dd\tau}
    &=0.
\end{align}

\section{First Integral of the Time Equation}

Begin with
\begin{equation}
    \frac{\dd^2t}{\dd\tau^2}
    +\frac{2GM}{r^2}f^{-1}
    \frac{\dd r}{\dd\tau}\frac{\dd t}{\dd\tau}=0.
\end{equation}
Assuming $\dd t/\dd\tau\ne0$, divide through by $\dd t/\dd\tau$:
\begin{equation}
    \left(\frac{\dd t}{\dd\tau}\right)^{-1}
    \frac{\dd^2t}{\dd\tau^2}
    +\frac{2GM}{r^2}f^{-1}\frac{\dd r}{\dd\tau}=0.
\end{equation}
The first term is
\begin{equation}
    \left(\frac{\dd t}{\dd\tau}\right)^{-1}
    \frac{\dd^2t}{\dd\tau^2}
    =\frac{\dd}{\dd\tau}
    \ln\left(\frac{\dd t}{\dd\tau}\right).
\end{equation}
For the second term, use
\begin{equation}
    \frac{\dd}{\dd r}\ln f(r)
    =\frac{f'}{f}
    =\frac{2GM}{r^2}f^{-1}.
\end{equation}
Therefore
\begin{align}
    \frac{2GM}{r^2}f^{-1}\frac{\dd r}{\dd\tau}
    &=\frac{\dd}{\dd r}\ln f(r)\frac{\dd r}{\dd\tau}
    \\
    &=\frac{\dd}{\dd\tau}\ln f(r).
\end{align}
The time equation is thus
\begin{equation}
    \frac{\dd}{\dd\tau}
    \left[
        \ln\left(\frac{\dd t}{\dd\tau}\right)+\ln f(r)
    \right]=0,
\end{equation}
or
\begin{equation}
    \frac{\dd}{\dd\tau}
    \ln\left[f(r)\frac{\dd t}{\dd\tau}\right]=0.
\end{equation}
Hence
\begin{equation}
    \boxed{
    A\equiv f(r)\frac{\dd t}{\dd\tau}=\text{constant}
    }.
\end{equation}
Equivalently,
\begin{equation}
    \frac{\dd t}{\dd\tau}=\frac{A}{1-2GM/r}.
\end{equation}
For timelike motion with $\tau=s$, this is
\begin{equation}
    A=f\frac{\dd t}{\dd s}=-u_t,
\end{equation}
so $A$ is the conserved energy per unit rest mass.  A particle at rest at
infinity has $A=1$, which is the normalization relevant to the Newtonian
limit.

\section{First Integral of the Azimuthal Equation}

The azimuthal equation is
\begin{equation}
    \frac{\dd^2\phi}{\dd\tau^2}
    +\frac{2}{r}\frac{\dd r}{\dd\tau}\frac{\dd\phi}{\dd\tau}=0.
\end{equation}
Assuming $\dd\phi/\dd\tau\ne0$, divide by $\dd\phi/\dd\tau$:
\begin{equation}
    \left(\frac{\dd\phi}{\dd\tau}\right)^{-1}
    \frac{\dd^2\phi}{\dd\tau^2}
    +\frac{2}{r}\frac{\dd r}{\dd\tau}=0.
\end{equation}
The two terms are
\begin{equation}
    \left(\frac{\dd\phi}{\dd\tau}\right)^{-1}
    \frac{\dd^2\phi}{\dd\tau^2}
    =\frac{\dd}{\dd\tau}
    \ln\left(\left\vert\frac{\dd\phi}{\dd\tau}\right\vert\right)
\end{equation}
and
\begin{equation}
    \frac{2}{r}\frac{\dd r}{\dd\tau}
    =\frac{\dd}{\dd\tau}\ln(r^2).
\end{equation}
Thus
\begin{equation}
    \frac{\dd}{\dd\tau}
    \left[
        \ln\left(\left\vert\frac{\dd\phi}{\dd\tau}\right\vert\right)+\ln(r^2)
    \right]=0,
\end{equation}
which gives
\begin{equation}
    \boxed{
    J\equiv r^2\frac{\dd\phi}{\dd\tau}=\text{constant}
    }.
\end{equation}
For timelike motion parametrized by proper time,
$J=u_\phi$ is the conserved angular momentum per unit rest mass.

\section{First Integral of the Radial Equation}

The equatorial radial equation is
\begin{equation}
    \frac{\dd^2r}{\dd\tau^2}
    +\frac{GM}{r^2}f
    \left(\frac{\dd t}{\dd\tau}\right)^2
    -\frac{GM}{r^2}f^{-1}
    \left(\frac{\dd r}{\dd\tau}\right)^2
    -rf\left(\frac{\dd\phi}{\dd\tau}\right)^2=0.
\end{equation}
Use the two constants of motion,
\begin{equation}
    \frac{\dd t}{\dd\tau}=\frac{A}{f},
    \qquad
    \frac{\dd\phi}{\dd\tau}=\frac{J}{r^2}.
\end{equation}
Then
\begin{align}
    0
    &=\frac{\dd^2r}{\dd\tau^2}
      +\frac{GM}{r^2}f\left(\frac{A^2}{f^2}\right)
      -\frac{GM}{r^2}f^{-1}
       \left(\frac{\dd r}{\dd\tau}\right)^2
      -rf\left(\frac{J^2}{r^4}\right)
    \\
    &=\frac{\dd^2r}{\dd\tau^2}
      +\frac{GM}{r^2}f^{-1}
       \left[
          A^2-\left(\frac{\dd r}{\dd\tau}\right)^2
       \right]
      -f\frac{J^2}{r^3}.
\end{align}
Thus
\begin{equation}
    \boxed{
    \frac{\dd^2r}{\dd\tau^2}
    +\frac{GM}{r^2}f^{-1}
    \left[
        A^2-\left(\frac{\dd r}{\dd\tau}\right)^2
    \right]
    -f\frac{J^2}{r^3}=0
    }.
\end{equation}

To integrate this equation, multiply by
\begin{equation}
    2f^{-1}\frac{\dd r}{\dd\tau}.
\end{equation}
We obtain
\begin{align}
    0={}&
    2f^{-1}\frac{\dd r}{\dd\tau}\frac{\dd^2r}{\dd\tau^2}
    +\frac{2GM}{r^2}f^{-2}\frac{\dd r}{\dd\tau}
     \left[
        A^2-\left(\frac{\dd r}{\dd\tau}\right)^2
     \right]
    \nonumber\\
    &\qquad
    -\frac{2J^2}{r^3}\frac{\dd r}{\dd\tau}.
\end{align}
Now consider the derivative
\begin{equation}
    \frac{\dd}{\dd\tau}
    \left
    \{
       f^{-1}
       \left[
          \left(\frac{\dd r}{\dd\tau}\right)^2-A^2
       \right]
    \right\}.
\end{equation}
Using the product rule,
\begin{align}
    &=
    f^{-1}\,2\frac{\dd r}{\dd\tau}\frac{\dd^2r}{\dd\tau^2}
    +\frac{\dd f^{-1}}{\dd r}\frac{\dd r}{\dd\tau}
    \left[
       \left(\frac{\dd r}{\dd\tau}\right)^2-A^2
    \right].
\end{align}
Since
\begin{equation}
    \frac{\dd f^{-1}}{\dd r}
    =-f^{-2}f'
    =-\frac{2GM}{r^2}f^{-2},
\end{equation}
this becomes
\begin{align}
    2f^{-1}\frac{\dd r}{\dd\tau}\frac{\dd^2r}{\dd\tau^2}
    +\frac{2GM}{r^2}f^{-2}\frac{\dd r}{\dd\tau}
    \left[
       A^2-\left(\frac{\dd r}{\dd\tau}\right)^2
    \right].
\end{align}
The last term in the radial equation is also a total derivative:
\begin{equation}
    \frac{\dd}{\dd\tau}\left(\frac{J^2}{r^2}\right)
    =-\frac{2J^2}{r^3}\frac{\dd r}{\dd\tau}.
\end{equation}
Therefore the entire radial equation is
\begin{equation}
    \frac{\dd}{\dd\tau}
    \left\{
        f^{-1}
        \left[
            \left(\frac{\dd r}{\dd\tau}\right)^2-A^2
        \right]
        +\frac{J^2}{r^2}
    \right\}=0.
\end{equation}
Hence
\begin{equation}
    \boxed{
    K
    \equiv
    f^{-1}
    \left[
        \left(\frac{\dd r}{\dd\tau}\right)^2-A^2
    \right]
    +\frac{J^2}{r^2}
    =\text{constant}
    }.
\end{equation}

\section{Physical Meaning of the Constants}

The constant $K$ is simply the norm of the tangent vector.  In the equatorial
plane,
\begin{align}
    g_{\mu\nu}
    \frac{\dd x^\mu}{\dd\tau}
    \frac{\dd x^\nu}{\dd\tau}
    &=-f\left(\frac{\dd t}{\dd\tau}\right)^2
      +f^{-1}\left(\frac{\dd r}{\dd\tau}\right)^2
      +r^2\left(\frac{\dd\phi}{\dd\tau}\right)^2
    \\
    &=-f\left(\frac{A}{f}\right)^2
      +f^{-1}\left(\frac{\dd r}{\dd\tau}\right)^2
      +r^2\left(\frac{J}{r^2}\right)^2
    \\
    &=f^{-1}
      \left[
         \left(\frac{\dd r}{\dd\tau}\right)^2-A^2
      \right]
      +\frac{J^2}{r^2}
    \\
    &=K.
\end{align}
Thus
\begin{equation}
    \boxed{
    K
    =g_{\mu\nu}
    \frac{\dd x^\mu}{\dd\tau}
    \frac{\dd x^\nu}{\dd\tau}
    }.
\end{equation}
For a timelike geodesic parametrized by proper time, $\tau=s$,
\begin{equation}
    K=u^\mu u_\mu=-1,
\end{equation}
while for a null geodesic
\begin{equation}
    K=0.
\end{equation}

The three constants therefore have direct physical meanings:
\begin{equation}
    A=f\frac{\dd t}{\dd\tau},
    \qquad
    J=r^2\frac{\dd\phi}{\dd\tau},
    \qquad
    K=g_{\mu\nu}
      \frac{\dd x^\mu}{\dd\tau}
      \frac{\dd x^\nu}{\dd\tau}.
\end{equation}
For timelike geodesics parametrized by $s$, $A$ and $J$ are respectively the
energy and angular momentum per unit rest mass, while $K=-1$ fixes the
normalization of the four-velocity.

\chapter{Equations of Motion in Schwarzschild Spacetime}
\label{chap:lecture19}

\section{Four-Momentum and the Affine Parameter}

So far, we have taken $\tau$ to be a general affine parameter, not necessarily
the proper time. The reason for this is that we want to describe photons, with
geodesics $d s^2 = 0$, as well as massive particles. 

We now choose the normalization of \(\tau\) so that the four-momentum is
\begin{equation}
    \boxed{
    p^\mu \equiv \frac{dx^\mu}{d\tau}
    }.
\end{equation}
For a massive particle,
\begin{equation}
    p^\mu = m u^\mu
    = m\frac{dx^\mu}{ds},
\end{equation}
where \(s\) is proper time.  Therefore
\begin{equation}
    \boxed{
    d\tau=\frac{ds}{m}
    }.
\end{equation}
For a massless particle, \(\tau\) remains an affine parameter, and the
same definition \(p^\mu=dx^\mu/d\tau\) continues to apply.

Thus, in either case,
\begin{equation}
    p^0=\frac{dt}{d\tau},
    \qquad
    p^i=\frac{dx^i}{d\tau}.
\end{equation}

The invariant four-momentum normalization is
\begin{equation}
    \boxed{
    g_{\alpha\beta}p^\alpha p^\beta=-m^2
    }.
\end{equation}
For a photon this reduces to \(p^\mu p_\mu=0\).

\section{The Radial First Integral}

For equatorial motion,
\begin{equation}
    \theta=\frac{\pi}{2},
    \qquad
    \frac{d\theta}{d\tau}=0,
\end{equation}
and the conserved quantities obtained in the previous lecture are
\begin{equation}
    \boxed{
    A
    =
    \left(1-\frac{2GM}{r}\right)\frac{dt}{d\tau}
    },
    \qquad
    \boxed{
    J=r^2\frac{d\phi}{d\tau}
    }.
\end{equation}

The four-momentum normalization gives
\begin{align}
    -m^2
    &=
    -\left(1-\frac{2GM}{r}\right)
    \left(\frac{dt}{d\tau}\right)^2
    +
    \left(1-\frac{2GM}{r}\right)^{-1}
    \left(\frac{dr}{d\tau}\right)^2
    +
    r^2\left(\frac{d\phi}{d\tau}\right)^2.
\end{align}
Substituting the conserved quantities,
\begin{equation}
    \frac{dt}{d\tau}
    =
    \frac{A}{1-2GM/r},
    \qquad
    \frac{d\phi}{d\tau}
    =
    \frac{J}{r^2},
\end{equation}
we obtain
\begin{equation}
    \left(1-\frac{2GM}{r}\right)^{-1}
    \left[
        \left(\frac{dr}{d\tau}\right)^2-A^2
    \right]
    +
    \frac{J^2}{r^2}
    =
    -m^2.
\end{equation}
This identifies the integration constant \(K\) of the previous lecture
as
\begin{equation}
    \boxed{K=-m^2}.
\end{equation}

The radial equation can therefore be written
\begin{equation}
    \boxed{
    \left(\frac{dr}{d\tau}\right)^2
    +
    \left(1-\frac{2GM}{r}\right)
    \left(
        \frac{J^2}{r^2}+m^2
    \right)
    =
    A^2
    }.
\end{equation}

\section{Newtonian Limit}

To interpret the constants physically, first consider a massive
particle in the weak-field, slow-motion limit.  Since
\begin{equation}
    d\tau=\frac{ds}{m}\simeq\frac{dt}{m},
\end{equation}
we have
\begin{equation}
    \frac{dr}{d\tau}\simeq m\dot r,
\end{equation}
where the dot now denotes differentiation with respect to the
coordinate time \(t\).

Substituting this into the radial equation gives
\begin{equation}
    m^2\dot r^2
    +
    \left(1-\frac{2GM}{r}\right)
    \left(
        \frac{J^2}{r^2}+m^2
    \right)
    =
    A^2.
\end{equation}
Expanding the product and dividing by \(2m\),
\begin{equation}
    \boxed{
    \frac12 m\dot r^2
    +
    \frac{J^2}{2mr^2}
    -
    \frac{GMm}{r}
    -
    \frac{GMJ^2}{mr^3}
    =
    \frac{A^2-m^2}{2m}
    }.
\end{equation}

The first three terms on the left are exactly the Newtonian radial
energy equation,
\begin{equation}
    \frac12 m\dot r^2
    +
    \frac{L^2}{2mr^2}
    -
    \frac{GMm}{r}
    =
    E_{\rm N},
\end{equation}
so in the Newtonian limit we identify
\begin{equation}
    \boxed{J=L}.
\end{equation}
The additional term
\begin{equation}
    -\frac{GMJ^2}{mr^3}
\end{equation}
is the leading relativistic correction to the Newtonian effective
potential.

\section{Physical Interpretation of \texorpdfstring{\(A\)}{A}}

We can physically interpret the integration constant $A$ by considering the asymptotically flat
region \(r\rightarrow\infty\).  There the radial equation becomes
\begin{equation}
    \left(\frac{dr}{d\tau}\right)^2+m^2=A^2.
\end{equation}
Using \(d\tau=ds/m\), and restoring \(c\),
\begin{equation}
    \left(\frac{dr}{ds}\right)^2
    =
    \frac{A^2-m^2c^4}{m^2c^4}.
\end{equation}

At spatial infinity the Schwarzschild metric approaches Minkowski
spacetime,
\begin{equation}
    ds^2=c^2dt^2-d\mathbf{x}^2
\end{equation}
For a particle moving with speed \(v\), define
\begin{equation}
    \beta\equiv\frac{v}{c},
    \qquad
    \gamma\equiv\frac{1}{\sqrt{1-\beta^2}}.
\end{equation}
Then
\begin{equation}
    \left(\frac{dr}{ds}\right)^2
    =
    \frac{\beta^2}{1-\beta^2}
\end{equation}
for purely radial motion at infinity.  Comparing with the radial
equation gives
\begin{equation}
    \frac{\beta^2}{1-\beta^2}
    =
    \frac{A^2-m^2c^4}{m^2c^4},
\end{equation}
and hence
\begin{equation}
    \boxed{
    A^2
    =
    \frac{m^2c^4}{1-\beta^2}
    }.
\end{equation}
Therefore
\begin{equation}
    \boxed{
    A=\gamma mc^2=E
    }.
\end{equation}

This is also immediate from the asymptotic four-momentum,
\begin{equation}
    p^\mu
    =
    \left(
        \frac{E}{c^2},
        \gamma m\mathbf{v}
    \right)
\end{equation}
when \(x^0=t\), so that \(p^0=E/c^2\).  In units with \(c=1\), this reduces simply to \(p^0=E\).
Since
\begin{equation}
    p^0
    =
    \frac{dt}{d\tau}
    =
    \frac{A}{1-2GM/r},
\end{equation}
we have
\begin{equation}
    p^0\longrightarrow A
    \qquad
    (r\rightarrow\infty),
\end{equation}
confirming that \(A\) is the conserved energy associated with
Schwarzschild time translation symmetry.

\section{Summary: Orbital Equations}

For equatorial geodesic motion in Schwarzschild spacetime,
\begin{equation}
    \boxed{
    \left(\frac{dr}{d\tau}\right)^2
    +
    \left(1-\frac{2GM}{r}\right)
    \left(
        \frac{J^2}{r^2}+m^2
    \right)
    =
    E^2
    },
\end{equation}
where
\begin{equation}
    \boxed{
    \frac{dt}{d\tau}
    =
    \frac{E}{1-2GM/r}
    },
    \qquad
    \boxed{
    J=r^2\frac{d\phi}{d\tau}
    =
    \text{constant}
    }.
\end{equation}
Here \(E=A\) is the conserved relativistic energy and \(J\) is the
conserved angular momentum.

For a massive particle, the Newtonian limit may be written
\begin{equation}
    \boxed{
    \frac12m\dot r^2
    =
    E_{\rm N}-V_{\rm eff}(r)
    },
\end{equation}
with
\begin{equation}
    \boxed{
    V_{\rm eff}(r)
    =
    -\frac{GMm}{r}
    +
    \frac{J^2}{2mr^2}
    \left(
        1-\frac{2GM}{c^2r}
    \right)
    }.
\end{equation}
Equivalently,
\begin{equation}
    V_{\rm eff}(r)
    =
    -\frac{GMm}{r}
    +
    \frac{J^2}{2mr^2}
    -
    \frac{GMJ^2}{mc^2r^3}.
\end{equation}
The final \(r^{-3}\) term is the relativistic correction. 

\chapter{The Schwarzschild Metric: Perihelion Precession, Gravitational Redshift, and GPS}
\label{chap:lecture20}

\section{Precession of Perihelion}
Recall that for motion in a central potential \(V(r)\), with \(u\equiv1/r\),
\begin{equation}
u''(\phi)+u(\phi)=-\frac{m}{J^2}\frac{d}{du}V(1/u),
\end{equation}
where \(J\) is the conserved angular momentum.

For Schwarzschild motion, the Newtonian effective potential acquires the relativistic correction
\begin{equation}
V(r)=-\frac{GMm}{r}-\frac{GMJ^2}{mc^2r^3}.
\end{equation}
Thus
\begin{equation}
V(1/u)=-GMm\,u-\frac{GMJ^2}{mc^2}u^3,
\end{equation}
so
\begin{equation}
\frac{dV}{du}=-GMm-\frac{3GMJ^2}{mc^2}u^2.
\end{equation}
The orbit equation is therefore
\begin{equation}
\boxed{u''+u=\frac{GMm^2}{J^2}+\frac{3GM}{c^2}u^2}.
\end{equation}
Equivalently,
\begin{equation}
u''+\left(1-\frac{3GM}{c^2}u\right)u=\frac{GMm^2}{J^2}.
\end{equation}

For a nearly circular orbit, write
$u=u_0+\delta u$, where $u_0\equiv 1/r_0$ is the
circular-orbit solution. To first order in $\delta u$,
\begin{equation}
u^2 \simeq u_0^2+2u_0\delta u.
\end{equation}
Subtracting the equation for the circular orbit,
\begin{equation}
u_0=\frac{GMm^2}{J^2}+\frac{3GM}{c^2}u_0^2,
\end{equation}
gives
\begin{equation}
\delta u''+\left(1-\frac{6GM}{c^2r_0}\right)
\delta u=0.
\end{equation}

Define
\begin{equation}
\Phi=\sqrt{1-\frac{6GM}{c^2r_0}}\,\phi.
\end{equation}
One radial period has $\Delta\Phi=2\pi$, so
\begin{equation}
\Delta\phi=
\frac{2\pi}{\sqrt{1-\dfrac{6GM}{c^2r_0}}}.
\end{equation}
Hence the perihelion advance per orbit is
\begin{align}
\delta\phi&=\Delta\phi-2\pi\\
&=2\pi\left[
\left(1-\frac{6GM}{c^2r_0}\right)^{-1/2}-1
\right]\\
&\simeq
\boxed{\frac{6\pi GM}{c^2r_0}}.
\end{align}
We have assumed a nearly circular orbit. Adding eccentricity $e$, the standard
first-order result is
\begin{equation}
\boxed{
\delta\phi=\frac{6\pi GM}{a(1-e^2)c^2}
},
\end{equation}
where $a$ is the semimajor axis and $e$ is the
eccentricity.

\subsection{Mercury}
For Mercury,
\[
a\simeq5.8\times10^{10}\ {\rm m},\qquad e\simeq0.2056,
\]
with
\[
G=6.67\times10^{-11}\ {\rm N\,m^2\,kg^{-2}},\quad
M_\odot\simeq2.0\times10^{30}\ {\rm kg},\quad
c\simeq3.0\times10^8\ {\rm m\,s^{-1}}.
\]
The dimensionless relativistic correction is of order
\begin{equation}
\frac{3GM_\odot}{c^2a}\simeq7.6\times10^{-8}.
\end{equation}
Mercury completes about \(4.15\) orbits per year, giving
\begin{equation}
\boxed{\delta\phi\simeq43''\ {\rm per\ century}}.
\end{equation}

\section{Gravitational Redshift}
Consider a photon propagating between static observers at different Schwarzschild radii. Choose an affine parameter \(\tau\) so that
\begin{equation}
p^\mu=\frac{dx^\mu}{d\tau}.
\end{equation}
The conserved quantity associated with Schwarzschild time translation is
\begin{equation}
E=\left(1-\frac{2GM}{c^2r}\right)\frac{dt}{d\tau}.
\end{equation}
The coordinate \(t\) is not the time measured by a static observer. For \(dr=d\theta=d\phi=0\),
\begin{equation}
ds^2=-g_{\mu\nu}dx^\mu dx^\nu
\end{equation}
gives
\begin{equation}
ds=c\sqrt{1-\frac{2GM}{c^2r}}\,dt.
\end{equation}
Therefore the observer's measured frequency is
\begin{equation}
\omega(r)=\sqrt{1-\frac{2GM}{c^2r}}\frac{dt}{d\tau}
=\frac{E}{\sqrt{1-\dfrac{2GM}{c^2r}}}.
\end{equation}
Thus
\begin{equation}
\frac{\omega_{\rm obs}}{\omega_{\rm em}}
=\sqrt{\frac{1-\dfrac{2GM}{c^2r_{\rm em}}}
{1-\dfrac{2GM}{c^2r_{\rm obs}}}},
\end{equation}
and
\begin{equation}
\frac{\lambda_{\rm obs}}{\lambda_{\rm em}}
=\sqrt{\frac{1-\dfrac{2GM}{c^2r_{\rm obs}}}
{1-\dfrac{2GM}{c^2r_{\rm em}}}}.
\end{equation}
The gravitational redshift is
\begin{equation}
z_{\rm grav}\equiv\frac{\lambda_{\rm obs}-\lambda_{\rm em}}{\lambda_{\rm em}}
=\sqrt{\frac{1-\dfrac{2GM}{c^2r_{\rm obs}}}
{1-\dfrac{2GM}{c^2r_{\rm em}}}}-1.
\end{equation}
In the weak-field limit,
\begin{equation}
\boxed{z_{\rm grav}\simeq\frac{GM}{c^2}\left(\frac1{r_{\rm em}}-\frac1{r_{\rm obs}}\right)}.
\end{equation}
A photon climbing outward (\(r_{\rm obs}>r_{\rm em}\)) is redshifted.

\section{Relativistic Corrections to GPS}
GPS satellites carry atomic clocks, and a receiver determines its position from signal arrival times. A timing error \(\Delta t\) corresponds roughly to
\begin{equation}
\Delta\ell\sim c\,\Delta t.
\end{equation}
Thus \(1\,{\rm m}\) position accuracy requires timing accuracy of order
\begin{equation}
\Delta t\sim\frac{1\,{\rm m}}{c}\sim3\times10^{-9}\ {\rm s}=3\ {\rm ns}.
\end{equation}

GPS satellites orbit at altitude \(h\simeq2.0\times10^7\,{\rm m}\), so
\begin{equation}
r_{\rm sat}\simeq R_\oplus+h\simeq2.66\times10^7\ {\rm m},
\qquad R_\oplus\simeq6.37\times10^6\ {\rm m}.
\end{equation}

\subsection{General-Relativistic Clock Shift}
A clock farther from Earth runs faster than an otherwise identical clock on Earth's surface. In the weak-field limit,
\begin{equation}
\left(\frac{\Delta\omega}{\omega}\right)_{\rm GR}
\simeq\frac{GM_\oplus}{c^2}\left(\frac1{R_\oplus}-\frac1{r_{\rm sat}}\right)
\simeq5.3\times10^{-10}.
\end{equation}
This corresponds to
\begin{equation}
\boxed{\Delta t_{\rm GR}\simeq+45.7\ \mu{\rm s/day}}.
\end{equation}
For comparison,
\begin{equation}
R_S=\frac{2GM_\oplus}{c^2}\simeq8.9\times10^{-3}\ {\rm m},
\end{equation}
so Earth's Schwarzschild radius is about one centimeter.

\subsection{Special-Relativistic Clock Shift}
Special-relativistic time dilation makes the moving satellite clock run more slowly. To leading order,
\begin{equation}
\left(\frac{\Delta\omega}{\omega}\right)_{\rm SR}
\simeq-\frac{v_{\rm sat}^2-v_{\rm surf}^2}{2c^2}.
\end{equation}
For a circular GPS orbit,
\[
v_{\rm sat}\simeq\sqrt{\frac{GM_\oplus}{r_{\rm sat}}}\simeq3.9\times10^3\ {\rm m\,s^{-1}},
\qquad
v_{\rm surf}\simeq4.6\times10^2\ {\rm m\,s^{-1}}.
\]
Hence
\begin{equation}
\boxed{\Delta t_{\rm SR}\simeq-7.2\ \mu{\rm s/day}}.
\end{equation}
Combining the effects,
\begin{equation}
\boxed{\Delta t_{\rm net}\simeq+38.5\ \mu{\rm s/day}}.
\end{equation}
Without relativistic correction, this would rapidly produce kilometer-scale navigation errors. Other corrections include
\begin{itemize}
\item orbital eccentricity and orbital perturbations,
\item Earth's nonspherical gravitational field,
\item Earth's rotation and the Sagnac effect,
\item synchronization and signal-propagation effects.
\end{itemize}
These are incorporated into GPS timing and navigation models.

\chapter{The Schwarzschild Metric: General Orbits}
\label{chap:lecture21}

\section{General Timelike Orbits}

For motion in the Schwarzschild geometry, the radial equation may be written
\begin{equation}
    \left(\frac{dr}{d\tau}\right)^2
    +
    \left(1-\frac{2GM}{r}\right)
    \left(
        \frac{J^2}{r^2}+m^2
    \right)
    =
    E^2,
\end{equation}
where $\tau$ is an affine parameter, $E$ and $J$ are the conserved energy
and angular momentum, and $m$ is the particle mass.

For a massive particle it is convenient to use proper time $s$, defined by
\begin{equation}
    ds = m\,d\tau.
\end{equation}
We then introduce the conserved energy and angular momentum per unit mass,
\begin{equation}
    \widetilde E \equiv \frac{E}{m},
    \qquad
    \widetilde J \equiv \frac{J}{m}.
\end{equation}
Dividing the radial equation by $m^2$ gives
\begin{equation}
    \left(\frac{dr}{ds}\right)^2
    +
    \left(1-\frac{2GM}{r}\right)
    \left(
        1+\frac{\widetilde J^2}{r^2}
    \right)
    =
    \widetilde E^2.
\end{equation}

This suggests defining an effective potential by
\begin{equation}
    \boxed{
    \widetilde V^2(r)
    \equiv
    \left(1-\frac{2GM}{r}\right)
    \left(
        1+\frac{\widetilde J^2}{r^2}
    \right)
    },
\end{equation}
so that the radial equation takes the Newtonian-looking form
\begin{equation}
    \boxed{
    \left(\frac{dr}{ds}\right)^2 + \widetilde V^2(r)=\widetilde E^2
    }.
\end{equation}
The remaining first integrals are
\begin{equation}
    \frac{d\phi}{ds}=\frac{\widetilde J}{r^2},
    \qquad
    \frac{dt}{ds}=\frac{\widetilde E}{1-2GM/r}.
\end{equation}

Thus much of the qualitative behavior of orbits can be understood by plotting
$\widetilde V^2(r)$.

\section{Dimensionless Variables}

Define the Schwarzschild radius
\begin{equation}
    R_S \equiv 2GM
\end{equation}
and the dimensionless radius
\begin{equation}
    \rho \equiv \frac{r}{R_S} = \frac{r}{2GM}.
\end{equation}
Then
\begin{align}
    \widetilde V^2(\rho)
    &=
    \left(1-\frac{1}{\rho}\right)
    \left[1+\frac{\widetilde J^2}{4G^2M^2\rho^2}\right]
    \nonumber\\
    &=
    \boxed{
    \left(1-\frac{1}{\rho}\right)
    \left(1+\frac{\alpha}{\rho^2}\right)
    },
\end{align}
where
\begin{equation}
    \boxed{
    \alpha \equiv \left(\frac{\widetilde J}{2GM}\right)^2
    }.
\end{equation}

\section{Circular Orbits}

Circular orbits occur at extrema of the effective potential, so we set
\begin{equation}
    \frac{d\widetilde V^2}{d\rho}=0.
\end{equation}
Differentiating,
\begin{align}
    \frac{d\widetilde V^2}{d\rho}
    &=
    \frac{d}{d\rho}\left[\left(1-\frac{1}{\rho}\right)
    \left(1+\frac{\alpha}{\rho^2}\right)\right]
    \nonumber\\
    &=
    \frac{1}{\rho^2}\left(1+\frac{\alpha}{\rho^2}\right)
    -
    \left(1-\frac{1}{\rho}\right)\frac{2\alpha}{\rho^3}
    \nonumber\\
    &=
    \frac{1}{\rho^4}
    \left(\rho^2 + \alpha -2\alpha\rho + 2\alpha\right)
    \nonumber\\
    &=
    \frac{1}{\rho^4}\left(\rho^2-2\alpha\rho+3\alpha\right).
\end{align}
Hence the circular-orbit radii satisfy
\begin{equation}
    \rho^2-2\alpha\rho+3\alpha=0,
\end{equation}
with solutions
\begin{equation}
    \boxed{
    \rho_\pm
    =
    \alpha\left[1\pm\sqrt{1-\frac{3}{\alpha}}\right]
    }.
\end{equation}
Real extrema therefore require
\begin{equation}
    \boxed{\alpha\ge 3}.
\end{equation}

\subsection{Large-\texorpdfstring{$\alpha$}{alpha} Limit and the Newtonian Circular Orbit}

For $\alpha\gg1$, corresponding to $\widetilde J\gg2GM$, we may expand
\begin{equation}
    \sqrt{1-\frac{3}{\alpha}} \simeq 1-\frac{3}{2\alpha}.
\end{equation}
Then
\begin{align}
    \rho_+
    &\simeq
    \alpha\left[1+\left(1-\frac{3}{2\alpha}\right)\right]
    = 2\alpha - \frac{3}{2}
    \simeq 2\alpha,
    \\
    \rho_-
    &\simeq
    \alpha\left[1-\left(1-\frac{3}{2\alpha}\right)\right]
    = \frac{3}{2}.
\end{align}
Thus the outer circular orbit has
\begin{equation}
    \frac{r_c}{2GM} \simeq 2\alpha,
\end{equation}
so that
\begin{equation}
    \boxed{
    r_c \simeq \frac{\widetilde J^2}{GM} = \frac{J^2}{GMm^2}
    },
\end{equation}
which is exactly the Newtonian result.

Expanding the relativistic potential gives
\begin{align} \label{eq:Vepanded}
    \widetilde V^2(r)
    &=
    \left(1-\frac{2GM}{r}\right)
    \left(1+\frac{\widetilde J^2}{r^2}\right)
    \nonumber\\
    &=
    1 - \frac{2GM}{r} + \frac{\widetilde J^2}{r^2}
    - \frac{2GM\widetilde J^2}{r^3}.
\end{align}
Therefore the Newtonian effective potential per unit mass is obtained from
\begin{equation}
    V_N(r) \equiv \frac12\left[\widetilde V^2(r)-1\right],
\end{equation}
so that
\begin{equation}
    V_N(r)
    \simeq
    -\frac{GM}{r} + \frac{\widetilde J^2}{2r^2},
\end{equation}
with the final $r^{-3}$ term in $\widetilde V^2$ representing the leading
relativistic correction.

\begin{center}
\begin{tikzpicture}[x=1.05cm,y=1.1cm,>=Latex]
    \draw[->] (0,-2.5) -- (0,1.55) node[above] {$V_N$};
    \draw[->] (0,0) -- (7.2,0) node[right] {$r/r_c$};
    \draw[thick,domain=0.38:7.0,samples=240,smooth]
      plot (\x,{-1.55/\x + 0.78/(\x*\x)});
    \draw[dashed] (1.0,0) -- (1.0,-0.80);
    \node[above] at (1.0,0) {$r_c$};
    \node[fill=white,inner sep=1.5pt] at (4.9,-1.55) {$V_N\to0^-$};
\end{tikzpicture}
\end{center}

\subsection{Separating the Contributions to the Effective Potential}

It is useful to separate the different pieces of the effective potential (\ref{eq:Vepanded}), which in dimensionless variables is
\begin{equation}
    \widetilde V^2(\rho)
    =
    1
    -\frac{1}{\rho}
    +\frac{\alpha}{\rho^2}
    -\frac{\alpha}{\rho^3}.
\end{equation}
The separate contributions are therefore:
\begin{itemize}
    \item the attractive gravitational term $-1/\rho$,
    \item the positive angular-momentum barrier $\alpha/\rho^2$,
    \item the relativistic correction $-\alpha/\rho^3$.
\end{itemize}
The competition between the positive $\rho^{-2}$ term and the negative
$\rho^{-3}$ term produces the local maximum and local minimum in the
full relativistic effective potential.  The first panel displays the separate
terms on a common scale; the second shows the exact sum with a magnified
vertical scale around its asymptotic value of unity.

\begin{center}
\begin{tikzpicture}[>={Stealth[length=2.5mm]}, thick,
    declare function={
      A = 4.5;                                   
      S(\r) = 1 - 1/\r + A/(\r*\r) - A/(\r*\r*\r);
    }]
  \def\xs{0.75}   

  \begin{scope}[x=\xs cm, y=1cm]
    \draw[->] (0,0) -- (13.4,0) node[right] {$\rho$};
    \draw[->] (0,-2.7) -- (0,3.5) node[above] {$\tilde V^2$};
    \draw[dotted] (1,-2.6) -- (1,3.3);
    \node[below left=1pt] at (1,0) {$1$};
    \node[left] at (0,1) {$1$};

    \draw[dashed, gray] (0,1) -- (13,1);
    \node[gray, above] at (12.3,1) {$+1$};

    \draw[red!75!black] plot[domain=1.19:13, samples=120, variable=\r]
      (\r, {A/(\r*\r)});
    \node[red!75!black, right] at (1.62, {A/(1.62*1.62)}) {$+\alpha/\rho^2$};

    \draw[blue!70!black] plot[domain=1:13, samples=120, variable=\r]
      (\r, {-1/\r});
    \node[blue!70!black, below] at (4.3, {-1/4.3}) {$-1/\rho$};

    \draw[orange!85!black] plot[domain=1.22:13, samples=120, variable=\r]
      (\r, {-A/(\r*\r*\r)});
    \node[orange!85!black, right] at (1.45, {-A/(1.45^3)}) {$-\alpha/\rho^3$};

    \draw[line width=1.5pt] plot[domain=1:13, samples=200, variable=\r] (\r, {S(\r)});
    \node[above] at (8.5,1.05) {sum $\tilde V^2$};

    \node[anchor=north west] at (0.2,-2.75)
      {(a) Separate terms in $\tilde V^2 = 1 - 1/\rho + \alpha/\rho^2 - \alpha/\rho^3$};
  \end{scope}

  \begin{scope}[yshift=-20.1cm, x=\xs cm, y=14cm]
    \def\lo{0.86}
    \draw[->] (0,\lo) -- (13.4,\lo) node[right] {$\rho$};
    \draw[->] (0,\lo) -- (0,1.13) node[above] {$\tilde V^2$};
    \foreach \v in {0.9, 1.0, 1.1}
      \draw (0.08,\v) -- (-0.08,\v) node[left] {$\pgfmathprintnumber[fixed, precision=1]{\v}$};
    \draw[dashed, gray] (0,1) -- (13,1);

    \draw[line width=1.5pt] plot[domain=1.33:13, samples=200, variable=\r] (\r, {S(\r)});

    \pgfmathsetmacro{\rmin}{A*(1 - sqrt(1 - 3/A))}
    \pgfmathsetmacro{\rpl}{A*(1 + sqrt(1 - 3/A))}
    \fill (\rmin, {S(\rmin)}) circle (2pt) node[above] {$\rho_-$};
    \fill (\rpl, {S(\rpl)}) circle (2pt) node[below] {$\rho_+$};

    \node[anchor=north west] at (0.2,\lo-0.006)
      {(b) The sum, with the vertical scale magnified about $\tilde V^2 = 1$};
  \end{scope}
\end{tikzpicture}
\end{center}

\section{Stable and Unstable Circular Orbits}

To determine the nature of the extrema, compute the second derivative:
\begin{align}
    \frac{d^2\widetilde V^2}{d\rho^2}
    &=
    \frac{d}{d\rho}\left(
        \frac{3\alpha}{\rho^4}-\frac{2\alpha}{\rho^3}+\frac{1}{\rho^2}
    \right)
    \nonumber\\
    &=
    -\frac{12\alpha}{\rho^5}+\frac{6\alpha}{\rho^4}-\frac{2}{\rho^3}
    \nonumber\\
    &=
    -\frac{2}{\rho^5}\left(\rho^2-3\alpha\rho+6\alpha\right).
\end{align}
Let
\begin{equation}
    \Delta \equiv \sqrt{1-\frac{3}{\alpha}},
    \qquad
    \rho_\pm = \alpha(1\pm\Delta).
\end{equation}
Then
\begin{align}
    \rho_\pm^2 - 3\alpha\rho_\pm + 6\alpha
    &=
    \alpha^2(1\pm\Delta)^2 - 3\alpha^2(1\pm\Delta)+6\alpha
    \nonumber\\
    &=
    -\alpha^2\left[\left(1-\frac{3}{\alpha}\right)\pm\Delta\right]
    \nonumber\\
    &=
    -\alpha^2\left(\Delta^2\pm\Delta\right).
\end{align}
Here we used $\Delta^2=1-3/\alpha$ in the second line.
Therefore
\begin{equation}
    \left.\frac{d^2\widetilde V^2}{d\rho^2}\right|_{\rho_\pm}
    =
    \frac{2\alpha^2}{\rho_\pm^5}\left(\Delta^2\pm\Delta\right).
\end{equation}
Since for $\alpha>3$ we have $0<\Delta<1$, it follows that
\begin{equation}
    \left.\frac{d^2\widetilde V^2}{d\rho^2}\right|_{\rho_+}>0,
    \qquad
    \left.\frac{d^2\widetilde V^2}{d\rho^2}\right|_{\rho_-}<0.
\end{equation}
So $\rho_+$ is a \emph{stable} circular orbit and $\rho_-$ is an
\emph{unstable} circular orbit.

At the limiting value $\alpha=3$, the two extrema merge:
\begin{equation}
    \rho_+=\rho_-=3.
\end{equation}
Since $r=2GM\rho$, this gives
\begin{equation}
    \boxed{r_{\rm ISCO}=6GM},
\end{equation}
the innermost stable circular orbit.

For $\alpha<3$, the quantity $1-3/\alpha$ is negative, so there are no real
extrema of the effective potential and hence no stable circular orbits.

\section{Qualitative Form of the Effective Potential}

For sufficiently large angular momentum the effective potential has a local
maximum at $\rho_-$ and a local minimum at $\rho_+$.  The following plot
emphasizes the structure of the potential schematically; in particular, the
vertical separations are exaggerated so that the energy levels and turning
points are easy to distinguish.

\begin{center}
\begin{tikzpicture}[>={Stealth[length=2.5mm]}, thick]
  \def\one{1.3}                                   
  \def\rs{1.3}                                    
  \def\Vs(#1){\one*(1 - 10.3*exp(-(#1)) + 35.5*exp(-2*(#1)) - 26.2*exp(-3*(#1)))}
  \def\Xs(#1){1.3 + 2.0*(#1)}
  \coordinate (pk) at (1.952,2.871);   
  \coordinate (mn) at (4.712,0.186);   

  \begin{scope}
    \clip (0,-2.4) -- plot[domain=-0.0816:0.3262, samples=150, variable=\s]
      ({\Xs(\s)}, {\Vs(\s)}) -- (0,2.871) -- cycle;
    \foreach \k in {0,...,34}
      \draw[thin, gray] (-0.5,-4.4+\k*0.25) -- ++(3.0,1.8);
  \end{scope}
  \node[rotate=90, fill=white, inner sep=2pt, font=\small] at (0.5,0.25)
    {NO STABLE ORBITS};

  \draw[->] (0,-2.6) -- (0,3.7) node[above] {$\widetilde V^2(\rho)$};
  \draw[->] (0,0) -- (11.0,0) node[right] {$\rho$};
  \draw (0,\one) -- (10.7,\one);
  \node[left] at (0,0) {$0$};
  \node[left] at (0,\one) {$1$};

  \draw[dashed, thin] (0,2.15) -- (10.7,2.15) node[right] {$\tilde{E}^2 > 1$: unbound};
  \draw[dashed, thin] (0,0.75) -- (10.7,0.75) node[right] {$\tilde{E}^2 < 1$: bound};

  \draw[line width=1.3pt] plot[domain=-0.0816:4.6, samples=400, variable=\s]
    ({\Xs(\s)}, {\Vs(\s)});
  \fill (pk) circle (2pt);
  \fill (mn) circle (2pt);
  \fill (\rs,0) circle (1.6pt);

  \node[anchor=west] (lm) at (2.8,3.45) {$\rho = \rho_-$: unstable circular orbit};
  \draw[->, thin] (lm.west) -- ($(pk)+(0.12,0.08)$);
  \node[anchor=west] (lp) at (5.5,-1.0) {$\rho = \rho_+$: stable circular orbit};
  \draw[->, thin] (lp.west) -- ($(mn)+(0.05,-0.12)$);
  \node[anchor=west, align=left] (l1) at (2.1,-1.1) {$\rho = 1$\\ $r = R_S$};
  \draw[->, thin] (l1.west) -- (\rs+0.08,-0.12);
\end{tikzpicture}
\end{center}

Notice in particular:
\begin{itemize}
    \item $\widetilde V^2(\rho)<0$ for $\rho<1$, i.e.
    inside the Schwarzschild radius;
    \item no stable orbits exist for $\rho<\rho_-$;
    \item the local maximum at $\rho_-$ separates scattering trajectories from
    capture trajectories.
\end{itemize}

\section{Three Types of Orbit}

The radial equation
\begin{equation}
    \left(\frac{dr}{ds}\right)^2 = \widetilde E^2-\widetilde V^2(r)
\end{equation}
shows that motion is allowed only where
\begin{equation}
    \widetilde E^2 \ge \widetilde V^2(r).
\end{equation}
For fixed angular momentum there are three qualitatively distinct types of
orbit.  In the following potential diagrams the energy and potential are
shown schematically. 

\subsection{Bound Orbits}

If
\begin{equation}
    \widetilde E^2<1,
\end{equation}
and the energy lies above the minimum of the potential well, the motion is
confined between two turning points $\rho_1$ and $\rho_2$.  The particle
oscillates in radius between these two values, so the orbit is bound.

\begin{center}
\begin{tikzpicture}[>={Stealth[length=2.5mm]}, thick]
  \def\one{1.3}
  \def\Vs(#1){\one*(1 - 10.3*exp(-(#1)) + 35.5*exp(-2*(#1)) - 26.2*exp(-3*(#1)))}
  \def\Xs(#1){1.3 + 2.0*(#1)}

  \draw[->] (0,-2.6) -- (0,3.4) node[above] {$\widetilde V^2$};
  \draw[->] (0,0) -- (11.0,0) node[right] {$\rho$};
  \draw (0,\one) -- (10.7,\one);
  \node[left] at (0,0) {$0$};
  \node[left] at (0,\one) {$1$};

  \def\E{0.75}
  \draw[dashed, thin] (0,\E) -- (10.7,\E) node[right] {$\tilde{E}^2$};
  \draw[thin] (3.452,\E) -- (3.452,0) node[below] {$\rho_1$};
  \draw[thin] (7.329,\E) -- (7.329,0) node[below] {$\rho_2$};

  \draw[line width=1.3pt] plot[domain=-0.0816:4.6, samples=400, variable=\s]
    ({\Xs(\s)}, {\Vs(\s)});

  \draw[<->, thin] (3.85,0.66) to[bend right=12] (6.3,0.66);
\end{tikzpicture}
\end{center}

In real space these look like approximately elliptical orbits, except that
the ellipse precesses.

\begin{center}
\begin{tikzpicture}[>={Stealth[length=2.5mm]}, thick]
  \def\ra{1.2} \def\rb{6.0}
  \pgfmathsetmacro{\a}{(\ra+\rb)/2}
  \pgfmathsetmacro{\b}{sqrt(\ra*\rb)}
  \pgfmathsetmacro{\c}{\a-\ra}          
  \coordinate (M) at (-\c,0);
  \def\Mr{0.3}

  \draw[gray!50, dashed, thin, rotate around={18:(M)}] (0,0) ellipse ({\a} and {\b});

  \draw (0,0) ellipse ({\a} and {\b});
  \draw[-{Stealth[length=3mm]}] (0.3,\b) -- (0.29,\b);
  \draw[-{Stealth[length=3mm]}] (-0.3,-\b) -- (-0.29,-\b);

  \fill (0.4,{-\b*sqrt(1-(0.4/\a)^2)}) circle (2.5pt) node[below=2pt] {$m$};

  \begin{scope}
    \clip (M) circle (\Mr);
    \foreach \k in {-4,...,4}
      \draw[thin] ($(M)+(\k*0.12-0.4,-0.4)$) -- ++(0.8,0.8);
  \end{scope}
  \draw (M) circle (\Mr);
  \node[above right] at ($(M)+(0.1,0.2)$) {$M$};

  \draw[<->, thin] (-\a,0) -- node[above] {$\rho_1$} ($(M)-(\Mr,0)$);
  \draw[<->, thin] ($(M)+(\Mr,0)$) -- node[above] {$\rho_2$} (\a,0);

  \node[anchor=west, align=left] (nt) at (\a+0.7,{0.55*\b}) {Note:\\ ellipse\\ precesses!};
  \draw[->, thin] (nt.west) -- ({\a*cos(40)+0.1},{\b*sin(40)+0.05});
\end{tikzpicture}
\end{center}

The stable circular orbit at $\rho_+$ is the limiting case in which the two
turning points coincide.

\subsection{Unbound Orbits}

If
\begin{equation}
    1<\widetilde E^2<\widetilde V^2(\rho_-),
\end{equation}
a particle coming in from infinity encounters a turning point at some
$\rho_1$ and returns to infinity.  These are unbound scattering orbits,
analogous to hyperbolic orbits in Newtonian gravity.

\begin{center}
\begin{tikzpicture}[>={Stealth[length=2.5mm]}, thick]
  \def\one{1.3}
  \def\Vs(#1){\one*(1 - 10.3*exp(-(#1)) + 35.5*exp(-2*(#1)) - 26.2*exp(-3*(#1)))}
  \def\Xs(#1){1.3 + 2.0*(#1)}

  \draw[->] (0,-2.6) -- (0,3.4) node[above] {$\widetilde V^2$};
  \draw[->] (0,0) -- (11.0,0) node[right] {$\rho$};
  \draw (0,\one) -- (10.7,\one);
  \node[left] at (0,0) {$0$};
  \node[left] at (0,\one) {$1$};

  \def\E{2.15}
  \draw[dashed, thin] (0,\E) -- (10.7,\E) node[right] {$\tilde{E}^2$};
  \draw[thin] (2.540,\E) -- (2.540,0) node[below] {$\rho_1$};

  \draw[line width=1.3pt] plot[domain=-0.0816:4.6, samples=400, variable=\s]
    ({\Xs(\s)}, {\Vs(\s)});

  \draw[->, thin] plot[smooth] coordinates {(7.500,0.927) (7.428,0.912) (7.356,0.896) (7.284,0.880) (7.212,0.864) (7.141,0.847) (7.069,0.830) (6.997,0.813) (6.925,0.795) (6.853,0.777) (6.781,0.759) (6.709,0.741) (6.637,0.722) (6.565,0.703) (6.494,0.684) (6.422,0.665) (6.350,0.646) (6.278,0.627) (6.206,0.608) (6.134,0.589) (6.062,0.570) (5.990,0.551) (5.919,0.532) (5.847,0.513) (5.775,0.495) (5.703,0.477) (5.631,0.460) (5.559,0.443) (5.487,0.427) (5.415,0.412) (5.343,0.397) (5.272,0.383) (5.200,0.371) (5.128,0.360) (5.056,0.350) (4.984,0.341) (4.912,0.335) (4.840,0.330) (4.768,0.327) (4.696,0.326) (4.625,0.328) (4.553,0.333) (4.481,0.340) (4.409,0.350) (4.337,0.363) (4.265,0.380) (4.193,0.401) (4.121,0.426) (4.049,0.454) (3.978,0.488) (3.906,0.526) (3.834,0.569) (3.762,0.617) (3.690,0.670) (3.618,0.726) (3.546,0.785) (3.474,0.849) (3.403,0.916) (3.331,0.989) (3.259,1.067) (3.187,1.150) (3.115,1.239) (3.043,1.334) (2.971,1.435) (2.899,1.542) (2.827,1.655) (2.756,1.773) (2.684,1.895) (2.612,2.021) (2.540,2.150)};
  \draw[->, thin] plot[smooth] coordinates {(2.540,2.150) (2.615,2.018) (2.689,1.893) (2.764,1.775) (2.839,1.665) (2.914,1.562) (2.989,1.467) (3.063,1.380) (3.138,1.299) (3.213,1.226) (3.288,1.157) (3.363,1.094) (3.437,1.034) (3.512,0.978) (3.587,0.923) (3.662,0.870) (3.736,0.815) (3.811,0.763) (3.886,0.717) (3.961,0.676) (4.036,0.641) (4.110,0.610) (4.185,0.584) (4.260,0.562) (4.335,0.544) (4.409,0.530) (4.484,0.519) (4.559,0.512) (4.634,0.508) (4.709,0.506) (4.783,0.507) (4.858,0.511) (4.933,0.517) (5.008,0.524) (5.083,0.533) (5.157,0.544) (5.232,0.556) (5.307,0.570) (5.382,0.585) (5.456,0.600) (5.531,0.617) (5.606,0.634) (5.681,0.652) (5.756,0.670) (5.830,0.689) (5.905,0.708) (5.980,0.728) (6.055,0.748) (6.130,0.768) (6.204,0.787) (6.279,0.807) (6.354,0.827) (6.429,0.847) (6.503,0.867) (6.578,0.887) (6.653,0.906) (6.728,0.925) (6.803,0.944) (6.877,0.963) (6.952,0.982) (7.027,1.000) (7.102,1.018) (7.177,1.035) (7.251,1.052) (7.326,1.069) (7.401,1.086) (7.476,1.102) (7.550,1.118) (7.625,1.133) (7.700,1.149)};
  \fill (2.540,\E) circle (1.8pt);
\end{tikzpicture}
\end{center}

In real space the trajectory looks like a relativistic version of a hyperbola:

\begin{center}
\begin{tikzpicture}[>={Stealth[length=2.5mm]}, thick]
  \def\a{3.0} \def\b{2.2}
  \pgfmathsetmacro{\c}{sqrt(\a*\a+\b*\b)}
  \coordinate (M) at (\c,0);
  \def\Mr{0.18}

  \draw plot[domain=-1.3:1.3, samples=80, variable=\u] ({\a*cosh(\u)}, {\b*sinh(\u)});
  \foreach \u in {0.95, -0.95}
    \draw[-{Stealth[length=3mm]}] plot[domain=\u:\u-0.01, samples=2, variable=\t]
      ({\a*cosh(\t)}, {\b*sinh(\t)});

  \fill ({\a*cosh(0.55)}, {\b*sinh(0.55)}) circle (2.5pt) node[above left] {$m$};

  \begin{scope}
    \clip (M) circle (\Mr);
    \foreach \k in {-3,...,3}
      \draw[thin] ($(M)+(\k*0.1-0.3,-0.3)$) -- ++(0.6,0.6);
  \end{scope}
  \draw (M) circle (\Mr);
  \node[right] at ($(M)+(\Mr,0.05)$) {$M$};

  \draw[<->, thin] (\a,0) -- ($(M)-(\Mr,0)$);
  \node[below] at ({(\a+\c-\Mr)/2},-0.05) {$\rho_1$};
\end{tikzpicture}
\end{center}

Such unbound scattering orbits exist only if the potential barrier rises above
its asymptotic value at infinity, namely above $1$.  We therefore require
\begin{equation}
    \widetilde V^2(\rho_-) > 1.
\end{equation}
A convenient way to analyze this condition is to use the extremum equation
\begin{equation}
    \rho^2 -2\alpha\rho +3\alpha = 0,
\end{equation}
which can be solved for $\alpha$:
\begin{equation}
    \alpha = \frac{\rho^2}{2\rho-3}.
\end{equation}
Substituting this into
$\widetilde V^2=(1-1/\rho)(1+\alpha/\rho^2)$ gives, at an extremum,
\begin{align}
    \widetilde V^2
    &=
    \left(1-\frac{1}{\rho}\right)
    \left(1+\frac{1}{2\rho-3}\right)
    \\
    &=
    \frac{\rho-1}{\rho}\cdot\frac{2(\rho-1)}{2\rho-3}
    =
    \frac{2(\rho-1)^2}{\rho(2\rho-3)}.
\end{align}
Therefore the condition $\widetilde V^2(\rho_-) > 1$ becomes
\begin{equation}
    \frac{2(\rho_- -1)^2}{\rho_-(2\rho_- -3)} >1.
\end{equation}
Multiplying out,
\begin{equation}
    2\rho_-^2 - 4\rho_- + 2 > 2\rho_-^2 - 3\rho_-,
\end{equation}
so
\begin{equation}
    2-\rho_- > 0,
    \qquad
    \rho_- < 2.
\end{equation}
Finally, from
\begin{equation}
    \rho_- = \alpha\left(1-\sqrt{1-\frac{3}{\alpha}}\right),
\end{equation}
one finds that $\rho_-=2$ precisely when $\alpha=4$.  Hence
\begin{equation}
    \boxed{\widetilde V^2(\rho_-) > 1 \iff \alpha>4}.
\end{equation}
So scattering orbits from infinity exist only for sufficiently large angular
momentum.

\subsection{Capture Orbits}

If
\begin{equation}
    \widetilde E^2 > \widetilde V^2(\rho_-),
\end{equation}
then there is no outer turning point.  A particle coming in from infinity
crosses the barrier and continues inward through the Schwarzschild radius.
These are capture orbits.

\begin{center}
\begin{tikzpicture}[>={Stealth[length=2.5mm]}, thick]
  \def\one{1.3}
  \def\Vs(#1){\one*(1 - 10.3*exp(-(#1)) + 35.5*exp(-2*(#1)) - 26.2*exp(-3*(#1)))}
  \def\Xs(#1){1.3 + 2.0*(#1)}

  \draw[->] (0,-2.6) -- (0,3.9) node[above] {$\widetilde V^2$};
  \draw[->] (0,0) -- (11.0,0) node[right] {$\rho$};
  \draw (0,\one) -- (10.7,\one);
  \node[left] at (0,0) {$0$};
  \node[left] at (0,\one) {$1$};

  \def\E{3.25}
  \draw[dashed, thin] (0,\E) -- (10.7,\E) node[right] {$\tilde{E}^2$};

  \draw[line width=1.3pt] plot[domain=-0.0816:4.6, samples=400, variable=\s]
    ({\Xs(\s)}, {\Vs(\s)});

  \draw[->, thin] plot[smooth] coordinates {(7.256,0.939) (7.222,0.931) (7.189,0.923) (7.155,0.916) (7.122,0.908) (7.088,0.900) (7.055,0.892) (7.021,0.884) (6.988,0.876) (6.954,0.868) (6.921,0.860) (6.887,0.852) (6.854,0.843) (6.820,0.835) (6.787,0.827) (6.753,0.818) (6.720,0.810) (6.686,0.801) (6.653,0.793) (6.619,0.784) (6.586,0.775) (6.553,0.767) (6.519,0.758) (6.486,0.749) (6.453,0.740) (6.419,0.732) (6.386,0.723) (6.353,0.714) (6.319,0.705) (6.286,0.696) (6.253,0.687) (6.220,0.679) (6.187,0.670) (6.153,0.661) (6.120,0.652) (6.087,0.643) (6.054,0.634) (6.021,0.626) (5.988,0.617) (5.955,0.608) (5.922,0.599) (5.889,0.591) (5.856,0.582) (5.823,0.574) (5.790,0.565) (5.758,0.557) (5.725,0.549) (5.692,0.541) (5.659,0.533) (5.627,0.525) (5.594,0.517) (5.562,0.509) (5.529,0.502) (5.497,0.494) (5.465,0.487) (5.432,0.480) (5.400,0.473) (5.368,0.466) (5.336,0.459) (5.304,0.453) (5.272,0.447) (5.240,0.441) (5.208,0.435) (5.176,0.430) (5.145,0.425) (5.113,0.420) (5.082,0.415) (5.050,0.411) (5.019,0.407) (4.988,0.403) (4.957,0.400) (4.926,0.397) (4.895,0.394) (4.864,0.392) (4.833,0.390) (4.803,0.388) (4.772,0.387) (4.742,0.387) (4.712,0.386) (4.682,0.387) (4.652,0.387) (4.622,0.388) (4.592,0.390) (4.562,0.392) (4.533,0.395) (4.503,0.398) (4.474,0.402) (4.445,0.407) (4.416,0.412) (4.387,0.417) (4.358,0.424) (4.329,0.430) (4.300,0.438) (4.271,0.446) (4.242,0.455) (4.214,0.465) (4.185,0.475) (4.156,0.487) (4.127,0.499) (4.099,0.511) (4.070,0.525) (4.041,0.540) (4.012,0.555) (3.983,0.572) (3.954,0.590) (3.925,0.608) (3.896,0.628) (3.866,0.648) (3.837,0.670) (3.807,0.693) (3.777,0.717) (3.748,0.743) (3.717,0.769) (3.687,0.797) (3.657,0.826) (3.627,0.857) (3.596,0.888) (3.565,0.921) (3.534,0.956) (3.504,0.992) (3.472,1.029) (3.441,1.068) (3.410,1.108) (3.378,1.149) (3.347,1.192) (3.315,1.236) (3.283,1.282) (3.252,1.328) (3.220,1.377) (3.188,1.426) (3.155,1.477) (3.123,1.529) (3.091,1.582) (3.058,1.636) (3.026,1.691) (2.993,1.747) (2.961,1.804) (2.928,1.862) (2.895,1.921) (2.862,1.980) (2.829,2.040) (2.796,2.100) (2.763,2.160) (2.730,2.220) (2.696,2.281) (2.662,2.341) (2.629,2.400) (2.595,2.459) (2.560,2.517) (2.526,2.574) (2.491,2.630) (2.455,2.684) (2.419,2.736) (2.382,2.787) (2.344,2.836) (2.304,2.882) (2.262,2.925) (2.216,2.966) (2.166,3.003) (2.108,3.035) (2.041,3.059) (1.965,3.070) (1.883,3.063) (1.804,3.037) (1.735,2.994) (1.677,2.939) (1.627,2.876) (1.583,2.804) (1.542,2.722) (1.504,2.628) (1.468,2.521) (1.432,2.398) (1.398,2.259) (1.363,2.101) (1.329,1.923) (1.295,1.723) (1.262,1.498) (1.228,1.248) (1.194,0.969) (1.161,0.660)};
\end{tikzpicture}
\end{center}

In real space the particle spirals inward:

\begin{center}
\begin{tikzpicture}[thick]
  \def\Mr{0.2}

  \begin{scope}
    \clip (0,0) circle (\Mr);
    \foreach \k in {-3,...,3}
      \draw[thin] (\k*0.1-0.3,-0.3) -- ++(0.6,0.6);
  \end{scope}
  \draw (0,0) circle (\Mr);

  \draw plot[smooth] coordinates {(6.688,2.594) (6.181,2.586) (5.735,2.579) (5.338,2.571) (4.983,2.563) (4.662,2.556) (4.371,2.548) (4.106,2.540) (3.862,2.532) (3.638,2.524) (3.430,2.516) (3.237,2.508) (3.057,2.500) (2.888,2.491) (2.730,2.483) (2.581,2.474) (2.440,2.466) (2.307,2.457) (2.181,2.448) (2.060,2.439) (1.946,2.430) (1.836,2.421) (1.731,2.412) (1.630,2.402) (1.533,2.393) (1.440,2.383) (1.350,2.373) (1.264,2.363) (1.180,2.352) (1.098,2.342) (1.019,2.331) (0.943,2.320) (0.868,2.309) (0.796,2.298) (0.725,2.286) (0.656,2.275) (0.589,2.263) (0.523,2.250) (0.458,2.238) (0.395,2.225) (0.333,2.212) (0.272,2.199) (0.212,2.185) (0.153,2.171) (0.095,2.157) (0.038,2.142) (-0.018,2.127) (-0.073,2.112) (-0.128,2.096) (-0.182,2.080) (-0.235,2.064) (-0.288,2.047) (-0.340,2.030) (-0.392,2.012) (-0.443,1.994) (-0.494,1.975) (-0.544,1.956) (-0.594,1.936) (-0.643,1.916) (-0.692,1.896) (-0.741,1.875) (-0.789,1.853) (-0.837,1.831) (-0.885,1.808) (-0.932,1.784) (-0.979,1.760) (-1.026,1.735) (-1.073,1.710) (-1.119,1.684) (-1.165,1.657) (-1.211,1.629) (-1.256,1.601) (-1.302,1.572) (-1.347,1.542) (-1.392,1.511) (-1.436,1.479) (-1.480,1.447) (-1.524,1.413) (-1.568,1.379) (-1.611,1.344) (-1.654,1.307) (-1.697,1.270) (-1.739,1.232) (-1.781,1.193) (-1.823,1.152) (-1.864,1.111) (-1.905,1.068) (-1.945,1.024) (-1.984,0.979) (-2.023,0.933) (-2.062,0.886) (-2.100,0.838) (-2.137,0.788) (-2.173,0.737) (-2.208,0.685) (-2.243,0.632) (-2.276,0.577) (-2.309,0.521) (-2.340,0.464) (-2.371,0.405) (-2.400,0.346) (-2.428,0.285) (-2.454,0.223) (-2.479,0.159) (-2.502,0.095) (-2.524,0.029) (-2.544,-0.037) (-2.562,-0.105) (-2.578,-0.174) (-2.592,-0.243) (-2.604,-0.313) (-2.614,-0.385) (-2.622,-0.456) (-2.627,-0.529) (-2.629,-0.602) (-2.629,-0.675) (-2.627,-0.748) (-2.621,-0.822) (-2.613,-0.895) (-2.602,-0.968) (-2.588,-1.041) (-2.570,-1.114) (-2.550,-1.186) (-2.527,-1.257) (-2.500,-1.326) (-2.471,-1.395) (-2.438,-1.463) (-2.402,-1.528) (-2.363,-1.592) (-2.321,-1.655) (-2.277,-1.715) (-2.229,-1.772) (-2.178,-1.828) (-2.125,-1.880) (-2.070,-1.930) (-2.011,-1.978) (-1.951,-2.022) (-1.888,-2.063) (-1.824,-2.100) (-1.757,-2.135) (-1.689,-2.166) (-1.620,-2.194) (-1.550,-2.218) (-1.478,-2.238) (-1.406,-2.256) (-1.333,-2.269) (-1.259,-2.280) (-1.186,-2.286) (-1.112,-2.290) (-1.039,-2.290) (-0.966,-2.287) (-0.893,-2.281) (-0.822,-2.272) (-0.751,-2.260) (-0.681,-2.245) (-0.612,-2.227) (-0.545,-2.207) (-0.479,-2.185) (-0.414,-2.161) (-0.351,-2.134) (-0.290,-2.105) (-0.230,-2.075) (-0.172,-2.043) (-0.116,-2.009) (-0.062,-1.975) (-0.010,-1.938) (0.040,-1.901) (0.088,-1.863) (0.134,-1.824) (0.179,-1.784) (0.221,-1.743) (0.261,-1.703) (0.300,-1.661) (0.337,-1.619) (0.371,-1.577) (0.404,-1.535) (0.436,-1.493) (0.465,-1.451) (0.493,-1.409) (0.519,-1.367) (0.543,-1.325) (0.566,-1.284) (0.587,-1.242) (0.607,-1.202) (0.625,-1.161) (0.642,-1.121) (0.658,-1.081) (0.672,-1.042) (0.686,-1.004) (0.697,-0.966) (0.708,-0.928) (0.718,-0.891) (0.726,-0.855) (0.734,-0.819) (0.741,-0.784) (0.746,-0.749) (0.751,-0.715) (0.755,-0.682) (0.758,-0.650) (0.760,-0.618) (0.761,-0.586) (0.762,-0.556) (0.762,-0.525) (0.762,-0.496) (0.760,-0.467) (0.759,-0.439) (0.756,-0.412) (0.753,-0.385) (0.750,-0.358) (0.746,-0.333) (0.741,-0.308) (0.737,-0.283) (0.731,-0.259) (0.726,-0.236) (0.720,-0.213) (0.713,-0.191) (0.706,-0.170) (0.699,-0.149) (0.692,-0.128) (0.684,-0.108) (0.676,-0.089) (0.668,-0.070) (0.660,-0.051) (0.651,-0.034) (0.642,-0.016) (0.633,0.001) (0.624,0.017) (0.614,0.033) (0.604,0.048) (0.595,0.063) (0.585,0.078) (0.575,0.092) (0.564,0.106) (0.554,0.119) (0.544,0.132) (0.533,0.144) (0.522,0.156) (0.512,0.168) (0.501,0.179) (0.490,0.189) (0.479,0.200) (0.468,0.210) (0.457,0.220) (0.446,0.229) (0.435,0.238) (0.424,0.246) (0.412,0.254) (0.401,0.262) (0.390,0.270) (0.379,0.277) (0.367,0.284) (0.356,0.291) (0.345,0.297) (0.334,0.303) (0.322,0.308) (0.311,0.314) (0.300,0.319) (0.289,0.323) (0.277,0.328) (0.266,0.332) (0.255,0.336) (0.244,0.339) (0.233,0.343) (0.222,0.346) (0.211,0.349) (0.200,0.351) (0.189,0.353) (0.179,0.355) (0.168,0.357) (0.157,0.359) (0.147,0.360) (0.136,0.361) (0.126,0.362) (0.115,0.362) (0.105,0.363) (0.095,0.363) (0.085,0.363) (0.075,0.362) (0.065,0.362) (0.055,0.361) (0.045,0.360) (0.035,0.359) (0.026,0.357) (0.016,0.356) (0.007,0.354) (-0.003,0.352) (-0.012,0.350) (-0.021,0.347) (-0.030,0.345) (-0.039,0.342) (-0.047,0.339) (-0.056,0.336) (-0.064,0.332) (-0.073,0.329) (-0.081,0.325) (-0.089,0.322) (-0.097,0.318) (-0.105,0.313) (-0.113,0.309) (-0.120,0.305) (-0.127,0.300) (-0.135,0.295) (-0.142,0.290) (-0.149,0.285) (-0.156,0.280) (-0.162,0.275) (-0.169,0.269) (-0.175,0.264) (-0.181,0.258) (-0.187,0.252) (-0.193,0.246) (-0.199,0.240) (-0.204,0.234) (-0.210,0.228) (-0.215,0.222) (-0.220,0.215) (-0.225,0.209) (-0.229,0.202) (-0.234,0.195) (-0.238,0.188) (-0.242,0.181) (-0.246,0.174) (-0.250,0.167) (-0.253,0.160) (-0.256,0.153) (-0.260,0.146) (-0.262,0.139) (-0.265,0.131) (-0.268,0.124) (-0.270,0.116) (-0.272,0.109) (-0.274,0.101) (-0.276,0.094) (-0.278,0.086) (-0.279,0.079) (-0.280,0.071) (-0.281,0.064) (-0.282,0.056) (-0.283,0.049) (-0.283,0.041) (-0.283,0.034) (-0.283,0.026) (-0.283,0.018) (-0.282,0.011) (-0.282,0.004) (-0.281,-0.004) (-0.280,-0.011) (-0.279,-0.018) (-0.277,-0.026) (-0.276,-0.033) (-0.274,-0.040) (-0.272,-0.047) (-0.270,-0.054) (-0.268,-0.061) (-0.265,-0.068) (-0.263,-0.075) (-0.260,-0.081) (-0.257,-0.088) (-0.254,-0.094) (-0.250,-0.100) (-0.247,-0.107) (-0.243,-0.113) (-0.239,-0.119) (-0.235,-0.125) (-0.231,-0.130) (-0.227,-0.136) (-0.223,-0.141) (-0.218,-0.147) (-0.213,-0.152) (-0.209,-0.157) (-0.204,-0.162) (-0.199,-0.166) (-0.193,-0.171) (-0.188,-0.175) (-0.183,-0.179) (-0.177,-0.184) (-0.172,-0.187) (-0.166,-0.191) (-0.161,-0.195) (-0.155,-0.198) (-0.149,-0.201) (-0.143,-0.204) (-0.137,-0.207) (-0.131,-0.210) (-0.125,-0.212) (-0.119,-0.215) (-0.113,-0.217) (-0.106,-0.219) (-0.100,-0.220) (-0.094,-0.222) (-0.088,-0.223) (-0.081,-0.225) (-0.075,-0.226) (-0.069,-0.226) (-0.063,-0.227) (-0.056,-0.228) (-0.050,-0.228) (-0.044,-0.228) (-0.038,-0.228) (-0.032,-0.228)};
  \draw[-{Stealth[length=2.5mm]}] (-0.041,2.121) -- (-0.062,2.115);
  \draw[-{Stealth[length=2.5mm]}] (-0.755,-2.260) -- (-0.728,-2.255);
  \draw[-{Stealth[length=2.5mm]}] (0.346,0.296) -- (0.342,0.298);
  \draw[-{Stealth[length=2.5mm]}] (-0.273,-0.045) -- (-0.272,-0.048);
\end{tikzpicture}
\end{center}

There is no Newtonian analogue of this behavior for a point mass with nonzero
angular momentum: in Newtonian gravity the centrifugal barrier forces the
particle back out, whereas in the relativistic problem the potential turns
downward at small radius.

\section{Low Angular Momentum}

For $3<\alpha<4$, the top of the potential barrier lies below $1$.  In that
case every orbit arriving from infinity is a capture orbit, although bound
orbits can still exist in the potential well.  

\begin{tikzpicture}[x=1cm, y=2.4cm, >={Stealth[length=2.5mm]}, thick]
  \def\one{1}
  \def\Vs(#1){\one*(1 - 6.45*exp(-(#1)) + 16.7*exp(-2*(#1)) - 11.25*exp(-3*(#1)))}
  \def\Xs(#1){1.3 + 2.0*(#1)}
  \coordinate (pk) at (1.939,0.8146);   

  \draw[->] (0,-1.1) -- (0,1.45) node[above] {$\widetilde V^2$};
  \draw[->] (0,0) -- (11.0,0) node[right] {$\rho$};
  \draw (0,\one) -- (10.7,\one);
  \node[left] at (0,0) {$0$};
  \node[left] at (0,\one) {$1$};

  \def\E{0.91}
  \draw[dashed, thin] (0,\E) -- (10.7,\E) node[right] {$\tilde{E}^2 < 1$};

  \draw[line width=1.3pt] plot[domain=-0.1069:4.6, samples=400, variable=\s]
    ({\Xs(\s)}, {\Vs(\s)});
  \fill (pk) circle (2pt);

  \node[anchor=west] (lm) at (3.2,1.25) {$\rho_-$};
  \draw[->, thin] (lm.west) -- ($(pk)+(0.08,0.035)$);
  \node at (7.6,0.3) {$3 < \alpha < 4$};
\end{tikzpicture}

Finally consider the case
\begin{equation}
    \alpha < 3
    \qquad
    \left(\widetilde J < 2\sqrt{3}\,GM\right).
\end{equation}
Then $1-3/\alpha<0$, so there are no real solutions for $\rho_\pm$.  The
effective potential has no extrema and takes a qualitatively monotonic form.

\begin{center}
\begin{tikzpicture}[x=1cm, y=2.4cm, >={Stealth[length=2.5mm]}, thick]
  \draw[->] (0,-1.1) -- (0,1.45) node[above] {$\widetilde V^2(\rho)$};
  \draw[->] (0,0) -- (11.0,0) node[right] {$\rho$};
  \draw (0,1) -- (10.7,1);
  \node[left] at (0,0) {$0$};
  \node[left] at (0,1) {$1$};

  \draw[line width=1.3pt] plot[domain=0.7:10.4, samples=200, variable=\x]
    ({\x}, {1 - 2.764*exp(-1.6646*\x) - 1.3636*exp(-((\x-2.4)/3.996)^2)});

  \draw[->, thin] (5.6,0.62) -- (4.5,0.26);

  \node at (7.6,-0.45) {$\alpha < 3$};
\end{tikzpicture}
\end{center}

In this regime there are no stable orbits.  All trajectories with sufficiently
small radius simply continue inward.  

\section{Summary}

The qualitative behavior is controlled by
\begin{equation}
    \alpha = \left(\frac{\widetilde J}{2GM}\right)^2.
\end{equation}
The possibilities can be summarized as follows.

\begin{center}
\renewcommand{\arraystretch}{1.35}
\begin{tabular}{|c|c|c|c|}
\hline
$\alpha$ & $\widetilde E^2<1$ & $1<\widetilde E^2<\widetilde V^2(\rho_-)$ & $\widetilde E^2>\widetilde V^2(\rho_-)$ \\
\hline
$\alpha>4$ & Bound & Unbound & Capture \\
\hline
$3<\alpha<4$ & Bound or capture & --- & Capture \\
\hline
$\alpha<3$ & Capture & --- & Capture \\
\hline
\end{tabular}
\end{center}

At $\alpha=3$, the stable and unstable circular orbits merge at the ISCO,
$r=6GM$.  At $\alpha=4$, the height of the unstable maximum is exactly
$\widetilde V^2(\rho_-)=1$, marking the threshold for scattering orbits from
infinity.

\bigskip
\begin{center}
\emph{Moral: when dealing with a black hole, angular momentum is your friend.}
\end{center}

\chapter{The Schwarzschild Metric: General Orbits and Coordinate Singularities}
\label{chap:lecture22}

\section{General Orbits}

From the previous lecture, the equations of motion for a massive particle
moving in the equatorial plane may be written
\begin{equation}
 \left(\frac{\dd r}{\dd s}\right)^2+\widetilde V^2(r)=\widetilde E^2,
 \qquad
 \widetilde V^2(r)=f(r)\left(1+\frac{\widetilde J^2}{r^2}\right),
 \label{eq:radial}
\end{equation}
with
\begin{equation}
 \frac{\dd\phi}{\dd s}=\frac{\widetilde J}{r^2},
 \qquad \widetilde E\equiv\frac{E}{m},\qquad
 \widetilde J\equiv\frac{J}{m}.
\end{equation}
Here $s$ is proper time.  These equations specify both the radial and
angular motion, but it is often useful to eliminate $s$ and obtain the
\emph{shape} of an orbit, $r(\phi)$, directly.

Using the chain rule,
\begin{align}
 \frac{\dd\phi}{\dd r}
 &=\frac{\dd\phi}{\dd s}\frac{\dd s}{\dd r}
 =\frac{\widetilde J}{r^2}\left(\frac{\dd r}{\dd s}\right)^{-1}
 \\
 &=\pm\frac{\widetilde J}{r^2\sqrt{\widetilde E^2-\widetilde V^2(r)}}.
 \label{eq:phi-r}
\end{align}
The sign distinguishes the two radial branches: $\dd r/\dd s>0$ for
outward motion and $\dd r/\dd s<0$ for inward motion (with the corresponding
sign if $\widetilde J>0$).

Now introduce the reciprocal radial coordinate
\begin{equation}
 u\equiv\frac1r,\qquad \frac{\dd u}{\dd r}=-\frac1{r^2}=-u^2.
\end{equation}
By the chain rule once more,
\begin{align}
 \frac{\dd u}{\dd\phi}
 &=\frac{\dd u}{\dd r}\frac{\dd r}{\dd s}
   \frac{\dd s}{\dd\phi}
 =-\frac1{r^2}\frac{\dd r}{\dd s}\frac{r^2}{\widetilde J}
 =-\frac1{\widetilde J}\frac{\dd r}{\dd s}.
\end{align}
Consequently,
\begin{equation}
 \boxed{\left(\frac{\dd u}{\dd\phi}\right)^2
 =\frac{\widetilde E^2-\widetilde V^2(r)}{\widetilde J^2}.}
\end{equation}
Since $r=1/u$, the effective potential is
\begin{equation}
 \widetilde V^2(u)=\left(1-2GMu\right)
 \left(1+\widetilde J^2 u^2\right),
\end{equation}
and therefore
\begin{equation}
 \boxed{\left(\frac{\dd u}{\dd\phi}\right)^2
 =\frac{1}{\widetilde J^2}\left[\widetilde E^2-
 (1-2GMu)(1+\widetilde J^2u^2)\right].}
 \label{eq:orbit-u}
\end{equation}
This equation is first order in $u(\phi)$.  Separating variables gives
\begin{equation}
 \dd\phi=\pm\frac{\dd u}{\sqrt{\widetilde J^{-2}
 [\widetilde E^2-(1-2GMu)(1+\widetilde J^2u^2)]}},
\end{equation}
so that an orbit is determined implicitly by
\begin{equation}
 \boxed{\phi(u)-\phi(u_0)=\pm\int_{u_0}^{u}
 \frac{\dd\bar u}{\sqrt{\widetilde J^{-2}
 [\widetilde E^2-(1-2GM\bar u)(1+\widetilde J^2\bar u^2)]}}.}
 \label{eq:orbit-integral}
\end{equation}
The integrand is real precisely in the portions of the orbit for which
$\widetilde E^2\geq\widetilde V^2$.  An orbit must be continued from one
radial branch to the other at a turning point.  The integral is generally
expressed in terms of elliptic functions or evaluated numerically.

\section{Black Holes and Coordinate Singularities}

\subsection{Two-dimensional radial spacetime}

To study what happens near the Schwarzschild radius we restrict attention
to radial motion: $\dd\theta=\dd\phi=0$.  The line element becomes
\begin{equation}
 \boxed{\dd s^2=f(r)\,\dd t^2-\frac{\dd r^2}{f(r)},}
 \label{eq:radialmetric}
\end{equation}
which describes an effectively two-dimensional problem in $(t,r)$.
The Schwarzschild metric coefficients appear singular at two radii:
\begin{equation}
 r=R_S:\quad f(r)=0,\quad \frac1{f(r)}\longrightarrow\infty,
 \qquad
 r=0:\quad f(r)\longrightarrow-\infty.
\end{equation}
The divergence of a metric component does not necessarily indicate the presence of a physical singularity.  
For an ordinary star or planet, $R_S$ lies inside the material body,
where the exterior vacuum Schwarzschild solution does not apply.
For a black hole, the exterior vacuum solution extends down to $r=R_S$,
so we must examine what an observer actually experiences there.

The distinction can be checked in a coordinate-invariant way.  For the Schwarzschild geometry,
the squared curvature tensor is
\begin{equation}
 R_{\mu\nu\rho\sigma}R^{\mu\nu\rho\sigma}
 =\frac{48G^2M^2}{r^6}=\frac{12R_S^2}{r^6}.
 \label{eq:kretschmann}
\end{equation}
This is finite at $r=R_S$ but diverges as $r\to0$.  Hence $r=R_S$
is not a curvature singularity, while $r=0$ is.

\subsection{A freely falling observer}

Consider a massive particle falling radially inward from rest at infinity.
For radial motion $\widetilde J=0$ and the initial condition gives
$\widetilde E=1$.  Equation~\eqref{eq:radial} reduces to
\begin{align}
 \left(\frac{\dd r}{\dd s}\right)^2
 &=1-\left(1-\frac{R_S}{r}\right)=\frac{R_S}{r},
 \\
 \therefore\quad \frac{\dd r}{\dd s}&=-\sqrt{\frac{R_S}{r}}.
 \label{eq:infall}
\end{align}
The minus sign selects the inward-moving branch.  In particular,
\begin{equation}
 \left.\frac{\dd r}{\dd s}\right|_{r=R_S}=-1.
\end{equation}
Thus the particle crosses $R_S$ with no singular behavior in its proper
time.  Indeed,
\begin{equation}
 \dd s=-\sqrt{\frac{r}{R_S}}\,\dd r,
\end{equation}
so the elapsed proper time between $r_i$ and $r_f<r_i$ is
\begin{equation}
 \Delta s=\frac{2}{3\sqrt{R_S}}\left(r_i^{3/2}-r_f^{3/2}\right).
\end{equation}
In particular, the proper time remaining from the horizon to $r=0$
for this trajectory is just $2R_S/3$.

\subsection{The same fall in Schwarzschild time}

The time equation from the previous lecture gives
\begin{equation}
 \frac{\dd t}{\dd s}=\frac{\widetilde E}{f(r)}.
\end{equation}
For a particle falling from rest at infinity $\widetilde E=1$, and
\begin{align}
 \frac{\dd r}{\dd t}
 &=\frac{\dd r/\dd s}{\dd t/\dd s}
 =f(r)\frac{\dd r}{\dd s}
 =-\left(1-\frac{R_S}{r}\right)\sqrt{\frac{R_S}{r}}.
\end{align}
Just outside $r=R_S$ this tends to zero:
\begin{equation}
 \boxed{\frac{\dd r}{\dd t}\longrightarrow0\quad(r\to R_S^+).}
\end{equation}
At the same time $\dd t/\dd s$ becomes arbitrarily large.  The
infalling observer reaches the horizon in finite proper time $s$, but
Schwarzschild coordinate time $t$ grows without bound along the same
approaching trajectory.  This contrast is a property of the chosen
time coordinate, not a physical barrier encountered by the observer.

\section{Radial Photons}

For a radial light ray the spacetime interval vanishes, $\dd s^2=0$.
Equation~\eqref{eq:radialmetric} becomes
\begin{equation}
 0=f(r)\,\dd t^2-\frac{\dd r^2}{f(r)}.
\end{equation}
Multiplying by $f(r)$ away from the horizon,
\begin{equation}
 f(r)^2\,\dd t^2=\dd r^2,
\end{equation}
and thus
\begin{equation}
 \boxed{\frac{\dd r}{\dd t}=\pm f(r)
 =\pm\left(1-\frac{R_S}{r}\right).}
 \label{eq:nullslopes}
\end{equation}
Outside $R_S$ the plus sign corresponds to an outgoing photon and the
minus sign to an ingoing photon, with $t$ increasing toward the future.
Both have $\dd r/\dd t\to0$ as $r\to R_S^+$.

We can also integrate these equations explicitly:
\begin{align}
 \dd t
 &=\pm\frac{\dd r}{f(r)}
 =\pm\frac{r\,\dd r}{r-R_S}
 =\pm\left(1+\frac{R_S}{r-R_S}\right)\dd r,
 \\
 t(r)-t_0
 &=\pm\left[r+R_S\ln\left|\frac{r}{R_S}-1\right|\right].
 \label{eq:null-integral}
\end{align}
The logarithm becomes unbounded at the horizon.  Thus a ray approaching
$R_S$ reaches it only at an infinite value of Schwarzschild time,
even though the horizon itself is a regular part of the spacetime.

\subsection{Radial null trajectories in the \texorpdfstring{$(t,r)$}{(t,r)} plane}

The following diagram plots representative branches of the
integrated null trajectories.  Outgoing rays satisfy $\dd t/\dd r=1/f(r)$;
ingoing rays satisfy $\dd t/\dd r=-1/f(r)$.  The near-horizon portions
of these curves become increasingly vertical in Schwarzschild
coordinates.

\begin{center}
\begin{tikzpicture}[x=1.3cm, y=0.75cm, >={Stealth[length=2.5mm]}, thick]
  \pgfmathsetmacro{\rz}{1.77}
  \pgfmathsetmacro{\rsz}{\rz + ln(\rz - 1)}
  \pgfmathsetmacro{\slope}{\rz/(\rz - 1)}   

  \foreach \y in {-4.3,-3.3,...,3.8}
    \draw[thin] (0.05,\y) -- (0.85,\y+0.6);
  \draw[->] (0,-4.6) -- (0,4.9) node[above] {$t$};
  \draw (1,-4.6) -- (1,4.6);
  \draw[->] (0,0) -- (5.6,0) node[right] {$r$};

  \draw[|-|, thin] (0,-5.2) -- node[below=2pt] {$R_S$} (1,-5.2);

  \def\tout(#1){1 + exp(#1) + #1 - \rsz}      
  \def\tin(#1){-(1 + exp(#1) + #1) + \rsz}    
  \draw plot[domain=-3.9:1.2, samples=120, variable=\s] ({1 + exp(\s)}, {\tout(\s)});
  \draw plot[domain=-3.9:1.2, samples=120, variable=\s] ({1 + exp(\s)}, {\tin(\s)});

  \foreach \a in {-1.9, 0.9}
    \draw[-{Stealth[length=2.5mm]}] plot[domain=\a-0.05:\a, samples=2, variable=\s]
      ({1 + exp(\s)}, {\tout(\s)});
  \foreach \a in {-1.9, 0.55}
    \draw[{Stealth[length=2.5mm]}-] plot[domain=\a-0.05:\a, samples=2, variable=\s]
      ({1 + exp(\s)}, {\tin(\s)});

  \pgfmathsetmacro{\h}{0.75}
  \pgfmathsetmacro{\w}{\h/\slope}
  \draw[fill=gray!20, line join=round]
    (\rz,0) -- (\rz-\w,\h) arc[start angle=180, end angle=360, x radius=\w, y radius=0.12]
    -- cycle;
  \draw (\rz,\h) ellipse ({\w} and 0.12);
  \fill (\rz,0) circle (1.6pt);

  \node[anchor=west] (lc) at (2.5,0.65) {Light cone};
  \draw[->, thin] (lc.west) -- (\rz+\w+0.05,0.6);
  \node[anchor=west] (out) at (4.45,3.05) {Outgoing photon};
  \draw[->, thin] (out.west) -- (3.95,3.4);
  \node[anchor=west, align=left] (in) at (4.45,-3.2) {Ingoing photon};
  \draw[->, thin] (in.west) -- (4.0,-3.4);
\end{tikzpicture}
\end{center}

\section{Light Cones Outside the Schwarzschild Radius}

At each event the two radial null directions form the edges of the local
light cone.  Setting $\dd s^2=0$ in the radial metric gives
\begin{equation}
 \frac{\dd t}{\dd r}=\pm\frac1{f(r)}.
 \label{eq:cone-slopes}
\end{equation}
Outside the horizon $f(r)>0$, so future-directed timelike motion still means
increasing $t$.  In a $(t,r)$ diagram the future light cone therefore opens
upward, just as it does in flat spacetime.

The important point is that the \emph{opening angle depends on radius}.
Far from the black hole, $f(r)\to 1$, so the null directions have slopes
$\dd t/\dd r\approx\pm1$ and the cone looks essentially Minkowskian.
As $r$ decreases toward $R_S$, the quantity $f(r)$ decreases, so
\begin{equation}
 \left|\frac{\dd t}{\dd r}\right|=\frac1{f(r)}
 \quad\text{increases,}
 \qquad
 \left|\frac{\dd r}{\dd t}\right|=f(r)
 \quad\text{decreases.}
\end{equation}
Thus, when we draw the cone as a function of radius, it becomes narrower and
narrower in the radial direction.  

\begin{center}
\begin{tikzpicture}[x=1.3cm, y=1cm, >={Stealth[length=2.5mm]}, thick]
  \def\h{0.9}   
  \def\e{0.1}  
  \newcommand{\cone}[1]{
    \pgfmathsetmacro{\w}{\h*(#1-1)/#1}
    \draw[fill=gray!25, line join=round]
      (#1,0) -- (#1-\w,\h) arc[start angle=180, end angle=360, x radius=\w, y radius=\e] -- cycle;
    \draw[fill=gray!8] (#1,\h) ellipse ({\w} and {\e});
    \draw[thin, dashed] (#1-\w,-\h) arc[start angle=180, end angle=0, x radius=\w, y radius=\e];
    \draw[fill=gray!25, fill opacity=0.9, line join=round]
      (#1,0) -- (#1-\w,-\h) arc[start angle=180, end angle=360, x radius=\w, y radius=\e] -- cycle;
    \fill (#1,0) circle (1.5pt);
  }

  \foreach \y in {-2.9,-2.2,...,2.8}
    \draw[thin] (0.05,\y) -- (0.85,\y+0.45);
  \draw[->] (0,-3.2) -- (0,3.6) node[above] {$t$};
  \draw (1,-3.2) -- (1,3.4);
  \draw[->] (0,0) -- (6.0,0) node[right] {$r$};

  \draw[|-|, thin] (0,-3.6) -- node[below=2pt] {$R_S$} (1,-3.6);

  \foreach \r in {1.2, 2.0, 3.2, 4.8}
    {\cone{\r}}
\end{tikzpicture}
\end{center}

The cone at large $r$ is wide, while the cone drawn close to $R_S$ is almost
pinched shut.  In Schwarzschild coordinates the limiting cone at the horizon
is infinitely narrow because
\begin{equation}
 f(r)\to0^+
 \qquad\Longrightarrow\qquad
 \frac{\dd t}{\dd r}\to\pm\infty.
\end{equation}
So on a $(t,r)$ diagram the null rays become tangent to the $t$ direction.
This should \emph{not} be interpreted as a physical collapse of causality.
It only tells us that Schwarzschild coordinates are becoming singular at
$r=R_S$.

\section{Inside the Schwarzschild Radius}

For $r<R_S$, the function $f(r)$ is negative.  It is convenient to define
\begin{equation}
 F(r)\equiv -f(r)=\frac{R_S}{r}-1>0.
\end{equation}
Then the radial part of the interval may be written as
\begin{align}
 \dd s^2
 &= -F(r)\,\dd t^2+\frac{\dd r^2}{F(r)}.
 \label{eq:radial-interior}
\end{align}
The key qualitative point is that inside the horizon the roles of $t$ and $r$
have interchanged: the $r$ direction is timelike, while $t$ is spacelike.
Accordingly, the local light cone has rotated.

For a radial null ray we set $\dd s^2=0$ and obtain
\begin{equation}
 \left|\frac{\dd r}{\dd t}\right|=F(r)=\frac{R_S}{r}-1.
 \label{eq:null-inner}
\end{equation}
There are still two null directions, but they no longer mean ``ingoing'' and
``outgoing'' in the same way as outside the horizon, because $t$ is no longer
a time coordinate.  The future direction must be identified by continuity of
the cone across the horizon.  When this is done, one finds that \emph{both}
future-directed null rays point toward smaller $r$.

Equivalently, if $\lambda$ is any future-increasing affine parameter,
\begin{equation}
 \boxed{\frac{\dd r}{\dd\lambda}<0\qquad (0<r<R_S).}
\end{equation}
The same is true for every future-directed timelike worldline.  Once an
observer crosses the horizon, he inevitably travels toward the singularity at $r = 0$. 

\subsection{The cones tip through ninety degrees}

This tipping can be represented schematically by drawing the local cones as a
function of radius.  As we pass inside the horizon, the cones no longer open
upward in the $t$ direction.  Instead they open left and right, with the
future half pointing toward smaller $r$.  In that sense the cones are now
``horizontal.'' 

\begin{center}
\begin{tikzpicture}[x=6cm, y=3cm, >={Stealth[length=2.5mm]}, thick]
  \pgfmathsetmacro{\rz}{0.9}                       
  \pgfmathsetmacro{\rsz}{\rz + ln(1 - \rz)}
  \def\ta(#1){(1 - exp(#1) + #1) - \rsz}
  \def\tb(#1){-((1 - exp(#1) + #1) - \rsz)}

  \draw[->] (0,-1.75) -- (0,1.8) node[above] {$t$};
  \draw[->] (0,0) -- (1.45,0) node[right] {$r$};
  \draw (1,-1.75) -- (1,1.75);
  \draw[|-|, thin] (0,-1.95) -- node[below=2pt] {$R_S$} (1,-1.95);

  \draw plot[domain=-4.0:0, samples=150, variable=\s] ({1 - exp(\s)}, {\ta(\s)});
  \draw plot[domain=-4.0:0, samples=150, variable=\s] ({1 - exp(\s)}, {\tb(\s)});

  \foreach \a in {-3.3, -0.7} {
    \draw[-{Stealth[length=2.5mm]}] plot[domain=\a-0.02:\a, samples=2, variable=\s]
      ({1 - exp(\s)}, {\ta(\s)});
    \draw[-{Stealth[length=2.5mm]}] plot[domain=\a-0.02:\a, samples=2, variable=\s]
      ({1 - exp(\s)}, {\tb(\s)});
  }

  \newcommand{\cone}[2]{
    \pgfmathsetmacro{\H}{#2*#1/(1-#1)}
    \pgfmathsetmacro{\e}{0.012}
    \draw[fill=gray!25, line join=round]
      (#1,0) -- (#1-#2,\H) arc[start angle=90, end angle=270, x radius=\e, y radius=\H]
      -- cycle;
    \draw[fill=gray!8] (#1-#2,0) ellipse ({\e} and {\H});
    \fill (#1,0) circle (1.5pt);
  }
  \cone{0.3}{0.2}
  \cone{0.6}{0.1}
  \cone{\rz}{0.025}

  \node[align=center] (lc) at (0.33,-0.55) {Light\\ cone};
  \draw[->, thin] (lc.north west) -- (0.13,-0.12);
  \draw[->, thin] (lc.north east) -- (0.49,-0.17);
\end{tikzpicture}
\end{center}

The cone nearest the horizon has nearly completed the flip from vertical to
horizontal.  Deeper inside, the future half points toward the
left, that is, toward smaller $r$.  Because of the tipping of the light cones,
we can travel in ``time'' all we want, but must fall inexorably toward the
singularity at $r = 0$. 

For completeness, equation~\eqref{eq:nullslopes} can still be integrated on
the interior patch to give the coordinate form of radial null curves:
\begin{equation}
 t(r)=t_0\pm\left[r+R_S\ln\left(1-\frac{r}{R_S}\right)\right].
 \label{eq:inner-null}
\end{equation}
For any two radii strictly inside the horizon, this expression remains finite.
The divergence occurs only as one tries to describe the horizon itself in
Schwarzschild time.

\section{The Singularity Lies in the Future}

The preceding discussion can be summarized in a single schematic picture.
Outside the horizon, the future half of the cone points upward in Schwarzschild
time.  At the horizon the cone appears to pinch in Schwarzschild coordinates.
Inside the horizon, the cone has tipped over so that the future points toward
smaller $r$.

\begin{center}
\begin{tikzpicture}[thick]
  \def\H{1.2}  \def\e{0.1}
  \newcommand{\hatchtri}[4]{
    \begin{scope}
      \clip #2 -- #3 -- #4 -- cycle;
      \foreach \k in {0,...,60}
        \draw[gray!80, line width=0.5pt] (#1-4+\k*0.13,-\H) -- ++(2*\H,2*\H);
    \end{scope}
  }

  \newcommand{\incone}[2]{
    \pgfmathsetmacro{\L}{\H*(1-#2)/#2}
    \hatchtri{#1}{(#1-\L,\H)}{(#1+\L,\H)}{(#1,0)}
    \hatchtri{#1}{(#1-\L,-\H)}{(#1+\L,-\H)}{(#1,0)}
    \draw (#1-\L,\H) -- (#1+\L,-\H)  (#1-\L,-\H) -- (#1+\L,\H);
    \draw (#1-\L,0) ellipse ({\e} and {\H});
    \draw (#1+\L,0) ellipse ({\e} and {\H});
    \node[left] at (#1-\L-\e,0) {$F$};
    \node[right] at (#1+\L+\e,0) {$P$};
  }
  \newcommand{\outcone}[2]{%
    \pgfmathsetmacro{\L}{\H*(#2-1)/#2}
    \hatchtri{#1}{(#1-\L,\H)}{(#1-\L,-\H)}{(#1,0)}
    \hatchtri{#1}{(#1+\L,\H)}{(#1+\L,-\H)}{(#1,0)}
    \draw (#1-\L,\H) -- (#1+\L,-\H)  (#1-\L,-\H) -- (#1+\L,\H);
    \draw (#1,\H) ellipse ({\L} and {\e});
    \draw (#1,-\H) ellipse ({\L} and {\e});
    \node[above] at (#1,\H+\e) {$F$};
    \node[below] at (#1,-\H-\e) {$P$};
  }

  \incone{1.3}{0.5}
  \incone{4.0}{0.8}
  \outcone{7.0}{1.3}
  \outcone{9.5}{2.5}

  \draw[dashed] (5.5,-1.9) -- (5.5,1.9);
  \node[below] at (5.5,-1.9) {$R_S$};
\end{tikzpicture}
\end{center}

This picture is the geometric content of the ``coordinate singularity.''
What seems paradoxical in Schwarzschild time is simply the fact that the cone
is rotating as we move through the horizon.  The horizon is not a curvature
singularity; it is the place where Schwarzschild coordinates cease to provide
a regular description.

It also resolves the apparent contradiction between the distant observer and
the infalling observer.  The statement that the horizon is reached only at
$t\to\infty$ refers to the Schwarzschild time coordinate of the outside chart.
The infalling observer nonetheless reaches the horizon in finite proper time. 
Once the cone has tipped, every future-directed timelike or
null path leads to smaller $r$, and the singularity at $r=0$ lies in the
observer's future. The horizon, for which all null geodesics converge to 
$r = 0$, is called a \textit{trapped surface}. 

We next constreuct a coordinate system which is well-behaved at $r = R_S$. 

\chapter{Black Holes: Rindler Space and Horizons}
\label{chap:lecture23}

\section{Rindler Space}

As a simple example of how to remove an apparent coordinate singularity,
consider the two-dimensional spacetime with line element
\begin{equation}
   \boxed{ds^2=x^2dt^2-dx^2.}
   \label{eq:rindler}
\end{equation}
The coordinate ranges are
\begin{equation}
    -\infty<t<\infty,\qquad 0<x<\infty.
\end{equation}
The metric and its inverse are
\begin{equation}
    g_{\mu\nu}=
    \begin{pmatrix}-x^2&0\\[1pt]0&1\end{pmatrix},
    \qquad
    g^{\mu\nu}=
    \begin{pmatrix}-x^{-2}&0\\[1pt]0&1\end{pmatrix}.
    \label{eq:rindler-matrices}
\end{equation}
Thus the determinant tends to zero and the inverse metric diverges as
$x\to0$.  The line $x=0$ is excluded from the coordinate domain.
This failure of the coordinates does not by itself establish a curvature
singularity.  In particular, the proper meaning of the boundary must be
determined by examining curves which approach it, rather than by looking at
individual metric components.

This is reminiscent of the apparent singularity of Schwarzschild
coordinates at $r=2GM$.  Rindler space provides a simpler model because the
underlying spacetime turns out to be flat.

\begin{center}
\begin{tikzpicture}[x=0.92cm,y=0.82cm,>=Latex]
  \fill[gray!12] (-0.92,-2.65) rectangle (0,2.65);
  \foreach \h in {-2.55,-2.15,...,2.45}
    \draw[gray!65] (-0.85,\h) -- (-0.12,\h+0.38);
  \draw[very thick] (0,-2.65)--(0,2.65);
  \draw[->] (0,-2.85)--(0,3.0) node[above] {$t$};
  \draw[->] (0,0)--(5.4,0) node[right] {$x$};
  \node[align=center] at (2.8,1.30) {Rindler coordinate patch\\$x>0$};
  \node[align=center,left] at (-0.98,1.15) {outside\\the chart};
  \node[below right] at (0,0) {$x=0$};
\end{tikzpicture}
\end{center}

We first follow null geodesics to find coordinates in which the
boundary can be understood more clearly.

\section{Null Coordinates}

For radial null motion, $ds^2=0$.  From
Eq.~\eqref{eq:rindler},
\begin{equation}
   x^2dt^2-dx^2=0,
   \qquad\Longrightarrow\qquad
   \frac{dt}{dx}=\pm\frac{1}{x}.
\end{equation}
Integrating,
\begin{equation}
   t(x)=\pm\ln x+\text{constant}.
\end{equation}
For an outgoing photon, $dx/dt>0$, so $dt/dx=+1/x$; for an
ingoing photon, $dx/dt<0$, so $dt/dx=-1/x$.  Thus
\begin{align}
   t-\ln x &=\text{constant}
      &&\text{(outgoing)},\label{eq:outgoing}\\
   t+\ln x &=\text{constant}
      &&\text{(ingoing)}.\label{eq:ingoing}
\end{align}
The combinations that stay constant along the light rays suggest
the null coordinates
\begin{align}
   \bar U &\equiv t-\ln x,
   &
   d\bar U &=dt-\frac{dx}{x},\\
   \bar V &\equiv t+\ln x,
   &
   d\bar V &=dt+\frac{dx}{x}.
\end{align}
Multiplying the differentials,
\begin{equation}
  d\bar U\,d\bar V
  =\left(dt-\frac{dx}{x}\right)
   \left(dt+\frac{dx}{x}\right)
  =dt^2-\frac{dx^2}{x^2}.
\end{equation}
Therefore
\begin{equation}
    \boxed{ds^2=x^2\,d\bar U\,d\bar V.}
\end{equation}
Moreover,
\begin{equation}
    \bar V-\bar U=2\ln x,
    \qquad x^2=e^{\bar V-\bar U},
\end{equation}
and hence
\begin{equation}
   \boxed{ds^2=e^{\bar V-\bar U}\,d\bar U\,d\bar V.}
   \label{eq:UVmetric}
\end{equation}

Since $t$ takes all real values and $\ln x$ takes all real values,
both $\bar U$ and $\bar V$ range from $-\infty$ to $+\infty$.
Null geodesics are now the coordinate lines
\begin{equation}
    \bar U=\text{constant}
    \qquad\hbox{or}\qquad
    \bar V=\text{constant}.
\end{equation}
The important point is that \emph{the null coordinates are themselves the
coordinates along the edges of the light cones}.  To make the causal
interpretation explicit, consider an infinitesimal displacement from an event
$P$.  Since the conformal factor $e^{\bar V-\bar U}$ is positive,
\begin{equation}
    ds^2\ge0
    \quad\Longleftrightarrow\quad
    d\bar U\,d\bar V\ge0
\end{equation}
for timelike or null displacements.  A future-directed displacement also
satisfies
\begin{equation}
    dt=\frac12(d\bar U+d\bar V)>0.
\end{equation}
Combining these conditions gives
\begin{equation}
    \boxed{d\bar U\ge0,\qquad d\bar V\ge0
    \qquad\text{(future-directed causal displacement).}}
\end{equation}
Inside the future light cone, both inequalities are strict; on its two
boundaries, one of the two differentials vanishes.  The past light cone has
$d\bar U\le0$ and $d\bar V\le0$.  Thus light cones in null-coordinate
diagrams are bounded by \emph{horizontal and vertical rays}, rather than by
two diagonal lines as in a $(t,x)$ spacetime diagram.

The original boundary $x=0$ has not yet been made regular: at fixed
finite $t$, it corresponds to $\bar U\to+\infty$ and
$\bar V\to-\infty$.  The next transformation will remedy this.

\begin{center}
\begin{tikzpicture}[>={Stealth[length=2.5mm]}, thick]
  \def\Ex{1.7} \def\Ey{1.2}   
  \def\s{2.4}                 
  \def\e{0.13}                

  \draw[->] (-3.2,0) -- (5.0,0) node[right] {$\bar{U}$};
  \draw[->] (0,-2.8) -- (0,4.2) node[above] {$\bar{V}$};

  \newcommand{\nullcone}[1]{
    \pgfmathsetmacro{\d}{#1*\s}
    \fill[gray!25] (\Ex,\Ey) -- (\Ex,\Ey+\d) -- (\Ex+\d,\Ey) -- cycle;
    \draw[fill=gray!8, rotate around={-45:(\Ex+\d/2,\Ey+\d/2)}]
      (\Ex+\d/2,\Ey+\d/2) ellipse ({\s/sqrt(2)} and {\e});
    \draw[line join=round] (\Ex,\Ey+\d) -- (\Ex,\Ey) -- (\Ex+\d,\Ey);
  }
  \nullcone{1}
  \nullcone{-1}
  \fill (\Ex,\Ey) circle (1.6pt);

  \node[anchor=west, align=left] (lc) at (4.6,2.6) {Light\\ cone};
  \draw[->, thin] (lc.west) -- (\Ex+0.62*\s+0.12,\Ey+0.38*\s+0.12);
\end{tikzpicture}
\end{center}

Because $\bar U=t-\ln x$ and $\bar V=t+\ln x$, a photon traveling toward
increasing $x$ has constant $\bar U$, whereas one traveling toward
decreasing $x$ has constant $\bar V$.  The same construction works at
every event: the light cones do not narrow or tilt in these null coordinates.

\section{Extending the Null Coordinates}

Define new coordinates
\begin{equation}
    u\equiv-e^{-\bar U},
    \qquad
    v\equiv e^{\bar V}.
    \label{eq:uvdef}
\end{equation}
Taking differentials,
\begin{equation}
    du=e^{-\bar U}\,d\bar U,
    \qquad
    dv=e^{\bar V}\,d\bar V.
\end{equation}
Consequently,
\begin{equation}
  du\,dv=e^{\bar V-\bar U}d\bar U\,d\bar V,
\end{equation}
and Eq.~\eqref{eq:UVmetric} becomes
\begin{equation}
    \boxed{ds^2=du\,dv.}
    \label{eq:uvflat}
\end{equation}
The metric coefficients are now finite and constant everywhere.

But there is still a distinction between the \emph{original coordinate
patch} and the \emph{extended spacetime}.  Because exponentials are
positive, Eq.~\eqref{eq:uvdef} implies
\begin{equation}
    u<0,\qquad v>0
\end{equation}
throughout the original Rindler patch.  This is only the upper-left
quadrant of the $(u,v)$ plane.

\begin{center}
\begin{tikzpicture}[>={Stealth[length=2.5mm]}, thick]
  \def\Ex{-1.9} \def\Ey{1.7}  
  \def\s{1.3}                 
  \def\e{0.11}                

  \begin{scope}
    \clip (-4.0,0) rectangle (0,3.6);
    \foreach \k in {0,...,30}
      \draw[gray!70, line width=0.5pt] (-8+\k*0.28,0) -- ++(3.6,3.6);
  \end{scope}

  \draw[->] (-4.3,0) -- (3.0,0) node[right] {$u$};
  \draw[->] (0,-2.6) -- (0,4.0) node[above] {$v$};

  \newcommand{\nullcone}[2]{
    \pgfmathsetmacro{\a}{#1*\s} \pgfmathsetmacro{\b}{#2*\s}
    \pgfmathsetmacro{\ang}{atan2(\b,-\a)}
    \fill[white] (\Ex,\Ey) -- (\Ex,\Ey+\b) -- (\Ex+\a,\Ey) -- cycle;
    \fill[gray!25] (\Ex,\Ey) -- (\Ex,\Ey+\b) -- (\Ex+\a,\Ey) -- cycle;
    \draw[fill=gray!8, rotate around={\ang:(\Ex+\a/2,\Ey+\b/2)}]
      (\Ex+\a/2,\Ey+\b/2) ellipse ({\s/sqrt(2)} and {\e});
    \draw[line join=round] (\Ex,\Ey+\b) -- (\Ex,\Ey) -- (\Ex+\a,\Ey);
  }
  \nullcone{-1}{1}
  \nullcone{1}{-1}
  \fill (\Ex,\Ey) circle (1.5pt);

  \node[anchor=east, align=left] (ar) at (-4.7,3.1) {Allowed\\ region};
  \draw[->, thin] (ar.east) -- (-3.55,2.9);
  \node[anchor=east, align=left] (lc) at (-4.7,1.5) {Light\\ cone};
  \draw[->, thin] (lc.east) -- (-2.85,2.25);
\end{tikzpicture}
\end{center}

Within the patch we can combine the transformations:
\begin{equation}
  u=-xe^{-t},\qquad v=xe^t.
  \label{eq:uvxt}
\end{equation}
Their product and ratio are
\begin{equation}
   uv=-x^2,
   \qquad
   -\frac{v}{u}=e^{2t}.
   \label{eq:hyperbola-rays}
\end{equation}
Therefore surfaces of constant $x$ are hyperbolae,
\begin{equation}
    uv=-x_0^2,
\end{equation}
whereas constant-$t$ surfaces are straight rays through the origin,
\begin{equation}
    v=-e^{2t_0}u.
\end{equation}
The null lines $u=\text{constant}$ and $v=\text{constant}$ are vertical
and horizontal, respectively.  The derivatives
\begin{equation}
   \frac{du}{d\bar U}=e^{-\bar U}>0,
   \qquad
   \frac{dv}{d\bar V}=e^{\bar V}>0
\end{equation}
show that the reparametrization preserves the future direction along
both null axes.  Again the future light cone is the upper-right quadrant
of the tangent plane at each event:
\begin{equation}
   \boxed{du\ge0,\qquad dv\ge0.}
\end{equation}
The original region $u<0$, $v>0$ has a null boundary rather than a
curvature singularity: the metric $ds^2=du\,dv$ remains regular
there.

\begin{center}
\begin{tikzpicture}[scale=0.9, >={Stealth[length=2.5mm]}, thick]

  \draw[->] (-5.6,0) -- (3.0,0) node[right] {$u$};
  \draw[->] (0,0) -- (0,5.6) node[above] {$v$};

  \foreach \x in {1.0, 2.0}
    \draw plot[domain=-5.2:{-\x*\x/5.2}, samples=100, variable=\u] ({\u}, {-\x*\x/\u});

  \draw (0,0) -- (-5.2,{0.6*5.2});
  \draw (0,0) -- ({-5.2/1.6},5.2);

  \node (xc) at (-2.0,6.0) {$x = \mathrm{const.}$};
  \draw[->, thin] (xc.south) -- (-1.0,4.15);

  \node (tc) at (-5.0,4.4) {$t = \mathrm{const.}$};
  \draw[->, thin] (tc.east) -- (-2.55,4.0);
  \draw[->, thin] (tc.south) -- (-4.3,2.65);

  \node[anchor=west] (vp) at (0.7,3.3)
    {$\left\{\begin{array}{l} x = 0\\ t = +\infty \end{array}\right.$};
  \draw[->, thin] (vp.west) -- (0.08,3.3);

  \node[anchor=east] (um) at (-2.2,-0.85)
    {$\left.\begin{array}{l} x = 0\\ t = -\infty \end{array}\right\}$};
  \draw[->, thin] (um.east) to[bend right=30] (-1.7,-0.08);
\end{tikzpicture}
\end{center}

The boundary of the original patch corresponds to portions of the
null axes:
\begin{align}
  t\to+\infty,\quad x\to0,\quad v\text{ finite}
      &\quad\Longrightarrow\quad u=0,\ v>0,\\
  t\to-\infty,\quad x\to0,\quad u\text{ finite}
      &\quad\Longrightarrow\quad v=0,\ u<0.
\end{align}
At finite $t$ and $x\to0$, both $u$ and $v$ tend to zero.  Thus
$x=0$ is not a single regular line in the extended diagram.

\section{Geodesic Completeness}

To understand what it means for a coordinate patch to have an edge, we
must distinguish two different notions.  A coordinate chart can stop
at a boundary even though physical curves can continue; by contrast,
a geodesic is \emph{incomplete} if it cannot be continued to arbitrarily
large values of its affine parameter in the spacetime under consideration.
The finiteness of the affine parameter is crucial: a coordinate time
may tend to infinity without the geodesic being complete.

Here we can check this directly.  The metric in the new null coordinates is
\begin{equation}
   ds^2=du\,dv,
   \qquad
   g_{uv}=g_{vu}=- \frac12,
\end{equation}
with all other components vanishing.  Since these components are constant,
all connection coefficients vanish:
\begin{equation}
   \Gamma^\mu{}_{\nu\sigma}=0.
\end{equation}
Thus the affinely parameterized geodesic equations reduce to
\begin{equation}
   \frac{d^2u}{d\lambda^2}=0,
   \qquad
   \frac{d^2v}{d\lambda^2}=0,
\end{equation}
with general solution
\begin{equation}
   \boxed{u(\lambda)=u_0+a\lambda,
   \qquad v(\lambda)=v_0+b\lambda.}
   \label{eq:affine-null-general}
\end{equation}
For a causal future-directed geodesic we take $a\ge0$ and $b\ge0$.
The null condition is
\begin{equation}
   0=ds^2=ab\,d\lambda^2
   \qquad\Longrightarrow\qquad ab=0.
\end{equation}
Consequently the two families of null geodesics are
\begin{equation}
   v=v_0,\quad u=u_0+a\lambda,
   \qquad\text{or}\qquad
   u=u_0,\quad v=v_0+b\lambda.
\end{equation}
In particular, consider an ingoing light ray that starts at an event
$u_0<0$, $v_0>0$, with $a>0$ and $b=0$.  It reaches the future
Rindler horizon $u=0$ at
\begin{equation}
   \boxed{\lambda_{\rm H}=-\frac{u_0}{a}<\infty.}
\end{equation}
Within the restricted region $u<0$, $v>0$, the ray cannot be extended
beyond this value, even though nothing is singular in the metric.
Similarly, a past-directed null ray can meet $v=0$ at finite affine
parameter.  This is the precise sense in which the \emph{Rindler wedge
is geodesically incomplete}.

\begin{center}
\begin{tikzpicture}[>={Stealth[length=2.5mm]}, thick,
    geo/.style={line width=1.3pt},
    mid/.style={-{Stealth[length=3mm]}},
    endpt/.style={circle, draw, fill=white, inner sep=1.8pt, line width=1pt}]
  \def\R{4.5}

  \fill[gray!10] (-\R,0) rectangle (0,\R);
  \begin{scope}
    \clip (-\R,0) rectangle (0,\R);
    \foreach \x in {0.8, 1.6, 2.4, 3.2}
      \draw[gray!50, thin] plot[domain=-\R:{-\x*\x/\R}, samples=80, variable=\u]
        ({\u}, {-\x*\x/\u});
    \foreach \m in {0.35, 0.7, 1.4, 2.8}
      \draw[gray!50, thin] (0,0) -- (-\R,\m*\R);
  \end{scope}

  \draw[->] (-\R-0.4,0) -- (1.2,0) node[right] {$u$};
  \draw[->] (0,-0.6) -- (0,\R+0.5) node[above] {$v$};
  \node[anchor=west, align=left] at (0.1,1.0) {$x = 0$\\ $t = +\infty$};
  \node[below] at (-3.0,-0.05) {$x = 0,\ t = -\infty$};

  \draw[geo] (-3.4,0) -- (0,3.4);
  \draw[geo, mid] (-3.4,0) -- (-1.4,2.0);
  \node[rotate=45, below] at (-2.3,1.1) {timelike};

  \draw[geo] (-\R,2.7) -- (0,2.7);
  \draw[geo, mid] (-\R,2.7) -- (-3.4,2.7);
  \node[above] at (-2.3,2.7) {null};

  \draw[geo] (-1.0,0) -- (-1.0,\R);
  \draw[geo, mid] (-1.0,0) -- (-1.0,3.8);
  \node[rotate=90, above] at (-1.0,1.3) {null};

  \foreach \p in {(0,2.7), (-1.0,0), (-3.4,0), (0,3.4)}
    \node[endpt] at \p {};

  \node[anchor=north west, align=left, font=\small] at (1.4,\R+0.3)
    {$\circ$ geodesic leaves the wedge\\ \phantom{$\circ$} at finite affine parameter\\
     \phantom{$\circ$} or proper time};
\end{tikzpicture}
\end{center}

Timelike geodesics can be incomplete in this patch as well.  For example,
choose $a=b=1$ in Eq.~\eqref{eq:affine-null-general}.  Then
\begin{equation}
   ds^2=du\,dv=d\lambda^2,
\end{equation}
so $\lambda$ is the proper time $s$ (up to an additive constant).
If $u_0<0$ and $v_0>0$, the worldline reaches $u=0$ after the finite
proper-time interval
\begin{equation}
   \Delta s=-u_0.
\end{equation}
The diagonal line in the diagram illustrates such a timelike geodesic.
Notice that these are freely falling trajectories, not the
accelerated worldlines $x=\text{constant}$ considered below.

However, we can now \emph{extend} the coordinate ranges to
\begin{equation}
   -\infty<u<\infty,
   \qquad
   -\infty<v<\infty.
\end{equation}
There is no obstruction to continuing either line through the horizon
because the metric is exactly $ds^2=du\,dv$ on both sides.  As we will
see next, the resulting extended spacetime is the complete two-dimensional
Minkowski spacetime.  In this example incompleteness of the Rindler wedge
reflects an artificial restriction of the manifold, not a curvature
singularity.

\section{Minkowski Coordinates}

Introduce
\begin{equation}
   u=T-X,\qquad v=T+X.
   \label{eq:TXdef}
\end{equation}
Since
\begin{equation}
    du=dT-dX,\qquad dv=dT+dX,
\end{equation}
we have
\begin{equation}
    du\,dv=(dT-dX)(dT+dX)=dT^2-dX^2.
\end{equation}
Hence
\begin{equation}
   \boxed{ds^2=dT^2-dX^2.}
   \label{eq:minkowski}
\end{equation}
This is simply the two-dimensional Minkowski line element, and its
curvature vanishes.  The apparent singularity of Eq.~\eqref{eq:rindler}
came entirely from the original coordinate choice.

Inverting Eq.~\eqref{eq:TXdef},
\begin{equation}
  T=\frac{v+u}{2},
  \qquad
  X=\frac{v-u}{2}.
\end{equation}
Using Eq.~\eqref{eq:uvxt} gives
\begin{align}
   X&=\frac{x}{2}(e^t+e^{-t})=x\cosh t,
      \label{eq:Xrindler}\\
   T&=\frac{x}{2}(e^t-e^{-t})=x\sinh t.
      \label{eq:Trindler}
\end{align}
Consequently
\begin{equation}
   X^2-T^2=x^2(\cosh^2t-\sinh^2t)=x^2>0.
\end{equation}
Because $x>0$ and $\cosh t>0$, we also have $X>0$.
Thus the original chart covers the \emph{right Rindler wedge}
\begin{equation}
   \boxed{X>|T|.}
\end{equation}

The null lines $T=X$ and $T=-X$ form the two horizons.  Constant-$x$
worldlines are the hyperbolae
\begin{equation}
   X^2-T^2=x_0^2,
\end{equation}
while constant-$t$ surfaces obey
\begin{equation}
   T=(\tanh t_0)X,
\end{equation}
which are straight rays inside the wedge.

\begin{center}
\begin{tikzpicture}[scale=1.1, >={Stealth[length=2.5mm]}, thick]

  \draw[->] (-3.2,0) -- (5.8,0) node[right] {$\mathcal{X}$};
  \draw[->] (0,-3.5) -- (0,3.6) node[above] {$T$};

  \draw[dashed] (0,0) -- (3.5,3.5);
  \draw[dashed] (0,0) -- (3.5,-3.5);

  \draw[domain=-1.5:1.5, samples=80, variable=\u]
    plot ({1.5*cosh(\u)}, {1.5*sinh(\u)});
  \draw[domain=-1.15:1.15, samples=80, variable=\u]
    plot ({2.4*cosh(\u)}, {2.4*sinh(\u)});

  \draw (0,0) -- (4.2,{0.4*4.2});
  \draw (0,0) -- (4.2,{-0.4*4.2});

  \node at (-2.4,4.1) {\large $ds^2 = dT^2 - d\mathcal{X}^2$};

  \node[anchor=west] (xc) at (4.0,3.6) {$x = \mathrm{const.}$};
  \draw[->, thin] (xc.west) -- ({1.5*cosh(1.5)+0.12},{1.5*sinh(1.5)});

  \node[anchor=west] (tc) at (4.65,0.95) {$t = \mathrm{const.}$};
  \draw[->, thin] (tc.north west) -- (4.3,1.72);
  \draw[->, thin] (tc.south west) -- (4.3,-1.72);

  \node[align=left] (rh) at (-2.2,2.3) {Rindler\\ horizon};
  \draw[->, thin] (rh.east) -- (1.42,1.5);
  \draw[->, thin] (rh.south) to[out=-90, in=180] (1.3,-1.4);
\end{tikzpicture}
\end{center}

The coordinate system $(T,X)$ also makes clear why this is not a
physical singularity: there is nothing singular about the Minkowski
metric along either null line.  Indeed, a freely moving observer with
fixed $X=X_0>0$ follows a straight timelike geodesic, with
$T=s$ as proper time (after choosing the origin of $s$).  The portion of
this worldline in the right wedge satisfies $|T|<X_0$.  It reaches the
future horizon at
\begin{equation}
    T=X=X_0,\qquad s=X_0<\infty.
\end{equation}
The corresponding Rindler coordinates are
\begin{equation}
    x=\sqrt{X_0^2-s^2},\qquad
    t=\tanh^{-1}\!\left(\frac{s}{X_0}\right).
\end{equation}
As $s\to X_0^-$, the proper time remains finite but $t\to+\infty$.
The distinction between an infinite \emph{coordinate time} and a finite
\emph{proper time} is especially important when interpreting horizons.

\section{Uniform Acceleration}

The Rindler coordinates have an immediate physical meaning.
A stationary observer in the Rindler chart has
\begin{equation}
   x=x_0=\text{constant}.
\end{equation}
By Eqs.~\eqref{eq:Xrindler}--\eqref{eq:Trindler}, the observer follows
\begin{equation}
   X(t)=x_0\cosh t,\qquad T(t)=x_0\sinh t.
\end{equation}
Thus her trajectory is a hyperbola in Minkowski spacetime.

To find her proper time $s$, set $dx=0$ in the Rindler metric:
\begin{equation}
   ds^2=x_0^2dt^2,
   \qquad \frac{ds}{dt}=x_0,
   \qquad s=x_0t,
\end{equation}
where the origins of $s$ and $t$ have been chosen to coincide.
Hence
\begin{equation}
   X(s)=x_0\cosh\!\left(\frac{s}{x_0}\right),
   \qquad
   T(s)=x_0\sinh\!\left(\frac{s}{x_0}\right).
\end{equation}

Compare this with the uniformly accelerated special-relativistic
worldline
\begin{equation}
   X(s)=\frac{1}{g}\cosh(gs),
   \qquad
   T(s)=\frac{1}{g}\sinh(gs).
\end{equation}
We identify
\begin{equation}
   \boxed{x_0=\frac1g,\qquad g=\frac1{x_0}.}
\end{equation}
We can verify the result directly.  The four-velocity and
four-acceleration in $(T,X)$ coordinates are
\begin{align}
   U^\mu=\left(\frac{dT}{ds},\frac{dX}{ds}\right)
     &=\left(\cosh\frac{s}{x_0},\sinh\frac{s}{x_0}\right),\\
   a^\mu=\frac{dU^\mu}{ds}
     &=\frac{1}{x_0}
       \left(\sinh\frac{s}{x_0},\cosh\frac{s}{x_0}\right).
\end{align}
With the Minkowski metric of Eq.~\eqref{eq:minkowski},
\begin{equation}
   a^\mu a_\mu
      =\frac1{x_0^2}
       \left(\cosh^2\frac{s}{x_0} - \sinh^2\frac{s}{x_0}\right)
      =\frac1{x_0^2},
\end{equation}
so the magnitude of the proper acceleration is
\begin{equation}
    g=\sqrt{a^\mu a_\mu}=\frac1{x_0}.
\end{equation}

An observer at fixed $x$ is therefore uniformly accelerating.
Observers closer to $x=0$ must accelerate more strongly:
\begin{equation}
    g\to\infty\qquad\text{as}\qquad x_0\to0.
\end{equation}
The Rindler horizon is simply the boundary of the region accessible
to this family of accelerated observers.

\begin{center}
\begin{tikzpicture}[scale=1.1, >={Stealth[length=2.5mm]}, thick]
  \def\Tmax{3.0}

  \draw[->] (-0.6,0) -- (4.8,0) node[right] {$X$};
  \draw[->] (0,-3.6) -- (0,3.7) node[above] {$T$};

  \draw[dashed, thin] (0,0) -- (3.4,3.4);
  \draw[dashed, thin] (0,0) -- (3.4,-3.4);
  \node[above, sloped, rotate=45] at (1.3,1.3) {horizon};

  \foreach \a/\i in {0.9/1, 1.6/2, 2.5/3} {
    \pgfmathsetmacro{\um}{ln(\Tmax/\a + sqrt((\Tmax/\a)^2 + 1))}  
    \draw[line width=1.3pt] plot[domain=-\um:\um, samples=80, variable=\u]
      ({\a*cosh(\u)}, {\a*sinh(\u)});
    \fill (\a,0) circle (1.5pt);
    \node[below right] at (\a-0.05,0) {$x_\i$};
    \node[above right] at (\a-0.05,0) {$g_\i$};
  }

  \node[anchor=west] at (3.9,1.4) {$g_i = 1/x_i$};
  \draw[->, thin] (3.6,-0.85) node[right] {\small larger $g$} -- (1.3,-0.85);
\end{tikzpicture}
\end{center}

\section{A Photon Falling Toward the Rindler Horizon}

Consider an ingoing photon in Minkowski coordinates, with null
trajectory
\begin{equation}
   X=X_0-T.
   \label{eq:photon}
\end{equation}
It is a straight line of slope $-1$ on a $(T,X)$ diagram and
crosses the future horizon $X=T$ at
\begin{equation}
   T=X=\frac{X_0}{2}.
\end{equation}
Nothing singular happens to the photon at this crossing.

Now describe the same photon using the Rindler coordinates.  From
$X=x\cosh t$ and $T=x\sinh t$,
Eq.~\eqref{eq:photon} gives
\begin{align}
   x\cosh t &=X_0-x\sinh t,\\
   x(\cosh t+\sinh t)&=X_0,\\
   xe^t&=X_0.
\end{align}
For $X_0=1$, this reduces to
\begin{equation}
   \boxed{x(t)=e^{-t}.}
\end{equation}
Thus the photon approaches $x=0$ only as
\begin{equation}
   t\to+\infty.
\end{equation}
In Minkowski coordinates, however, the photon passes smoothly through
the null boundary at finite $T$.  Using $u=T-X$ and $v=T+X$,
Eq.~\eqref{eq:photon} is also
\begin{equation}
   v=X_0,\qquad u=2T-X_0.
\end{equation}
Thus the photon has $v=\text{constant}$ and reaches $u=0$ at
$T=X_0/2$.  The straight-line form verifies the finite-affine-parameter
argument given above.

\begin{center}
\begin{tikzpicture}[scale=1.8, >={Stealth[length=2.5mm]}, thick]
  \def\c{1.6}

  \draw[->] (-1.0,0) -- (3.9,0) node[right] {$\mathcal{X}$};
  \draw[->] (0,-2.4) -- (0,2.6) node[above] {$T$};
  \draw (0,0) -- (2.45,2.45);
  \draw (0,0) -- (2.45,-2.45);

  \draw plot[domain=-1.5:1.5, samples=80, variable=\t] ({cosh(\t)}, {sinh(\t)});
  \foreach \a in {-0.75, 0.75}
    \draw[-{Stealth[length=2.5mm]}] plot[domain=\a-0.02:\a, samples=2, variable=\t]
      ({cosh(\t)}, {sinh(\t)});

  \draw[dashed, -{Stealth[length=2.5mm]}] (3.4,\c-3.4) -- (\c/2+0.02,\c/2-0.02);
  \fill (\c/2,\c/2) circle (1.2pt);

  \node[anchor=west] (obs) at (2.35,1.45) {$\mathcal{X} = \cosh t$};
  \draw[->, thin] (obs.west) -- ({cosh(1.05)+0.06},{sinh(1.05)-0.03});
  \node[anchor=west, align=left] (ng) at (3.2,-0.85) {Null\\ geodesic};
  \draw[->, thin] (ng.west) -- (2.62,-1.0);
\end{tikzpicture}
\end{center}

\begin{center}
\begin{tikzpicture}[x=1.4cm, y=1.1cm, >={Stealth[length=2.5mm]}, thick]
  \def\c{1.6}

  \foreach \y in {-1.6,-1.2,...,3.2}
    \draw[thin] (0,\y) -- ++(-0.25,-0.3);
  \draw[->] (0,-1.9) -- (0,3.7) node[above] {$t$};
  \draw[->] (0,0) -- (4.6,0) node[right] {$x$};

  \draw plot[domain=-1.0:3.3, samples=100, variable=\t] ({\c*exp(-\t)}, {\t});
  \foreach \a in {-0.45, 1.5}
    \draw[-{Stealth[length=2.5mm]}] plot[domain=\a-0.02:\a, samples=2, variable=\t]
      ({\c*exp(-\t)}, {\t});

  \node[anchor=west, align=left] (lab) at (0.75,2.6)
    {Photon asymptotically\\ approaches horizon!};
  \draw[->, thin] (lab.west) -- ({\c*exp(-2.6)+0.08},2.6);
\end{tikzpicture}
\end{center}

This is the same coordinate phenomenon encountered at the
Schwarzschild horizon.  A clock held at fixed Rindler $x$ describes
the crossing as occurring only at infinite Rindler time, whereas the
Minkowski extension describes a completely regular event.

Outgoing photons can be treated in the same way: they follow the other
family of null lines.  In the Minkowski extension, the two boundaries
of the original Rindler patch are the null lines
\begin{equation}
   T=X\qquad\hbox{and}\qquad T=-X.
\end{equation}

The important lesson is that a horizon may arise from the coordinate
system used by a particular family of observers, even in a flat
spacetime.  This example provides the model for finding coordinates
that remain regular at the Schwarzschild horizon.

\chapter{Black Holes: Penrose Diagrams and Kruskal--Szekeres Coordinates}
\label{chap:lecture24}

\section{Penrose Diagrams}

We begin by constructing a Penrose diagram for flat spacetime.  The point of a
Penrose diagram is to represent an infinite spacetime by a finite region while
preserving its causal structure.  Distances and angles are not preserved, but
null directions are.

Consider two-dimensional Minkowski spacetime,
\begin{equation}
    \boxed{ds^2=dt^2-dx^2.}
\end{equation}
Introduce null coordinates
\begin{equation}
    \bar U\equiv t+x,
    \qquad
    \bar V\equiv t-x.
\end{equation}
Then
\begin{equation}
    d\bar U=dt+dx,
    \qquad
    d\bar V=dt-dx,
\end{equation}
so that
\begin{equation}
    d\bar U\,d\bar V=(dt+dx)(dt-dx)=dt^2-dx^2.
\end{equation}
Hence the metric becomes
\begin{equation}
    \boxed{ds^2=d\bar U\,d\bar V.}
\end{equation}
Therefore null rays are simply the coordinate lines
\begin{equation}
    d\bar U=0
    \qquad\text{or}\qquad
    d\bar V=0.
\end{equation}

The ranges of $\bar U$ and $\bar V$ are infinite.  To compactify them, define
\begin{equation}
    u\equiv\tan^{-1}\bar U,
    \qquad
    v\equiv\tan^{-1}\bar V.
\end{equation}
Since $\tan^{-1}y\in(-\pi/2,\pi/2)$ for all real $y$, we have
\begin{equation}
    -\frac{\pi}{2}<u<\frac{\pi}{2},
    \qquad
    -\frac{\pi}{2}<v<\frac{\pi}{2}.
\end{equation}
The infinite $\left(\bar U,\bar V\right)$ plane has therefore been mapped to the
finite square in the $\left(u,v\right)$ plane.

\begin{center}
\begin{tikzpicture}[x=1.1cm,y=1.1cm,>=Latex]
    \draw[->] (-2.0,0)--(2.2,0) node[right] {$u$};
    \draw[->] (0,-2.0)--(0,2.2) node[above] {$v$};
    \draw[very thick] (-1.5,-1.5) rectangle (1.5,1.5);
    \node[below] at (-1.5,-1.5) {$-\pi/2$};
    \node[below] at (1.5,-1.5) {$\pi/2$};
    \node[left] at (-1.5,-1.5) {$-\pi/2$};
    \node[left] at (-1.5,1.5) {$\pi/2$};
    \draw[dashed,gray] (-1.5,-1.5)--(1.5,1.5);
    \draw[dashed,gray] (-1.5,1.5)--(1.5,-1.5);
\end{tikzpicture}
\end{center}

So the first stage of the Penrose construction is a compactification of the
null-coordinate plane to a finite square.  The second stage is simply a
$45^\circ$ rotation of that square into the familiar diamond picture.

Differentiating gives
\begin{equation}
    d\bar U=\sec^2u\,du,
    \qquad
    d\bar V=\sec^2v\,dv.
\end{equation}
So the metric becomes
\begin{equation}
    ds^2=\sec^2u\,\sec^2v\,du\,dv
    =\frac{du\,dv}{\cos^2u\cos^2v}.
\end{equation}

To draw the Penrose diagram in a more familiar form, define rotated coordinates
\begin{equation}
    T\equiv\frac12(u+v),
    \qquad
    X\equiv\frac12(u-v),
\end{equation}
so that
\begin{equation}
    u=T+X,
    \qquad
    v=T-X.
\end{equation}
Then
\begin{equation}
    du=dT+dX,
    \qquad
    dv=dT-dX,
\end{equation}
which gives
\begin{equation}
    du\,dv=(dT+dX)(dT-dX)=dT^2-dX^2.
\end{equation}
Therefore
\begin{equation}
    \boxed{
    ds^2=
    \frac{dT^2-dX^2}{\cos^2(T+X)\cos^2(T-X)}
    }.
    \label{eq:flat-penrose-metric}
\end{equation}
This metric is conformal to the Minkowski metric.  The conformal factor changes
lengths, but it does not change which directions are null.  Hence light rays
remain at $45^\circ$.

This is the key point.  Penrose diagrams are not meant to preserve proper
lengths or proper times.  They preserve the causal structure.  Any timelike,
null, or spacelike direction in the original spacetime remains timelike, null,
or spacelike in the conformally related diagram.

The allowed region is obtained from
\begin{equation}
    -\frac{\pi}{2}<T+X<\frac{\pi}{2},
    \qquad
    -\frac{\pi}{2}<T-X<\frac{\pi}{2}.
\end{equation}
These inequalities define a diamond in the $\left(X,T\right)$ plane.

\begin{center}
\begin{tikzpicture}[scale=1.5, >={Stealth[length=2.5mm]}, thick,
    inf/.style={circle, fill, inner sep=1.8pt}]
  \draw[->, thin] (-2.7,0) -- (2.8,0) node[right] {$X$};
  \draw[->, thin] (0,-2.7) -- (0,2.8) node[above] {$T$};

  \draw[line join=round] (0,2) -- (2,0) -- (0,-2) -- (-2,0) -- cycle;

  \draw[->] (-0.9,-0.45) -- (0.95,1.4);
  \draw[->] (0.9,-0.45) -- (-0.95,1.4);

  \node[inf, label={[label distance=1pt]right:$i^+$}] at (0,2) {};
  \node[inf, label={[label distance=1pt]right:$i^-$}] at (0,-2) {};
  \node[inf, label={[label distance=1pt]above left:$i^0$}] at (-2,0) {};
  \node[inf, label={[label distance=1pt]above right:$i^0$}] at (2,0) {};

  \node[above right] at (1,1) {$\mathscr{I}^+$};
  \node[above left]  at (-1,1) {$\mathscr{I}^+$};
  \node[below right] at (1,-1) {$\mathscr{I}^-$};
  \node[below left]  at (-1,-1) {$\mathscr{I}^-$};
\end{tikzpicture}
\end{center}

Thus the infinities of Minkowski spacetime have been brought to a finite
boundary:
\begin{itemize}
    \item $i^+$ is future timelike infinity,
    \item $i^-$ is past timelike infinity,
    \item $i^0$ is spacelike infinity,
    \item $\mathscr I^+$ and $\mathscr I^-$ are future and past null infinity.
\end{itemize}

\subsection*{Spherical Minkowski spacetime}

For comparison with Schwarzschild spacetime, write flat $3+1$ dimensional
spacetime in spherical coordinates:
\begin{equation}
    ds^2=dt^2-dr^2-r^2d\Omega^2.
\end{equation}
If we suppress the angular coordinates, the radial $\left(t,r\right)$ part is
just $1+1$ Minkowski space with the restriction
\begin{equation}
    r\ge0.
\end{equation}
So the Penrose diagram is just the right half of the diamond, with the line
$r=0$ as the left edge:

\begin{center}
\begin{tikzpicture}[scale=1.5, >={Stealth[length=2.5mm]}, thick,
    inf/.style={circle, fill, inner sep=1.8pt}]
  \draw[->, thin] (0,0) -- (2.8,0) node[right] {$R$};
  \draw[->, thin] (0,-2.5) -- (0,2.8) node[above] {$T$};

  \draw[line join=round] (0,2) -- (2,0) -- (0,-2) -- cycle;
  \node[left] at (0,0.9) {$r = 0$};

  \node[inf, label={[label distance=1pt]left:$i^+$}] at (0,2) {};
  \node[inf, label={[label distance=1pt]left:$i^-$}] at (0,-2) {};
  \node[inf, label={[label distance=1pt]above right:$i^0$}] at (2,0) {};

  \node[above right] at (1,1) {$\mathscr{I}^+$};
  \node[below right] at (1,-1) {$\mathscr{I}^-$};
\end{tikzpicture}
\end{center}

\section{Eddington--Finkelstein Null Coordinates}

We now return to Schwarzschild spacetime.  For radial null motion,
\begin{equation}
    0=ds^2=
    \left(1-\frac{R_S}{r}\right)dt^2
    -\frac{dr^2}{1-R_S/r}.
\end{equation}
Therefore
\begin{equation}
    \left(1-\frac{R_S}{r}\right)dt^2
    =\frac{dr^2}{1-R_S/r},
\end{equation}
so that
\begin{equation}
    dt=\pm\frac{dr}{1-R_S/r}.
\end{equation}
It is useful to evaluate this integral explicitly.  Rewrite the integrand as
\begin{equation}
    \frac{1}{1-R_S/r}
    =\frac{r}{r-R_S}
    =1+\frac{R_S}{r-R_S}.
\end{equation}
Hence
\begin{align}
    t
    &=\pm\int\frac{dr}{1-R_S/r}
    =\pm\int\left(1+\frac{R_S}{r-R_S}\right)dr
    \nonumber\\
    &=\pm\left[r+R_S\ln|r-R_S|\right]+\text{constant}.
\end{align}
It is conventional to absorb an additive constant into the logarithm by writing
\begin{equation}
    \boxed{
    r^*\equiv r+R_S\ln\left|\frac{r}{R_S}-1\right|
    }.
\end{equation}
This is the \emph{tortoise coordinate}.  Radial null geodesics satisfy
\begin{equation}
    t=\pm r^*+\text{constant},
\end{equation}
that is,
\begin{align}
    t-r^*&=\text{constant}
    &&\text{(outgoing)},
    \\
    t+r^*&=\text{constant}
    &&\text{(ingoing)}.
\end{align}

Differentiating the definition of $r^*$ gives
\begin{align}
    dr^*
    &=dr+R_S\,d\left[\ln\left|\frac{r}{R_S}-1\right|\right]
    \nonumber\\
    &=dr+R_S\frac{dr/R_S}{(r/R_S)-1}
    \nonumber\\
    &=dr+\frac{R_S\,dr}{r-R_S}
    =\frac{r\,dr}{r-R_S}
    =\frac{dr}{1-R_S/r}.
\end{align}
So the radial part of the metric becomes
\begin{equation}
    ds^2=
    \left(1-\frac{R_S}{r}\right)
    \left(dt^2-dr^{*2}\right).
\end{equation}

The tortoise coordinate has the following qualitative behavior:
\begin{equation}
    r\to R_S^+
    \Longrightarrow r^*\to-\infty,
    \qquad
    r\to\infty
    \Longrightarrow r^*\sim r.
\end{equation}
Thus a finite interval in $r$ near the horizon is stretched into an infinite
interval in $r^*$.

This is why the Schwarzschild horizon appears so pathological in the
$(t,r)$ chart: the coordinate system is trying to describe the approach to
$r=R_S$ with a variable $r^*$ that runs off to $-\infty$.

\begin{center}
\begin{tikzpicture}[x=0.92cm,y=0.9cm,>=Latex]
    \draw[->] (-0.2,0)--(6.3,0) node[right] {$r$};
    \draw[->] (0,-3.5)--(0,3.8) node[above] {$r^*$};
    \draw[dashed] (1.8,-3.5)--(1.8,3.6);
    \node[below] at (1.8,0) {$R_S$};
    \draw[thick,domain=1.9:6.0,samples=200,smooth]
       plot (\x,{0.8*(\x + 1.8*ln((\x/1.8)-1) - 2.2)});
    \draw[dashed] (0,0)--(6.2,0);
    \node[fill=white,inner sep=2pt] at (4.75,2.65) {$r^*(r)$};
    \node[fill=white,inner sep=2pt] at (4.7,-2.8) {$r^*\to-\infty$};
\end{tikzpicture}
\end{center}

Now define null Eddington--Finkelstein coordinates
\begin{equation}
    \bar U\equiv t-r^*,
    \qquad
    \bar V\equiv t+r^*.
\end{equation}
Then
\begin{equation}
    d\bar U=dt-dr^*,
    \qquad
    d\bar V=dt+dr^*,
\end{equation}
so that
\begin{equation}
    d\bar U\,d\bar V=(dt-dr^*)(dt+dr^*)=dt^2-dr^{*2}.
\end{equation}
Therefore the radial metric becomes
\begin{equation}
    \boxed{
    ds^2=\left(1-\frac{R_S}{r}\right)d\bar U\,d\bar V
    }.
    \label{eq:EF-radial}
\end{equation}
As before, outgoing rays have $\bar U=\text{const.}$ and ingoing rays have
$\bar V=\text{const.}$

The relation between $r$ and $\bar V-\bar U$ is
\begin{equation}
    \bar V-\bar U=2r^*=2r+2R_S\ln\left|\frac{r}{R_S}-1\right|.
\end{equation}
Hence $r$ is an implicit function of the null coordinates.  But the factor
$1-R_S/r$ still vanishes at the horizon, so one further transformation is
needed to remove the coordinate singularity.

\section{Kruskal--Szekeres Coordinates}

The construction is completely analogous to the one used for Rindler space.
Define new null coordinates
\begin{equation}
    \boxed{
    u\equiv-e^{-\bar U/(2R_S)},
    \qquad
    v\equiv e^{\bar V/(2R_S)}
    }.
\end{equation}
Differentiating,
\begin{equation}
    du=\frac{1}{2R_S}e^{-\bar U/(2R_S)}d\bar U
    =-\frac{u}{2R_S}d\bar U,
    \qquad
    dv=\frac{v}{2R_S}d\bar V.
\end{equation}
Hence
\begin{equation}
    du\,dv=
    \frac{1}{4R_S^2}
    e^{(\bar V-\bar U)/(2R_S)}
    d\bar U\,d\bar V.
    \label{eq:du-dv-step}
\end{equation}
But
\begin{equation}
    \frac12(\bar V-\bar U)=r^*=r+R_S\ln\left|\frac{r}{R_S}-1\right|,
\end{equation}
so that
\begin{equation}
    e^{(\bar V-\bar U)/(2R_S)}
    =e^{r/R_S}\left|\frac{r}{R_S}-1\right|.
\end{equation}
Outside the horizon, where $r>R_S$, this is
\begin{equation}
    e^{(\bar V-\bar U)/(2R_S)}
    =\left(\frac{r}{R_S}-1\right)e^{r/R_S}.
\end{equation}
Insert this into Eq.~\eqref{eq:du-dv-step}:
\begin{equation}
    d\bar U\,d\bar V
    =
    \frac{4R_S^2}{\left(\frac{r}{R_S}-1\right)e^{r/R_S}}\,du\,dv.
\end{equation}
Substituting into Eq.~\eqref{eq:EF-radial} gives
\begin{align}
    ds^2
    &=
    \left(1-\frac{R_S}{r}\right)
    \frac{4R_S^2}{\left(\frac{r}{R_S}-1\right)e^{r/R_S}}\,du\,dv
    \nonumber\\
    &=
    \frac{(r-R_S)}{r}
    \frac{4R_S^2}{\left(\frac{r-R_S}{R_S}\right)e^{r/R_S}}\,du\,dv
    \nonumber\\
    &=
    \boxed{
    \frac{4R_S^3}{r}e^{-r/R_S}\,du\,dv
    }.
\end{align}
The apparent singularity at $r=R_S$ has disappeared.

Now define Kruskal coordinates by
\begin{equation}
    X\equiv\frac12(v-u),
    \qquad
    T\equiv\frac12(v+u).
\end{equation}
Equivalently,
\begin{equation}
    v=T+X,
    \qquad
    u=T-X.
\end{equation}
Then
\begin{equation}
    du=dT-dX,
    \qquad
    dv=dT+dX,
\end{equation}
so
\begin{equation}
    du\,dv=(dT-dX)(dT+dX)=dT^2-dX^2.
\end{equation}
Therefore the radial metric becomes
\begin{equation}
    \boxed{
    ds^2=
    \frac{4R_S^3}{r}e^{-r/R_S}(dT^2-dX^2)
    }.
    \label{eq:kruskal-radial}
\end{equation}
This is conformal to two-dimensional Minkowski space, so radial null geodesics
are again straight $45^\circ$ lines,
\begin{equation}
    dT=\pm dX.
\end{equation}

\subsection*{Relation to Schwarzschild coordinates}

Using the definitions,
\begin{align}
    u&=-e^{-(t-r^*)/(2R_S)}=-e^{-t/(2R_S)}e^{r^*/(2R_S)},
    \\
    v&=e^{(t+r^*)/(2R_S)}=e^{t/(2R_S)}e^{r^*/(2R_S)}.
\end{align}
Since
\begin{equation}
    e^{r^*/(2R_S)}=e^{r/(2R_S)}\sqrt{\left|\frac{r}{R_S}-1\right|},
\end{equation}
we obtain for $r>R_S$,
\begin{align}
    u&=-e^{r/(2R_S)}\sqrt{\frac{r}{R_S}-1}\,e^{-t/(2R_S)},
    \\
    v&=e^{r/(2R_S)}\sqrt{\frac{r}{R_S}-1}\,e^{t/(2R_S)}.
\end{align}
Hence
\begin{align}
    X&=\frac12(v-u)
       =e^{r/(2R_S)}\sqrt{\frac{r}{R_S}-1}\,
        \cosh\left(\frac{t}{2R_S}\right),
    \\
    T&=\frac12(v+u)
       =e^{r/(2R_S)}\sqrt{\frac{r}{R_S}-1}\,
        \sinh\left(\frac{t}{2R_S}\right).
\end{align}
These equations immediately show:
\begin{itemize}
    \item constant $r$ gives hyperbolae in the $(X,T)$ plane;
    \item constant $t$ gives straight lines through the origin;
    \item the horizon corresponds to $T=\pm X$.
\end{itemize}
Indeed,
\begin{equation}
    \frac{T}{X}=\tanh\left(\frac{t}{2R_S}\right)
    \qquad (r>R_S).
\end{equation}
So $t=\text{const.}$ corresponds to a ray through the origin, while
\begin{equation}
    X^2-T^2=
    \left(\frac{r}{R_S}-1\right)e^{r/R_S}
    \qquad (r>R_S)
\end{equation}
shows that $r=\text{const.}$ is a hyperbola. The picture may be summarized as follows.
\begin{itemize}
    \item The two null lines $T=\pm X$ are the horizons.
    \item Curves of constant $r$ are hyperbolae.
    \item Curves of constant $t$ are straight lines through the origin.
    \item Radial null rays remain straight lines of slope $\pm1$.
\end{itemize}

\begin{center}
\begin{tikzpicture}[scale=1.4, >={Stealth[length=2.5mm]}, thick]
  \draw[->] (-1.8,0) -- (3.9,0) node[below=2pt] {$\mathcal{X}$};
  \draw[->] (0,-2.8) -- (0,3.3) node[right=2pt] {$T$};

  \draw (0,0) -- (3.2,3.2)
    node[pos=0.45, above, sloped] {Horizon: $r=R_S,\ t=+\infty$};
  \draw (0,0) -- (3.2,-3.2)
    node[pos=0.5, below, sloped] {Horizon: $r=R_S,\ t=-\infty$};

  \draw[domain=-1.85:1.85, samples=60, variable=\u]
    plot ({0.8*cosh(\u)}, {0.8*sinh(\u)});
  \draw[domain=-1.0:1.0, samples=60, variable=\u]
    plot ({1.8*cosh(\u)}, {1.8*sinh(\u)});

  \draw (0,0) -- (3.6,1.55);
  \draw (0,0) -- (3.6,-1.55);

  \node[anchor=west] at (3.45,3.1) {$r=\mathrm{const.}$};
  \draw[->] (3.4,3.1) -- (2.72,2.6);
  \draw[->] (3.55,2.85) -- (2.95,2.2);

  \node[anchor=west] (tc) at (4.3,0.6) {$t=\mathrm{const.}$};
  \draw[->] (tc.north west) -- (3.7,1.5);
  \draw[->] (tc.south west) -- (3.7,-1.5);
\end{tikzpicture}
\end{center}

Now consider radial null geodesics in these coordinates.  Since the metric is
conformal to $dT^2-dX^2$, the condition $ds^2=0$ implies
\begin{equation}
    dT=\pm dX.
\end{equation}
So ingoing and outgoing radial light rays are straight lines at $45^\circ$.
The horizons are also null lines, namely $T=\pm X$.

\begin{center}
\begin{tikzpicture}[scale=1.4, >={Stealth[length=2.5mm]}, thick]
  \draw[->] (-1.6,0) -- (3.8,0) node[below=2pt] {$\mathcal{X}$};
  \draw[->] (0,-2.1) -- (0,2.6) node[right=2pt] {$T$};

  \draw (0,0) -- (2.4,2.4) node[pos=0.88, above left, sloped] {$t=+\infty$};
  \draw (0,0) -- (2.4,-2.4) node[pos=0.85, below left, sloped] {$t=-\infty$};
  \node[sloped, above, rotate=45] at (0.60,0.60) {$r=R_S$};
  \node[sloped, below, rotate=-45] at (0.60,-0.60) {$r=R_S$};

  \draw[->] (1,-1) -- (3.4,1.4) node[right] {outgoing};
  \draw[->] (3.4,-1.4) node[below right] {ingoing} -- (1,1);

\end{tikzpicture}
\end{center}

The Schwarzschild exterior covers only the wedge
\begin{equation}
    X>|T|,
    \qquad r>R_S.
\end{equation}
So Schwarzschild coordinates describe just one quadrant of the full Kruskal
extension.

\subsection*{Inside the horizon}

For $r<R_S$, the factor under the square root changes sign, and the roles of
space and time are interchanged relative to the Schwarzschild exterior.  The
algebra is still straightforward, provided we rewrite the square root in a form
that is manifestly real.  In that region one may write
\begin{align}
    X&=e^{r/(2R_S)}\sqrt{1-\frac{r}{R_S}}
       \sinh\left(\frac{t}{2R_S}\right),
    \\
    T&=e^{r/(2R_S)}\sqrt{1-\frac{r}{R_S}}
       \cosh\left(\frac{t}{2R_S}\right).
\end{align}
Then
\begin{equation}
    T^2-X^2=
    \left(1-\frac{r}{R_S}\right)e^{r/R_S},
\end{equation}
so the black-hole interior is the region
\begin{equation}
    T>|X|.
\end{equation}

Thus the black-hole interior maps to the wedge
\begin{equation}
    T>|X|,
\end{equation}
and in that wedge the constant-$r$ curves bend across the diagram in a way that
reflects the fact that $r$ has become timelike.

\begin{center}
\begin{tikzpicture}[scale=1.4, >={Stealth[length=2.5mm]}, thick]
  \draw[->] (-3.2,0) -- (3.9,0) node[right=2pt] {$\mathcal{X}$};
  \draw (0,-1) -- (0,3.2) node[above] {$T$};

  \draw (0,0) -- (3.1,3.1);
  \draw (0,0) -- (-3.1,3.1);

  \draw[domain=-1.6:1.6, samples=60, variable=\u]
    plot ({1.0*sinh(\u)}, {1.0*cosh(\u)});
  \draw[domain=-0.95:0.95, samples=60, variable=\u]
    plot ({2.0*sinh(\u)}, {2.0*cosh(\u)});

  \draw (0,0) -- (1.1,3.2)
    node[pos=0.88, above, sloped] {\small $t=\mathrm{const.}$};
  \draw (0,0) -- (-1.1,3.2);

  \node[anchor=west] at (3.0,3.35) {$r=\mathrm{const.}$};
  \draw[->] (2.95,3.35) -- ({2.0*sinh(0.95)+0.1},{2.0*cosh(0.95)+0.05});
  \draw[->] (3.2,3.15) -- ({1.0*sinh(1.6)+0.08},{1.0*cosh(1.6)+0.05});
\end{tikzpicture}
\end{center}

Combining the exterior and interior formulas, the invariant relation can be
written compactly as
\begin{equation}
    \boxed{
    X^2-T^2=
    \left(\frac{r}{R_S}-1\right)e^{r/R_S}
    }.
    \label{eq:invariant-rXT}
\end{equation}
At the horizon $r=R_S$,
\begin{equation}
    X^2-T^2=0,
\end{equation}
so the horizon is the null pair of lines
\begin{equation}
    T=\pm X.
\end{equation}
At the curvature singularity $r=0$,
\begin{equation}
    X^2-T^2=-1,
\end{equation}
that is,
\begin{equation}
    \boxed{T^2-X^2=1.}
\end{equation}
Thus the singularity is a spacelike hyperbola, not a point.

\begin{center}
\begin{tikzpicture}[scale=1.4, >={Stealth[length=2.5mm]}, thick]
  \draw[->] (-3.3,0) -- (3.6,0) node[right=2pt] {$\mathcal{X}$};
  \draw[->] (0,-3.0) -- (0,3.8) node[above] {$T$};

  \draw (0,0) -- (3.0,3.0)
    node[pos=0.6, below, sloped] {$r=R_S;\ t=+\infty$};
  \draw (-2.6,2.6) -- (2.8,-2.8);
  \node[below, sloped, rotate=-45] at (-1.85,1.85) {$r=R_S;\ t=-\infty$};
  \node[below, sloped, rotate=-45] at (1.9,-1.9) {$r=R_S;\ t=-\infty$};

  \def\a{2.2}
  \draw[domain=-1.0:1.0, samples=60, variable=\u]
    plot ({\a*sinh(\u)}, {\a*cosh(\u)});
  \foreach \u in {-0.95,-0.85,...,0.96}
    \draw[thin] ({\a*sinh(\u)}, {\a*cosh(\u)}) -- ++(0.12,0.2);
  \node[align=center] (sing) at (3.6,3.75) {Singularity\\ $r=0$};
  \draw[->] (sing.south west) -- ({\a*sinh(0.97)+0.2},{\a*cosh(0.97)+0.1});

  \node[draw, inner sep=4pt] at (0.66,1.78) {$r<R_S$};
  \node[draw, inner sep=6pt, font=\large] at (2.5,0.65) {$r>R_S$};
  \node[rotate=-45, font=\large, below] at (-0.13,-0.13)
    {E\,L\,S\,E\,W\,H\,E\,R\,E};
\end{tikzpicture}
\end{center}

Any future-directed causal trajectory that crosses the future horizon enters the
region $T>|X|$.  Once in that region, it cannot reverse course and escape back
across the horizon, because the singularity $r=0$ is a spacelike boundary lying
to its future.  Thus every infalling causal curve eventually reaches the
singularity.

This is one of the main virtues of Kruskal coordinates: the causal structure is
made geometrically transparent.  The horizon is seen to be a perfectly regular
null surface, whereas the true singularity is the spacelike hyperbola
$T^2-X^2=1$.

\section{The Full Schwarzschild Metric in Kruskal Coordinates}

Restoring the angular directions, the full Schwarzschild metric takes the form
\begin{equation}
    \boxed{
    ds^2=
    \frac{4R_S^3}{r}e^{-r/R_S}(dT^2-dX^2)-r^2d\Omega^2
    }.
\end{equation}
Here $r=r(X,T)$ is determined implicitly by
Eq.~\eqref{eq:invariant-rXT}.  Each point in the two-dimensional Kruskal
$(X,T)$ diagram therefore represents a two-sphere of areal radius $r$.

A final schematic figure summarizes the causal story for an observer entering
from the exterior.  Crossing the horizon is unremarkable in the Kruskal chart,
but all future-directed ingoing trajectories end on the singularity.

\begin{center}
\begin{tikzpicture}[scale=1.4, >={Stealth[length=2.5mm]}, thick]
  \draw[->] (0,0) -- (3.8,0) node[right=2pt] {$\mathcal{X}$};
  \draw[->] (0,0) -- (0,3.2) node[right=2pt] {$T$};

  \draw (0,0) -- (2.7,2.7)
    node[pos=0.3, above, sloped] {Horizon};
  \draw (-2.6,2.6) -- (2.6,-2.6)
    node[pos=0.75, above, sloped] {Horizon};

  \def\a{1.9}
  \draw[domain=-0.9:0.85, samples=60, variable=\u]
    plot ({\a*sinh(\u)}, {\a*cosh(\u)});
  \foreach \u in {-0.85,-0.75,...,0.81}
    \draw[thin] ({\a*sinh(\u)}, {\a*cosh(\u)}) -- ++(0.12,0.2);

  \foreach \c in {2.6,3.3} {
    \pgfmathsetmacro{\Tend}{(\c + \a*\a/\c)/2}
    \pgfmathsetmacro{\Xend}{(\c - \a*\a/\c)/2}
    \draw[->, dashed] ({\c-0.9},0.9) -- (\Xend,\Tend);
  }

  \node at (-1.0,1.8) {$r<R_S$};
  \node at (2.5,0.4) {$r>R_S$};

  \node[anchor=west, align=left] (note) at (3.6,2.0)
    {All ingoing geodesics\\ hit singularity!};
  \draw[->] (note.west) -- (2.15,1.4);
\end{tikzpicture}
\end{center}

The essential conclusions are:
\begin{itemize}
    \item the Schwarzschild horizon $r=R_S$ is not a curvature singularity;
    \item in Kruskal coordinates it becomes a regular null surface;
    \item the true singularity is at $r=0$;
    \item the Kruskal extension continues the Schwarzschild spacetime smoothly
    through the horizon.
\end{itemize}

This is the coordinate system in which the maximal analytic extension of the
Schwarzschild geometry becomes manifest.  In the next step one can use these
coordinates to draw the full Penrose diagram of the black-hole spacetime.

\chapter{Black Holes: Extended Schwarzschild Spacetime and Charged Black Holes}
\label{chap:lecture25}

\section{The Maximally Extended Schwarzschild Spacetime}

The Kruskal coordinates developed previously reveal that the usual Schwarzschild exterior is only part of a larger spacetime. In the extended coordinates the metric is
\begin{equation}
 \boxed{ds^2=\frac{4R_S^3}{r}e^{-r/R_S}\left(dT^2-dX^2\right)-r^2d\Omega^2},
\end{equation}
where
\begin{equation}
 X^2-T^2=\left(\frac{r}{R_S}-1\right)e^{r/R_S}.
\end{equation}
The curvature singularities at $r=0$ occur at
\begin{equation}
 X^2-T^2=-1.
\end{equation}

The horizon $r=R_S$ is instead the pair of null lines $T=\pm X$.  To
understand the singularity, rearrange its equation as
\begin{equation}
 T^2-X^2=1,
 \qquad T=\pm\sqrt{1+X^2}.
\end{equation}
The upper hyperbola is a \emph{future} spacelike singularity and the lower one
is a \emph{past} spacelike singularity.  The conformal factor in the metric is
finite at $r=R_S$; it diverges only as $r\to0$.

\begin{center}
\begin{tikzpicture}[scale=1.4, >={Stealth[length=2.5mm]}, thick]
  \draw[->] (-3.4,0) -- (3.8,0) node[right=2pt] {$\mathcal{X}$};
  \draw[->] (0,-3.4) -- (0,3.6) node[right=2pt] {$T$};

  \draw (-2.7,-2.7) -- (2.7,2.7);
  \draw (-2.7,2.7) -- (2.7,-2.7);
  \node[above, rotate=45]  at (1.75,1.75)   {$r=R_S;\ t=+\infty$};
  \node[above, rotate=45]  at (-1.75,-1.75) {$r=R_S;\ t=+\infty$};
  \node[above, rotate=-45] at (-1.75,1.75)  {$r=R_S;\ t=-\infty$};
  \node[above, rotate=-45] at (1.75,-1.75)  {$r=R_S;\ t=-\infty$};

  \def\a{2.0}
  \draw[domain=-0.95:0.95, samples=60, variable=\u]
    plot ({\a*sinh(\u)}, {\a*cosh(\u)});
  \draw[domain=-0.95:0.95, samples=60, variable=\u]
    plot ({\a*sinh(\u)}, {-\a*cosh(\u)});
  \foreach \u in {-0.9,-0.8,...,0.91} {
    \draw[thin] ({\a*sinh(\u)}, {\a*cosh(\u)}) -- ++(0.12,0.2);
    \draw[thin] ({\a*sinh(\u)}, {-\a*cosh(\u)}) -- ++(-0.12,-0.2);
  }
  \node[below] at (0.75,{sqrt(\a*\a+0.5625)}) {$r=0$};
  \node[above] at (0.75,{-sqrt(\a*\a+0.5625)}) {$r=0$};

  \node[anchor=west] (s1) at (2.9,3.35) {singularity};
  \draw[->] (s1.west) -- ({\a*sinh(0.95)+0.15},{\a*cosh(0.95)+0.15});
  \node[anchor=west] (s2) at (2.9,-3.35) {singularity};
  \draw[->] (s2.west) -- ({\a*sinh(0.95)+0.15},{-\a*cosh(0.95)-0.15});

  \node[font=\Large] at (2.6,0.6)  {I};
  \node[font=\Large] at (0.35,1.4) {II};
  \node[font=\Large] at (-0.6,-1.4) {III};
  \node[font=\Large] at (-2.6,0.6) {IV};
\end{tikzpicture}

\smallskip\emph{Four regions of the Kruskal extension.  The curved upper
and lower boundaries are the physical singularities $r=0$.}
\end{center}

Just as Rindler space is a wedge of a larger Minkowski spacetime, the usual Schwarzschild coordinates cover only part of the maximally extended Schwarzschild spacetime.

Define
\begin{equation}
 f(r)\equiv \sqrt{\left|1-\frac{r}{R_S}\right|}\,e^{r/(2R_S)}.
\end{equation}
The map from Schwarzschild coordinates $(t,r)$ to Kruskal coordinates $(T,X)$ can be written separately in the four regions:
It is convenient to write $\eta=t/(2R_S)$ and recall the identities
$\cosh^2\eta-\sinh^2\eta=1$ and $f(r)^2=|1-r/R_S|e^{r/R_S}$.
The signs of $X$ and $T$ distinguish the two exterior wedges and the two
interior wedges:

\begin{align}
\text{Region I:}\qquad
 X&=f(r)\cosh\!\left(\frac{t}{2R_S}\right), &
 T&=f(r)\sinh\!\left(\frac{t}{2R_S}\right),\\
\text{Region II:}\qquad
 X&=f(r)\sinh\!\left(\frac{t}{2R_S}\right), &
 T&=f(r)\cosh\!\left(\frac{t}{2R_S}\right),\\
\text{Region III:}\qquad
 X&=-f(r)\sinh\!\left(\frac{t}{2R_S}\right), &
 T&=-f(r)\cosh\!\left(\frac{t}{2R_S}\right),\\
\text{Region IV:}\qquad
 X&=-f(r)\cosh\!\left(\frac{t}{2R_S}\right), &
 T&=-f(r)\sinh\!\left(\frac{t}{2R_S}\right).
\end{align}

The four coordinate patches can be characterized invariantly:
\begin{align}
 \text{I:}\quad &X>|T|, & r>R_S,\\
 \text{II:}\quad &T>|X|, & 0<r<R_S,\\
 \text{III:}\quad &-T>|X|, & 0<r<R_S,\\
 \text{IV:}\quad &-X>|T|, & r>R_S.
\end{align}
Regions I and IV are \emph{distinct asymptotically flat exteriors}.  Region II
is the black-hole interior: its future is bounded by the spacelike singularity.
Region III is the time-reversed \emph{white-hole} region, with a past
singularity.  An observer from either exterior can cross a future event horizon
and enter Region II, but no future-directed causal trajectory connects one
exterior to the other exterior through the bridge.

\subsection*{Why the black hole is trapped and the white hole is anti-trapped}

The expression $X^2-T^2=F(r)$, where
\begin{equation}
 F(r)=\left(\frac{r}{R_S}-1\right)e^{r/R_S},
\end{equation}
allows us to see how the areal radius changes along radial light rays.
Differentiating with respect to $r$ gives
\begin{equation}
 F'(r)=\frac{1}{R_S}e^{r/R_S}
   +\left(\frac{r}{R_S}-1\right)\frac{1}{R_S}e^{r/R_S}
 =\frac{r}{R_S^2}e^{r/R_S}>0 \qquad(r>0).
\end{equation}
On a future-directed radial null curve in Kruskal coordinates, $T$ increases
and $dX/dT=\pm1$.  Consequently
\begin{align}
 \frac{r}{R_S^2}e^{r/R_S}\frac{dr}{dT}
 &=\frac{d}{dT}(X^2-T^2)
  =2X\frac{dX}{dT}-2T,\\
 \boxed{\frac{dr}{dT}}
 &=\boxed{\frac{2R_S^2}{r}e^{-r/R_S}(\pm X-T)}.
\end{align}
In Region II, $T>|X|$, so $dr/dT<0$ for \emph{both} choices of sign.
Both future-directed radial null congruences head toward decreasing areal
radius: Region II is a \emph{trapped} region.

\begin{center}
\begin{tikzpicture}[scale=1.4, >={Stealth[length=2.5mm]}, thick]
  \draw[->, gray!60] (-2.8,0) -- (2.9,0) node[right] {$\mathcal{X}$};
  \draw[->, gray!60] (0,-0.4) -- (0,3.3) node[above] {$T$};

  \draw (0,0) -- (2.6,2.6);
  \draw (0,0) -- (-2.6,2.6);

  \def\a{1.6}
  \draw[domain=-1.0:1.0, samples=60, variable=\u]
    plot ({\a*sinh(\u)}, {\a*cosh(\u)});
  \foreach \u in {-0.95,-0.85,...,0.96}
    \draw[thin] ({\a*sinh(\u)}, {\a*cosh(\u)}) -- ++(0.1,0.17);
  \node at (0.8,2.25) {$r = 0$};

  \fill (0,0.4) circle (1.6pt);
  \draw[->, line width=1.4pt] (0,0.4) -- (0.45,0.85);
  \draw[->, line width=1.4pt] (0,0.4) -- (-0.45,0.85);

  \node[fill=white, inner sep=2pt] at (0,1.2) {II: trapped};
  \node[align=center] at (2.0,1.2) {both rays\\ $r\downarrow$};
\end{tikzpicture}

\smallskip\emph{Schematic future-directed radial null directions in Region II.}
\end{center}

In Region III, $T<-|X|$, so the same formula gives $dr/dT>0$ for
\emph{both} future-directed rays: Region III is \emph{anti-trapped}.  Light
emerges from the past singularity and moves toward larger $r$.

\begin{center}
\begin{tikzpicture}[scale=1.4, >={Stealth[length=2.5mm]}, thick]
  \draw[->, gray!60] (-2.8,0) -- (2.9,0) node[right] {$\mathcal{X}$};
  \draw[->, gray!60] (0,-3.3) -- (0,0.6) node[above] {$T$};

  \draw (0,0) -- (2.6,-2.6);
  \draw (0,0) -- (-2.6,-2.6);

  \def\a{1.6}
  \draw[domain=-1.0:1.0, samples=60, variable=\u]
    plot ({\a*sinh(\u)}, {-\a*cosh(\u)});
  \foreach \u in {-0.95,-0.85,...,0.96}
    \draw[thin] ({\a*sinh(\u)}, {-\a*cosh(\u)}) -- ++(-0.1,-0.17);
  \node at (0.55,-2.3) {$r = 0$};

  \fill (0,-0.95) circle (1.6pt);
  \draw[->, line width=1.4pt] (0,-0.95) -- (0.4,-0.55);
  \draw[->, line width=1.4pt] (0,-0.95) -- (-0.4,-0.55);

  \node[fill=white, inner sep=2pt] at (0,-1.3) {III: anti-trapped};
  \node[align=center] at (2.0,-1.2) {both rays\\ $r\uparrow$};
\end{tikzpicture}

\smallskip\emph{Schematic future-directed radial null directions in Region III.}
\end{center}

\section{The Einstein--Rosen Bridge}

Regions I and IV represent two separate asymptotically flat universes.
Observers from the two universes can meet inside the black hole (Region II),
but neither can return to the other exterior region.

Suppose we take a spatial ``slice'' through the extended Schwarzschild
spacetime at $T=0$.  Setting $dT=0$ in the Kruskal line element gives
\begin{equation}
 ds^2=-\left[\frac{4R_S^3}{r}e^{-r/R_S}\,dX^2
 +r^2\left(d\theta^2+\sin^2\theta\,d\phi^2\right)\right].
\end{equation}
We can suppress one spatial dimension by taking $d\phi=0$, and
consider the two-dimensional spatial surface with coordinates $(X,\theta)$.
The geometry of the surface is given by
\begin{equation}
 \boxed{ds^2=-r^2\left[4\left(\frac{R_S}{r}\right)^3
 e^{-r/R_S}\,dX^2+d\theta^2\right].}
\end{equation}
The positive-definite spatial line element is $d\ell^2=-ds^2$.
A constant-$\phi$ meridian can be continued across the poles to form a
complete great circle on each two-sphere.

At $T=0$, the relation between $X$ and $r$ is
\begin{equation}
 X=\pm\sqrt{\frac{r}{R_S}-1}\,e^{r/(2R_S)},\qquad r\geq R_S.
\end{equation}
The positive sign corresponds to Region I, and the negative sign to
Region IV.  At $X=0$, the areal radius takes its minimum value, $r=R_S$.
As $X\rightarrow\pm\infty$, $r\rightarrow\infty$ on both sides.
The geometry is that of a Schwarzschild wormhole, or
\emph{Einstein--Rosen bridge}, as shown schematically in the figure below.
Here $X$ is a coordinate along the bridge, with the throat at $X=0$.

\begin{center}
\begin{tikzpicture}[x=0.84cm,y=0.84cm,>=Latex]
 \draw[very thick] (-5,1.90) .. controls (-3.6,1.85) and (-2.2,0.53) .. (0,0.48)
                 .. controls (2.2,0.53) and (3.6,1.85) .. (5,1.90);
 \draw[very thick] (-5,-1.90) .. controls (-3.6,-1.85) and (-2.2,-0.53) .. (0,-0.48)
                 .. controls (2.2,-0.53) and (3.6,-1.85) .. (5,-1.90);
 \foreach \xx/\ry in {-5/1.90,-3.3/1.35,-1.7/0.65,0/0.48,1.7/0.65,3.3/1.35,5/1.90}{
     \draw[gray!65] (\xx,0) ellipse ({0.16+0.035*\ry} and \ry);
 }
 \draw[thick] (0,0) ellipse (0.21 and 0.48);
 \draw[->] (-1.0,2.65)--(1.5,2.65) node[right] {$X$};
 \node[below,fill=white,inner sep=1pt] at (0,-0.83) {$r=R_S$};
 \node[above] at (-4.2,2.05) {Region IV};
 \node[above] at (4.2,2.05) {Region I};
\end{tikzpicture}

\smallskip\emph{The Schwarzschild wormhole at $T=0$.  The two exterior regions are
joined at the throat, $X=0$, where $r=R_S$.  Each circle represents
a great circle of a two-sphere in the full spatial slice.}
\end{center}

Note that the bridge shown here is a spacelike hypersurface (with one
angular dimension suppressed), and is not a possible trajectory for a
physical observer.  In the full spacetime, an observer entering Region II
from Region I or IV cannot leave it for the other exterior region.  Thus
the Einstein--Rosen bridge is not traversable.

There is also an important distinction between \emph{eternal} and
\emph{collapse-formed} black holes.  The maximally extended, eternal solution
contains both the white-hole region and the second exterior.  A black hole
formed by ordinary gravitational collapse need have neither: the interior is
formed by matter crossing a future horizon.  The diagram below is schematic;
the shaded left-hand region is occupied by collapsing matter rather than
vacuum Schwarzschild spacetime.

\begin{center}
\begin{tikzpicture}[x=0.9cm,y=0.85cm,>=Latex]
 \draw[->,gray!70] (0,-0.8)--(0,4.3) node[above] {$T$};
 \draw[->,gray!70] (-0.2,0)--(5.4,0) node[right] {$X$};
 \draw[thick] (0,0)--(3.7,3.7);
 \draw[thick,densely dashed] (0,0)--(4.2,4.2);
 \path[pattern=north east lines,pattern color=gray!50]
     (0,0)--(0,3.9)--(1.1,3.9)
       .. controls (1.4,2.4) and (1.6,1.2) .. (2.4,0.5)
       .. controls (1.5,0.2) and (0.7,0) .. cycle;
 \draw[very thick] (1.1,3.9) .. controls (1.4,2.4) and (1.6,1.2) .. (2.4,0.5);
 \draw[very thick] (0.2,3.9)--(1.2,3.9);
 \node[anchor=west,fill=white,inner sep=1pt] at (0.1,2.25) {matter};
 \node at (3.9,1.0) {exterior};
 \node[rotate=45,fill=white,inner sep=1pt] at (2.85,2.85) {future horizon};
 \node[above,fill=white,inner sep=1pt] at (0.65,4.10) {$r=0$};
\end{tikzpicture}

\smallskip\emph{A schematic collapse geometry: the collapsing matter replaces
the white-hole and second-exterior sectors of the eternal solution.}
\end{center}

\section{Penrose Diagram for the Extended Schwarzschild Solution}

The maximally extended Schwarzschild spacetime has the conformal diagram
\begin{center}
\begin{tikzpicture}[x=0.9cm,y=0.9cm,>=Latex]
 \coordinate (O) at (0,0);
 \coordinate (L) at (-4,0); \coordinate (R) at (4,0);
 \coordinate (UL) at (-2,2); \coordinate (UR) at (2,2);
 \coordinate (DL) at (-2,-2); \coordinate (DR) at (2,-2);
 \draw[thick] (L)--(UL)--(O)--(DL)--cycle;
 \draw[thick] (O)--(UR)--(R)--(DR)--cycle;
 \draw[decorate,decoration={zigzag,segment length=6pt,amplitude=1.4pt},very thick]
      (UL)--(UR);
 \draw[decorate,decoration={zigzag,segment length=6pt,amplitude=1.4pt},very thick]
      (DL)--(DR);
 \node at (2,0) {I}; \node at (-2,0) {IV};
 \node at (0,1.05) {II}; \node at (0,-1.05) {III};
 \node[right] at (R) {$i^0_{\mathrm I}$};
 \node[left] at (L) {$i^0_{\mathrm{IV}}$};
 \node[above right] at (UR) {$i^+$}; \node[above left] at (UL) {$i^+$};
 \node[below right] at (DR) {$i^-$}; \node[below left] at (DL) {$i^-$};
 \node[right,fill=white,inner sep=1pt] at (3.13,1.13) {$\mathscr I^+$};
 \node[right,fill=white,inner sep=1pt] at (3.13,-1.13) {$\mathscr I^-$};
 \node[left,fill=white,inner sep=1pt] at (-3.13,1.13) {$\mathscr I^+$};
 \node[left,fill=white,inner sep=1pt] at (-3.13,-1.13) {$\mathscr I^-$};
 \node[above] at (0,2.20) {$r=0$};
 \node[below] at (0,-2.20) {$r=0$};
 \node[rotate=45,fill=white,inner sep=1pt] at (0.75,0.75) {$r=R_S$};
 \node[rotate=-45,fill=white,inner sep=1pt] at (0.75,-0.75) {$r=R_S$};
\end{tikzpicture}

\smallskip\emph{Penrose diagram of maximally extended Schwarzschild space.
The zigzag upper and lower boundaries are the future and past spacelike singularities, not null infinities.}
\end{center}
The conformal transformation compresses an infinitely extended spacetime to a
finite region without changing the slopes of radial null rays.  In particular,
the two future horizons emerge from the bifurcation point at the center, and
the two past horizons converge into it.  The \emph{spacelike} singularities
form the horizontal upper and lower boundaries.  Regions I and IV have their
\emph{own} spatial and null infinities, so they are genuinely distinct
asymptotically flat universes.

\section{Other Black-Hole Solutions}

A general stationary black hole can possess angular momentum and electric charge. Two important generalizations of Schwarzschild are:
\begin{enumerate}
 \item angular momentum: the \emph{Kerr} solution;
 \item electric charge: the \emph{Reissner--Nordstr\"om} solution.
\end{enumerate}
Astrophysical black holes are expected to carry substantial angular momentum, so the Kerr solution is especially important. A qualitative feature of rotating black holes is that the singularity is no longer pointlike but takes the form of a ring.

\begin{center}
\begin{tikzpicture}[x=1cm,y=1cm,>=Latex]
 \fill (-2.6,0) circle (2.2pt);
 \node[below] at (-2.6,-0.25) {Schwarzschild: point};
 \draw[->,thick] (-1.15,0)--(1.25,0);
 \draw[very thick] (2.4,0) ellipse (0.63 and 0.21);
 \node[below] at (2.4,-0.38) {Kerr: ring};
\end{tikzpicture}
\end{center}

The ring is a genuine curvature singularity of the idealized Kerr geometry;
its global causal structure is richer than that of Schwarzschild.  We now
concentrate on the electrically charged, nonrotating solution, for which the
horizon structure can be studied directly from a single function $\Delta(r)$.

\section{The Reissner--Nordstr\"om Solution}

A black hole can have electric charge $Q$ as well as mass $M$.  For the
spherically symmetric charged solution, the electric field is radial,
\begin{equation}
 \mathbf E=\frac{Q}{r^2}\,\hat{\mathbf r},
\end{equation}
where $Q$ is the charge in Gaussian electromagnetic units, with $c = 1$. In Schwarzschild-like coordinates the metric is
\begin{equation}
 g_{\mu\nu}\,dx^\mu dx^\nu
 =-\Delta(r)\,dt^2+\Delta(r)^{-1}dr^2+r^2d\Omega^2,
\end{equation}
where
\begin{equation}
 \boxed{\Delta(r)=1-\frac{2GM}{r}+\frac{GQ^2}{r^2}.}
\end{equation}
Equivalently,
\begin{equation}
 ds^2=\Delta(r)\,dt^2-\Delta(r)^{-1}dr^2-r^2d\Omega^2.
\end{equation}

\subsection{Horizons}

As in the Schwarzschild solution, the candidate horizons occur at the
coordinate singularities of the metric, where
\begin{equation}
 \Delta(r)=1-\frac{2GM}{r}+\frac{GQ^2}{r^2}=0.
\end{equation}
Multiplying by $r^2$,
\begin{equation}
 r^2-2GMr+GQ^2=0,
\end{equation}
which gives
\begin{equation}
 \boxed{r_\pm=GM\pm\sqrt{G^2M^2-GQ^2}.}
\end{equation}
There are three qualitatively different cases, depending on the sign of
$G^2M^2-GQ^2$.

\subsection{No horizon: \texorpdfstring{$G^2M^2<GQ^2$}{G2M2 < GQ2}}

Here the square root is imaginary, and there are no real solutions of
$\Delta(r)=0$.  In fact, completing the square gives
\begin{equation}
 r^2\Delta(r)=(r-GM)^2+GQ^2-G^2M^2>0
\end{equation}
for every $r>0$.  Hence $\Delta>0$ everywhere outside $r=0$.
In the metric above, $t$ is consequently timelike and $r$ spacelike.

Recall the difference from the Schwarzschild black hole.  Inside the
Schwarzschild horizon, $r$ becomes timelike and the $r=0$ singularity
is a \emph{spacelike} boundary.  Here, by contrast, $r$ remains a
spacelike coordinate all the way down to $r=0$.  The singularity
therefore appears as a \emph{timelike} boundary of the conformal
diagram, and there is no horizon to hide it.  Such a singularity is
called \emph{naked}.

\begin{center}
\begin{tikzpicture}[x=1.0cm,y=1.0cm,>=Latex]
 \draw[very thick,decorate,decoration={zigzag,segment length=5pt,amplitude=0.9pt}]
    (0,-2.2)--(0,2.2);
 \draw[thick] (0,2.2)--(2.2,0)--(0,-2.2);
 \node[left] at (-0.12,0) {$r=0$};
 \node[above] at (0,2.2) {$i^+$};
 \node[below] at (0,-2.2) {$i^-$};
 \node[right] at (2.22,0) {$i^0$};
 \node[above right,inner sep=1pt] at (1.13,1.12) {$\mathscr I^+$};
 \node[below right,inner sep=1pt] at (1.15,-1.13) {$\mathscr I^-$};
 \draw[->,thick] (0.15,-0.68)--(1.38,0.55);
 \node[font=\small,anchor=west] at (2.65,0.70) {outgoing null ray};
 \draw[->,thin] (2.55,0.64)--(1.30,0.59);
\end{tikzpicture}

\smallskip\emph{No horizon: the singularity at $r=0$ is timelike,
and outgoing null rays can reach $\mathscr I^+$.}
\end{center}

\subsection{Two horizons: \texorpdfstring{$G^2M^2>GQ^2$}{G2M2 > GQ2}}

In this case the square root is real, and there are two distinct horizons,
\begin{equation}
 r_-=GM-\sqrt{G^2M^2-GQ^2},
 \qquad
 r_+=GM+\sqrt{G^2M^2-GQ^2}.
\end{equation}
The surface $r=r_+$ is the \emph{outer} horizon, while $r=r_-$ is
the \emph{inner} horizon.  To see what happens between them, write
\begin{equation}
 \Delta(r)=\frac{(r-r_+)(r-r_-)}{r^2}.
\end{equation}
For nonzero charge, $0<r_-<r_+$, so the sign of $\Delta$ changes
at each horizon.

For $r>r_+$, both factors in the numerator are positive:
\begin{equation}
 \Delta>0,
 \qquad
 g_{\mu\nu}dx^\mu dx^\nu
 =-\Delta\,dt^2+\Delta^{-1}dr^2+r^2d\Omega^2.
\end{equation}
Thus $t$ is timelike and $r$ spacelike, exactly as in the exterior of
Schwarzschild.

For $r_-<r<r_+$, however, one factor is negative and the other
positive.  Then $\Delta<0$, and
\begin{equation}
 g_{\mu\nu}dx^\mu dx^\nu
 =|\Delta|\,dt^2-|\Delta|^{-1}dr^2+r^2d\Omega^2.
\end{equation}
The roles are reversed: $t$ is spacelike and $r$ is timelike.

Finally, for $0<r<r_-$, both factors are negative.  Hence $\Delta>0$
once again, with
\begin{equation}
 g_{\mu\nu}dx^\mu dx^\nu
 =-\Delta\,dt^2+\Delta^{-1}dr^2+r^2d\Omega^2.
\end{equation}
Both coordinate directions return to their original roles: $t$ is
timelike and $r$ is spacelike.  The light cones tip over between
$r_+$ and $r_-$ and tip upright again inside $r_-$.

\begin{center}
\begin{tikzpicture}[scale=1.4, >={Stealth[length=2.5mm]}, thick]
  \def\h{0.45} \def\w{0.32} \def\e{0.07}
  \newcommand{\vcone}[2]{
    \draw (#1-\w,#2+\h) -- (#1+\w,#2-\h);
    \draw (#1+\w,#2+\h) -- (#1-\w,#2-\h);
    \draw (#1,#2+\h) ellipse ({\w} and {\e});
    \draw (#1,#2-\h) ellipse ({\w} and {\e});
  }
  \newcommand{\hcone}[2]{
    \draw (#1-\h,#2+\w) -- (#1+\h,#2-\w);
    \draw (#1-\h,#2-\w) -- (#1+\h,#2+\w);
    \draw (#1-\h,#2) ellipse ({\e} and {\w});
    \draw (#1+\h,#2) ellipse ({\e} and {\w});
  }

  \draw[->] (0,-0.7) -- (0,4.0) node[left=2pt] {$t$};
  \draw[->] (0,0) -- (5.6,0) node[right=2pt] {$r$};

  \foreach \y in {-0.3,0.2,...,3.8}
    \draw[thin] (0,\y) -- ++(-0.3,-0.4);

  \draw[dashed] (1.6,-0.7) -- (1.6,3.9) node[above] {$r_-$};
  \draw[dashed] (3.9,-0.7) -- (3.9,3.9) node[above] {$r_+$};

  \vcone{0.75}{2.3}
  \hcone{2.75}{2.3}
  \vcone{4.9}{2.3}
\end{tikzpicture}

\smallskip\emph{Schematic radial light cones: two horizons cause two
changes in the roles of $t$ and $r$.}
\end{center}

This is the important difference from Schwarzschild.  For $r<r_-$,
light cones point back in the $t$-direction, and an observer who has
passed through the outer horizon is no longer forced by the local
causal structure to move toward $r=0$.  The $r=0$ singularity is
timelike, so there are null geodesics which avoid it.

To draw the conformal diagram, recall that the Schwarzschild
singularity is spacelike, represented by an upper horizontal boundary:

\begin{center}
\begin{tikzpicture}[x=0.9cm,y=0.9cm]
 \draw[thick] (-2,2)--(-1,1)--(0,0)--(1,1)--(0,2)--cycle;
 \draw[thick] (-1,1)--(0,2);
 \draw[thick,decorate,decoration={zigzag,segment length=5pt,amplitude=0.8pt}]
      (-2,2)--(0,2);
 \node[above] at (-1,2.15) {$r=0$};
 \node[above right,inner sep=1pt] at (0,2) {$i^+$};
 \node[right] at (1,1) {$i^0$};
 \node[below] at (0,0) {$i^-$};
 \node[right] at (0.64,1.57) {$\mathscr I^+$};
 \node[right] at (0.63,0.46) {$\mathscr I^-$};
\end{tikzpicture}

\smallskip\emph{Recall Schwarzschild: $r=0$ is spacelike.}
\end{center}

For Reissner--Nordstr\"om the singularity becomes timelike.  A single
piece of its conformal diagram is therefore represented as follows.

\begin{center}
\begin{tikzpicture}[x=1.0cm,y=0.96cm,>=Latex]
 \coordinate (S1) at (-2.2,3.0);
 \coordinate (S0) at (-2.2,0.8);
 \coordinate (H)  at (-1.1,1.9);
 \coordinate (L)  at (-1.1,-0.3);
 \coordinate (P)  at (0,0.8);
 \coordinate (R)  at (1.1,-0.3);
 \coordinate (D)  at (0,-1.4);
 \draw[very thick,decorate,decoration={zigzag,segment length=5pt,amplitude=0.85pt}]
      (S0)--(S1);
 \draw[thick] (S1)--(P);
 \draw[thick] (S0)--(H);
 \draw[thick] (S0)--(L);
 \draw[thick] (L)--(P);
 \draw[thick] (L)--(D);
 \draw[thick] (P)--(R)--(D);
 \node[left] at (-2.35,1.9) {$r=0$};
 \node[rotate=-45,fill=white,inner sep=1pt,font=\small] at (-1.40,2.27) {$r=r_-$};
 \node[rotate=45,fill=white,inner sep=1pt,font=\small] at (-0.48,0.32) {$r=r_+$};
 \node[above right,inner sep=1pt] at (0,0.80) {$i^+$};
 \node[below right,inner sep=1pt] at (0,-1.40) {$i^-$};
 \node[right] at (1.10,-0.3) {$i^0$};
 \node[right] at (0.63,0.29) {$\mathscr I^+$};
 \node[right] at (0.65,-0.85) {$\mathscr I^-$};
\end{tikzpicture}

\smallskip\emph{A piece of the subextremal conformal diagram.  The
wavy $r=0$ boundary is timelike.  The two different null horizons
separate the successive regions.}
\end{center}

Just as for the extended Schwarzschild solution, we can continue across
the horizons.  In this case the continuation is not a single
four-region diagram, but an infinite chain of regions, with timelike
$r=0$ boundaries.  The characteristic overlapping diamonds are shown
schematically below.  A null geodesic can pass through the horizons
without meeting the timelike singularity: in the complete analytic
extension it can travel from past null infinity of one asymptotically
flat universe to future null infinity of another.

\begin{center}
\begin{tikzpicture}[x=0.85cm,y=0.85cm,>=Latex]
  \foreach \y in {0,4,8} {
    \draw[thick] (0,{\y-2}) -- (2,\y) -- (0,{\y+2})
                 -- (-2,\y) -- cycle;
    \draw[thick] (-1,{\y-1}) -- (1,{\y+1});
    \draw[thick] (-1,{\y+1}) -- (1,{\y-1});
  }
  \foreach \y in {1,5} {
    \draw[very thick,decorate,decoration={zigzag,segment length=5pt,amplitude=0.8pt}]
      (-1,\y) -- (-1,{\y+2});
    \draw[very thick,decorate,decoration={zigzag,segment length=5pt,amplitude=0.8pt}]
      (1,\y) -- (1,{\y+2});
  }
  \foreach \x in {-1,1} {
    \draw[very thick,decorate,decoration={zigzag,segment length=5pt,amplitude=0.8pt}]
      (\x,-2.5) -- (\x,-1);
    \draw[very thick,decorate,decoration={zigzag,segment length=5pt,amplitude=0.8pt}]
      (\x,9) -- (\x,10.5);
  }
  \node at (0,10.55) {$\vdots$};
  \node at (0,-2.58) {$\vdots$};
  \node[rotate=-45,font=\scriptsize] at (-0.55,0.31) {$r=r_+$};
  \node[rotate=45,font=\scriptsize] at (-0.35,1.31) {$r=r_-$};
  \node[rotate=-45,font=\scriptsize] at (-0.35,2.59) {$r=r_-$};
  \node[rotate=45,font=\scriptsize] at (-0.59,3.65) {$r=r_+$};
  \node[left] at (-1.42,2.05) {$r=0$};
  \draw[->,thin] (-1.40,2.05) -- (-1.09,2.05);
  \node[right] at (1.42,2.05) {$r=0$};
  \draw[->,thin] (1.40,2.05) -- (1.09,2.05);
  \foreach \y in {0,4} {
    \node[right,inner sep=3pt] at (2,\y) {$i^0$};
    \node[above right,inner sep=2pt,font=\small] at (1,{\y+1}) {$i^+$};
    \node[below right,inner sep=2pt,font=\small] at (1,{\y-1}) {$i^-$};
    \node[above right,inner sep=1pt] at (1.65,{\y+0.35}) {$\mathscr I^+$};
    \node[below right,inner sep=1pt] at (1.65,{\y-0.35}) {$\mathscr I^-$};
  }
  \draw[->,very thick] (1.55,-0.45)
    .. controls (1.30,0.05) and (0.42,0.95) .. (0.42,1.55)
    .. controls (0.35,1.85) and (0.35,2.15) .. (0.42,2.45)
    .. controls (0.42,3.05) and (1.30,3.95) .. (1.55,4.45);
\end{tikzpicture}

\smallskip\emph{The maximally extended, subextremal
Reissner--Nordstr\"om geometry. The timelike singularities at $r=0$
are bounded by the inner horizons $r=r_-$. A causal curve can pass
from past null infinity in one asymptotically flat region to future
null infinity in another without meeting a singularity.}
\end{center}

\subsection{One horizon: \texorpdfstring{$G^2M^2=GQ^2$}{G2M2 = GQ2}}

In the last case, the two horizons coincide:
\begin{equation}
 \boxed{r_+=r_-=GM}.
\end{equation}
This is the \emph{extremal} Reissner--Nordstr\"om solution.  The metric
function becomes a perfect square,
\begin{equation}
 \Delta(r)=\left(1-\frac{GM}{r}\right)^2,
\end{equation}
so the spacetime metric is
\begin{equation}
 g_{\mu\nu}dx^\mu dx^\nu
 =-\left(1-\frac{GM}{r}\right)^2dt^2
  +\left(1-\frac{GM}{r}\right)^{-2}dr^2+r^2d\Omega^2.
\end{equation}
Because $\Delta(r)>0$ on either side of the single horizon $r=GM$,
$t$ is timelike and $r$ spacelike in both static regions.  The horizon
is now \emph{degenerate}: there is no interval with $\Delta<0$.
The $r=0$ singularity remains timelike.

The conformal block accordingly resembles the previous diagram,
but the two distinct horizons are replaced by one degenerate horizon:

\begin{center}
\begin{tikzpicture}[x=1.0cm,y=2.0cm,>=Latex]
 \draw[very thick,decorate,decoration={zigzag,segment length=5pt,amplitude=0.95pt}]
   (-2,0)--(-2,2);
 \draw[thick] (-2,2)--(0,1);
 \draw[thick] (-2,0)--(0,1)--(2,0)--(0,-1)--cycle;
 \node[left] at (-2.16,1) {$r=0$};
 \node[above right,inner sep=1pt] at (0,1) {$i^+$};
 \node[below right,inner sep=1pt] at (0,-1) {$i^-$};
 \node[right] at (2,0) {$i^0$};
 \node[right] at (1.20,0.61) {$\mathscr I^+$};
 \node[right] at (1.20,-0.61) {$\mathscr I^-$};
 \node[rotate=45,font=\small,fill=white,inner sep=1pt] at (-1.00,0.54) {$r=GM$};
\end{tikzpicture}

\smallskip\emph{One degenerate horizon at $r=GM$ and a timelike
$r=0$ singularity.}
\end{center}

As in the preceding case, the idealized spacetime can be continued past
its horizon.  The resulting conformal diagram consists of a repeating
sequence of exterior regions joined through the degenerate horizon.
Keeping the timelike singularity along the left, we obtain the following pattern:

\begin{center}
\begin{tikzpicture}[x=1.0cm,y=1.0cm,>=Latex]
 \draw[very thick,decorate,
    decoration={zigzag,segment length=5pt,amplitude=0.92pt}]
    (-2.05,-6)--(-2.05,4.05); 
 \draw[thick] (-2,2)--(0,4)--(2,2)--(0,0)--cycle;
 \draw[thick] (-2,-2)--(0,0)--(2,-2)--(0,-4)--cycle;
 \draw[thick] (0,-4)--(-2,-6);
 \draw[thick] (0,-4)--(2,-6);
 \node[rotate=90,fill=white,inner sep=1pt] at (-2.48,0.05) {$r=0$};
 \node[rotate=-45,fill=white,inner sep=1pt,font=\small] at (-0.94,0.95) {$r=GM$};
 \node[rotate=45,fill=white,inner sep=1pt,font=\small] at (-0.97,-1.00) {$r=GM$};
 \node[rotate=-45,fill=white,inner sep=1pt,font=\small] at (-1.05,-3.00) {$r=GM$};
 \node[right] at (2.06,-2.00) {$i^0$};
 \node[right] at (1.13,2.93) {$\mathscr I^+$};
 \node[right] at (1.13,1.05) {$\mathscr I^-$};
 \node[right] at (1.13,-1.05) {$\mathscr I^+$};
 \node[right] at (1.13,-2.95) {$\mathscr I^-$};
 \node[right,fill=white,inner sep=1pt] at (0.14,0.10) {$i^+$};
 \node[right,fill=white,inner sep=1pt] at (0.14,-4.08) {$i^-$};
\end{tikzpicture}

\smallskip\emph{A repeated part of the extremal conformal diagram.
Distinct asymptotically flat regions are connected across the null
horizons.}
\end{center}

\subsection*{Physical interpretation}

The diagrams of the charged black holes here concern \emph{exact, eternal}
solutions of the Einstein--Maxwell equations.  The maximal analytic extension
of subextremal Reissner--Nordstr\"om includes a Cauchy horizon, but that
horizon is unstable to incoming perturbations: energy accumulates there and
can generate a mass-inflation singularity.  Therefore the repeated-universe
structure of the exact metric should not be assumed to describe the interior
of a realistic charged black hole.  The contrast between \emph{spacelike}
and \emph{timelike} singularities, and the change in causal signature of
$\Delta$, are nevertheless the central lessons of these geometries.

\chapter{Congruences and the Raychaudhuri Equation}
\label{chap:lecture26}

\section{Congruences}

A single worldline describes one observer. To understand the geometry of a
family of observers, or the flow of matter through spacetime, we consider a
\emph{congruence}. Its behavior tells us whether neighboring worldlines are
converging, diverging, shearing, or rotating relative to one another. This is
the starting point for the Raychaudhuri Equation.

\begin{definition}[Congruence]
A \emph{congruence} is a collection of worldlines such that every event $P$
in the region under consideration lies on exactly one worldline. In
particular, the worldlines cannot intersect within this region.
\end{definition}

\begin{center}
\begin{tikzpicture}[x=1.0cm,y=1.0cm,>=Latex]
  \draw[->,semithick] (-3.6,-1.15)--(3.6,-1.15) node[right] {$y$};
  \draw[->,semithick] (-3.6,-1.15)--(-4.65,-2.25) node[below left] {$x$};
  \draw[->,semithick] (-3.6,-1.15)--(-3.6,3.6) node[above] {$t$};
  \draw[thick,->] (-2.95,-1.65) .. controls (-2.45,-0.05) and (-2.65,1.6) .. (-2.90,3.18);
  \draw[thick,->] (-1.95,-1.40) .. controls (-1.52,0.05) and (-1.62,1.50) .. (-1.48,3.28);
  \draw[thick,->] (-0.92,-1.20) .. controls (-0.70,0.18) and (-0.55,1.56) .. (-0.35,3.23);
  \draw[thick,->] (0.20,-1.05) .. controls (0.05,0.30) and (0.54,1.65) .. (0.88,3.25);
  \draw[thick,->] (1.34,-0.92) .. controls (1.00,0.50) and (1.47,1.85) .. (1.63,3.31);
  \fill (-0.53,1.75) circle (1.55pt);
  \node[above left=1pt] at (-0.53,1.75) {$P$};
  \draw[->,semithick] (-0.53,1.75)--(-0.37,2.58)
       node[right] {$u^\mu$};
\end{tikzpicture}
\end{center}

The tangent vectors to the worldlines define a vector field $u^\mu(x)$.
The vector field is \emph{single-valued}: choosing an event $P$ picks out one
and only one flow direction there.

\subsection{Timelike congruences}

\begin{definition}[Timelike congruence]
A \emph{timelike congruence} is a congruence whose tangent vectors can be
normalized everywhere so that
\begin{equation}
  \boxed{u^\mu u_\mu=-1.}
  \label{eq:unit-timelike}
\end{equation}
If $s$ is proper time along its worldlines, then
$u^\mu=dx^\mu/ds$.
\end{definition}

For example, the four-velocity of a perfect fluid defines a timelike
congruence. With energy density $\rho$ and pressure $p$, its stress-energy
tensor is
\begin{equation}
 T^{\mu\nu}=p g^{\mu\nu}+(\rho+p)u^\mu u^\nu.
 \label{eq:perfect-fluid}
\end{equation}
Contracting twice with $u^\mu$, we obtain explicitly
\begin{align}
 T_{\mu\nu}u^\mu u^\nu
 &=p(u_\mu u^\mu)+(\rho+p)(u_\mu u^\mu)^2\\
 &=-p+(\rho+p)=\rho.
\end{align}
To extract the isotropic pressure, project onto the spatial subspace
orthogonal to $u^\mu$. Introducing $g^{\mu\nu}+u^\mu u^\nu$ for the moment,
\begin{align}
 &(g^{\mu\nu}+u^\mu u^\nu)T_{\mu\nu}\\
 &\quad=p(g^{\mu\nu}+u^\mu u^\nu)g_{\mu\nu}
    +(\rho+p)(g^{\mu\nu}+u^\mu u^\nu)u_\mu u_\nu\\
 &\quad=p\bigl(4+u^\mu u_\mu\bigr)
     +(\rho+p)\bigl(u^\mu u_\mu
                +(u^\mu u_\mu)^2\bigr)\\
 &\quad=p(4-1)+(\rho+p)(-1+1)=3p.
\end{align}
Consequently
\begin{equation}
 \boxed{\rho=T_{\mu\nu}u^\mu u^\nu,\qquad
 p=\frac13(g^{\mu\nu}+u^\mu u^\nu)T_{\mu\nu}.}
\end{equation}

\subsection{Null congruences}

\begin{definition}[Null congruence]
A \emph{null congruence} has tangent vectors $\zeta^\mu$ that are
null at every event:
\begin{equation}
 \boxed{\zeta^\mu\zeta_\mu=0.}
\end{equation}
\end{definition}

The magnitude of a timelike tangent vector can be fixed by
Eq.~\eqref{eq:unit-timelike}. For a null vector there is no analogous unit
normalization: if $\widetilde\zeta^\mu=C\zeta^\mu$, then
\begin{equation}
 \widetilde\zeta^\mu\widetilde\zeta_\mu
 =C^2\zeta^\mu\zeta_\mu=0.
\end{equation}
In particular, a constant rescaling changes the parameter along a null
geodesic without affecting its null character. We must therefore supply a
normalization or a choice of affine parameter when one is needed.

\subsection{Geodesic congruences}

\begin{definition}[Geodesic congruence]
A congruence is \emph{geodesic} if the tangent vector is parallel
transported along each of its own worldlines. For an affinely parameterized
timelike congruence,
\begin{equation}
 \boxed{\frac{D u^\mu}{ds}
     =u^\nu\nabla_\nu u^\mu
     =u^\mu{}_{;\nu}u^\nu=0.}
\end{equation}
For a null congruence with affine parameter $\lambda$, the analogous
condition is $\zeta^\nu\nabla_\nu\zeta^\mu=0$.
\end{definition}

Thus a geodesic congruence can be timelike or null. A general timelike
congruence need not be geodesic; its four-velocity may have nonzero
four-acceleration.

\section{Kinematics of a Timelike Congruence}

From now on, take
\begin{equation}
 u^\mu=\frac{dx^\mu}{ds},\qquad u^\mu u_\mu=-1.
\end{equation}

\begin{definition}[Derivative along the flow]
For any tensor $S$, its covariant derivative along a worldline is
\begin{equation}
 \boxed{\frac{D S}{ds}\equiv u^\nu\nabla_\nu S.}
\end{equation}
For a scalar this reduces to the ordinary derivative $dS/ds$.
In particular, the four-acceleration is
\begin{equation}
 a^\mu\equiv\frac{D u^\mu}{ds}=u^\nu\nabla_\nu u^\mu.
 \label{eq:acceleration}
\end{equation}
\end{definition}

Differentiate the normalization condition along the flow:
\begin{align}
 0&=\frac{D}{ds}(u^\mu u_\mu)
   =2u_\mu\frac{D u^\mu}{ds}=2u_\mu a^\mu.
\end{align}
Therefore
\begin{equation}
 \boxed{u_\mu a^\mu=0.}
 \label{eq:accel-orthog}
\end{equation}
The four-acceleration is orthogonal to the four-velocity.

\begin{definition}[Orthogonal projection]
The tensor
\begin{equation}
 \boxed{\lambda^{\mu\nu}=g^{\mu\nu}+u^\mu u^\nu}
 \label{eq:projection}
\end{equation}
projects onto the three-dimensional local rest space of the congruence.
Its other index placements are
\begin{equation}
 \lambda^\mu{}_{\nu}=\delta^\mu{}_{\nu}+u^\mu u_\nu,
 \qquad\lambda_{\mu\nu}=g_{\mu\nu}+u_\mu u_\nu.
\end{equation}
\end{definition}

To check that this really is a projection, first contract it with $u_\nu$:
\begin{align}
 \lambda^{\mu\nu}u_\nu
 &=g^{\mu\nu}u_\nu+u^\mu(u^\nu u_\nu)
 =u^\mu-u^\mu=0.
\end{align}
Next calculate the product of two projection tensors:
\begin{align}
 \lambda^\mu{}_{\rho}\lambda^\rho{}_{\nu}
 &=(\delta^\mu{}_{\rho}+u^\mu u_\rho)
   (\delta^\rho{}_{\nu}+u^\rho u_\nu)\\
 &=\delta^\mu{}_{\nu}+2u^\mu u_\nu
   +u^\mu(u_\rho u^\rho)u_\nu\\
 &=\delta^\mu{}_{\nu}+u^\mu u_\nu
 =\lambda^\mu{}_{\nu}.
\end{align}
In four spacetime dimensions its trace is
\begin{equation}
 \lambda^\mu{}_{\mu}=\delta^\mu{}_{\mu}+u^\mu u_\mu=4-1=3.
 \label{eq:trace-projector}
\end{equation}
Thus it projects onto precisely three spatial directions.

\begin{definition}[Spatial gradient]
For a scalar $S$, the gradient measured in the local rest space is
\begin{equation}
 \boxed{(\nabla_\perp S)^\mu\equiv\lambda^{\mu\nu}S_{;\nu}.}
\end{equation}
It obeys $u_\mu(\nabla_\perp S)^\mu=0$.
\end{definition}

\section{Perfect-Fluid Conservation Equations}

Using Eq.~\eqref{eq:projection}, the perfect-fluid stress-energy tensor
can also be written as
\begin{align}
 T^{\mu\nu}
 &=(\rho+p)u^\mu u^\nu+p g^{\mu\nu}\\
 &=\rho u^\mu u^\nu+p(g^{\mu\nu}+u^\mu u^\nu)\\
 &=\rho u^\mu u^\nu+p\lambda^{\mu\nu}.
\end{align}

\begin{definition}[Expansion]
The scalar expansion of the congruence is
\begin{equation}
 \boxed{\Theta\equiv\nabla_\mu u^\mu=u^\mu{}_{;\mu}.}
 \label{eq:theta}
\end{equation}
Positive $\Theta$ indicates local volume expansion and negative $\Theta$
indicates local contraction.
\end{definition}

Stress-energy conservation gives
\begin{equation}
 T^{\mu\nu}{}_{;\nu}=\nabla_\nu T^{\mu\nu}=0.
\end{equation}
We expand \emph{every} term by the covariant product rule:
\begin{align}
 0&=\nabla_\nu\left[(\rho+p)u^\mu u^\nu+p g^{\mu\nu}\right]\\
  &=u^\mu u^\nu\nabla_\nu(\rho+p)
    +(\rho+p)u^\nu\nabla_\nu u^\mu
    +(\rho+p)u^\mu\nabla_\nu u^\nu
    +g^{\mu\nu}\nabla_\nu p\\
  &=u^\mu\left(\frac{d\rho}{ds}+\frac{dp}{ds}
                 +(\rho+p)\Theta\right)
    +(\rho+p)a^\mu+\nabla^\mu p.
 \label{eq:conservation-intermediate}
\end{align}
The pressure gradient can be decomposed into parallel and perpendicular
parts. From the definition of $\lambda^{\mu\nu}$,
\begin{align}
 (\nabla_\perp p)^\mu
 &=\lambda^{\mu\nu}\nabla_\nu p
   =\nabla^\mu p+u^\mu u^\nu\nabla_\nu p\\
 &=\nabla^\mu p+u^\mu\frac{dp}{ds}.
\end{align}
Hence
\begin{equation}
 \nabla^\mu p=(\nabla_\perp p)^\mu-u^\mu\frac{dp}{ds}.
\end{equation}
Substituting this in Eq.~\eqref{eq:conservation-intermediate} makes the
two $dp/ds$ contributions cancel:
\begin{equation}
 0=u^\mu\left[\frac{d\rho}{ds}+(\rho+p)\Theta\right]
 +(\rho+p)a^\mu+(\nabla_\perp p)^\mu.
 \label{eq:fluid-split}
\end{equation}

To extract the time component, contract with $-u_\mu$. The acceleration
and spatial pressure gradient disappear because both are orthogonal to
$u^\mu$, and $-u_\mu u^\mu=1$:
\begin{equation}
 0=\frac{d\rho}{ds}+(\rho+p)\Theta.
\end{equation}
To extract the spatial component, multiply Eq.~\eqref{eq:fluid-split}
by $\lambda^\alpha{}_{\mu}$. The term proportional to $u^\mu$
vanishes, while the spatial terms are unchanged by the projector:
\begin{equation}
 0=(\rho+p)a^\alpha+(\nabla_\perp p)^\alpha.
\end{equation}
These are respectively the relativistic continuity and Euler equations:
\begin{align}
 \boxed{\frac{d\rho}{ds}+(\rho+p)\Theta=0,}
 \qquad&\text{energy conservation},\label{eq:continuity}\\[4pt]
 \boxed{(\rho+p)a^\mu+(\nabla_\perp p)^\mu=0,}
 \qquad&\text{Euler equation}.\label{eq:euler}
\end{align}
In particular, when the spatial pressure gradient is zero and
$\rho+p\ne0$, the Euler equation gives $a^\mu=0$: the fluid worldlines
form a geodesic congruence.

\section{Expansion, Shear, and Vorticity}

The derivative $u_{\mu;\nu}$ measures the infinitesimal variation of
the velocity field. Its three purely spatial pieces describe three distinct
forms of relative motion: \emph{expansion}, \emph{shear}, and \emph{vorticity}.

\begin{center}
\begin{tikzpicture}[x=1cm,y=1cm,>=Latex]
 \begin{scope}[shift={(-4.2,0)}]
   \draw[gray!60,dashed] (0,0) circle (0.46);
   \draw[thick] (0,0) circle (0.78);
   \foreach \a in {0,60,120,180,240,300}{
    \draw[->,semithick] ({0.84*cos(\a)},{0.84*sin(\a)})
          --({1.14*cos(\a)},{1.14*sin(\a)});
   }
   \node at (0,-1.55) {Expansion};
 \end{scope}
 \begin{scope}[shift={(0,0)}]
   \draw[gray!60,dashed] (0,0) circle (0.7);
   \draw[thick] (0,0) ellipse (1.22 and 0.46);
   \draw[->,semithick] (1.26,0)--(1.53,0);
   \draw[->,semithick] (-1.26,0)--(-1.53,0);
   \draw[->,semithick] (0,0.72)--(0,0.51);
   \draw[->,semithick] (0,-0.72)--(0,-0.51);
   \node at (0,-1.55) {Shear};
 \end{scope}
 \begin{scope}[shift={(4.2,0)}]
   \draw[thick] (0,0) circle (0.83);
   \draw[->,semithick] (0.35,1.02) arc[start angle=70,end angle=-165,radius=1.05];
   \node at (0,-1.55) {Vorticity};
 \end{scope}
\end{tikzpicture}
\end{center}

We now derive the precise covariant decomposition. First the normalization
$u^\mu u_\mu=-1$ implies
\begin{equation}
 u^\mu u_{\mu;\nu}=\frac12\nabla_\nu(u^\mu u_\mu)=0.
 \label{eq:normalization-derivative}
\end{equation}
So $u_{\mu;\nu}$ is already orthogonal to $u^\mu$ in its \emph{first}
index. In its second index we project with $\lambda^\alpha{}_{\nu}$:
\begin{align}
 B_{\mu\nu}
 &\equiv \lambda_\mu{}^\rho\lambda_\nu{}^\alpha
                    u_{\rho;\alpha}\\
 &=u_{\mu;\alpha}\lambda^\alpha{}_{\nu}
   &&\text{by Eq.~\eqref{eq:normalization-derivative}}\\
 &=u_{\mu;\nu}+u_{\mu;\alpha}u^\alpha u_\nu\\
 &=u_{\mu;\nu}+a_\mu u_\nu.
 \label{eq:def-B}
\end{align}
Both indices of $B_{\mu\nu}$ are spatial:
\begin{equation}
 B_{\mu\nu}u^\mu=0,
 \qquad B_{\mu\nu}u^\nu=0.
\end{equation}
The trace is
\begin{align}
 B^\mu{}_{\mu}
 &=u^\mu{}_{;\mu}+a^\mu u_\mu\\
 &=\Theta+0=\Theta.
\end{align}

A spatial rank-two tensor splits uniquely into a symmetric trace-free
part, an antisymmetric part, and its trace. Define
\begin{align}
 \sigma_{\mu\nu}&\equiv
  \frac12(B_{\mu\nu}+B_{\nu\mu})
  -\frac13\Theta\lambda_{\mu\nu},\label{eq:sigma-def}\\
 \omega_{\mu\nu}&\equiv
  \frac12(B_{\mu\nu}-B_{\nu\mu}).\label{eq:omega-def}
\end{align}
Adding these equations gives
\begin{align}
 \sigma_{\mu\nu}+\omega_{\mu\nu}
 +\frac13\Theta\lambda_{\mu\nu}
 &=\frac12(B_{\mu\nu}+B_{\nu\mu})
   +\frac12(B_{\mu\nu}-B_{\nu\mu})\\
 &=B_{\mu\nu}.
\end{align}
Using Eq.~\eqref{eq:def-B}, we therefore arrive at the complete
kinematic decomposition:
\begin{equation}
 \boxed{u_{\mu;\nu}=\sigma_{\mu\nu}+\omega_{\mu\nu}
          +\frac13\Theta\lambda_{\mu\nu}-a_\mu u_\nu.}
 \label{eq:decomposition}
\end{equation}

The factor $1/3$ follows directly from the projector trace:
\begin{align}
 B^\mu{}_{\mu}
 &=\sigma^\mu{}_{\mu}+\omega^\mu{}_{\mu}
   +\frac13\Theta\lambda^\mu{}_{\mu}\\
 &=0+0+\frac13\Theta(3)=\Theta.
\end{align}
This also shows why the factor is $1/(d-1)$ in $d$ spacetime
dimensions.

\begin{definition}[Shear tensor]
Equivalently, in terms of derivatives of the original velocity field,
\begin{equation}
 \boxed{\sigma_{\mu\nu}=\frac12\left(
     u_{\mu;\alpha}\lambda^\alpha{}_{\nu}
    +u_{\nu;\alpha}\lambda^\alpha{}_{\mu}\right)
    -\frac13\Theta\lambda_{\mu\nu}.}
\end{equation}
The shear is the symmetric, trace-free, spatial part of the velocity
gradient.
\end{definition}

The claimed properties follow one by one. Symmetry holds because
interchanging $\mu$ and $\nu$ leaves the expression unchanged. For the
trace,
\begin{align}
 \sigma^\mu{}_{\mu}
 &=\frac12(B^\mu{}_{\mu}+B^\mu{}_{\mu})
      -\frac13\Theta\lambda^\mu{}_{\mu}\\
 &=\Theta-\Theta=0.
\end{align}
For spatial orthogonality,
\begin{align}
 \sigma_{\mu\nu}u^\nu
 &=\frac12(B_{\mu\nu}u^\nu+B_{\nu\mu}u^\nu)
   -\frac13\Theta\lambda_{\mu\nu}u^\nu\\
 &=0.
\end{align}
The analogous contraction with $u^\mu$ also vanishes by symmetry.

\begin{definition}[Vorticity tensor]
\begin{equation}
 \boxed{\omega_{\mu\nu}=\frac12\left(
    u_{\mu;\alpha}\lambda^\alpha{}_{\nu}
   -u_{\nu;\alpha}\lambda^\alpha{}_{\mu}\right).}
\end{equation}
The vorticity is the antisymmetric, spatial part of the velocity gradient.
\end{definition}

Interchanging the indices gives explicitly
\begin{align}
 \omega_{\nu\mu}
 &=\frac12(B_{\nu\mu}-B_{\mu\nu})
 =-\omega_{\mu\nu}.
\end{align}
Consequently $\omega^\mu{}_{\mu}=0$. Its orthogonality is likewise
immediate:
\begin{align}
 \omega_{\mu\nu}u^\nu
 &=\frac12(B_{\mu\nu}u^\nu-B_{\nu\mu}u^\nu)=0.
\end{align}
Finally, using $B_{\mu\nu}=u_{\mu;\nu}+a_\mu u_\nu$, the sum of the
four terms in Eq.~\eqref{eq:decomposition} is explicitly
\begin{align}
 &\sigma_{\mu\nu}+\omega_{\mu\nu}
   +\frac13\Theta\lambda_{\mu\nu}-a_\mu u_\nu\\
 &\hspace{1cm}=B_{\mu\nu}-a_\mu u_\nu\\
 &\hspace{1cm}=u_{\mu;\nu}+a_\mu u_\nu-a_\mu u_\nu
   =u_{\mu;\nu},
\end{align}
which verifies the decomposition directly.

\section{The Raychaudhuri Equation}

\noindent\textbf{Theorem: Raychaudhuri Equation}\par\medskip
For any timelike congruence with tangent four-velocity $u^\mu$, define
\begin{equation}
 \sigma^2\equiv\sigma_{\mu\nu}\sigma^{\mu\nu},
 \qquad\omega^2\equiv\omega_{\mu\nu}\omega^{\mu\nu}.
\end{equation}
The expansion $\Theta \equiv u^\mu{}_{;\mu}$ obeys
\begin{equation}
 \boxed{\frac{d\Theta}{ds}+\frac13\Theta^2
       +(\sigma^2-\omega^2)-\nabla_\mu a^\mu
       =R_{\mu\nu}u^\mu u^\nu.}
 \label{eq:raychaudhuri}
\end{equation}

\subsection{Detailed derivation}

We begin with the divergence of the four-acceleration. Using
$a^\mu=u^\nu u^\mu{}_{;\nu}$ and the product rule,
\begin{align}
 a^\mu{}_{;\mu}
 &=\left(u^\nu u^\mu{}_{;\nu}\right)_{;\mu}\\
 &=u^\nu{}_{;\mu}u^\mu{}_{;\nu}
   +u^\nu u^\mu{}_{;\nu;\mu}.
 \label{eq:div-accel}
\end{align}
To exchange the two covariant derivatives, use the Ricci identity,
\begin{equation}
 A^\lambda{}_{;\nu;\mu}-A^\lambda{}_{;\mu;\nu}
 =R^\lambda{}_{\rho\nu\mu}A^\rho.
\end{equation}
Setting $A^\lambda=u^\lambda$, contracting $\lambda=\mu$, and using
antisymmetry of the last two curvature indices,
\begin{align}
 u^\mu{}_{;\nu;\mu}-u^\mu{}_{;\mu;\nu}
 &=R^\mu{}_{\rho\nu\mu}u^\rho\\
 &=-R^\mu{}_{\rho\mu\nu}u^\rho\\
 &=-R_{\rho\nu}u^\rho.
\end{align}
Therefore
\begin{align}
 u^\nu u^\mu{}_{;\nu;\mu}
 &=u^\nu\bigl(u^\mu{}_{;\mu;\nu}
             -R_{\rho\nu}u^\rho\bigr)\\
 &=u^\nu\Theta_{;\nu}-R_{\rho\nu}u^\rho u^\nu\\
 &=\frac{d\Theta}{ds}-R_{\mu\nu}u^\mu u^\nu.
\end{align}
Equation~\eqref{eq:div-accel} then becomes
\begin{equation}
 \nabla_\mu a^\mu
 =u^\nu{}_{;\mu}u^\mu{}_{;\nu}
  +\frac{d\Theta}{ds}-R_{\mu\nu}u^\mu u^\nu.
 \label{eq:pre-quadratic}
\end{equation}

It remains to evaluate the quadratic term \emph{without omitting the
cross terms}. From Eq.~\eqref{eq:decomposition},
\begin{equation}
 u^\nu{}_{;\mu}
 =\sigma^\nu{}_{\mu}+\omega^\nu{}_{\mu}
  +\frac13\Theta\lambda^\nu{}_{\mu}-a^\nu u_\mu.
\end{equation}
Multiplying by the expression with $\mu$ and $\nu$ exchanged gives
sixteen terms. The four diagonal terms are:
\begin{align}
 \sigma^\nu{}_{\mu}\sigma^\mu{}_{\nu}
 &=\sigma_{\mu\nu}\sigma^{\mu\nu}\equiv\sigma^2,\\
 \omega^\nu{}_{\mu}\omega^\mu{}_{\nu}
 &=-\omega_{\mu\nu}\omega^{\mu\nu}\equiv-\omega^2,\\
 \left(\frac13\Theta\right)^2
 \lambda^\nu{}_{\mu}\lambda^\mu{}_{\nu}
 &=\frac19\Theta^2\lambda^\mu{}_{\mu}
   =\frac13\Theta^2,\\
 (a^\nu u_\mu)(a^\mu u_\nu)
 &=(a^\mu u_\mu)^2=0.
\end{align}
Here we used the symmetry of $\sigma$, the antisymmetry of $\omega$,
the idempotence and trace of $\lambda$, and Eq.~\eqref{eq:accel-orthog}.

Now the \emph{off-diagonal} terms vanish separately. A contraction of
symmetric and antisymmetric tensors gives
\begin{equation}
 \sigma^\nu{}_{\mu}\omega^\mu{}_{\nu}
 =-\sigma^\nu{}_{\mu}\omega^\mu{}_{\nu}=0.
\end{equation}
Contracting either tensor with the spatial projector gives
\begin{equation}
 \sigma^\nu{}_{\mu}\lambda^\mu{}_{\nu}
 =\sigma^\mu{}_{\mu}=0,
 \qquad
 \omega^\nu{}_{\mu}\lambda^\mu{}_{\nu}
 =\omega^\mu{}_{\mu}=0.
\end{equation}
Every cross term with the acceleration vanishes due to orthogonality:
\begin{align}
 \sigma^\nu{}_{\mu}a^\mu u_\nu&=0,&
 \omega^\nu{}_{\mu}a^\mu u_\nu&=0,&
 \lambda^\nu{}_{\mu}a^\mu u_\nu&=0,\\
 a^\nu u_\mu\sigma^\mu{}_{\nu}&=0,&
 a^\nu u_\mu\omega^\mu{}_{\nu}&=0,&
 a^\nu u_\mu\lambda^\mu{}_{\nu}&=0.
\end{align}
Thus all sixteen products have been accounted for, and the quadratic
contraction reduces to
\begin{equation}
 \boxed{u^\nu{}_{;\mu}u^\mu{}_{;\nu}
       =\sigma^2-\omega^2+\frac13\Theta^2.}
 \label{eq:quadratic}
\end{equation}
Substitution in Eq.~\eqref{eq:pre-quadratic} gives
\begin{align}
 \nabla_\mu a^\mu
 &=\sigma^2-\omega^2+\frac13\Theta^2
    +\frac{d\Theta}{ds}-R_{\mu\nu}u^\mu u^\nu,
\end{align}
which, on rearranging, is the Raychaudhuri Equation
\eqref{eq:raychaudhuri}.

\section{Raychaudhuri Equation for a Perfect Fluid}

For a perfect fluid, the stress-energy tensor is Eq.~\eqref{eq:perfect-fluid}:
\begin{equation}
 T_{\mu\nu}=p g_{\mu\nu}+(\rho+p)u_\mu u_\nu.
\end{equation}
The Einstein field equation is
\begin{equation}
 R_{\mu\nu}=-8\pi G\left(T_{\mu\nu}
              -\frac12 g_{\mu\nu}T^\lambda{}_{\lambda}\right).
 \label{eq:einstein-trace-reversed}
\end{equation}
We evaluate both contractions required by this equation. For the trace,
\begin{align}
 T^\lambda{}_{\lambda}
 &=g^{\mu\nu}T_{\mu\nu}\\
 &=p\,g^{\mu\nu}g_{\mu\nu}
    +(\rho+p)g^{\mu\nu}u_\mu u_\nu\\
 &=4p+(\rho+p)(-1)\\
 &=3p-\rho.
\end{align}
For the time-time projection,
\begin{align}
 T_{\mu\nu}u^\mu u^\nu
 &=p(u^\mu u_\mu)
   +(\rho+p)(u^\mu u_\mu)(u^\nu u_\nu)\\
 &=-p+(\rho+p)=\rho.
\end{align}
Now contract Eq.~\eqref{eq:einstein-trace-reversed} with
$u^\mu u^\nu$. Because $g_{\mu\nu}u^\mu u^\nu=-1$,
\begin{align}
 R_{\mu\nu}u^\mu u^\nu
 &=-8\pi G\left[T_{\mu\nu}u^\mu u^\nu
       -\frac12(g_{\mu\nu}u^\mu u^\nu)T^\lambda{}_{\lambda}\right]\\
 &=-8\pi G\left[\rho+\frac12(3p-\rho)\right]\\
 &=-8\pi G\left(\frac12\rho+\frac32p\right)\\
 &=-4\pi G(\rho+3p).
\end{align}
Inserting this result into Eq.~\eqref{eq:raychaudhuri} gives
\begin{equation}
 \boxed{\frac{d\Theta}{ds}+\frac13\Theta^2
  +(\sigma^2-\omega^2)-\nabla_\mu a^\mu
  =-4\pi G(\rho+3p).}
 \label{eq:raychaudhuri-fluid}
\end{equation}
For a geodesic congruence $a^\mu=0$ everywhere, so the acceleration
divergence also vanishes. The equation simplifies to
\begin{equation}
 \boxed{\frac{d\Theta}{ds}+\frac13\Theta^2
       +(\sigma^2-\omega^2)=-4\pi G(\rho+3p).}
 \label{eq:raychaudhuri-fluid-geodesic}
\end{equation}

\section{Example: Robertson--Walker Spacetime}

As a check, consider spatially flat Robertson--Walker spacetime. The line element is:
\begin{equation}
 ds^2=dt^2-a^2(t)\,\delta_{ij}\,dx^i dx^j.
\end{equation}
Equivalently, the metric tensor entering covariant derivatives is
\begin{equation}
 g_{\mu\nu}dx^\mu dx^\nu
 =-dt^2+a^2(t)\,\delta_{ij}\,dx^i dx^j,
\end{equation}
and therefore
\begin{equation}
 g_{00}=-1,\quad g_{0i}=0,\quad g_{ij}=a^2\delta_{ij},
 \qquad g^{00}=-1,\quad g^{0i}=0,\quad
 g^{ij}=a^{-2}\delta^{ij}.
\end{equation}

\subsection{The affine connection}

Compute the nonzero affine connections explicitly from
\begin{equation}
 \Gamma^\alpha{}_{\mu\nu}
 =\frac12g^{\alpha\beta}
   (\partial_\mu g_{\beta\nu}
   +\partial_\nu g_{\beta\mu}
   -\partial_\beta g_{\mu\nu}).
\end{equation}
The only nonzero metric derivatives are
\begin{equation}
 \partial_0g_{ij}=2a\frac{da}{dt}\delta_{ij},
 \qquad\partial_kg_{\mu\nu}=0.
\end{equation}
For one time and two spatial indices,
\begin{align}
 \Gamma^0{}_{ij}
 &=\frac12g^{00}
   (\partial_i g_{0j}+\partial_j g_{0i}-\partial_0g_{ij})\\
 &=\frac12(-1)\left(-2a\frac{da}{dt}\delta_{ij}\right)
 =a\frac{da}{dt}\delta_{ij}.
\end{align}
For one spatial, one time, and one spatial index,
\begin{align}
 \Gamma^i{}_{0j}
 &=\frac12 g^{ik}
   (\partial_0g_{kj}+\partial_jg_{k0}-\partial_kg_{0j})\\
 &=\frac12\frac{\delta^{ik}}{a^2}
   \left(2a\frac{da}{dt}\delta_{kj}\right)\\
 &=\frac1a\frac{da}{dt}\delta^i{}_j.
\end{align}
Symmetry in the lower indices then gives
$\Gamma^i{}_{j0}=\Gamma^i{}_{0j}$. All other connection components
vanish for these Cartesian spatial coordinates. In particular
$\Gamma^\mu{}_{00}=0$.

\subsection{Expansion, acceleration, shear, and vorticity}

For a comoving congruence,
\begin{equation}
 u^\mu=(1,0,0,0),\qquad u_\mu=(-1,0,0,0).
\end{equation}
Since the coordinate components of $u^\mu$ are constant,
$\partial_\nu u^\mu=0$. Its acceleration is
\begin{align}
 a^\mu
 &=u^\nu\nabla_\nu u^\mu
 =u^\nu\left(\partial_\nu u^\mu
             +\Gamma^\mu{}_{\rho\nu}u^\rho\right)\\
 &=\Gamma^\mu{}_{00}=0.
\end{align}
The congruence is geodesic. Its expansion is
\begin{align}
 \Theta=\nabla_\mu u^\mu
 &=\partial_\mu u^\mu
     +\Gamma^\mu{}_{\rho\mu}u^\rho\\
 &=\Gamma^0{}_{00}
     +\Gamma^1{}_{01}+\Gamma^2{}_{02}+\Gamma^3{}_{03}\\
 &=0+\frac1a\frac{da}{dt}
       +\frac1a\frac{da}{dt}
       +\frac1a\frac{da}{dt}\\
 &=3\frac1a\frac{da}{dt}.
\end{align}
Thus
\begin{definition}[Hubble parameter]
\begin{equation}
 \boxed{H\equiv\frac1a\frac{da}{dt}=\frac13\Theta.}
\end{equation}
\end{definition}

We can also verify, rather than assume, that shear and vorticity vanish.
For the comoving congruence, $a_\mu=0$, so
$B_{\mu\nu}=u_{\mu;\nu}$. Its spatial components are
\begin{align}
 B_{ij}=u_{i;j}
 &=\partial_j u_i-\Gamma^\alpha{}_{ij}u_\alpha\\
 &=0-\Gamma^0{}_{ij}(-1)
 =a\frac{da}{dt}\delta_{ij}.
\end{align}
The time components satisfy $B_{0\nu}=B_{\mu0}=0$. The spatial
projection tensor has $\lambda_{ij}=a^2\delta_{ij}$; hence
\begin{align}
 B_{ij}
 &=\left(\frac1a\frac{da}{dt}\right)
     a^2\delta_{ij}=H\lambda_{ij}
   =\frac13\Theta\lambda_{ij}.
\end{align}
Its symmetric trace-free part therefore vanishes:
\begin{align}
 \sigma_{ij}
 &=\frac12(B_{ij}+B_{ji})-\frac13\Theta\lambda_{ij}\\
 &=H\lambda_{ij}-H\lambda_{ij}=0.
\end{align}
Its antisymmetric part vanishes as well:
\begin{equation}
 \omega_{ij}=\frac12(B_{ij}-B_{ji})=0.
\end{equation}
All time components vanish by orthogonality, so
\begin{equation}
 \boxed{\sigma_{\mu\nu}=0,\qquad\omega_{\mu\nu}=0,
        \qquad a^\mu=0.}
\end{equation}

\subsection{The acceleration equation}

Because $ds=dt$ along a comoving worldline, $d/ds=d/dt$ for scalars
there. Differentiating $\Theta=3a^{-1}da/dt$ gives
\begin{align}
 \frac{d\Theta}{ds}
 &=\frac{d}{dt}\left(3\frac1a\frac{da}{dt}\right)\\
 &=3\left[\frac1a\frac{d^2a}{dt^2}
           -\frac1{a^2}\left(\frac{da}{dt}\right)^2\right].
\end{align}
On the other hand,
\begin{equation}
 \frac13\Theta^2
 =\frac13\left(3\frac1a\frac{da}{dt}\right)^2
 =3\left(\frac1a\frac{da}{dt}\right)^2.
\end{equation}
Now substitute both terms, along with $\sigma^2=\omega^2=0$,
into Eq.~\eqref{eq:raychaudhuri-fluid-geodesic}:
\begin{align}
 -4\pi G(\rho+3p)
 &=\frac{d\Theta}{ds}+\frac13\Theta^2\\
 &=3\left[\frac1a\frac{d^2a}{dt^2}
          -\frac1{a^2}\left(\frac{da}{dt}\right)^2\right]
    +3\left(\frac1a\frac{da}{dt}\right)^2\\
 &=3\frac1a\frac{d^2a}{dt^2}.
\end{align}
The terms quadratic in the Hubble parameter cancel exactly, leaving
\begin{equation}
 \boxed{\frac1a\frac{d^2a}{dt^2}
         =-\frac{4\pi G}{3}(\rho+3p).}
\end{equation}
This is the familiar Robertson--Walker acceleration equation. The
Raychaudhuri Equation therefore reproduces the dynamical result of the
Einstein field equations in the homogeneous, isotropic case.

\chapter{Energy Conditions}
\label{chap:lecture27}

\section{Energy Conditions}

The singularity theorems do not follow from geometry alone.  They also require
assumptions about the matter content of spacetime.  These assumptions are
expressed as restrictions on the stress-energy tensor $T_{\mu\nu}$, known as
\emph{energy conditions}.

Throughout this lecture we specialize to a perfect fluid, with four-velocity
$u^\mu$ normalized by
\begin{equation}
    u^\mu u_\mu = -1,
\end{equation}
and stress-energy tensor
\begin{equation}
    T^{\mu\nu} = p g^{\mu\nu} + (\rho + p) u^\mu u^\nu .
\end{equation}
Lowering the indices gives
\begin{equation}
    T_{\mu\nu} = p g_{\mu\nu} + (\rho + p) u_\mu u_\nu .
\end{equation}
Here $\rho$ is the energy density and $p$ is the isotropic pressure in the local
rest frame of the fluid.

\subsection{Null energy condition}

\begin{definition}[Null energy condition]
For every null vector $\zeta^\mu$,
\begin{equation}
    T_{\mu\nu} \zeta^\mu \zeta^\nu \ge 0.
\end{equation}
\end{definition}

Let us evaluate this for a perfect fluid.  Contracting $T_{\mu\nu}$ with two
copies of $\zeta^\mu$ gives
\begin{align}
    T_{\mu\nu} \zeta^\mu \zeta^\nu
    &= \left[p g_{\mu\nu} + (\rho+p)u_\mu u_\nu\right]\zeta^\mu\zeta^\nu \\
    &= p g_{\mu\nu}\zeta^\mu\zeta^\nu + (\rho+p)(u_\mu\zeta^\mu)(u_\nu\zeta^\nu) \\
    &= p\,\zeta^\mu\zeta_\mu + (\rho+p)(u_\mu\zeta^\mu)^2.
\end{align}
Because $\zeta^\mu$ is null,
\begin{equation}
    \zeta^\mu\zeta_\mu = 0,
\end{equation}
so the pressure term vanishes and we are left with
\begin{equation}
    T_{\mu\nu} \zeta^\mu \zeta^\nu = (\rho+p)(u_\mu\zeta^\mu)^2.
\end{equation}
The factor $(u_\mu\zeta^\mu)^2$ is nonnegative, so the null energy condition is
equivalent to
\begin{equation}
    \boxed{\rho + p \ge 0.}
\end{equation}

\subsection{Weak energy condition}

\begin{definition}[Weak energy condition]
For every timelike vector $w^\mu$,
\begin{equation}
    T_{\mu\nu} w^\mu w^\nu \ge 0.
\end{equation}
Equivalently, every timelike observer measures a nonnegative local energy
density.
\end{definition}

For a perfect fluid,
\begin{align}
    T_{\mu\nu} w^\mu w^\nu
    &= \left[p g_{\mu\nu} + (\rho+p)u_\mu u_\nu\right] w^\mu w^\nu \\
    &= p\,w^\mu w_\mu + (\rho+p)(u_\mu w^\mu)^2.
\end{align}
If $w^\mu$ is taken to be unit timelike, then
\begin{equation}
    w^\mu w_\mu = -1,
\end{equation}
so
\begin{align}
    T_{\mu\nu} w^\mu w^\nu
    &= -p + (\rho+p)(u_\mu w^\mu)^2 \\
    &= \rho (u_\mu w^\mu)^2 + p\left[(u_\mu w^\mu)^2 - 1\right].
\end{align}

To obtain necessary conditions, first choose $w^\mu = u^\mu$.  Then
$u_\mu w^\mu = u_\mu u^\mu = -1$, and hence
\begin{equation}
    T_{\mu\nu} u^\mu u^\nu = \rho.
\end{equation}
Therefore the weak energy condition implies
\begin{equation}
    \rho \ge 0.
\end{equation}

Next consider a timelike observer whose velocity relative to the fluid approaches the speed of light. 
In that limit the factor $(u_\mu w^\mu)^2$ can become arbitrarily large, so the
coefficient of the growing term must be nonnegative.  This requires
\begin{equation}
    \rho + p \ge 0.
\end{equation}

These two inequalities are therefore necessary. To show that they are also sufficient, suppose both hold.   Since $u^\mu$ and $w^\mu$ are
both timelike unit vectors, one has
\begin{equation}
    (u_\mu w^\mu)^2 \ge 1.
\end{equation}
Then
\begin{align}
    T_{\mu\nu} w^\mu w^\nu
    &= -p + (\rho+p)(u_\mu w^\mu)^2 \\
    &= \rho + (\rho+p)\left[(u_\mu w^\mu)^2-1\right].
\end{align}
The first term is nonnegative because $\rho\ge0$, while the second term is
nonnegative because $\rho+p\ge0$ and $(u_\mu w^\mu)^2-1\ge0$.  Hence
\begin{equation}
    T_{\mu\nu} w^\mu w^\nu \ge 0
\end{equation}
for every timelike $w^\mu$.  We conclude that, for a perfect fluid,
\begin{equation}
    \boxed{\text{WEC} \iff \rho\ge0,\quad \rho+p\ge0.}
\end{equation}

\subsection{Strong energy condition}

\begin{definition}[Strong energy condition]
For every timelike vector $w^\mu$,
\begin{equation}
    \left(T_{\mu\nu} - \frac12 T g_{\mu\nu}\right) w^\mu w^\nu \ge 0,
    \qquad T \equiv T^\lambda{}_{\lambda}.
\end{equation}
\end{definition}

For a perfect fluid,
\begin{align}
    T &= g_{\mu\nu} T^{\mu\nu}
      = p g_{\mu\nu}g^{\mu\nu} + (\rho+p) g_{\mu\nu} u^\mu u^\nu \\
      &= 4p + (\rho+p)(-1) \\
      &= 3p - \rho.
\end{align}
Now evaluate the strong energy condition on the fluid four-velocity
$w^\mu = u^\mu$:
\begin{align}
    \left(T_{\mu\nu} - \frac12 T g_{\mu\nu}\right)u^\mu u^\nu
    &= T_{\mu\nu}u^\mu u^\nu - \frac12 T g_{\mu\nu}u^\mu u^\nu \\
    &= \rho - \frac12 T(-1) \\
    &= \rho + \frac12(3p-\rho) \\
    &= \frac12(\rho+3p).
\end{align}
Therefore the strong energy condition implies
\begin{equation}
    \rho + 3p \ge 0.
\end{equation}
As with the weak energy condition, taking a timelike vector toward a null
direction yields the additional condition
\begin{equation}
    \rho + p \ge 0.
\end{equation}
Hence, for a perfect fluid,
\begin{equation}
    \boxed{\text{SEC} \iff \rho+3p\ge0,\quad \rho+p\ge0.}
\end{equation}

The strong energy condition can be written geometrically by using the
trace-reversed Einstein equation,
\begin{equation}
    R_{\mu\nu} = -8\pi G \left(T_{\mu\nu} - \frac12 T g_{\mu\nu}\right).
\end{equation}
Multiplying by $w^\mu w^\nu$ gives
\begin{equation}
    R_{\mu\nu} w^\mu w^\nu
    = -8\pi G \left(T_{\mu\nu} - \frac12 T g_{\mu\nu}\right) w^\mu w^\nu.
\end{equation}
Therefore the strong energy condition is equivalent to
\begin{equation}
    \boxed{R_{\mu\nu} w^\mu w^\nu \le 0.}
\end{equation}
This is precisely the combination that appears in the timelike
Raychaudhuri Equation.

\subsection{Dominant energy condition}

\begin{definition}[Dominant energy condition]
For every future-directed timelike vector $w^\mu$,
\begin{equation}
    T_{\mu\nu} w^\mu w^\nu \ge 0,
\end{equation}
and the energy-flux vector
\begin{equation}
    V^\mu \equiv -T^{\mu\nu}w_\nu
\end{equation}
is future-directed and non-spacelike:
\begin{equation}
    V^\mu V_\mu \le 0.
\end{equation}
\end{definition}

Thus the dominant energy condition includes the weak energy condition and adds
the requirement that energy and momentum not flow outside the light cone.

For a perfect fluid,
\begin{align}
    V^\mu
    &= -\left[p g^{\mu\nu} + (\rho+p)u^\mu u^\nu\right] w_\nu \\
    &= -p w^\mu - (\rho+p)(u^\nu w_\nu)u^\mu.
\end{align}
Now square this vector:
\begin{align}
    V^\mu V_\mu
    &= \Big[-p w^\mu - (\rho+p)(u\cdot w)u^\mu\Big]
       \Big[-p w_\mu - (\rho+p)(u\cdot w)u_\mu\Big] \\
    &= p^2 w^\mu w_\mu
      +2p(\rho+p)(u\cdot w)^2
      +(\rho+p)^2 (u\cdot w)^2 u^\mu u_\mu \\
    &= p^2(-1) + 2p(\rho+p)(u\cdot w)^2 - (\rho+p)^2 (u\cdot w)^2 \\
    &= -p^2 + (u\cdot w)^2\Big[2p(\rho+p) - (\rho+p)^2\Big] \\
    &= -p^2 + (u\cdot w)^2(\rho+p)(p-\rho).
\end{align}
Therefore
\begin{equation}
    V^\mu V_\mu = -p^2 + (\rho+p)(p-\rho)(u\cdot w)^2.
\end{equation}
For this to be non-spacelike for every timelike $w^\mu$, together with the weak
energy condition, one finds
\begin{equation}
    -\rho \le p \le \rho.
\end{equation}
Equivalently,
\begin{equation}
    \boxed{\text{DEC} \iff \rho \ge |p|.}
\end{equation}

For a barotropic fluid, the sound speed is
\begin{equation}
    c_s^2 = \frac{d p}{d \rho}.
\end{equation}
Causality suggests the physically reasonable condition
\begin{equation}
    c_s^2 \le 1,
\end{equation}
so that small disturbances do not propagate faster than light.  

\section{Summary of the Energy Conditions}

Let $w^\mu$ denote a timelike vector field and $\zeta^\mu$ a null vector field.
For a perfect fluid, the standard energy conditions may be summarized as
follows.  

\begin{center}
\renewcommand{\arraystretch}{1.45}
\begin{tabular}{>{\raggedright\arraybackslash}p{0.16\textwidth}
                >{\raggedright\arraybackslash}p{0.45\textwidth}
                >{\raggedright\arraybackslash}p{0.21\textwidth}}
\toprule
Condition & General form & Perfect fluid \\
\midrule
Null &
$T_{\mu\nu}\zeta^\mu\zeta^\nu\ge0$,
$\zeta^\mu$ null &
$\rho+p\ge0$ \\

Weak &
$T_{\mu\nu}w^\mu w^\nu\ge0$,
$w^\mu$ timelike &
$\rho\ge0,\quad \rho+p\ge0$ \\

Strong &
$\left(T_{\mu\nu}-\frac12 Tg_{\mu\nu}\right)w^\mu w^\nu\ge0$
(or equivalently $R_{\mu\nu}w^\mu w^\nu\le0$) &
$\rho+3p\ge0,\quad \rho+p\ge0$ \\

Dominant &
$T_{\mu\nu}w^\mu w^\nu\ge0$ and
$-T^\mu{}_{\nu}w^\nu$ future-directed non-spacelike &
$\rho\ge|p|$ \\
\bottomrule
\end{tabular}
\end{center}

\chapter{Trapped Surfaces and Geodesic Incompleteness}
\label{chap:lecture28}

\section{Raychaudhuri Equation and convergence}

We return to the Raychaudhuri Equation derived in Chapter~\ref{chap:lecture26}.  For a timelike
geodesic congruence with unit tangent $u^\mu=dx^\mu/ds$, its expansion is
\begin{equation}
  \Theta=\nabla_\mu u^\mu,
  \qquad u^\mu u_\mu=-1,
\end{equation}
where $s$ denotes proper time along the geodesics.  If the congruence is
hypersurface-orthogonal, the vorticity vanishes, $\omega_{\mu\nu}=0$.
The Raychaudhuri Equation then takes the form
\begin{equation}
 \boxed{\frac{d\Theta}{ds}+\frac13\Theta^2+\sigma^2
             -R_{\mu\nu}u^\mu u^\nu=0,}
 \label{eq:ray-timelike}
\end{equation}
with $\sigma^2=\sigma_{\mu\nu}\sigma^{\mu\nu}\ge0$.

To see the importance of the different terms, solve explicitly for the
proper-time derivative:
\begin{align}
 \frac{d\Theta}{ds}
   &= -\frac13\Theta^2-\sigma^2+R_{\mu\nu}u^\mu u^\nu\\
   &\le -\frac13\Theta^2+R_{\mu\nu}u^\mu u^\nu,
\end{align}
since $-\sigma^2\le0$.  The strong energy condition (SEC) implies
\begin{equation}
    R_{\mu\nu}u^\mu u^\nu\le0.
\end{equation}
Consequently,
\begin{equation}
 \boxed{\frac{d\Theta}{ds}+\frac13\Theta^2\le0.}
 \label{eq:ray-inequality}
\end{equation}
Thus a congruence that starts with $\Theta<0$ cannot evolve back to
$\Theta>0$ while these assumptions remain valid.  In fact, the inequality
will give a stronger result: initially converging timelike geodesics focus
within a finite interval of proper time.

\section{Trapped surfaces}

For a small bundle of geodesics, the expansion measures the fractional
rate of change of the transverse volume (or, for a null bundle,
transverse area).  An expanding bundle has $\Theta>0$; a bundle with
zero instantaneous expansion has $\Theta=0$; and a contracting bundle
has $\Theta<0$.

\begin{center}
\begin{tikzpicture}[x=1cm,y=1cm,>=Latex]
  \foreach \xx/\lab in {0/{\Theta>0},4.0/{\Theta=0},8.0/{\Theta<0}}{
    \node at (\xx,1.74) {$\lab$};
  }
  \draw[thick,-{Latex[length=2.2mm]}] (-0.52,0)--(-1.02,1.2);
  \draw[thick,-{Latex[length=2.2mm]}] (0,0)--(0,1.2);
  \draw[thick,-{Latex[length=2.2mm]}] (0.52,0)--(1.02,1.2);
  \foreach \xx in {3.5,4,4.5}{\draw[thick,-{Latex[length=2.2mm]}] (\xx,0)--(\xx,1.2);}
  \draw[thick,-{Latex[length=2.2mm]}] (7.05,0)--(7.58,1.2);
  \draw[thick,-{Latex[length=2.2mm]}] (8.0,0)--(8.0,1.2);
  \draw[thick,-{Latex[length=2.2mm]}] (8.95,0)--(8.42,1.2);
  \node[below] at (0,-.13) {diverging};
  \node[below] at (4,-.13) {parallel};
  \node[below] at (8,-.13) {converging};
\end{tikzpicture}
\end{center}

A trapped surface concerns the two independent families of future-directed
\emph{null} geodesics orthogonal to a closed two-dimensional surface.  This is the geometrically precise form of the definition sketched earlier.

\begin{definition}[Future trapped surface]
A \emph{future trapped surface} is a closed, spacelike, two-dimensional
surface for which the expansions of \emph{both} future-directed null-normal
congruences are negative:
\begin{equation}
 \boxed{\Theta_{(+)}<0,\qquad\Theta_{(-)}<0.}
\end{equation}
\end{definition}

A normal surface has an inward-pointing future null family with negative
expansion and an outward-pointing one with positive expansion.  A surface
with both future expansions positive is \emph{past trapped}, also called
\emph{anti-trapped}, as in the white-hole region of the extended
Schwarzschild solution.

\begin{center}
\begin{tikzpicture}[x=1cm,y=1cm,>=Latex]
  \draw[->,thin] (-3.55,0)--(3.55,0) node[right] {$X$};
  \draw[->,thin] (0,-0.35)--(0,3.7) node[above] {$T$};
  \draw[very thick] (0,0)--(-2.75,2.75);
  \draw[very thick] (0,0)--(2.75,2.75);
  \draw[very thick,decorate,decoration={zigzag,segment length=5.2pt,amplitude=1.1pt}]
       (-2.75,2.75)--(2.75,2.75);
  \node[above,fill=white,inner sep=2pt] at (0,2.92) {$r=0$ (singularity)};
  \node[rotate=45,below] at (1.92,1.92) {future horizon};
  \node[rotate=-45,below] at (-1.92,1.92) {future horizon};
  \draw[semithick,-{Latex[length=2mm]}] (-1.17,1.42)--(-1.07,2.37);
  \draw[semithick,-{Latex[length=2mm]}] (-.48,.85)--(-.58,1.88);
  \draw[semithick,-{Latex[length=2mm]}] (.30,.72)--(.48,1.75);
  \draw[semithick,-{Latex[length=2mm]}] (1.0,1.38)--(.83,2.35);
  \node[fill=white,inner sep=1.5pt] at (0,0.34) {black-hole interior};
\end{tikzpicture}
\end{center}

In the Schwarzschild black-hole interior, future causal directions tend toward
smaller areal radius $r$.  In the Penrose picture the future spacelike
singularity $r=0$ lies above the entire interior region.  The sketch makes
the causal orientation visible; to prove trapping, however, we must examine
\emph{both null expansions}, not just the direction of an individual worldline.

\section{Trapped spheres in Schwarzschild spacetime}

\textbf{Proposition.} The spherical sections with $0<r<R_S$ in the
future Schwarzschild black-hole interior are future trapped. On the
horizon, $r=R_S=2GM$, the outward future null expansion vanishes while
the inward future null expansion is negative. The horizon sections are
therefore \emph{marginally outer trapped}.

\medskip
\noindent\textbf{Proof.}
The area of a sphere of constant Schwarzschild radius $r$ is
\begin{equation}
    A=4\pi r^2.
\end{equation}
To determine whether the sphere is trapped, we need the rate of change
of this area along \emph{both} future-directed radial null normals.

Write
\begin{equation}
    f(r)=1-\frac{R_S}{r},\qquad R_S=2GM.
\end{equation}
As in Chapter 19, introduce the ingoing Eddington--Finkelstein coordinate
$v=t+r^*$, where $dr^*/dr=1/f(r)$. Since $dt=dv-dr/f(r)$, the radial
part of the line element becomes
\begin{align}
    f\,dt^2-\frac{dr^2}{f}
    &=f\left(dv-\frac{dr}{f}\right)^2-\frac{dr^2}{f}\\
    &=f\,dv^2-2\,dv\,dr.
\end{align}
Thus
\begin{equation}
    ds^2=f(r)\,dv^2-2\,dv\,dr-r^2d\Omega^2.
    \label{eq:ef-metric}
\end{equation}
This form is regular at the future horizon $r=R_S$.

Two future-directed radial null normals to the symmetry spheres can be
chosen as
\begin{equation}
    \ell^\mu\partial_\mu
      =\partial_v+\frac{f(r)}{2}\,\partial_r,
    \qquad
    n^\mu\partial_\mu=-\partial_r.
    \label{eq:null-normals}
\end{equation}
Both vectors are null: the radial line element vanishes for
$(dv,dr)=(1,f/2)$ and for $(dv,dr)=(0,-1)$.
The first normal is outward-directed outside the horizon, while the
second is inward-directed. Their rates of change of $r$ are
\begin{equation}
    \ell^\mu\partial_\mu r=\frac{f(r)}{2},
    \qquad
    n^\mu\partial_\mu r=-1.
\end{equation}

For either future-directed null normal $k^\mu$, consider a
small bundle of neighboring radial null rays orthogonal to
the sphere. The expansion measures how the cross-sectional
area of this bundle changes as we follow the rays.

To see this explicitly, consider rays separated by a small
solid angle $\delta\Omega$. Since the rays are radial, their
angular coordinates remain constant, but their physical
transverse separation depends on the Schwarzschild radius
$r$. The cross-sectional area of the bundle is
\begin{equation}
    \delta A = r^2\,\delta\Omega.
\end{equation}
Thus, as the rays move toward larger or smaller $r$, the
area of the bundle increases or decreases accordingly.

Let $\lambda$ be a parameter along the null rays, so that
$k^\mu=dx^\mu/d\lambda$. The expansion is defined as the
fractional rate of change of the transverse area:
\begin{align}
    \Theta_{(k)}
    &=\frac{1}{\delta A}\frac{d(\delta A)}{d\lambda}\\
    &=\frac{1}{r^2}\frac{d(r^2)}{d\lambda}\\
    &=\frac{2}{r}\frac{dr}{d\lambda}\\
    &=\frac{2}{r}\,k^\mu\partial_\mu r.
\end{align}

By spherical symmetry, this is also the fractional rate
of change of the area $A=4\pi r^2$ of the entire sphere:
\begin{equation}
    \Theta_{(k)}
    =\frac{1}{A}\,\mathcal{L}_k A
    =\frac{2}{r}\,k^\mu\partial_\mu r.
\end{equation}
A positive expansion means that neighboring rays are
diverging, while a negative expansion means that they
are converging.

Substituting the two null normals gives
\begin{equation}
    \boxed{\Theta_{(\ell)}=\frac{f(r)}{r}
      =\frac{1}{r}\left(1-\frac{R_S}{r}\right),
      \qquad
      \Theta_{(n)}=-\frac{2}{r}.}
    \label{eq:null-expansions}
\end{equation}
Therefore,
\begin{align}
    r>R_S &: \quad \Theta_{(\ell)}>0,\quad\Theta_{(n)}<0
      &&\text{(normal spheres)},\\
    r=R_S &: \quad \Theta_{(\ell)}=0,\quad\Theta_{(n)}<0
      &&\text{(marginally outer trapped)},\\
    0<r<R_S &: \quad \Theta_{(\ell)}<0,\quad\Theta_{(n)}<0
      &&\text{(future trapped spheres)}.
\end{align}
Inside the horizon, \emph{both} future-directed families of radial light
rays converge toward decreasing area. This is precisely the defining
property of a future trapped surface. \hfill $\square$

\section{Focusing in finite proper time}

\textbf{Focusing theorem (timelike form).}
Suppose a timelike geodesic congruence is hypersurface-orthogonal,
the strong energy condition holds, and initially
$\Theta(s_0)=\Theta_0<0$.  Then the expansion becomes unboundedly
negative within the proper-time interval
\begin{equation}
 \boxed{\Delta s\le\frac{3}{|\Theta_0|}.}
 \label{eq:focusing-bound}
\end{equation}

\textbf{Proof.} From Eq.~\eqref{eq:ray-inequality},
\begin{equation}
 \frac{d\Theta}{ds}\le-\frac13\Theta^2.
\end{equation}
First consider the limiting case in which equality holds.  Separating
variables,
\begin{align}
 \frac{d\Theta}{ds}&=-\frac13\Theta^2,\\
 \frac{d\Theta}{\Theta^2}&=-\frac13\,ds,\\
 -d\!\left(\frac1\Theta\right)&=-\frac13\,ds,\\
 d\!\left(\frac1\Theta\right)&=\frac13\,ds.
\end{align}
Integrating from $s_0$ to $s$ gives
\begin{align}
 \int_{1/\Theta_0}^{1/\Theta(s)}d\!\left(\frac1\Theta\right)
 &=\frac13\int_{s_0}^{s}ds',\\
 \frac1{\Theta(s)}-\frac1{\Theta_0}&=\frac{s-s_0}{3}.
\end{align}
Solving for the expansion,
\begin{equation}
 \Theta(s)=\frac{\Theta_0}{1+\frac13\Theta_0(s-s_0)}.
 \label{eq:theta-solution}
\end{equation}
For $\Theta_0<0$, the denominator reaches zero at
\begin{equation}
 s-s_0=-\frac3{\Theta_0}=\frac3{|\Theta_0|}.
\end{equation}
Approaching this time from below, $\Theta(s)\to-\infty$.

For the general inequality, where shear and Ricci focusing may make
$d\Theta/ds$ even more negative, divide by $\Theta^2>0$ as long as
$\Theta$ is finite and negative:
\begin{align}
 -\frac1{\Theta^2}\frac{d\Theta}{ds}&\ge\frac13,\\
 \frac{d}{ds}\!\left(\frac1\Theta\right)&\ge\frac13.
\end{align}
Integration gives
\begin{equation}
 \frac1{\Theta(s)}\ge\frac1{\Theta_0}+\frac{s-s_0}{3}.
\end{equation}
The left-hand side remains negative as long as $\Theta(s)<0$ is
finite.  But the right-hand side becomes zero at
$s-s_0=3/|\Theta_0|$.  Hence the expansion must become unboundedly
negative no later than that time, establishing
Eq.~\eqref{eq:focusing-bound}. The bundle therefore develops a focal point or caustic, 
where its infinitesimal cross-sectional volume collapses. 

\subsection*{Null focusing and trapped surfaces}

Because a trapped surface is defined through null normals, we now derive the corresponding focusing result for null congruences.  
For an affinely parametrized twist-free null
congruence, with affine parameter $\lambda$ and expansion $\Theta$,
the Raychaudhuri Equation has a factor $1/2$ (there are two transverse
dimensions):
\begin{equation}
 \frac{d\Theta}{d\lambda}+\frac12\Theta^2
       +\sigma_{\mu\nu}\sigma^{\mu\nu}-R_{\mu\nu}k^\mu k^\nu=0.
\end{equation}
The null energy condition implies $R_{\mu\nu}k^\mu k^\nu\le0$.  With nonnegative shear,
\begin{equation}
 \frac{d\Theta}{d\lambda}\le-\frac12\Theta^2.
\end{equation}
As in the timelike case,
\begin{align}
 \frac{d}{d\lambda}\left(\frac1\Theta\right)&\ge\frac12,\\
 \frac1{\Theta(\lambda)}&\ge\frac1{\Theta_0}+\frac{\lambda-\lambda_0}{2}.
\end{align}
Thus, if $\Theta_0<0$, the null geodesics focus within affine length
\begin{equation}
 \boxed{\Delta\lambda\le\frac2{|\Theta_0|}.}
\end{equation}
The timelike result uses the \emph{strong}
energy condition, while null focusing uses the \emph{null} energy
condition.  In conjunction with suitable global assumptions, the latter
is the main ingredient in Penrose's trapped-surface singularity theorem.

\section{Geodesic completeness}

\begin{definition}[Timelike geodesic completeness]
A spacetime is \emph{timelike geodesically complete} if every
inextendible timelike geodesic admits a proper-time parameter covering
all real values,
\begin{equation}
 \boxed{s\in(-\infty,+\infty).}
\end{equation}
If an inextendible timelike geodesic has a finite endpoint of proper
time in either direction, the spacetime is timelike geodesically incomplete.
\end{definition}

The same idea applies to null geodesics, except that a null geodesic has
no proper time.  It is instead parametrized by an affine parameter
$\lambda$; if an inextendible null geodesic has finite affine length,
the spacetime is \emph{null geodesically incomplete}.

The Schwarzschild spacetime, because of the $r=0$ curvature singularity,
and Robertson--Walker models with a genuine big-bang or big-crunch
singular boundary are familiar examples of geodesically incomplete
spacetimes.  The singularity theorems formulate their conclusions in
terms of the existence of incomplete causal geodesics; they do not,
in general, require a divergence of a curvature invariant.

\bibliographystyle{unsrturl}
\bibliography{Bibliography}

\end{document}